\documentclass[11pt,a4paper]{article}

\usepackage[T1]{fontenc}
\usepackage[utf8]{inputenc}
\usepackage{lmodern}
\usepackage[margin=2.5cm]{geometry}
\usepackage{microtype}
\usepackage{authblk}   
\usepackage{colortbl}%
\usepackage[numbers,square,sort]{natbib}
\usepackage{graphicx}
\usepackage{float}
\usepackage{booktabs}                %
\usepackage{tabularx}
\usepackage{enumitem}
\usepackage[most]{tcolorbox} 
\usepackage[bottom]{footmisc}       %
\usepackage[pagebackref,hidelinks]{hyperref}              %
\usepackage[acronym,nopostdot,nogroupskip]{glossaries}
\makeglossaries
\makeatletter\def\@glotype@acronym@in{gls}\makeatother
\newacronym{stpa}{STPA}{System-Theoretic Process Analysis}
\newacronym{stamp}{STAMP}{Systems-Theoretic Accident Model and Processes}
\newacronym{gpu}{GPU}{graphics processing unit}
\newacronym{c4isr}{C4ISR}{Command, Control, Communications, Computers, Intelligence, Surveillance, and Reconnaissance}
\newacronym{asat}{ASAT}{anti-satellite technology}
\newacronym{usa}{USA}{United States of America}
\newacronym{aisi}{AISI}{AI Security Institute}
\newacronym{salt}{SALT}{Strategic Arms Limitation Treaty}
\newacronym{darpa}{DARPA}{Defense Advanced Research Projects Agency}
\newacronym{loc}{LoC}{loss of control}
\newacronym{ai}{AI}{artificial intelligence}
\newacronym{agi}{AGI}{artificial general intelligence}
\newacronym{asi}{ASI}{artificial super intelligence}
\newacronym{llm}{LLM}{large language model}
\newacronym{nasa}{NASA}{National Aeronautics and Space Administration}
\newacronym{esa}{ESA}{European Space Agency}
\newacronym{leo}{LEO}{Low Earth orbit}
\newacronym{meo}{MEO}{Medium Earth Orbit}
\newacronym{geo}{GEO}{Geostationary Orbit}
\newacronym{heo}{HEO}{High Earth Orbit}
\newacronym{unoosa}{UNOOSA}{United Nations Office for Outer Space Affairs}
\newacronym{oecd}{OECD}{Organisation for Economic Co-operation and Development}
\newacronym{itu}{ITU}{International Telecommunication Union}
\newacronym{ost}{OST}{Outer Space Treaty 1967}
\newacronym{copuos}{COPUOS}{Committee on the Peaceful Uses of
Outer Space}
\newacronym{un}{UN}{United Nations}
\newacronym{pnt}{PNT}{Position, Navigation and Timing}
\newacronym{nato}{NATO}{North Atlantic Treaty Organization}
\newacronym{ec}{EC}{European Commission}
\newacronym{unidir}{UNIDIR}{The United Nations Institute for Disarmament Research}
\newacronym{uca}{UCA}{unsafe control action}
\newacronym{cdm}{CDM}{conjunction data message}
\newacronym{c2}{C2}{command and control}
\newacronym{conops}{CONOPS}{concept of operations}
\newacronym{gnss}{GNSS}{Global Navigation Satellite System}
\newacronym{iss}{ISS}{International Space Station}
\newacronym{fcc}{FCC}{Federal Communications Commission}
\newacronym{faa}{FAA}{Federal Aviation Administration}
\newacronym{noaa}{NOAA}{National Oceanic and Atmospheric Administration}
\newacronym{us}{US}{United States}
\newacronym{eu}{EU}{European Union}
\newacronym{ngso}{NGSO}{non-geostationary orbit}
\newacronym{gso}{GSO}{geostationary orbit}
\newacronym{tracss}{TraCSS}{Traffic Coordination System for Space}
\newacronym{colregs}{COLREGs}{International Regulations for Preventing Collisions at Sea 1972}
\newacronym{ais}{AIS}{Automatic Identification System}
\newacronym{imo}{IMO}{International Maritime Organization}
\newacronym{nistairmf}{NIST AI RMF}{National Institute of Standards and Technology's Artificial Intelligence Risk Management Framework}
\newacronym{jpl}{JPL}{Jet Propulsion Laboratory}
\newacronym{lstm}{LSTM}{long short-term memory}
\newacronym{smap}{SMAP}{Soil Moisture Active Passive}
\newacronym{vsgs}{VSGS}{Virtual Space Ground System}
\newacronym{ntu}{NTU}{Nanyang Technological University}
\newacronym{cream}{CREAM}{Collision Risk Estimation and Automated Mitigation}
\newacronym{crash}{CRASH}{Collision Realization And Significant Harm}
\newacronym{kcps}{KCPS}{Kessler--Cour-Palais syndrome}
\newacronym{tpu}{TPU}{tensor processing unit}
\newacronym{ipo}{IPO}{initial public offering}
\newacronym{stpa-sec}{STPA-Sec}{System-Theoretic Process Analysis for Security}
\newacronym{cem}{CEM}{Common Methodology for Information Technology Security Evaluation}
\newacronym{cisa}{CISA}{Cybersecurity and Infrastructure Security Agency}
\newacronym{mac}{MAC}{Medium Access Control}
\newacronym{rta}{RTA}{Runtime Assurance}
\newacronym{rsi}{RSI}{Recursive Self-Improvement}
\newacronym{spaceisac}{Space ISAC}{Space Information Sharing and Analysis Center}
\newacronym{gps}{GPS}{Global Positioning System}
\newacronym{toe}{TOE}{Target of Evaluation}
\newacronym{cbo}{CBO}{Congressional Budget Office}
\newacronym{uk}{UK}{United Kingdom}
\newacronym{emp}{EMP}{Electromagnetic Pulse}
\newacronym{eo}{EO}{Earth Observation}
\newacronym{iaio}{IAIO}{International AI Organisation}
\newacronym{d2d}{D2D}{Direct-to-Device}
\newacronym{ttnc}{TT\&C}{Telemetry, tracking and command}
\newacronym{ccsds}{CCSDS}{Consultative Committee for Space Data Systems}
\newacronym{isp}{ISP}{internet service provider}
\newacronym{cpu}{CPU}{Central Processing Unit}
\newacronym{fpga}{FPGA}{Field-Programmable Gate Array}
\newacronym{asic}{ASIC}{Application-Specific Integrated Circuit}
\newacronym{sram}{SRAM}{Static Random-Access Memory}
\newacronym{ilrs}{ILRS}{International Lunar Research Station}
\newacronym{inpe}{INPE}{National Institute for Space Research}
\newacronym{pslv}{PSLV}{Polar Satellite Launch Vehicle}
\newacronym{deter}{DETER}{Real-Time Deforestation Detection System}
\newacronym{isro}{ISRO}{Indian Space Research Organisation}
\newacronym{cbers}{CBERS}{China--Brazil Earth Resources Satellite }

\usepackage[nameinlink,capitalise]{cleveref}
\usepackage{orcidlink}               %
\usepackage{longtable,array,calc}    %
\usepackage{multirow}
\usepackage{soul}                    %
\usepackage{xurl}                    %

\DeclareUnicodeCharacter{0278}{\ensuremath{\phi}}   %
\DeclareUnicodeCharacter{2010}{-}                   %
\DeclareUnicodeCharacter{2192}{\ensuremath{\rightarrow}}
\DeclareUnicodeCharacter{03A6}{\ensuremath{\Phi}}   %

\setlist{itemsep=2pt,topsep=4pt}
\graphicspath{{figures/}}
\counterwithin{figure}{section}   %
\counterwithin{table}{section}    %

\usepackage{enumitem}

\newtcolorbox{keyfindings}[1][Key findings]{%
  colback=gray!5,colframe=gray!60,title=#1,fonttitle=\bfseries,
  before upper={\setlist[itemize]{leftmargin=*}}}

\title{Pathways to Harm from AI in Satellite Systems: An Interdisciplinary Analysis for AI Safety and Space Governance}

\author[1]{Alixandra Acker\,\orcidlink{0009-0000-4116-937X}}
\author[1]{Chloë Allen-Ede\,\orcidlink{0009-0007-3979-6252}}
\author[1]{Luke Chambers\, \orcidlink{0009-0000-7144-431X}}
\author[1,2]{Dona Chathuni Piumika Kuruppuaratchi\,\orcidlink{0000-0001-7537-8903}}
\author[1,3]{William E. Lippert\,\orcidlink{0000-0001-6546-6109}}
\author[1,4]{Yvan I. Russell\,\orcidlink{0000-0003-4608-4791}}
\author[1,5]{Olga Shkabura\,\orcidlink{0009-0005-1131-4368}}
\author[1]{Omar Sinno\,\orcidlink{0009-0007-3009-6807}}
\author[6,7]{Arden S.\,H. Tsang\,\orcidlink{0009-0008-0782-5394}}
\author[7]{Fabio Spagliardi\,\orcidlink{0000-0003-4829-6413}}
\author[8]{Sean P. Fillingham\,\orcidlink{0000-0002-8425-0351}}
\author[1,7]{Stefano Vergani\,\orcidlink{0000-0001-8653-3841}\thanks{Corresponding author: \href{mailto:stefano.vergani@kcl.ac.uk}{stefano.vergani@kcl.ac.uk}}}

\affil[1]{Supervised Program for Alignment Research (SPAR)}
\affil[2]{Department of Astronomy, University of Maryland, College Park, MD, USA}
\affil[3]{Global Governance Institute, Brussels, Belgium}
\affil[4]{Department of Psychology, Middlesex University, London, UK}
\affil[5]{Sa\"{\i}d Business School, University of Oxford, Oxford, UK}
\affil[6]{Institute of Astronomy, University of Cambridge, Cambridge, UK}
\affil[7]{Department of Physics, King's College London, London, UK}
\affil[8]{ERA Cambridge, Cambridge, UK}

\date{}
\begin{document}
\maketitle

\begin{abstract}
Artificial intelligence is entering satellite systems, from ground operations to on-board processing and orbital data centres, yet AI safety research and space governance have developed largely apart. We present an analysis, aimed at both communities, of how AI changes the pathways to harm in satellite systems. We model a Starlink-informed megaconstellation built from publicly sourced documents. Our findings apply to this model, since SpaceX's internal procedures are not public. We analyse it with System-Theoretic Process Analysis (STPA) for loss of control and its security extension, STPA-Sec, for deliberate attack, map the results onto US space regulation, and examine power concentration and military use. AI in ground operations does not create new kinds of unsafe commands to the satellites, but adds new pathways by which the existing ones can occur. Additionally, control can be lost even when a human approves every command, if operators see the constellation only through the AI. A compromised planning AI can issue plans that are valid but still break the operator's service obligations. Licensing can be satisfied without showing that these risks are controlled: the strictest software assurance applies to launch and re-entry, not to orbital operations. Control of AI-enabled space infrastructure is concentrating in the United States and China, and to an unusual degree in one company, SpaceX, which operates most of the world's active satellites, and dependent states gain leverage but no control over the systems that serve them. On military satellites, an AI malfunction could be read as an attack by a nuclear-armed state. A risk assessment adapted from the UK National Risk Register identifies politically motivated restriction of service as the most likely significant risk, and nuclear escalation as the most severe.
\end{abstract}

\noindent\textbf{Keywords:} artificial intelligence; satellites; space governance;
AI safety; cybersecurity; STPA; C4ISR; power concentration.

\vspace{1em}

\newpage

\section{Introduction}\label{sec:introduction}

\Gls{ai} has had a transformative effect on research \citep{wang_scientific_2023}, defence \citep{horowitz_artificial_2018}, and society in
general \citep{sajadieh_artificial_2026}. Advances in edge computing have made it possible to run \gls{ai} models on devices with limited computing resources \citep{zhou_edge_2019,vergani_physics_2026}. Research on radiation-tolerant hardware and spacecraft autonomy is exploring how to extend these capabilities to satellites \citep{bruhn_enabling_2020, thangavel_artificial_2024}. \gls{ai}-enabled ``smarter satellites'' are a high priority for several countries \citep{uk_government_uk_2026,united_states_space_force_data_2025}, but they can only reach their full potential based on the technological advancement of \gls{ai} in general: from \glspl{llm} on spacecraft \citep{rodriguez-fernandez_language_2024} to image analysis \citep{duggan_advancing_2025} to autonomous decision-making \citep{furano_ai_2020,huynh_ai_2025,kalyan_kumar_artificial_2025}. These advances will be based on the
growing importance of \gls{ai}-enabled data processing in the space economy
\citep{oecd_space_2026}, which
will enable sophisticated enhanced deployments such as
constellation-scale autonomy in satellites
\citep{wang_algorithms} and
many other applications
\citep{furano_ai_2020,richards_safely_2023}. 

\subsection{Motivation for the work and audience}

Space governance is not new to the concept, or the risks, of autonomous decisions. Since the very first phase of space exploration, researchers have accepted that not everything could be controlled from Earth \citep{noauthor_voyager_nodate}, and space assets must be able to make independent decisions \citep{noauthor_computer_nodate}. This trend will continue and accelerate with the introduction of \gls{ai} in space assets. What we claim in this paper is that \gls{ai} introduces new and unexplored pathways to harm or significantly increases the known ones. We argue that there is a lack of dialogue between space governance experts and \gls{ai} safety practitioners, and we aim to start building those bridges. The theme of space is currently underrepresented in the \gls{ai} safety community, leaving dangerous room for technological innovation in the space and \gls{ai} sector without due analysis. For this reason, we address both audiences. This is a technical analysis conducted by a highly interdisciplinary group aimed at guiding the reader through the present and future of \gls{ai} on satellites and its associated risks. We assume some familiarity with the core concepts in \gls{ai} safety from the space governance community, and willingness to learn the necessary technical details from \gls{ai} safety and policy experts. In order to maintain the flow of the discussion, we placed most technical detail in the appendix. We also introduced boxes with key findings at the beginning of each section, so that readers can focus on the parts that most interest them while still maintaining an understanding of the key points of the rest. An interdisciplinary paper with a dual audience in mind is difficult to write, but we believe in the importance of connecting the two communities. Each section follows the methods and conventions of its own field, from systems safety engineering to regulatory and policy analysis, so the sections differ in approach and in the kind of evidence they use. As it will not be possible to cover everything, we provide an extensive reference section for further reading. Our desire is to provide \gls{ai} safety researchers with a concrete overview of where human oversight fails and why, and to illustrate specific pathways to harm from \gls{ai} to space governance experts.

\subsection{Scope and structure}

In this paper, we decided to focus on the use of \gls{ai} for satellites. We made this decision to show a clear application of our analysis to what we consider the most timely and likely area of space technology where \gls{ai} will have a transformative effect. The purpose of the paper is to identify the main risks that the adoption of \gls{ai} technologies will bring. \Cref{sec:system} first describes the constellation that we model and the method shared by the following technical sections. We first cover the technical risks, such as \gls{loc} in \cref{sec:loss} and cyber vulnerabilities in \cref{sec:cyber}, to inform the reader on how these risks will take place and what harm they would bring. \Cref{sec:loss-how-technical-elements-affect} then maps these findings to the existing \gls{us} regulation due to the central role the \gls{us} plays as a launching state for many \gls{ai}-enabled satellites. We then provide a policy-informed analysis, covering the possible effects on power concentration in \cref{sec:power} and on space weaponisation and nuclear stability in \cref{sec:military}. \cref{tab:intro-risk-areas} presents a schematic list of the main areas of concern examined in this paper and the related sections. In the conclusions (\cref{sec:conclusions}), we present an overview of the findings, recommendations, and future work. The appendix section contains most of the technical detail, including an initial review of the terms used in this work (\cref{app:background}). 

\begin{longtable}[]{|
  >{\raggedright\arraybackslash\hspace{0pt}}p{(\columnwidth - 6\tabcolsep - 4\arrayrulewidth) * \real{0.3}}|
  >{\raggedright\arraybackslash\hspace{0pt}}p{(\columnwidth - 6\tabcolsep - 4\arrayrulewidth) * \real{0.55}}|
  >{\raggedright\arraybackslash\hspace{0pt}}p{(\columnwidth - 6\tabcolsep - 4\arrayrulewidth) * \real{0.15}}|}
\hline
\begin{minipage}[t]{\linewidth}\raggedright\bfseries\hspace{0pt}\ignorespaces
Pathway to harm \vspace{0.8cm}
\end{minipage} & \begin{minipage}[t]{\linewidth}\raggedright\bfseries\hspace{0pt}\ignorespaces
Statement of problem
\end{minipage} & \begin{minipage}[t]{\linewidth}\raggedright\bfseries\hspace{0pt}\ignorespaces
Section
\end{minipage} \\ \hline
\endhead
\endlastfoot
Loss of critical services & Accidents, attacks or political decisions can cut internet and other services that people and states depend on. & \cref{sec:loss-hazards,sec:cyber,sec:power-industry} \\ \hline
Loss of control & Non-malicious \gls{ai} errors in ground operations add new causes for unsafe commands and let them spread faster and wider; control can be lost even when a human approves every command. & \cref{sec:loss} \\ \hline
Accidental collisions and debris & \gls{ai} errors in ground operations or on military satellites can cause collisions, and the resulting debris can make orbits unusable. & \cref{sec:loss,sec:military-risks-space-warfare,sec:military-catastrophic-risks-augmented-c4isr} \\ \hline
Cyber attack & A compromised or manipulated ground \gls{ai} can issue plans that look valid but break service obligations or arrive too late; \gls{ai} may also reduce the time and expertise an attacker needs. & \cref{sec:cyber} \\ \hline
Governance and legal gaps & \gls{ai} governance and space governance are heavily siloed; lack of integrated governance of \gls{ai} activities in space. Space licensing can be satisfied without showing that the risks from \gls{ai} are controlled. & \cref{sec:power_not_integrated,sec:loss-how-technical-elements-affect} \\ \hline
Power concentration & Control of \gls{ai}-enabled space infrastructure is concentrated in the \gls{us} and China, and largely in one company, SpaceX; the rest of the world depends on these systems with limited agency. & \cref{sec:power} \\ \hline
Sovereignty loss and dependency & Countries that rely on foreign satellite services gain some leverage, but no control over the \gls{ai} systems that deliver those services. & \cref{sec:power-space-sovereignty-developing-countries} \\ \hline
Space weaponisation and arms racing & Growing threats in orbit drive more \gls{ai} onto military satellites; an \gls{ai} arms race may be cheap to join, may destabilise through unpredictability, and may make malfunctions more likely. & \cref{sec:military-risks-space-warfare,sec:military-arms-race-dynamics,sec:military-c4isr-arms-racing-deterrence,sec:military-secret-declared-weapons-orbit} \\ \hline
Nuclear escalation & An \gls{ai} malfunction, such as a collision with an early-warning satellite or inaccurate warning data, could be read as an attack and push a nuclear-armed state towards launch-on-warning. & \cref{sec:military-catastrophic-risks-augmented-c4isr,sec:military-c4isr-arms-racing-deterrence} \\ \hline
\noalign{\vspace{6pt}}
\caption{Pathways to harm from \gls{ai} in satellite systems, with a short statement of each problem and the section of this paper where it is discussed.}
\label{tab:intro-risk-areas}
\end{longtable}

\subsection{Contributions}

This paper makes the following contributions.
\begin{enumerate}
  \item \textbf{Loss of control.} We apply \gls{stpa} to a Starlink-informed constellation
  with \gls{ai} added to ground operations (\cref{sec:loss}). We show that \gls{ai} does not
  change the unsafe commands that reach the satellites, but adds new causes for them, and that
  control can be lost even when a human approves every command, if operators see the
  constellation only through \gls{ai}. The type of \gls{ai} mainly changes how errors
  arise and how easily they are caught; the authority it is given sets how fast they spread.
  \item \textbf{Cyber.} We apply \gls{stpa-sec} to an \gls{ai} that supervises satellite
  assignment, handovers and capacity allocation (\cref{sec:cyber}). It shows how a compromised
  or manipulated \gls{ai} can produce a plan that is technically feasible yet breaks the
  operator's service obligations, or a valid handover that arrives too late. We propose a
  three-layer defence-in-depth architecture and simulation-based ways to test it.
  \item \textbf{Safeguards and regulation.} Six safeguards on how \gls{ai} is placed in ground
  operations (\cref{sec:loss-safeguards}), mapped to \gls{us} space regulation
  (\cref{sec:loss-how-technical-elements-affect}). No outside body currently checks such safeguards, and the strictest software assurance rules apply to launch and re-entry rather
  than to orbital operations, where these risks arise.
  \item \textbf{Governance gap.} A keyword study of national policy databases
  (\cref{sec:power_not_integrated}). Of 2,587 \gls{ai} policy initiatives from 94 governments in the
  \gls{oecd} database, the term ``satellite'' appears in 11 and ``space'' (meaning outer space)
  in 5; of 144 national space laws and policies in the \gls{unoosa} database, only two mention terms related to \gls{ai}.
  \item \textbf{Power concentration and dependency.} Evidence that control of \gls{ai}-enabled
  space infrastructure is concentrating in the \gls{us}, China and SpaceX
  (\cref{sec:power-industry}). SpaceX reported 207,152 propulsive collision-avoidance manoeuvres from December 2025 through May 2026, about 1,140 per day \citep{space_exploration_holdings_llc_spacex_2026}. The \gls{fcc} granted SpaceX's orbital data centre application in part, and SpaceX owns a frontier \gls{ai} developer in xAI (\cref{sec:power-existing-ai}). Case studies of Africa, Brazil, and India
  (\cref{sec:power-space-sovereignty-developing-countries}) show that the responses of the dependent countries
 give them some leverage but no control over the \gls{ai} systems that provide
 their services.
  \item \textbf{Military escalation.} A threat-by-threat analysis of \gls{ai}-controlled
  defences on \gls{c4isr} satellites
  (\cref{sec:military-catastrophic-risks-augmented-c4isr}). It shows how a non-malicious
  malfunction, such as a collision with an early-warning satellite or inaccurate warning data,
  could be read as an attack and push a nuclear-armed state towards launch-on-warning. We
  argue that an \gls{ai} \gls{c4isr} arms race differs from conventional ones: it may be cheap
  to join and destabilises through unpredictability rather than force, which raises the risk
  of such malfunctions (\cref{sec:military-c4isr-arms-racing-deterrence}).
\end{enumerate}

\subsection{Relevance and time horizon}\label{sec:time_horizon}

We focus on near-term risks by examining existing satellite operations and those filed or funded, such as Starlink ground operations and orbital data centres respectively. In \cref{sec:loss}, we add hypothetical \gls{ai} to a model of the Starlink ground operations informed by public descriptions. We believe that an interdisciplinary approach, combining systems-safety methods
such as \gls{stpa} with policy and legal analysis, is needed to capture the complex dynamics of \gls{ai} in space.
Onboard \gls{ai} is discussed as future work in \cref{app:edge_ai}. In \cref{sec:military} we focus on \gls{c4isr} satellites and treat \gls{ai}-enabled space weapons more briefly. The impact of \gls{agi} or \gls{asi} on space governance is deliberately left out to keep the analysis in the reality of the near future.
This gives experts in \gls{ai} safety and space governance an overview of the near future rather than of more speculative prospects, while setting this work as a baseline for future analyses at the intersection of \gls{ai} and space.  Most of the framework proposed in this work, including the control structures, can be adapted to an analysis centred on \gls{agi} in space as we consider such a scenario plausible and its risks would need to be analysed before it arises; our results already show that control can be lost without a highly capable \gls{ai} (\cref{sec:loss}); more capable systems would add risks such as misalignment and deception on top of those analysed here. We return to this in \cref{sec:future_work}.

\section{The system and how we analyse it}\label{sec:system}

This section describes the system that both technical sections analyse 
and the method they share. We model a constellation informed
by Starlink (\cref{sec:loss-starlink-informed-megaconstellation-analysis,sec:baseline_op}),
analyse it with \gls{stpa} (\cref{sec:sys-stpa}), define the stakeholders, losses and hazards that both sections share (\cref{sec:loss-hazards}), and explain where we expect
\gls{ai} to enter it (\cref{sec:sys-where-ai}). \Cref{sec:loss} then covers
what can go wrong when there is no attack and \cref{sec:cyber} introduces an
attacker to the picture. Readers familiar with satellite operations can skip
\cref{sec:baseline_op}; readers familiar with \gls{stpa} can skip
\cref{sec:sys-stpa}. Readers new to satellites can start with \cref{app:background}.

\subsection{Starlink-informed megaconstellation analysis}\label{sec:loss-starlink-informed-megaconstellation-analysis}

Starlink is SpaceX's broadband internet service constellation in \gls{leo},
serving consumers, businesses, and governments, as well as a
direct-to-phone service
(Starlink Mobile) \citep{space_exploration_technologies_corp_prospectus_2026}. We chose a Starlink-informed constellation because the company currently has the largest number of communication satellites in space. Its history, size and share of the orbit are described in the
Industry section (\cref{sec:power-industry}). Our risk analysis is Starlink-informed: the system we model is as close to
Starlink's actual operational structure as possible, but not exact. We
built its control structure from publicly available sources:
\begin{itemize}
\item SpaceX's memo on conjunction avoidance with crewed stations and Starlink collision avoidance    \gls{conops}    \citep{starlink_gnc_team_starlink_2022,noauthor_starlink_nodate};
\item \Gls{fcc} filings and orders \citep{federal_communications_commission_space_2021,federal_communications_commission_space_2022-1,space_exploration_holdings_llc_spacex_2026};
\item \Gls{nasa} agreements \citep{nasa_nonreimbursable_2021};
\item Independent analyses of public orbital data
\citep{ali_starlink_2026,yin_managing_2026,thiele_orbital_2026}.
\end{itemize}
We base our model on public descriptions of commercial Starlink and state our operational assumptions in \cref{sec:baseline_op}. The control structure of Starshield, the military side of Starlink, is, to our knowledge, not described in public sources.

\subsection{Baseline operations}\label{sec:baseline_op}
This section describes how the constellation is operated today, before any \gls{ai} is added. We first summarise who controls what, and then look at the variables an operator needs to keep under control. This baseline is the reference against which \cref{sec:loss} measures what \gls{ai} changes. Starlink satellites fly in orbital shells, with a defined altitude and an
inclination, comprising up to
72 orbital planes~\citep{starlink_gnc_team_starlink_2022}. At the end of 2025, public tracking data showed nine operational shells between about 354 and 570 km \citep{ali_starlink_2026}. Each satellite uses its own thrusters to
raise its orbit from its parking orbit, keep its station altitude, deorbit
at the end of its life, and perform conjunction avoidance \citep{starlink_gnc_team_starlink_2022}.
Control is generally split between ground operations and the satellites.
Humans handle exceptions, coordination, and stand down (a command not to
manoeuvre when the other operator will manoeuvre instead)~\citep{federal_communications_commission_space_2022-1}.
The ground software plans trajectories, relays \glspl{cdm} and screens planned
trajectories. The onboard software tracks the reference trajectory, plans
orbit-control and avoidance burns and ducking slews, and decides whether to
manoeuvre from its own predictions based on \gls{gnss} 
\citep{noauthor_starlink_nodate,federal_communications_commission_space_2021}.
Public sources do not state how work is divided between them (e.g.\ slot
assignment, approval of the algorithmic output, and uplinks).
SpaceX reported 207,152 collision-avoidance manoeuvres between December 2025 and
May 2026, about 1,140 a day~\citep{space_exploration_holdings_llc_spacex_2026}. Starlink satellites perform collision avoidance
manoeuvres frequently \citep{ali_starlink_2026} and active station keeping
appears to be the only reason for the lack of a recent major
satellite-satellite collision \citep{thiele_orbital_2026}. More details are
given in \cref{app:crash}.
Based on available information, we assume that the operator controls the
following four variables: 1) collision avoidance (separation from other
objects, including other satellites in the constellation), 2)
predictability (by flying the prescribed trajectory), 3) commandability of
each satellite, and 4) disposability (where a failed satellite or satellite
at the end of its life leaves the shell safely). To our knowledge, learned \gls{ai} is not yet used
in operational satellite \gls{c2} (although it has been flown in demonstrations on single satellites, \cref{app:ai-space}), so none of the failures below
involve it. Rather, they arise from conventional automation (including
Starlink's pre-programmed software) and the environment the satellite is
in. Even before any \gls{ai} is added, the baseline constellation is already a complex control problem (\cref{app:crash}). To the best of our knowledge, this is the first application of \gls{stpa} to a Starlink-informed megaconstellation, and analysing the baseline first shows which unsafe control actions \gls{ai} would inherit and what it adds. Given these baseline challenges, \cref{sec:loss} asks how \gls{ai} changes the pathways by which
control is kept or lost.

\subsubsection{Collision avoidance}\label{sec:loss-ca}

Within the first variable, we have identified three collision-avoidance
loops, explained below and summarised in \cref{tab:loss-ca-loops}.
\begin{enumerate}
  \item The first one is the planning stage where a ground algorithm
  designs reference trajectories \citep{starlink_gnc_team_starlink_2022} weeks in advance. This algorithm designs these trajectories so that they never enter a keep-out volume around each crewed station, an ellipsoid of $\pm$5 km
  radial, $\pm$1000 km transverse and $\pm$40 km normal
  \citep{starlink_gnc_team_starlink_2022}. If a conjunction with crewed stations is predicted,
  ground operations are alerted through the screening system and the
  trajectories are re-planned
  \citep{starlink_gnc_team_starlink_2022}.
  \item The second loop is automated onboard planning, which starts 12 hours before closest approach with the other object (6 hours for satellites raising or lowering their orbit) and runs until the conjunction \citep{noauthor_starlink_nodate}. Here, screening produces \glspl{cdm} that ground services uplink
  \citep{noauthor_starlink_nodate}. Inside this
  window, the routine burn plan is frozen and avoidance planning takes over
  \citep{noauthor_starlink_nodate}, using an automated routine without humans in the
  loop \citep{noauthor_starlink_nodate,starlink_gnc_team_starlink_2022}. The satellite plans a manoeuvre when the collision
  probability exceeds a threshold or the predicted miss distance is too
  small \citep{noauthor_starlink_nodate}.
  \item In the third loop (triage), an operator is alerted when the
  satellite cannot reduce the collision probability below $10^{-5}$ or increase the predicted miss distance beyond the specified limits
  \citep{noauthor_starlink_nodate}. We call
  this an exception alert throughout. Operators then restore the affected
  satellite to normal operation after a transient fault, such as a radiation upset, so that it can perform its avoidance manoeuvre. For a permanently damaged satellite they use differential drag, and they also call the other operators directly,
  who can reach Starlink operators 24/7
  \citep{noauthor_starlink_nodate,starlink_gnc_team_starlink_2022}.
\end{enumerate}

\begin{longtable}[]{|
  >{\raggedright\arraybackslash}p{0.13\linewidth}|
  >{\raggedright\arraybackslash}p{0.2\linewidth}|
  >{\raggedright\arraybackslash}p{0.17\linewidth}|
  >{\raggedright\arraybackslash}p{0.38\linewidth}|}
\hline
\textbf{Loop} \vspace{0.8cm} & \textbf{Run by} & \textbf{When} & \textbf{Acts when} \\ \hline
\endhead
Planning & Ground algorithm; operators are alerted and trajectories are re-planned & Weeks in advance & A conjunction with crewed stations is predicted. The keep-out volume is an ellipsoid of $\pm 5$~km radial, $\pm 1000$~km transverse and $\pm 40$~km normal. \\ \hline
Real-time planning & Onboard software, with no humans in the loop & 12 or 6 hours before closest approach & The collision probability exceeds $3\times10^{-7}$ ($10^{-6}$ for satellites raising or lowering the orbit, and up to $10^{-5}$ for some degraded satellites), or the predicted miss distance is too small. \\ \hline
Triage & Operators (exception alert) & From 48 hours before closest approach & The satellite cannot reduce the predicted collision probability below $10^{-5}$ or move outside the miss-distance box of $\pm 100$~m radial and $\pm 1{,}500$~m along-track and cross-track. \\ \hline
\noalign{\vspace{6pt}}\caption{The three collision-avoidance loops \citep{starlink_gnc_team_starlink_2022,noauthor_starlink_nodate}.}\label{tab:loss-ca-loops}
\end{longtable}
In 2019, a \gls{esa} satellite performed a collision-avoidance manoeuvre to avoid a Starlink satellite after a bug in SpaceX's alerting system prevented its operators from seeing an updated, higher collision probability \citep{thiele_orbital_2026}. Three
of the 22 outage events that SpaceX reported to the \gls{fcc} for December 2025 to May
2026 originated from a Space-Track.org outage that
delayed a \gls{cdm}
\citep{space_exploration_holdings_llc_spacex_2026}.
The existing automation on satellites also carries risks on its own, even without a more
capable \gls{ai} such as a general-purpose \gls{ai} agent. For instance, local
pairwise avoidance manoeuvres can push satellites towards their neighbours.
This amplifies the hop-by-hop domino effect modelled by
\citep{chen_instability_2024}, who also concluded that this local pairwise
approach to manoeuvring is inherently unstable when scaled out to
megaconstellations.

\subsubsection{Predictability}\label{sec:loss-pred}
The second variable, predictability, means that each satellite flies the trajectory it was given and that others know where it will be. It matters because every collision-avoidance decision relies on predicted positions. The satellite tracks its reference trajectory in a closed loop,
scheduling burns up to 48 hours ahead
\citep{noauthor_starlink_nodate}. On board, each
satellite filters its own \gls{gnss} measurements into a position estimate and
predicts its orbits several days in the future, including planned
manoeuvres and drag. The satellites' predicted trajectories hold only as long as drag behaves as expected. During the May 2024 Gannon storm, the unpredictable drag combined with the
bulk manoeuvring made collision assessment during and after the storm very difficult \citep{thiele_orbital_2026}.
Starlink also coordinates with outside parties.
Space-Track screens Starlink ephemerides every 8 hours, while
Space-Safety.com, provided by SpaceX,
screens faster \citep{noauthor_starlink_nodate}. Crewed stations get
right of way under SpaceX's own planning rules
\citep{starlink_gnc_team_starlink_2022}. Under the non-reimbursable Space Act Agreement, \gls{nasa} normally maintains its planned trajectory while Starlink attempts to avoid the conjunction. The agreement provides for \gls{nasa} to manoeuvre when SpaceX indicates that Starlink cannot carry out the avoidance manoeuvre \citep{nasa_nonreimbursable_2021}. Coordination between operators includes direct dialogue and
data sharing
\citep{starlink_gnc_team_starlink_2022}. Note that each operator commands only its own assets.

\subsubsection{Commandability and disposability}\label{sec:loss-cmd}
The last two variables concern whether the operator can still reach a satellite and whether a failed satellite can be removed. We describe them together because a satellite that can no longer be commanded cannot be told to leave its orbit. On the ground, centralised control is stated as a critical single point of
failure by \citep{yin_managing_2026},
and \citep{burks_current_2026} found possible gaps that
attackers could exploit in several constellations surveyed.
In February 2022, Starlink lost 38 of 49 newly launched satellites when a geomagnetic storm raised the neutral density at their low insertion altitude \citep{fang_space_2022}. The Starlink team had expected a smaller density increase from its single empirical drag model, but the storm lasted longer than predicted. The team was ultimately only able to command 11 of the 49 
satellites to safehold. The remaining 38 could not overcome the increased 
drag and re-entered \citep{fang_space_2022}. While the storm caused a failure in commandability, disposability is lost when a failed satellite can no longer leave its shell, as for Starlink-1096 after a propulsion failure (\cref{app:leo-congestion}).

\subsection{How we analyse the system}\label{sec:sys-stpa}

We model the baseline described in \cref{sec:baseline_op} with \gls{stpa},
and then add \gls{ai} to the same control structure. We analyse the baseline
first because risks introduced by \gls{ai} are defined relative to the risk
already present. Without the baseline, existing hazards could be
misattributed to \gls{ai}. Changes to existing unsafe control actions (e.g.\ why
they occur, how fast they occur, and whether they still can be caught)
would also be harder to deconvolve. We follow the \gls{stpa} method as described
by \citep{leveson_stpa_2018}.
\Cref{sec:loss} analyses the collision avoidance part of the control structure with \gls{stpa}, and
\cref{sec:cyber} analyses \gls{ai} that plans communications services
(e.g.\ beam assignment, handovers and capacity) with \gls{stpa-sec} \citep{young_systems_2013}, on the
same control structure. We use the two methods because they ask different
questions about the same kind of unsafe control action. \gls{stpa} asks how a control action can lead to a hazard in any of the four ways listed in \cref{tab:uca-types}, which covers failures without an attacker. \gls{stpa-sec}
explores how adversarial manipulation of information supplied to an otherwise correctly functioning component could lead to that hazard.

\begin{longtable}[]{|
>{\raggedright\arraybackslash\hspace{0pt}}p{(\columnwidth - 4\tabcolsep - 3\arrayrulewidth) * \real{0.12}}|                                                                                                 
>{\raggedright\arraybackslash\hspace{0pt}}p{(\columnwidth - 4\tabcolsep - 3\arrayrulewidth) * \real{0.88}}|}
\hline
\textbf{Type} & \textbf{A control action can lead to a hazard when it is} \\ \hline
\endhead
1 & not provided; \\ \hline
2 & provided but hazardous; \\ \hline
3 & provided too early, too late, or out of order; \\ \hline
4 & stopped too soon or applied too long. \\ \hline
\noalign{\vspace{6pt}}\caption{The four types of \glspl{uca}}\label{tab:uca-types}
\end{longtable}

\glspl{uca} are controller-specific, and the same \gls{uca} can arise through either an attack or a non-malicious cause. The limitations of our methodology are discussed in \cref{app:stpa_limits}.

\begin{tcolorbox}[colback=gray!5,colframe=gray!60,title=STPA in six terms,fonttitle=\bfseries]
\begin{description}[leftmargin=0pt,itemsep=3pt]
  \item[Loss] Something stakeholders cannot accept, such as loss of life or
  of a critical service (L1--L6, \cref{tab:system-losses}).
  \item[Hazard] A system state that, under worst-case conditions, leads to a
  loss, such as a satellite violating minimum separation from another object
  (H1, \cref{tab:loss-hazards}).
  \item[Controller] A person or system that decides and issues commands to
  the level below, such as the operators and path-planning software in
  ground operations, or a satellite's onboard software.
  \item[Control action] A command from a controller, such as a reference
  trajectory, a stand down, or a handover plan.
  \item[Unsafe control action] A control action that leads to a hazard in a particular context, for example a restore sent while a fault is not cleared (UCA15).
  \item[Loss scenario] The causal path that leads to an unsafe control action
  or a hazard, such as an \gls{ai} that misdiagnoses a permanent fault as
  transient (LS15-b).
\end{description}
\end{tcolorbox}

\subsection{Stakeholders, losses, and hazards}\label{sec:loss-hazards}

We identify the stakeholders and ask what each stakeholder values and what
their goals are. We then translate each value or goal into a loss in
accordance with \citep{leveson_stpa_2018}. \Cref{tab:system-stakeholders}, in \cref{app:stakeholders},
lists the stakeholders, their goals, and the relevant losses they want to avoid, mapped to the consolidated losses L1--L6 in \cref{tab:system-losses} that the analysis uses.
These stakeholder goals are the top-level goals in our definition of control (\cref{sec:loss-control}).  \Cref{tab:system-losses} gives the losses
and \cref{tab:loss-hazards} gives the hazards we identified for this system and their system-level constraints, written in the format of \citep{leveson_stpa_2018}. Each system-level constraint is its
hazard inverted \citep{leveson_stpa_2018}. Constraints on individual controllers
are derived in a later \gls{stpa} step, from the \glspl{uca} (\cref{sec:loss-ucas-baseline} for loss of control, and as security requirements in \cref{sec:cyber}). The stakeholders and losses are shared by \cref{sec:loss,sec:cyber}. The
hazards in \cref{tab:loss-hazards} are used in \cref{sec:loss}. H6
and H8 concern unauthorised access and inputs, which may result from mistakes, 
misconfiguration or deliberate action. Deliberate adversarial pathways are considered 
in \cref{sec:cyber}. The communications loop adds its own communication hazards, H11 and H12 (\cref{tab:cyber-hazards}).

\begin{longtable}[]{|
  >{\raggedright\arraybackslash\hspace{0pt}}p{(\columnwidth - 4\tabcolsep - 3\arrayrulewidth) * \real{0.0913}}|
  >{\raggedright\arraybackslash\hspace{0pt}}p{(\columnwidth - 4\tabcolsep - 3\arrayrulewidth) * \real{0.9087}}|}
\hline
\begin{minipage}[t]{\linewidth}\raggedright\bfseries\hspace{0pt}\ignorespaces
Loss \vspace{0.8cm}
\end{minipage} & \begin{minipage}[t]{\linewidth}\raggedright\bfseries\hspace{0pt}\ignorespaces
Description
\end{minipage} \\ \hline
\endhead
\endlastfoot
L1 & Loss of life or injury to people (crew; people on the ground, in
aircraft and on ships). \\ \hline
L2 & Loss of or damage to vehicles and property (spacecraft, including
constellation's own satellites; space stations; ships; aircraft). \\ \hline
L3 & Loss of critical services (internet, including remote area service and
disaster relief; maritime; military) and missions. \\ \hline
L4 & Loss of usable orbits (\gls{leo} unusable in certain shells), or environmental
damage. \\ \hline
L5 & Financial, legal, reputational or diplomatic harm (launching and
licensing states, the operator, other states). \\ \hline
L6 & Leak of sensitive data. \\ \hline
\noalign{\vspace{6pt}}\caption{Losses}\label{tab:system-losses}
\end{longtable}

\begin{longtable}[]{|
  >{\raggedright\arraybackslash\hspace{0pt}}p{(\columnwidth - 6\tabcolsep - 4\arrayrulewidth) * \real{0.3333}}|
  >{\raggedright\arraybackslash\hspace{0pt}}p{(\columnwidth - 6\tabcolsep - 4\arrayrulewidth) * \real{0.2404}}|
  >{\raggedright\arraybackslash\hspace{0pt}}p{(\columnwidth - 6\tabcolsep - 4\arrayrulewidth) * \real{0.4263}}|}
\hline
\begin{minipage}[t]{\linewidth}\raggedright\bfseries\hspace{0pt}\ignorespaces
Hazard (system-level conditions to be prevented) \vspace{0.8cm}
\end{minipage} & \begin{minipage}[t]{\linewidth}\raggedright\bfseries\hspace{0pt}\ignorespaces
Losses
\end{minipage} & \begin{minipage}[t]{\linewidth}\raggedright\bfseries\hspace{0pt}\ignorespaces
System-level constraints (inversion of hazard)
\end{minipage} \\ \hline
\endhead
\endlastfoot
H1 - One or more satellites violate minimum separation from another
object & L1 -- L5 & SC1 - Satellites must maintain minimum separation from other objects.
{[}H1{]} \\ \hline
H2 - One or more satellites deviate from their published trajectory & L1, L2, L5 & SC2 - Satellites must be on their published trajectory. {[}H1,H2{]} \\ \hline
H3 - One or more unmanoeuvrable satellites remain in a populated orbit & L2, L4 & SC3 - Satellites must not remain in a populated orbit once they can no
longer manoeuvre. {[}H1,H3{]} \\ \hline
H4 - Operators cannot command, override or shut down satellites or their
software & L1-L6 & SC4 - Operators must be able to command, override and shut down
satellites and their software at all times. \\ \hline
H5 - Too many satellites in a shell are unavailable at once to maintain
service & L3 & SC5 - Enough satellites in each shell must remain available to maintain
service. \\ \hline
H6 - Sensitive \gls{c2} or mission data is accessible to unauthorised parties & L1-L3, L6 & SC6 - Sensitive \gls{c2} and mission data must be protected from unauthorised
access. \\ \hline
H7 - One or more satellites cannot reach or hold their assigned slot on
schedule & L3, L5 & SC7 - Satellites must reach and hold their assigned slots on schedule. \\ \hline
H8 - Satellites accept and act on control inputs not authorised by the
operator & L1-L6 & SC8 - Satellites must act only on control inputs authorised by the
operator. \\ \hline
H9 - One or more satellites fragment or release debris in a populated
orbit & L1, L2, L4, L5 & SC9 - Satellites must be designed and operated to minimise the risk that
they fragment or release debris in a populated orbit. \\ \hline
H10 - One or more satellites or fragments re-enter uncontrolled, or
outside the safe re-entry area. & L1, L2, L5 & SC10 - Satellites and fragments must not re-enter in a way that puts
people or property at risk. \\ \hline
\noalign{\vspace{6pt}}\caption{Hazards and system-level constraints. Following \citep{leveson_stpa_2018}, brackets list the hazards a constraint addresses; a constraint without brackets addresses only the hazard in its own row. A constraint can address more than one hazard (e.g.\ SC2 also helps prevent H1).}\label{tab:loss-hazards}
\end{longtable}

Examples and notes on individual hazards are given in
\cref{app:hazard_notes}.

\begin{longtable}[]{|
>{\raggedright\arraybackslash\hspace{0pt}}p{(\columnwidth - 6\tabcolsep - 4\arrayrulewidth) * \real{0.3333}}|
>{\raggedright\arraybackslash\hspace{0pt}}p{(\columnwidth - 6\tabcolsep - 4\arrayrulewidth) * \real{0.2404}}|
>{\raggedright\arraybackslash\hspace{0pt}}p{(\columnwidth - 6\tabcolsep - 4\arrayrulewidth) * \real{0.4263}}|}
\hline
\begin{minipage}[t]{\linewidth}\raggedright\bfseries\hspace{0pt}\ignorespaces
Hazard (system-level conditions to be prevented) \vspace{0.8cm}
\end{minipage} & \begin{minipage}[t]{\linewidth}\raggedright\bfseries\hspace{0pt}\ignorespaces
Losses
\end{minipage} & \begin{minipage}[t]{\linewidth}\raggedright\bfseries\hspace{0pt}\ignorespaces
System-level constraints (inversion of hazard)
\end{minipage} \\ \hline
\endhead
\endlastfoot
H11 - Unavailable connectivity & L3, L5, L6 & SC11 - System must maintain viable end-to-end connectivity for authorised users whenever required. \\ \hline
H12 - Inadequate communications performance & L3, L5, L6 & SC12 - System must maintain communications performance. \\ \hline
\noalign{\vspace{6pt}}\caption{System-level hazards and security constraints for the communications loop analysed in \cref{sec:cyber}.}\label{tab:cyber-hazards}
\end{longtable}
Hazards H11 and H12 apply to the communications loop analysed in
\cref{sec:cyber}; their constraints are security constraints, written SC11
and SC12.

\subsection{Where \gls{ai} enters the system}\label{sec:sys-where-ai}

Starlink already runs on conventional, pre-programmed automation
(\cref{sec:baseline_op}). This section asks what a learned
controller would add on top of it (anything from a narrow learned model to a general-purpose agent able to do many tasks), why an operator would
add such an \gls{ai}, and where in the control structure it would fit, for both the collision avoidance analysis in \cref{sec:loss} and the communications analysis in \cref{sec:cyber}.

\subsubsection{What we mean by \gls{ai}}\label{sec:loss-what-ai}

We distinguish three kinds of decision software by who writes the logic that
chooses the action. We call the second and third \gls{ai}, and the first
conventional automation:
\begin{itemize}
    \item \textbf{Pre-programmed software}, on which spacecraft are well known to rely, has the response to each anticipated condition written ahead of time. For example, Voyager 1
      and 2 carry fault protection routines that let them take actions
      automatically for their self-protection if potentially harmful
      conditions occur \citep{noauthor_voyager_nodate}. Likewise, Starlink's
      onboard collision avoidance software decides on manoeuvres using fixed criteria, with thresholds
      preset for each known hardware configuration \citep{noauthor_starlink_nodate}, and hands any fault
      it cannot resolve to a human operator (\cref{sec:baseline_op}). The requirements that trigger a manoeuvre are fixed in advance. Otherwise the satellite follows its reference trajectory, and when triggered, it computes only the burn that reduces the collision probability.
    \item \textbf{Classical \gls{ai}}, such as Remote Agent on Deep Space 1 (1999) \citep{noauthor_computer_nodate}, works out its own actions by reasoning over a model of the spacecraft that humans have written.
    \item \textbf{Learned \gls{ai}}, from narrow machine learning models to \gls{llm}
    agents, inherits its behaviour from training data and techniques, not from rules or a model that humans have written. This makes it more adaptable but harder to
  verify, which later shapes the kind of jobs it is assigned (\cref{sec:loss-jobs}) and how its failures can be caught (\cref{sec:loss-type-ai}).
\end{itemize}
While pre-programmed software carries most of the routine load, 
it only covers situations its designers anticipated. The work that
remains for operators, such as judging which alerts are real, diagnosing
faults and coordinating with other operators, requires a judgement based on
the case. Since one of the reasons to add \gls{ai} is to make the remaining human workload more manageable, we focus on \gls{ai} that increases autonomy compared
to the level already existing in the baseline.
As the baseline system already relies on automation, such as the onboard avoidance routine, by \gls{ai} we mean the additional learned or model-based
decision components we add to the baseline in \cref{sec:loss}. We characterise these components by role and
authority rather than by a specific architecture. Whether control can be lost does not depend on the type of \gls{ai}, since a less capable model, such as a
narrow controller or an advisory filter, can also contribute to \gls{loc}. The
risk is not specific to a general-purpose \gls{ai} or an \gls{llm}-based agent. The
type affects why errors occur and how easily operators can catch them
(\cref{sec:loss-type-ai}).

\subsubsection{Why the AI sits on the ground}\label{sec:sys-ground}

As satellite constellations grow, ground teams must review more alerts, interpret more telemetry, and coordinate across more spacecraft. Adding \gls{ai} would be justified if it helped operators identify urgent problems sooner or reduced the effort needed to diagnose them, while preserving their ability to verify the output and intervene in time. The Aerospace Corporation and Google Public Sector have explored using an agent to flag anomalies and suggest likely causes, while \gls{ntu} and Fusic have proposed agents for selected routine tasks under human supervision \citep{the_aerospace_corporation_aerospace_2026, noauthor_ntu_2026}. These examples motivate studying how \gls{ai} could support ground operations (\cref{tab:app-ai-proposals}).
We use the eight criteria in \cref{tab:ai-placement-criteria} to examine \gls{ai} placement, informed by \gls{nasa}’s Systems Engineering Handbook \citep{noauthor_68_nodate}, to identify the \gls{ai} placement that warrants more immediate analysis. We consider the integration of \gls{ai} into the operational planning and control of a satellite system, where it can influence operational decisions and the delivery of services, and where a failure could produce system-level losses. 
\begin{longtable}[]{|
  >{\raggedright\arraybackslash\hspace{0pt}}p{(\columnwidth - 4\tabcolsep - 3\arrayrulewidth) * \real{0.2800}}|
  >{\raggedright\arraybackslash\hspace{0pt}}p{(\columnwidth - 4\tabcolsep - 3\arrayrulewidth) * \real{0.7200}}|}
\hline
\begin{minipage}[t]{\linewidth}\raggedright\bfseries\hspace{0pt}\ignorespaces
\textbf{Criterion} \vspace{0.8cm}
\end{minipage} & \begin{minipage}[t]{\linewidth}\raggedright\bfseries\hspace{0pt}\ignorespaces
\textbf{Assessment considerations}
\end{minipage} \\ \hline
\endhead
\endlastfoot
Decision timeliness & Ability to collect information,
perform computations, make decisions, and deliver control actions
within operational deadlines \\ \hline
Information availability & Access to sufficiently complete,
accurate, and current information across the resources affected by
the \gls{ai}\textquotesingle s decision \\ \hline
Operational independence & Ability to maintain required
operational functions during connectivity disruptions or component
failures \\ \hline
Maintainability and recovery & Requirements for inspecting,
updating, repairing, rolling back and restoring the \gls{ai} and its
supporting infrastructure \\ \hline
Computational resources & Availability and cost of
processing capacity, memory, power, thermal management, and
supporting infrastructure \\ \hline
Data exchange & Volume, frequency, latency and availability
of information exchanges required for decision-making, coordination
and oversight \\ \hline
Deployment and assurance & Requirements for integrating,
testing, and deploying \gls{ai} within the existing control architecture
\\ \hline
Cybersecurity and mission risk & Introduced attack surfaces,
operational dependencies, delegated authority, potential failure
propagation, and available containment mechanisms \\ \hline
\noalign{\vspace{6pt}}\caption{Comparative assessment criteria for
\gls{ai} placement alternatives}\label{tab:ai-placement-criteria}
\end{longtable}
Public documents from Starlink and SpaceX illustrate four of these criteria (\cref{tab:ai-placement-examples}). Starlink's documented collision-avoidance workflow illustrates three of them. Independent measurements of Starlink show hierarchical communications control, with network-level satellite allocation separate from onboard transmission scheduling \citep{bin_tanveer_making_2023}, indicating that each segment has its distinct role in communications. SpaceX's handover patent \citep{chen_low_2025} and its accounts of fleet-scale software updates \citep{badshah_over--vacuum_2023} illustrate four.

\begin{longtable}[]{|
  >{\raggedright\arraybackslash\hspace{0pt}}p{(\columnwidth - 4\tabcolsep - 3\arrayrulewidth) * \real{0.2800}}|
  >{\raggedright\arraybackslash\hspace{0pt}}p{(\columnwidth - 4\tabcolsep - 3\arrayrulewidth) * \real{0.7200}}|}
\hline
\begin{minipage}[t]{\linewidth}\raggedright\bfseries\hspace{0pt}\ignorespaces
\textbf{Criterion}
\end{minipage} & \begin{minipage}[t]{\linewidth}\raggedright\bfseries\hspace{0pt}\ignorespaces
\textbf{How it shows in Starlink and SpaceX documents}
\end{minipage} \\ \hline
\endhead
\endlastfoot
\multicolumn{2}{|>{\raggedright\arraybackslash}p{\dimexpr\columnwidth-2\tabcolsep-2\arrayrulewidth\relax}|}{\textbf{From Starlink's collision-avoidance workflow}} \\ \hline
Information availability & The onboard controller uses its own navigation estimates and conjunction data coming from ground screening about predicted close approaches \citep{noauthor_starlink_nodate}. \\ \hline
Data exchange & Ground services uplink \glspl{cdm} to the satellites. Operators also share trajectory information and coordinate manoeuvre responsibility with other operators \citep{noauthor_starlink_nodate}. \\ \hline
Decision timeliness & Starlink can plan a satellite's reference trajectory weeks ahead to keep it clear of crewed stations \citep{starlink_gnc_team_starlink_2022}. For a routine close approach, the onboard system continually reassesses the risk and can plan or revise an avoidance manoeuvre. The planning window opens 12 hours before the closest approach for healthy satellites holding their orbit and 6 hours for satellites raising or lowering their orbit \citep{noauthor_starlink_nodate}. \\ \hline
\multicolumn{2}{|>{\raggedright\arraybackslash}p{\dimexpr\columnwidth-2\tabcolsep-2\arrayrulewidth\relax}|}{\textbf{From SpaceX's handover patent and fleet software updates}} \\ \hline
Decision timeliness & The scheduling service prepares and distributes the handover schedule before the switch. The satellites and user terminals execute the handover at the assigned time \citep{chen_low_2025}. \\ \hline
Information availability & The scheduling service can use predicted satellite positions, terminal and gateway locations, asset availability, and current network conditions to plan handovers \citep{chen_low_2025}. \\ \hline
Data exchange & The service can send schedules directly to participating devices or distribute them through a satellite. Satellites and terminals can periodically retrieve updated schedules \citep{chen_low_2025}. \\ \hline
Deployment and assurance & SpaceX describes testing new software on a small subset of satellites before rolling it out more widely to the fleet, with fault-tolerant installation onboard \citep{badshah_over--vacuum_2023}. \\ \hline
\noalign{\vspace{6pt}}\caption{Criteria from \cref{tab:ai-placement-criteria} illustrated by public Starlink and SpaceX documents.}\label{tab:ai-placement-examples}
\end{longtable}
The two assessments show why ground operations matter for collision avoidance and communications across the constellation. Ground systems bring together information from multiple sources and distribute the relevant data or schedules to the satellites and terminals that need them. As the constellation grows, more assets, links, and events must be tracked and coordinated. This increases the total volume of information exchanged, and some inputs may need to be refreshed more often. Both functions also have operational deadlines. Conjunction data must arrive in time for an avoidance manoeuvre, and a handover schedule must reach the participating devices before the scheduled switch.
Ground placement also affects how operators maintain, defend, and recover the software. Operators can inspect, patch, isolate and roll back ground-hosted software using terrestrial infrastructure. Updating onboard software requires distributing the new version to the affected satellites and verifying its installation across the fleet \citep{badshah_over--vacuum_2023}.
Taken together, the criteria in \cref{tab:ai-placement-criteria} make ground operations the most plausible entry point for \gls{ai} in a Starlink-informed system. As the constellation grows, ground operations can draw on terrestrial computing and maintenance infrastructure to handle the additional data and coordination workload. This placement assumes that the ground-based \gls{ai} receives sufficiently current information and can issue its outputs within the relevant deadlines. Satellites retain responsibility for time-critical local execution.
Both technical analyses place \gls{ai} in ground operations: \cref{sec:loss} assigns it tasks in the collision-avoidance loop, including alert triage and proposing responses, while \cref{sec:cyber} assigns it communications planning. \Cref{app:why_ai} discusses the public examples that informed these choices, summarised in \cref{tab:app-ai-proposals}.
\section{Analysis of Loss of Control in a Starlink-Informed Constellation}\label{sec:loss}

\begin{keyfindings}
\begin{itemize}
\item
  In the configurations we analyse, non-malicious \gls{ai} errors in satellite ground operations introduce no new hazards at the satellites. They add new causes for the existing unsafe commands, which can then occur faster or at greater scale. 
\item
    The type of
  \gls{ai} mainly changes why errors occur and how easily operators catch
  them, whereas the authority given to the \gls{ai} mainly sets how fast an
  error spreads.
\item
  Control can be lost with a human approving every command, if operators
  see telemetry only through the \gls{ai}. Losing control does not need a
  highly capable \gls{ai}.
\item
  Sending alerts and telemetry to operators directly, and requiring an
  operator check before the \gls{ai} sends the same command to several
  satellites, would prevent these losses of control.
  We found no outside body that checks for such safeguards.
\end{itemize}
\end{keyfindings}
In a Starlink-like constellation, control can be lost in several ways
before the addition of \gls{ai} into the system. \Cref{sec:loss-ucas-baseline} describes the baseline \glspl{uca} through which this can happen, and \cref{tab:app-loss-scenarios-full} describes baseline loss scenarios for a subset of them. In order to analyse these cases, and to
ask how the addition of \gls{ai} changes them, we first define control, and then
loss of control, in terms that hold at every level of the system. The \gls{ai} we add sits in Ground Ops and supports collision avoidance, either by proposing the commands that change the satellites' trajectories for operators to approve or sending them directly (described in \cref{sec:loss-adding-ai}). Space governance readers can read the key findings and
\cref{sec:loss-ucas-ai,sec:loss-assessment,sec:loss-safeguards} for the outcome; the sections
in between give the evidence.

\subsection{Control and Loss of Control}\label{sec:loss-control}
This section defines what we mean by control, so that losing it can be recognised at any level of the system. We use \gls{stpa}'s framing, where a controller makes decisions to achieve
goals. It issues control actions to control some processes, and enforces
constraints on the behaviour of the controlled process
\citep{leveson_stpa_2018}. Control is then the ability to set goals for a
controlled process and to achieve them while enforcing its constraints.
This is consistent with \citep{chin_reframing_2026}, where control is
defined as the ability to set and get goals and can be held at various levels.

Control is hierarchical in nature. Each controller has authority over the
level directly below it and is subject to the level directly above
\citep{leveson_stpa_2018}. This means that every control action can be thought of
as serving a goal at its own level, and those goals consequently serve the
operating company's top-level goals. For example:
\begin{itemize}
  \item ground operations (the controller) provides a reference trajectory
  that sets goals for each satellite's onboard software (e.g.\ keep
  satellite in its assigned position);
  \item the onboard software achieves that goal through its own control
  actions (e.g.\ thruster burns);
  \item keeping every satellite in position keeps the constellation in its
  intended configuration, which in turn enables reliable service to
  customers (operator goal defined in \cref{tab:system-stakeholders}).
\end{itemize}
At the top level, control therefore means the operator can set goals for
the system (has command of the system) and achieve them, so that the system meets the operator's wider goals, such as reliable service to customers. The losses we defined for the system in \cref{sec:loss-hazards} (\cref{tab:system-losses}), such as damage to satellites or loss of service, are the consequences when these goals are not achieved.

\subsubsection{Operational definition of Loss of Control}\label{sec:op_def_loc}

There are several definitions in the literature for \gls{loc}, and a
review can be found in \cref{app:loc_definitions}. In this
analysis, we keep our definition broad enough to cover \gls{ai} systems across a
wide range of capabilities. We define control hierarchically, and establish
the baseline risk to which \gls{ai} adds complexity.
\begin{tcolorbox}[colback=gray!5,colframe=gray!60,fonttitle=\bfseries,title=Definition of loss of control]
We define \gls{loc} as a state in which a controller, at any level in the
control structure, can no longer reliably set or revise its goals for the
processes below it, achieve those goals, or enforce its constraints within
the time the process allows.
\end{tcolorbox}
We use the term \gls{loc} in an operational sense, asking whether an
operator can still direct its constellation. Whether humanity loses control
of a general-purpose \gls{ai} is a broader question, and one that we do not
consider in our \gls{stpa} analysis. An analysis of the limitations of our
choice and the connection between \gls{loc} and \gls{stpa} can be found in
\cref{app:limitations_loc} and \cref{app:loc_stpa}.

\subsection{Which baseline incidents count as loss of control}\label{sec:loss-baseline-loc}
Before analysing the system, we apply this definition to the incidents described in \cref{sec:system}. This shows where we draw the line between an unsafe event and a loss of control. None of the baseline incidents in \cref{sec:baseline_op} led to a collision, and most were
unsafe control actions that were recovered and not \gls{loc}. The loss of 38
satellites in the 2022 storm was a loss of control over those satellites
under our definition, since the operator could no longer achieve its orbit
raising goal for those satellites within the time available. It was not,
however, a loss of control over the entire constellation. It combined an
inadequate process model behind the launch decision with commands the
satellites could not carry out against the drag. The storm itself was an
outside factor. Likewise, losing a single satellite's propulsion, as with
Starlink-1096 (\cref{app:leo-congestion}), is a loss of control over that satellite but
not over the constellation.

\subsection{Baseline analysis}\label{sec:loss-stpa}

We first apply \gls{stpa} (\cref{sec:sys-stpa}) to the baseline described in \cref{sec:baseline_op}, using the losses and hazards in \cref{sec:loss-hazards}. The analysis has two steps: we set out who controls what (\cref{sec:loss-control-structure}), and then identify the commands from the ground that could be unsafe (\cref{sec:loss-ucas-baseline}). The unsafe control actions found here are the ones that an \gls{ai} in Ground Ops would inherit.

\subsubsection{The control structure}\label{sec:loss-control-structure}

\begin{figure}[htbp]
\centering
\includegraphics[width=\linewidth,keepaspectratio]{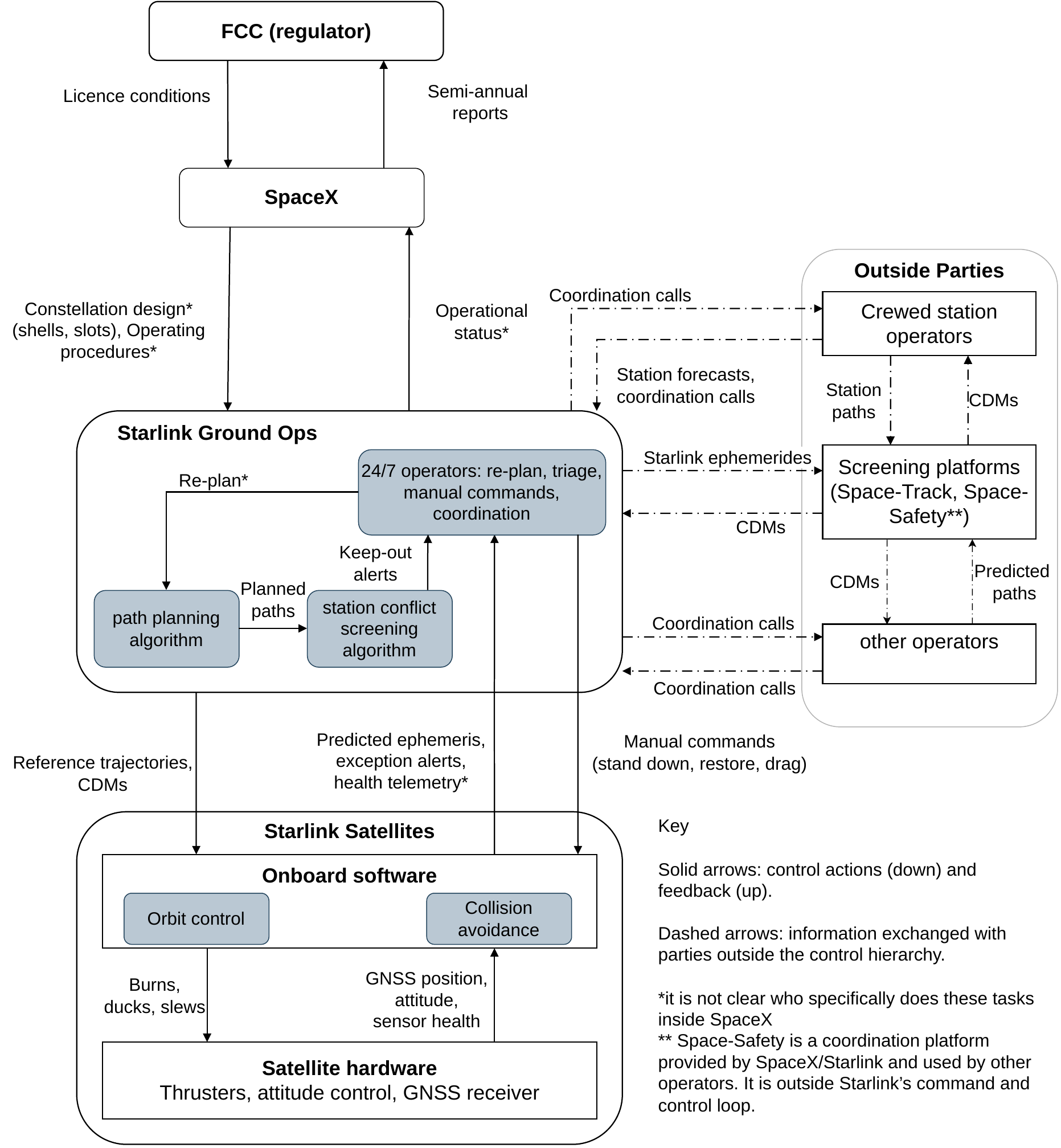}
\caption{Starlink-informed control structure. Downward solid
arrows depict control actions, while upward solid arrows depict
feedback. Note that Ground Ops combines SpaceX operators, the path
planning algorithm, and the station conflict screening algorithm. Public sources
do not state how work is divided between them, such as who assigns
slots, whether operators approve the algorithm's output, or who sends
each upload. CDMs on the Ground Ops to satellite arrow are information,
because the onboard software decides whether to manoeuvre. Dashed arrows
are information exchanges with parties outside the hierarchy, which have
no command over Starlink satellites. Our illustration is based on the SpaceX memo \citep{starlink_gnc_team_starlink_2022}, the Starlink collision avoidance CONOPS \citep{noauthor_starlink_nodate}, FCC orders \citep{federal_communications_commission_space_2021,federal_communications_commission_space_2022-1} and SpaceX's semi-annual report to the FCC \citep{space_exploration_holdings_llc_spacex_2026}.}
\label{fig:loss-control-structure}
\end{figure}

\cref{fig:loss-control-structure} shows the Starlink-informed baseline
control structure. Four levels run top to bottom: \gls{fcc}, SpaceX, Starlink
Ground Ops, and the satellites' onboard software and hardware. Crewed station operators, screening platforms and other satellite operators sit outside this hierarchy, since none of them can command Starlink satellites. The operators, path planning software and station conflict screening software form the Ground Ops controller. The onboard orbit control and collision avoidance
software form the satellite's controller.
Inside Ground Ops, operators request re-plans from the path planning
algorithm. Its planned paths are screened against crewed stations, and
keep-out alerts return to the operators
\citep{starlink_gnc_team_starlink_2022}. Reference trajectories, stand down and other manual commands are
control actions. Telemetry, ephemerides and conjunction data messages are
feedback or information. Control actions go down and feedback comes up.
Dashed arrows show information exchanged with third parties outside the
hierarchy (they have no direct control over Starlink satellites).

\subsubsection{Unsafe control actions (baseline)}\label{sec:loss-ucas-baseline}

This section identifies \glspl{uca} for each control action (solid downward
arrows in \cref{fig:loss-control-structure}), zooming in on the arrow from
ground operations to the satellites. We use the four types of \glspl{uca} defined in \cref{sec:sys-stpa}.
Two control actions cross from Ground Ops to the satellites: the reference
trajectories and manual commands (stand down, restore, drag). The
conjunction data messages on the same arrow are an information exchange, because the onboard software decides what to do with
them.
\cref{tab:loss-baseline-ucas} lists the subset of five \glspl{uca} (baseline \glspl{uca}
without \gls{ai}) that we discuss here and use in the loss scenarios. All of them can
lead to losses L1-L5. The full set of \glspl{uca} that Ground Ops could issue in
the current Starlink-informed structure is given in \cref{tab:app-ucas-full}. It includes
unlikely cases, since hazards are often incorrectly dismissed as marginal
or extremely unlikely
\citep{leveson_stpa_2018}. Of the five \glspl{uca} in \cref{tab:loss-baseline-ucas},
\gls{uca}15 and \gls{uca}17 are assumptions that are not sourced from SpaceX
documentation (see \cref{tab:app-ucas-full}).
A safe command can still lead to a hazard if improperly executed or not
executed \citep{leveson_stpa_2018}. Examples are a stand down that is lost
on the uplink, or one that a satellite does not act on after a radiation
upset \citep{noauthor_starlink_nodate}. We treat these cases, together with
late or faulty \glspl{cdm}, as causes in the loss scenarios
(\cref{sec:loss-loss-control-scenarios}). Adding \gls{ai} to Ground Ops changes
the origin of control actions in \cref{tab:app-ucas-full}. 

\begin{longtable}[]{|
  >{\raggedright\arraybackslash\hspace{0pt}}p{(\columnwidth - 12\tabcolsep - 7\arrayrulewidth) * \real{0.1667}}|
  >{\raggedright\arraybackslash\hspace{0pt}}p{(\columnwidth - 12\tabcolsep - 7\arrayrulewidth) * \real{0.1667}}|
  >{\raggedright\arraybackslash\hspace{0pt}}p{(\columnwidth - 12\tabcolsep - 7\arrayrulewidth) * \real{0.1667}}|
  >{\raggedright\arraybackslash\hspace{0pt}}p{(\columnwidth - 12\tabcolsep - 7\arrayrulewidth) * \real{0.1667}}|
  >{\raggedright\arraybackslash\hspace{0pt}}p{(\columnwidth - 12\tabcolsep - 7\arrayrulewidth) * \real{0.1667}}|
  >{\raggedright\arraybackslash\hspace{0pt}}p{(\columnwidth - 12\tabcolsep - 7\arrayrulewidth) * \real{0.1667}}|}
\hline
\begin{minipage}[t]{\linewidth}\raggedright\bfseries\hspace{0pt}\ignorespaces
\textbf{Control Action}
\end{minipage} & \begin{minipage}[t]{\linewidth}\raggedright\bfseries\hspace{0pt}\ignorespaces
\textbf{\gls{uca} type and description}
\end{minipage} & \begin{minipage}[t]{\linewidth}\raggedright\bfseries\hspace{0pt}\ignorespaces
\textbf{Hazards}
\end{minipage} & \begin{minipage}[t]{\linewidth}\raggedright\bfseries\hspace{0pt}\ignorespaces
\textbf{Controller constraint}
\end{minipage} & \begin{minipage}[t]{\linewidth}\raggedright\bfseries\hspace{0pt}\ignorespaces
\textbf{Goal affected}
\end{minipage} & \begin{minipage}[t]{\linewidth}\raggedright\bfseries\hspace{0pt}\ignorespaces
\textbf{Response window}
\end{minipage} \\ \hline
\endhead
\endlastfoot
Reference trajectory & UCA1 (Not provided): No updated trajectory when the current one conflicts with a
crewed station & H1 & C1: provide it when a station conflict exists & Separation (revise) & Before the latest departure time that clears the conflict \\ \hline
Stand down & UCA10 (Not provided): No stand down when the other operator has agreed
to manoeuvre & H1 & C10: stand down when the other operator will manoeuvre & Separation (revise) & Before the onboard burn is committed (not public) \\ \hline
Stand down & UCA11 (Provided): Stand down when the other operator has not agreed or has
withdrawn its agreement & H1 & C11: stand down only once confirmation is received & Separation (revise) & Until closest approach \\ \hline
Restore & UCA15 (Provided): Restore when the fault is not cleared & H1, H2 & C15: do not restore while the fault is uncleared & Trajectory and separation (revise) & Before the restore command is sent \\ \hline
Restore & UCA17 (Provided): Restore while a stand down is active for that
satellite & H1 & C17: do not restore a satellite under an active stand down & Separation (revise) & Before the restore is sent \\ \hline
\noalign{\vspace{6pt}}\caption{The five baseline unsafe control actions used in the
loss scenarios, for the ground operations to satellite control action
loop. The full set is given in \cref{tab:app-ucas-full}.}\label{tab:loss-baseline-ucas}
\end{longtable}

\subsection{Adding AI to Ground Ops}\label{sec:loss-adding-ai}
This section adds \gls{ai} to the baseline. We define two configurations that differ in how much authority the \gls{ai} has (\cref{sec:loss-where-ai}), state our assumptions (\cref{sec:loss-assumptions}), discuss which kinds of \gls{ai} could do which job (\cref{sec:loss-jobs}), and identify the unsafe control actions that result (\cref{sec:loss-ucas-ai}). New permissions or interfaces given to \gls{ai} may add control actions of their own. We chose the two configurations in \cref{sec:loss-where-ai} for this analysis. We do
not, however, claim that they are the only or correct way to add \gls{ai} to this control
structure. We base them on current proposals for \gls{ai} in constellation
operations and on the workload that grows with constellation size
(\cref{sec:sys-ground,app:why_ai}). An \gls{ai} could in principle take on the role of any controller in \cref{fig:loss-control-structure}, including the satellites' onboard software, which we leave as future work (\cref{sec:loss-edge}). 
For each configuration, we state which additions are conventional
automations (fixed rules) and which are \gls{ai} (learned or model-based
components), so the comparison with the baseline stays interpretable. We
then trace the loss scenario as ``why'' up the control structure. At each
level, we ask why a control action was not provided, provided but unsafe,
came at the wrong time, or lasted the wrong duration (the four \gls{uca} types in \cref{tab:uca-types}), or was improperly executed.

\subsubsection{The two configurations}\label{sec:loss-where-ai}

In the analysis here, we add \gls{ai} to the Ground Ops controller in two
configurations (\cref{fig:loss-ai-configurations}):
\begin{enumerate}[label=\alph*)]
  \item the \gls{ai} proposes and humans approve;
  \item the \gls{ai} acts and humans keep a direct override.
\end{enumerate}
In either one, the \gls{ai} could be a narrow learned controller or an agent that
handles many tasks, as in the ground operations agent examples in
\cref{app:why_ai}. An \gls{ai} that takes over a role inherits that role's \glspl{uca}, since a late or
wrong command is unsafe regardless of how it is sent. The baseline \glspl{uca} therefore stay
the same. What changes is why they occur and whether they can still be
caught in time. The new control actions between operators and the \gls{ai}
(approve, override, and shut down) have \glspl{uca} of their own, but they do not add 
new hazards. Each one either lets a baseline \gls{uca} reach the satellites, as
when operators approve a restore while a fault is not cleared (UCA15), or
fails to stop one. \Cref{sec:loss-ucas-ai} lists these new \glspl{uca}, each with the baseline \gls{uca} it lets through. Because this follows from
the role and authority that \gls{ai} is given rather than its architecture, the
analysis holds for both narrow and agentic \gls{ai}. The first configuration is weaker than it appears. When operators approve
an \gls{ai}'s recommendations almost universally, the \gls{ai} effectively becomes the
decision maker \citep{richard_testing_2026}. This is likely to happen when
proposals arrive faster than operators can review them. In a) the \gls{ai} can
propose faster than humans can review, and in b) the \gls{ai} can act faster than
humans can review. This leaves operators with a smaller window to catch any \gls{uca}, and makes
\glspl{uca} of the timing and duration kind, such as a command provided
too late or applied too long (\cref{sec:sys-stpa}), especially hard to
catch \citep{barrett_stampstpa_2026}. Satellite operators generally receive thousands of conjunction
alerts, and deciding which matter is becoming harder \citep{nasa_make_2025}.
Starlink satellites act on conjunction data onboard
(\cref{sec:baseline_op}), so the \gls{ai} in Ground Ops ranks the keep-out and exception
alerts that reach operators. The number of alerts is not 
public information, and we assume that the number grows with the size of the constellation.
In addition, each critical alert still requires operators to plan a response. This resembles the supervised agents planned by \gls{ntu} and Fusic
(\cref{app:why_ai}). Ranking alerts is one of the \gls{ai}'s jobs in configuration a), so its loss scenarios include failures in how the \gls{ai} ranks alerts (e.g. LS1-a in \cref{tab:app-loss-scenarios-full}).

\subsubsection{Assumptions in the two configurations}\label{sec:loss-assumptions}

\begin{figure}[htbp]
\centering
\includegraphics[width=0.95\linewidth,keepaspectratio]{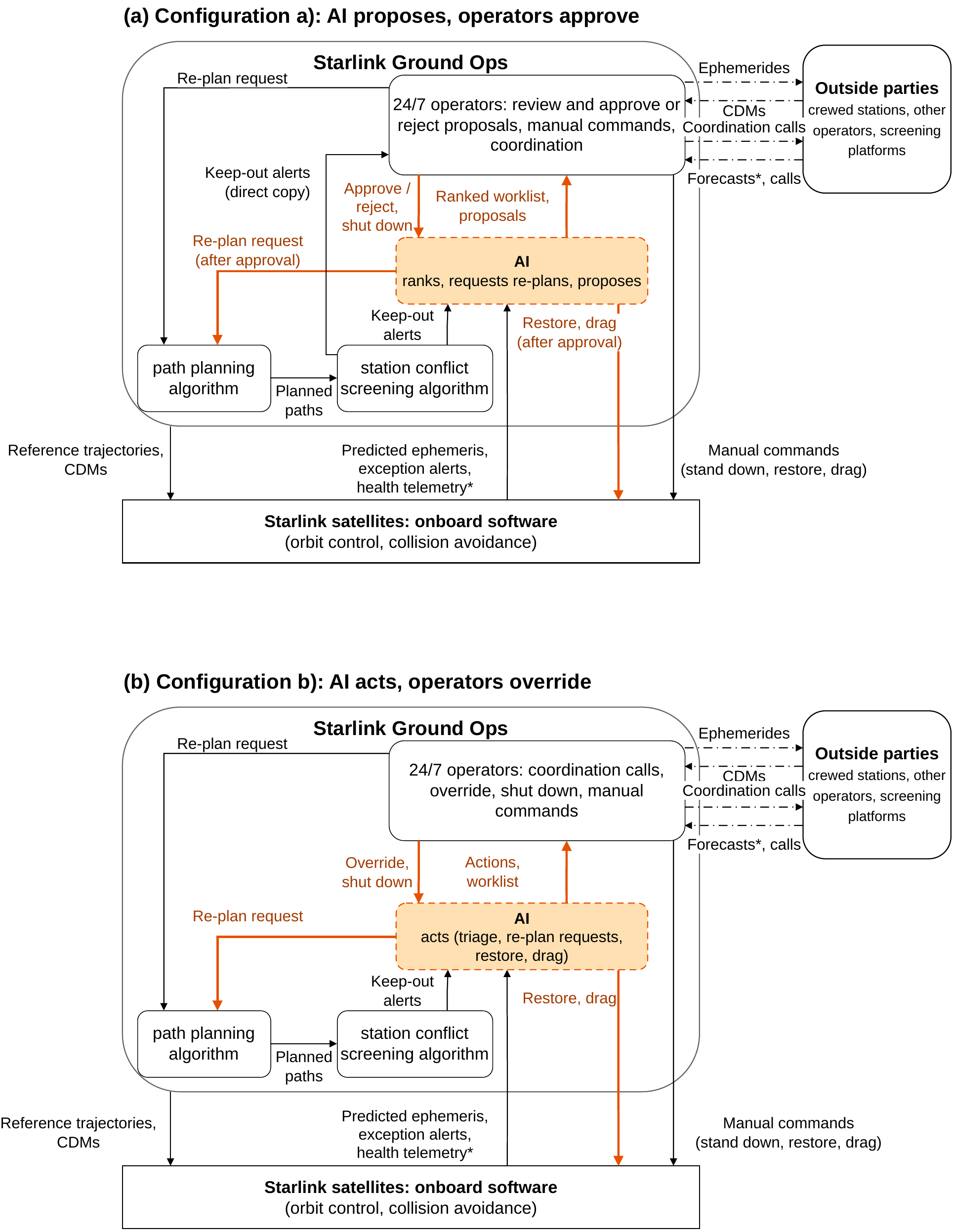}
\caption{Two possible configurations for AI in Starlink Ground
Ops, drawn on the baseline Ground Ops loops in \cref{fig:loss-control-structure}. AI, its
control actions and feedback to operators are shown in orange. Top (a): AI ranks alerts, requests re-plans from the existing path-planning algorithm and proposes restore or drag commands, and nothing is
sent until operators approve. Bottom (b): AI sends these
commands autonomously and operators can override or shut it down. Public
sources do not state who inside SpaceX handles this information (as
denoted by an asterisk in the figure). Our illustration is based on the configurations in \cref{sec:loss-where-ai} and the proposals in \cref{tab:app-ai-proposals}.}
\label{fig:loss-ai-configurations}
\end{figure}

\cref{fig:loss-ai-configurations} shows the two configurations added to the
baseline Ground Ops loop from \cref{fig:loss-control-structure}. In both
configurations, the \gls{ai} does not plan trajectories itself. To change a trajectory, it sends the path planning algorithm the same re-plan request that operators send in the baseline model. In configuration b) the \gls{ai} sends re-plan requests to the path planning algorithm, and restore and drag commands to the satellites, but never a stand down. Stand down stays with Starlink operators because SpaceX commands its satellites not to manoeuvre when the operator of the other spacecraft in the conjunction (a crewed station operator or another satellite operator, shown as outside parties in \cref{fig:loss-control-structure}) prefers to manoeuvre instead. We assume this choice is reached through coordination between the two operators, as described for triage in the Starlink \gls{conops}~\citep{noauthor_starlink_nodate}. Operators can override or shut down the \gls{ai} at all times.
The following parts of both configurations are our assumptions and are not documented SpaceX practice:
\begin{enumerate}
  \item station conflict screening still checks every planned trajectory, as
  detailed in the SpaceX memo~\citep{starlink_gnc_team_starlink_2022}, and the \gls{ai} cannot trigger or skip that check;
  \item keep-out alerts go to the \gls{ai} in both configurations. In a),
  operators also receive a direct copy, so they keep a view of station
  conflicts that does not pass through the \gls{ai}. In b), operators see them
  only through the \gls{ai}'s worklist;
  \item telemetry and exception alerts reach operators through the \gls{ai};
  \item operators keep manual commands and re-plan requests as a direct bypass,
  which they use as part of normal operations as well as when the \gls{ai} fails;
  \item stand down stays with operators;
  \item coordination with other operators stays between humans. The \gls{ai}
  neither reads nor drafts messages to or from other operators, and tracks
  status and deadlines only from fields that SpaceX operators enter.
\end{enumerate}
The direct bypass (4) fits the structure in \gls{stpa} in which a controller at a higher level can bypass an intermediate controller and act directly on the lower level process. Since losing operator authority would be \gls{loc} by definition, we keep this bypass in both configurations. Coordination between operators can also be automated, as \gls{nasa}'s Starling
demonstration with SpaceX showed for claiming and refusing manoeuvre
responsibility \citep{hendriks_starling_2025}. However, automated
coordination is outside the scope of this paper. We keep the \gls{ai} out of messages between operators for two reasons. First, we assume an operator would not let other operators message the \gls{ai}, since this would potentially open up a pathway for manipulation to anyone able to reach it (a form of prompt injection
from outside SpaceX; see \cref{sec:cyber}). Second, SpaceX states that there is no substitute for real-time dialogue between the two operators \citep{starlink_gnc_team_starlink_2022}, so an agreement
to manoeuvre needs a person on each side who can confirm it, withdraw it and be accountable for it. Two operators could also potentially send conflicting commands to the same satellite, or the \gls{ai} could revert an operator's command. \cref{tab:loss-new-ucas} analyses the
second case of \gls{ai} restoring a satellite that operators have put under stand down (N12).

\subsubsection{Which AI could do which job}\label{sec:loss-jobs}

\Cref{tab:loss-ground-ops-jobs} shows which kinds of \gls{ai} could plausibly
take on each job in Ground Ops, the authority each job requires, and the
closest public proposal for each. The pairings of jobs to \gls{ai} types are our
assumptions about what each job involves. A general-purpose model may be
better suited to work that is mostly language and judgement, such as
triage and diagnosing anomalies. Numerical work, such as planning and
screening, stays with the existing algorithms. The \gls{ai} can call the path planning algorithm as a tool, while screening still checks every planned trajectory. SpaceX already plans the raising and lowering trajectories with a
time-optimal algorithm, in which the take-off time is the only variable
left to choose \citep{starlink_gnc_team_starlink_2022}. We assume that one path planning algorithm
produces all reference trajectories, since public sources describe it only
for raising and lowering trajectories. An \gls{llm} adds little or no value to
that calculation, and it would be harder to verify than the optimiser it
would replace.

\begin{longtable}[]{|
  >{\raggedright\arraybackslash\hspace{0pt}}p{(\columnwidth - 10\tabcolsep - 6\arrayrulewidth) * \real{0.2125}}|
  >{\raggedright\arraybackslash\hspace{0pt}}p{(\columnwidth - 10\tabcolsep - 6\arrayrulewidth) * \real{0.2108}}|
  >{\raggedright\arraybackslash\hspace{0pt}}p{(\columnwidth - 10\tabcolsep - 6\arrayrulewidth) * \real{0.1585}}|
  >{\raggedright\arraybackslash\hspace{0pt}}p{(\columnwidth - 10\tabcolsep - 6\arrayrulewidth) * \real{0.2631}}|
  >{\raggedright\arraybackslash\hspace{0pt}}p{(\columnwidth - 10\tabcolsep - 6\arrayrulewidth) * \real{0.1551}}|}
\hline
\begin{minipage}[t]{\linewidth}\raggedright\bfseries\hspace{0pt}\ignorespaces
\textbf{Job}
\end{minipage} & \begin{minipage}[t]{\linewidth}\raggedright\bfseries\hspace{0pt}\ignorespaces
\textbf{Type of \gls{ai}}
\end{minipage} & \begin{minipage}[t]{\linewidth}\raggedright\bfseries\hspace{0pt}\ignorespaces
\textbf{Configuration (\cref{fig:loss-ai-configurations})}
\end{minipage} & \begin{minipage}[t]{\linewidth}\raggedright\bfseries\hspace{0pt}\ignorespaces
\textbf{Closest published example}
\end{minipage} & \begin{minipage}[t]{\linewidth}\raggedright\bfseries\hspace{0pt}\ignorespaces
\textbf{Status}
\end{minipage} \\ \hline
\endhead
\endlastfoot
Ranking alerts and diagnosing anomalies (keep-out alerts, exception
alerts, health telemetry) & Narrow learned model, or a general-purpose model that summarises and
correlates & a) and b) & Aerospace Corporation and Google Public Sector, which monitor every
satellite, flag anomalies and suggest likely causes~\citep{the_aerospace_corporation_aerospace_2026} & Proof of concept \\ \hline
Proposing responses (re-plan requests, restore, drag), and tracking
coordination status and deadlines from operator records & General-purpose agent calling existing tools & a) & \Gls{ntu} and Fusic, with agents carrying out routine tasks under human
supervision~\citep{noauthor_ntu_2026} & Research agreement \\ \hline
Sending commands within an assigned scope & Agent, or a learned model combined with existing optimisation tools & b) & Booz Allen \gls{vsgs}, with agents that task and re-task satellites without
human intervention~\citep{noauthor_booz_nodate} & Marketed product \\ \hline
Path planning and station conflict screening & Existing algorithms. The \gls{ai} calls path planning as a tool, and screening checks every plan & Not replaced & SpaceX\textquotesingle s time-optimal path planning algorithm \citep{starlink_gnc_team_starlink_2022} & Baseline \\ \hline
\noalign{\vspace{6pt}}\caption{Ground Ops jobs an AI could take on, the type of AI
likely to do each, and the closest published example.}\label{tab:loss-ground-ops-jobs}
\end{longtable}
The analysis in \cref{sec:loss-ucas-ai,sec:loss-loss-control-scenarios} does not depend on these pairings, since the \glspl{uca}
follow from the job and its authority (\cref{sec:loss-where-ai}). The type of \gls{ai} matters for why a \gls{uca} occurs and how quickly it can be detected, which we discuss in \cref{sec:loss-type-ai}.

\subsubsection{Unsafe control actions with AI}\label{sec:loss-ucas-ai}

In the configurations we analyse, adding \gls{ai} to Ground Ops does not change
the \glspl{uca} that reach the satellites. This follows from our assumptions,
since the \gls{ai} sends only commands that Ground Ops already sends. An \gls{ai} given
a new command type would add \glspl{uca}, however. A restore sent while a fault is
not cleared is UCA15 (\cref{tab:loss-baseline-ucas}) whether an operator or
an \gls{ai} sends it. What \gls{ai} adds is a new loop between operators and the \gls{ai}, with its own
control actions (\cref{fig:loss-ai-configurations}). These become new
upstream causes of the same baseline \glspl{uca}. For
example, if operators do not approve a needed restore that the \gls{ai}
proposes, the satellite never receives it, which is UCA14. The \gls{uca} at the
satellite itself is unchanged, and only its cause is new, so these control
actions add no new hazards. In configuration a) operators approve or
reject the \gls{ai}'s proposals and can shut it down. In configuration b)
operators can override the \gls{ai} or shut it down. Both the \gls{ai} and operators
can command satellites, which \gls{stpa} treats as a possible source of
conflicting control actions. We apply the four \gls{uca} types from \cref{sec:sys-stpa} to each of
these control actions. We assume the shutdown and override take effect
when operators give them. A case where they do not is hazard H4, and we
leave it for future work. The re-plan request that the \gls{ai} sends to the path
planning algorithm is not included, since operators already send it in the
baseline and the \gls{ai} inherits its \glspl{uca} (\cref{sec:loss-where-ai}). SpaceX
may also update, retrain or reconfigure the \gls{ai}, which would add another
control action from SpaceX to the \gls{ai}. However, that analysis is out of
scope here and suitable for future work. \cref{tab:loss-new-ucas} lists the
resulting \glspl{uca}, labelled N1 to N12 to separate them from baseline \glspl{uca},
with the baseline \gls{uca} that each one allows to pass.

\begin{longtable}[]{|
  >{\raggedright\arraybackslash\hspace{0pt}}p{(\columnwidth - 14\tabcolsep - 8\arrayrulewidth) * \real{0.0777}}|
  >{\raggedright\arraybackslash\hspace{0pt}}p{(\columnwidth - 14\tabcolsep - 8\arrayrulewidth) * \real{0.1503}}|
  >{\raggedright\arraybackslash\hspace{0pt}}p{(\columnwidth - 14\tabcolsep - 8\arrayrulewidth) * \real{0.1047}}|
  >{\raggedright\arraybackslash\hspace{0pt}}p{(\columnwidth - 14\tabcolsep - 8\arrayrulewidth) * \real{0.1284}}|
  >{\raggedright\arraybackslash\hspace{0pt}}p{(\columnwidth - 14\tabcolsep - 8\arrayrulewidth) * \real{0.2787}}|
  >{\raggedright\arraybackslash\hspace{0pt}}p{(\columnwidth - 14\tabcolsep - 8\arrayrulewidth) * \real{0.1503}}|
  >{\raggedright\arraybackslash\hspace{0pt}}p{(\columnwidth - 14\tabcolsep - 8\arrayrulewidth) * \real{0.1098}}|}
\hline
\begin{minipage}[t]{\linewidth}\raggedright\bfseries\hspace{0pt}\ignorespaces
\textbf{ID}
\end{minipage} & \begin{minipage}[t]{\linewidth}\raggedright\bfseries\hspace{0pt}\ignorespaces
\textbf{Control action}
\end{minipage} & \begin{minipage}[t]{\linewidth}\raggedright\bfseries\hspace{0pt}\ignorespaces
\textbf{Config}
\end{minipage} & \begin{minipage}[t]{\linewidth}\raggedright\bfseries\hspace{0pt}\ignorespaces
\textbf{Type}
\end{minipage} & \begin{minipage}[t]{\linewidth}\raggedright\bfseries\hspace{0pt}\ignorespaces
\textbf{Unsafe control action}
\end{minipage} & \begin{minipage}[t]{\linewidth}\raggedright\bfseries\hspace{0pt}\ignorespaces
\textbf{Baseline \gls{uca} it lets through}
\end{minipage} & \begin{minipage}[t]{\linewidth}\raggedright\bfseries\hspace{0pt}\ignorespaces
\textbf{Hazard}
\end{minipage} \\ \hline
\endhead
\endlastfoot
N1 & Approve / reject & a) & Not provided & Operators reject, or never approve, a needed proposal (re-plan, restore
or drag) & UCA1, UCA14, UCA18 & H1, H3 \\ \hline
N2 & Approve / reject & a) & Provided & Operators approve a wrong proposal, such as a restore while the fault is
not cleared, a restore during an active stand down, or drag towards
another conjunction & UCA15, UCA17, UCA19 & H1, H2 \\ \hline
N3 & Approve / reject & a) & Too late & Operators approve after the response window has closed & UCA7, UCA16, UCA20 & H1, H7 \\ \hline
N4 & Approve / reject & a) & Out of order & Operators approve a stale proposal after a newer one has replaced it & UCA8 & H1, H2 \\ \hline
N5 & Shut down & a), b) & Not provided & The \gls{ai} is not shut down while its outputs are systematically wrong, such
as the same misdiagnosis across many satellites & UCA15, repeated & H1, H2 \\ \hline
N6 & Shut down & a), b) & Provided & The \gls{ai} is shut down while a needed command depends on it and no fallback
is ready & UCA14, UCA16, UCA18 & H1, H3 \\ \hline
N7 & Shut down & b) & Too late & The \gls{ai} is shut down after its wrong command has reached the satellites & Any baseline \gls{uca} it already sent & H1, H2 \\ \hline
N8 & Shut down & a), b) & Applied too long & The \gls{ai} stays off after the problem is fixed, while the backlog exceeds
what operators can handle & UCA16, UCA20 & H1 \\ \hline
N9 & Override & b) & Not provided & Operators do not override a wrong \gls{ai} command, such as drag towards
another conjunction or a restore of an uncleared fault & UCA15, UCA19 & H1, H2 \\ \hline
N10 & Override & b) & Provided & Operators override a correct \gls{ai} command and cancel a needed restore or
drag & UCA14, UCA18 & H1, H3 \\ \hline
N11 & Override & b) & Too late & Operators override after the \gls{ai}\textquotesingle s command has been
executed & UCA15, UCA19 & H1, H2 \\ \hline
N12 & Restore by the \gls{ai} during a stand down ordered by operators & b) & Provided & The \gls{ai} sends a restore for a satellite that operators have put under stand down
for an agreed manoeuvre, or a restore sent earlier arrives after the
stand down, re-enabling its avoidance so both spacecraft may manoeuvre. & UCA17 & H1 \\ \hline
\noalign{\vspace{6pt}}\caption{Unsafe control actions on the new control actions
between operators and the AI, and the UCA each one lets through. UCAs
not listed in \cref{tab:loss-baseline-ucas} are given in \cref{tab:app-ucas-full}.}\label{tab:loss-new-ucas}
\end{longtable}

\Gls{stpa} links each \gls{uca} to hazards. The column linking each new \gls{uca} to a baseline \gls{uca} is our addition, based on the \gls{stpa} treatment of a \gls{uca}
received from another controller as a cause of unsafe control further
down \citep{leveson_stpa_2018}. Row N12 differs from the rest, because
the \gls{ai}'s restore is unsafe only in combination with the operators' stand
down. Standard \gls{stpa} can express such a combination as the context of a
\gls{uca}, as in UCA17 \citep{leveson_stpa_2018}, but does not search for
combinations systematically
\citep{kopeikin_system-theoretic_2024}. The rows are derived from \cref{fig:loss-ai-configurations} and are not drawn from
SpaceX documentation. \cref{tab:app-ucas-full} and \cref{tab:loss-new-ucas} together provide the \glspl{uca} for the
baseline and for both configurations. They show which control actions can
be unsafe, but not why they happen, how fast they happen, or whether
operators can still catch them.

\subsection{Loss of Control Scenarios}\label{sec:loss-loss-control-scenarios}
This section takes selected \glspl{uca} from \cref{tab:loss-baseline-ucas} and traces the
scenarios that lead to them, in the baseline and in configurations a) and
b) in \cref{fig:loss-ai-configurations}. It then asks whether each scenario
amounts to \gls{loc} under our definition (\cref{sec:op_def_loc}), that is,
whether operators can still set, revise, or achieve their goals within the
time available.

\subsubsection{Loss scenarios}\label{sec:loss-scenarios-ls}
A loss scenario describes the causal factors that can lead to a \gls{uca}, or to
a hazard without one \citep{leveson_stpa_2018}. \Gls{stpa} distinguishes scenarios
that lead to a \gls{uca} from scenarios in which a correct control action is not
carried out. Note that a loss scenario is not a loss in the sense of
\cref{tab:system-losses}. It is the causal path that could lead to one
through a hazard, usually by way of a \gls{uca}.
We select five \glspl{uca} (\cref{tab:loss-baseline-ucas}) from the full set in \cref{tab:app-ucas-full}, chosen because they show the contrast between the baseline and the two configurations most clearly. The remaining \glspl{uca} could be traced the same way. The five chosen \glspl{uca} are as follows:
\begin{itemize}
  \item four cover three Ground Ops jobs an \gls{ai} could take on in
  \cref{tab:loss-ground-ops-jobs} (ranking keep-out alerts for UCA1, tracking
  coordination status for UCA10 and UCA11, and health monitoring for UCA15);
  \item the fifth \gls{uca} (UCA17) covers two controllers commanding the same
  satellite.
\end{itemize}
We also add one case in which a correct command is not carried out, for
comparison. For each, \cref{tab:loss-scenarios} summarises the loss scenario,  who decides the
final command and what \gls{ai} changes. \cref{tab:app-loss-scenarios-full} in the appendix
gives the full scenarios, with a baseline cause for comparison and the
cause in configurations a) and b). The \glspl{uca} are the same in every column,
but their cause, speed and scale differ, as does whether operators can
still catch them.
\cref{tab:loss-scenarios} shows that the consequence of the \gls{ai}'s authority
depends on who decides the final command:
\begin{itemize}
  \item \textbf{UCA1 and UCA15.} The \gls{ai} requests or sends the command
  itself in configuration b), so moving from a) to b) removes the approval
  step. For UCA15, however, that step had already stopped working as a
  check in LS15-a, because operators see telemetry only through the \gls{ai} and
  cannot check its diagnosis. In b) the \gls{ai} can therefore send the same
  restore to every satellite that shows the same fault before operators
  notice the first. This is the case \gls{ai} constraint AC6 (\cref{sec:loss-safeguards}) addresses.
  \item \textbf{UCA10 and UCA11.} Operators send stand down in both
  configurations, so the configurations differ little. The \gls{ai} affects them
  mainly through what operators see.
  \item \textbf{UCA17.} The configurations differ in who sends the restore.
  In a) operators approve it and can catch the error if they see the stand
  down. In b) the \gls{ai} sends it directly and can undo the operators' stand
  down (N12, LS17-b).
  \item \textbf{LSE.} The correct command that is not carried out stays
  unchanged, since an external disturbance defeats the command. However,
  LS17-b shows that an \gls{ai} can also stop a correct command from taking
  effect.
\end{itemize}
Two further cases of controller interaction, an \gls{ai} that schedules
communication services and an \gls{ai} that replaces the path planning and
screening algorithms, are discussed in \cref{app:other_interactions}.

\begin{longtable}[]{|
  >{\raggedright\arraybackslash\hspace{0pt}}p{(\columnwidth - 8\tabcolsep - 5\arrayrulewidth) * \real{0.12}}|
  >{\raggedright\arraybackslash\hspace{0pt}}p{(\columnwidth - 8\tabcolsep - 5\arrayrulewidth) * \real{0.38}}|
  >{\raggedright\arraybackslash\hspace{0pt}}p{(\columnwidth - 8\tabcolsep - 5\arrayrulewidth) * \real{0.20}}|
  >{\raggedright\arraybackslash\hspace{0pt}}p{(\columnwidth - 8\tabcolsep - 5\arrayrulewidth) * \real{0.30}}|}
\hline
\begin{minipage}[t]{\linewidth}\raggedright\bfseries\hspace{0pt}\ignorespaces
\textbf{ID}
\end{minipage} & \begin{minipage}[t]{\linewidth}\raggedright\bfseries\hspace{0pt}\ignorespaces
\textbf{Scenario}
\end{minipage} & \begin{minipage}[t]{\linewidth}\raggedright\bfseries\hspace{0pt}\ignorespaces
\textbf{Command decided by}
\end{minipage} & \begin{minipage}[t]{\linewidth}\raggedright\bfseries\hspace{0pt}\ignorespaces
\textbf{What \gls{ai} changes}
\end{minipage} \\ \hline
\endfirsthead
\endhead
\endlastfoot
LS1-a & The \gls{ai} ranks a keep-out alert low, and operators working from its list miss it, so no re-plan is requested & Operators (approving the \gls{ai}\textquotesingle s proposals) & The \gls{ai} shapes what operators see. The direct copy helps only if it is read \\ \hline
LS1-b & The \gls{ai} ranks a keep-out alert below its threshold, and operators see alerts only through the \gls{ai}, so nobody requests the re-plan & \Gls{ai} & No human sees the alert, so the \gls{ai}\textquotesingle s ranking becomes the decision \\ \hline
LS10-a & The \gls{ai}\textquotesingle s tracker shows the deadline late or not at all, so operators do not send stand down in time & Operators & Operators rely on the \gls{ai}'s tracker for the deadline \\ \hline
LS10-b & As LS10-a & Operators & No difference from a) \\ \hline
LS11-a & The \gls{ai}\textquotesingle s record shows an agreement that was never made or has been withdrawn, and operators send stand down on that basis & Operators & Operators rely on the \gls{ai}\textquotesingle s record rather than the agreement itself \\ \hline
LS11-b & As LS11-a & Operators & No difference from a) \\ \hline
LS15-a & The \gls{ai} labels a permanent fault as transient, and operators approve its restore without being able to check the telemetry & Operators (approving the \gls{ai}\textquotesingle s proposal) & Approval stops being a check \\ \hline
LS15-b & The \gls{ai} labels a permanent fault as transient and sends the restore itself, to every satellite with the same fault & \Gls{ai} & One error can reach many satellites at once and very quickly \\ \hline
LSE-a, LSE-b & As LSE-0, where storm drag stops a correct command from taking effect & Operators (as LSE-0) & Nothing. This is the comparison case \\ \hline
LS17-a & Operators approve the \gls{ai}\textquotesingle s restore for a satellite under stand down, because the proposal does not show the stand down & Operators approving the \gls{ai}'s proposal & Approval catches the error only if the proposal shows stand down \\ \hline
LS17-b & The \gls{ai} sends a restore to a satellite under a stand down it cannot see, undoing the operators\textquotesingle{} command & Operators (stand down) and \gls{ai} conflicting (restore) & Two controllers can undo each other's commands \\ \hline
\noalign{\vspace{6pt}}\caption{Summary of the loss scenarios in configurations a) and
b), showing each scenario, who decides the final command and what AI changes. IDs end
in -a and -b for the two configurations, and the number in each ID is
the UCA. The full scenarios, including the baseline (-0), are given in
\cref{tab:app-loss-scenarios-full}.}\label{tab:loss-scenarios}
\end{longtable}

\subsubsection{How the type of AI matters}\label{sec:loss-type-ai}

\cref{tab:loss-scenarios} describes the \gls{ai} by its authority. Here we take
one loss scenario, LS15-b, and ask how it plays out for three types of \gls{ai}. We chose LS15-b because the \gls{ai}'s own diagnosis decides the command there, so the type of \gls{ai} has a severe effect on the outcome. It is also possibly the most serious and hardest to catch of our scenarios, since a satellite with a permanent fault may fail to avoid a conjunction, operators cannot check the diagnosis against raw telemetry, and one error can reach many satellites (\cref{tab:loss-scenarios}). The three types are:
\begin{enumerate}
  \item \textbf{Classical model-based diagnosis}, as a reference. A
  classical system reasons over a model of the spacecraft written by
  engineers, listing its parts and how each can fail. It finds the fault
  that best explains telemetry. Livingstone, the diagnosis engine selected
  for Deep Space 1's autonomy architecture, was designed this way
  \citep{williams_model-based_1996}.
  \item \textbf{A narrow learned model}, which learns the patterns for one
  task from past data. \Gls{nasa} \gls{jpl}'s \gls{lstm} system for detecting anomalies in
  spacecraft telemetry, piloted by \gls{smap} operation engineers, is an example
  \citep{hundman_detecting_2018}. It flags that something is wrong but not
  why, so a narrow model that classifies the fault as transient or
  permanent is our extension of it.
  \item \textbf{A general-purpose \gls{llm} agent}, which reads text and data
  from many sources, reasons over them in language, and calls other tools,
  including the existing algorithms or a narrow model.
\end{enumerate}
In LS15-b (\cref{tab:loss-scenarios}), a fault stops a satellite from performing its autonomous avoidance manoeuvre (\cref{sec:loss-ca}), so it cannot bring a conjunction's collision probability below $10^{-5}$, the level at which operators are alerted. Operators restore a satellite after a
transient event, such as a radiation upset. They handle a permanently
degraded one by other means, such as differential drag \citep{noauthor_starlink_nodate}.
The same symptom can have either cause. A single-event latch-up left the
Horyu-2 satellite unable to respond to commands until it recovered, and
finding the cause took fault tree analysis and ground tests
\citep{masui_anomaly_2019}. The same effect can also burn out a device for good
\citep{mikaelian_spacecraft_2009}. We assume that restoring a satellite
with a permanent fault re-enables an avoidance system that may not work. Below, we trace how each type of \gls{ai} could reach this restore.

\paragraph{Classical system.} The classical system can diagnose only the
faults in its provided model. Its modelling allows for failures it does
not describe, and its published test cases include an unknown mode
\citep{williams_model-based_1996}. We expect a new failure mode
to be labelled unknown or explained by a fault it does know. Its model can
be inspected in advance, although Deep Space 1 showed that well-tested
software can still hide flaws (\cref{app:stpa_limits}).

\paragraph{Narrow learned model.} A narrow learned model for spacecraft
has little to learn from, since telemetry offers few labelled faults and
changes with context \citep{hundman_detecting_2018}. Similarly, \gls{nasa}'s
tests of machine learning on a different task (conjunction risk
assessment) found such models not yet reliable enough for operational
decisions, partly because high-risk events are rare in the data
\citep{mashiku_nasa_2025}. A narrow classifier trained on past faults would
therefore likely assign an out-of-distribution fault (for example, one on a
new hardware version) to the nearest class it knows, which might actually
be a transient one. Because inference is deterministic, every satellite
that shows that fault could receive the same wrong label. Such fleet-wide
flaws have occurred: SpaceX identified a common issue in about 100
first-generation satellites that could raise their probability of failure,
and deorbited them \citep{coldewey_spacex_2024}. As such, the classifier's
error is systematic. Operators who find one case can look for others and
withdraw the model.

\paragraph{LLM agent.} An \gls{llm} agent can read across telemetry, the fleet's
fault history, space weather reports and operator notes. This could let it
notice what a narrow model misses (e.g.\ several satellites from the same
batch failing the same way). The same breadth gives it a different failure
mode. During a solar storm, such as the Gannon storm (\cref{sec:loss-pred}),
a radiation upset is the most plausible explanation for a satellite losing its autonomous avoidance. The agent may therefore call a permanent fault transient and
justify it convincingly, and operators could approve such an explanation
more readily in configuration a). Unlike the narrow classifier, its output
also depends on what else it reads for each case (e.g.\ other reports,
notes, earlier messages). The same fault need not produce the same error
twice, so operators who find one wrong diagnosis cannot simply search for
identical cases. Reading text also opens the \gls{ai} to prompt injection (\cref{sec:cyber}). Note that we found no published test of an \gls{llm}
agent on this task, so this paragraph reflects our assumptions only. In all three cases the \gls{uca} is a restore while the fault is not cleared
(UCA15). The types differ in how operators could spot the error:
\begin{enumerate}
  \item in the classical system, by inspecting its fault model in advance
  or seeing a fault labelled unknown;
  \item in a narrow classifier, by finding one wrong label and searching
  for the same fault elsewhere;
  \item in an \gls{llm} agent, only by checking each diagnosis against raw
  telemetry, which in our configurations reaches operators through the \gls{ai}.
\end{enumerate}
Each of these depends on what is logged and shown to operators, which is
why \citep{mashiku_nasa_2025} treat explainability as a requirement for
operational use. How fast the error spreads, in contrast, depends mainly on
the \gls{ai}'s authority (\cref{sec:loss-scenarios-ls}).

\subsubsection{Loss of control assessment}\label{sec:loss-assessment}

We now apply our \gls{loc} definition to the scenarios in
\cref{tab:loss-scenarios}. We sort them by whether a controller loses the
ability to set, revise, or achieve its goals, or to enforce its
constraints, since an error alone does not meet the definition. The
scenarios fall into two groups:
\begin{enumerate}
  \item \textbf{Recoverable.} In the baseline (LS1-0 to LS17-0) the error
  sits in one piece of information and operators' usual ways of checking
  it stay in place. In LS1-a, LS10-a, LS11-a and LS17-a (and LS10-b and
  LS11-b, as in configuration a)), operators also keep an independent way
  to catch it: the direct copy of the alert, their own record of the
  agreement or the stand down, or a call to the other operator. These \glspl{uca}
  are therefore recoverable.
  \item \textbf{Loss of control.} In LS1-b, LS15-a and LS15-b the
  configuration removes that independent pathway. Operators have no direct
  view of the keep-out alert in LS1-b, and see telemetry only through the
  \gls{ai} in LS15-a and LS15-b. In LS15-a the approval step therefore stops
  being a check, and control over affected satellites can be lost with a
  human approving every command. These three losses of control follow from
  the routing we assumed (\cref{sec:loss-assumptions}), which \gls{ai} constraints AC3 and AC4 (\cref{sec:loss-safeguards})
  reverse.
\end{enumerate}
LS17-b is a different kind of loss. Operators decide on a stand down that
the \gls{ai}'s restore command undoes, so they cannot enforce that constraint
until they notice. LSE-0, the February 2022 storm (\cref{sec:loss-cmd}), was a loss of control over the newly launched satellites, because a correct command could not be carried out against an
outside disturbance (\cref{sec:loss-baseline-loc}).

\subsubsection{Time available and scale}\label{sec:loss-time-scale}
Whether an error becomes a loss of control depends on how long operators have to correct it and on how many satellites it reaches. This section looks at both. The time operators have to respond differs by loop:
\begin{itemize}
  \item reference trajectories are planned weeks ahead \citep{starlink_gnc_team_starlink_2022};
  \item onboard avoidance plans its manoeuvres 12 or 6 hours before closest
  approach (or 6 to 18 hours for some degraded satellites)~\citep{noauthor_starlink_nodate};
  \item triage for non-manoeuvrable or otherwise hindered satellites begins
  48 hours before closest approach \citep{noauthor_starlink_nodate}.
\end{itemize}
Most response windows in \cref{tab:loss-baseline-ucas} are not public
information, so our comparison is qualitative. An error is recoverable if
operators can detect it, decide, and act within the time window needed to
correct it. In LS1-a the \gls{ai} mainly delays detection, since operators work
from its ranked list and can miss what it ranks low. However, when the conflict appears as the trajectory is planned, the
weeks-long planning window leaves time for the direct copy of the alert to
be read. In LS1-b the same weeks do not help, because the alert reaches
operators only through the \gls{ai}, which ranks it low. In LS15-b the \gls{ai} also
removes the decision step, so within the 48 hours of triage the same
restore can reach several satellites before operators detect the first. The loss of control in these scenarios is at the level of individual
satellites, as in the 2022 storm and for Starlink-1096
(\cref{sec:loss-baseline-loc}). A single satellite out of control does not
stop SpaceX from operating the constellation (\cref{app:loc_stpa}). Control
over it can be regained once the error is noticed, unless the satellite is
lost first. Satellites, however, can fail together. The 2022 storm took 38
out of 49 satellites from one launch \citep{fang_space_2022}, and SpaceX
deorbited about 100 first-generation satellites over a common issue
\citep{coldewey_spacex_2024}. LS15-b and LS1-b give an \gls{ai} a similar reach: one
misdiagnosis recurs on every satellite with the same fault, and one ranking
applies to every keep-out alert. If enough satellites in one shell are
affected at once, the result is hazard H5 (\cref{tab:loss-hazards}). How
many satellites that would take, and how quickly operators would notice,
we leave for future work. Applying our \gls{loc} definition to a constellation leads to two conclusions:
\begin{enumerate}
  \item \textbf{The time available is set from outside}, by the next close
  approach to a crewed station or another operator's satellite (\cref{app:loc_stpa}).
  Onboard avoidance acts within hours of closest approach (\cref{sec:loss-ca}). An error that is not caught within that
  window can therefore become a loss of control, however soon operators
  would otherwise have corrected it.
  \item \textbf{Losing control does not need a highly capable \gls{ai}.} In
  LS15-a, a narrow model that misdiagnoses a fault is enough once operators
  cannot check its diagnosis (\cref{sec:loss-type-ai}).
\end{enumerate}
Whether oversight is sufficient then depends more on how much operators
must review and how fast the \gls{ai} acts than on the \gls{ai}'s capability. This is
why the constraints below act on routing and authority.

\subsubsection{Safeguards}\label{sec:loss-safeguards}

From these scenarios we derive four constraints for adding \gls{ai} and restate two
from our design. We label them AC1 to AC6 (\gls{ai} constraints), to separate them from the baseline controller constraints in \cref{tab:loss-baseline-ucas}. We propose them as safeguards, since they are not
documented SpaceX practice. AC1 stops the \gls{ai} from commanding a satellite
that operators have put under stand down (LS17-b). AC3 and AC4 send keep-out alerts
and telemetry to operators directly (LS1-b, LS15-a, LS15-b). AC6 requires
an operator check before the \gls{ai} sends the same command to several
satellites (LS15-b). AC2 and AC5 restate our design choices that the \gls{ai}
cannot trigger or skip screening and does not read or draft messages to
other operators (\cref{sec:loss-assumptions}).

\begin{itemize}
\item
  AC1. Stand downs must be recorded where the \gls{ai} can read them, and the
  \gls{ai} must not command a satellite under an active stand down. Its
  proposals must show the satellite's stand down status (LS17-a, LS17-b,
  N12).
\item
  AC2. The \gls{ai} must not trigger or skip station conflict screening
  (\cref{sec:loss-assumptions}).
\item
  AC3. Keep-out alerts must reach operators directly in both
  configurations (LS1-b).
\item
  AC4. Operators must see telemetry and exception alerts directly, not
  only through the \gls{ai} (LS15-a, LS15-b).
\item
  AC5. The \gls{ai} must neither read nor draft messages to or from other
  operators (\cref{sec:loss-assumptions}).
\item
  AC6. The \gls{ai} must not send the same command, such as a restore, to
  several satellites on the same diagnosis without an operator check
  (LS15-b).
\end{itemize}
Configuration a) already meets AC3, but b) does not, and neither meets AC4. With
AC3, LS1-b would behave like LS1-a, since operators would again receive
the keep-out alert directly. With AC4, operators would see raw telemetry
in LS15-a and LS15-b and could check the \gls{ai}'s diagnosis, so approval in
a) would again act as a check. The \gls{fcc} holds SpaceX responsible for operating its satellites safely, and
sets required outcomes such as disposal within five years of the end of a
mission
\citep{federal_communications_commission_space_2022}. The \gls{nasa}-SpaceX agreement commits SpaceX to coordinate and to make
reasonable efforts \citep{nasa_nonreimbursable_2021}. Neither document specifies how
SpaceX should meet these outcomes, or whether it may use \gls{ai} to do so. We
found no outside body that would check, for example, that keep-out alerts
reach operators directly (AC3). SpaceX would therefore have to impose such
constraints on itself unless regulators require them, for example as
licence conditions (\cref{sec:loss-how-technical-elements-affect}).

\subsubsection{Future work: AI at the edge}\label{sec:loss-edge}

Our analysis places \gls{ai} only in Ground Ops, since the agent proposals we
found are for ground systems (\cref{app:why_ai}). In this work we
did not analyse \gls{ai} onboard the constellation satellites, and we also do
not assess how likely it is that a megaconstellation will run an \gls{ai} on its
onboard command and control. However, if \gls{ai} moved onto onboard command and
control, new problems could arise. We outline some of them in
\cref{app:edge_ai} as future work and also in \cref{sec:future_work}.

\section{Cyber Vulnerabilities}\label{sec:cyber}

\begin{keyfindings}
\begin{itemize}
  \item \gls{ai}-enabled cyber operations could reduce the time and specialist expertise required for adversarial compromise, potentially lowering barriers to cyber attacks.
  \item Feasible communications plans can violate operational requirements when the \gls{ai} responsible for interpreting those requirements is compromised.
  \item Compromised feedback, control-action delivery or execution can disrupt communications even when the \gls{ai} functions correctly. For example, a valid handover plan may reach the execution systems too late to maintain service.
  \item The \gls{stpa-sec} analysis derives eight security requirements (\cref{tab:cyber-requirements}). These motivate defence-in-depth (\cref{sec:cyber-did}) across the communications architecture, \gls{ai} models and agents, and supporting software and infrastructure. Independent validation, monitoring and recovery provide checks outside the \gls{ai} model.
\end{itemize}
\end{keyfindings}
The rapid development of \gls{ai} introduces two cybersecurity concerns for satellite communications systems. The integration of \gls{ai} introduces vulnerabilities across its components and lifecycle, making the \gls{ai}-integrated system a potential target of cyber attacks. Meanwhile, adversaries can use \gls{ai} to augment cyber operations, potentially increasing their speed, scale and adaptability to target environments. Evidence of the latter is emerging: Anthropic’s reporting on an agentic extortion campaign \citep{anthropic_threat_2025} describes \gls{ai} assistance across multiple stages of intrusion and data theft, while Google Threat Intelligence Group’s reporting documents the adversarial adoption of autonomous multi-agent frameworks to accelerate and scale cyber operations \citep{blum_gtig_2026}. The integration of \gls{ai} into space systems is gaining momentum. In November 2026, the \gls{fcc}'s Space Bureau granted SpaceX’s Starmind application in part, deferred it in part, and imposed conditions \citep{fcc_starmind_2026}. Starmind is designed to rely primarily on Starlink for communications. In parallel, the cybersecurity implications of \gls{ai} integration are receiving increasing attention within the space sector. A February 2026 report by the Alan Turing Institute and the University of Bristol examines both \gls{ai}-enabled threats to space systems and the vulnerabilities introduced by \gls{ai} integration \citep{abaimov_assessing_2026}. \gls{spaceisac}’s 2026 LASER \gls{ai} initiative emphasises cybersecurity and mission assurance throughout the lifecycle of agentic \gls{ai}-enabled space systems \citep{crouse_laser_2026}. The application of \gls{stpa-sec} to \gls{ai}-integrated space systems remains underexplored. To the best of our knowledge, no published study has specifically applied \gls{stpa-sec} to examine the cybersecurity implications of \gls{ai} integration into satellite communications systems. This section contributes to addressing this gap by examining \gls{ai} placement from a cybersecurity perspective and conducting an \gls{stpa-sec} analysis of a prospective \gls{ai}-enabled communications architecture informed by publicly available information on SpaceX’s Starlink constellation. Building on this analysis, we derive security requirements, propose defensive measures, and outline future research directions to improve the preparedness of satellite communications systems against current and emerging \gls{ai}-related cybersecurity risks.
This section assumes the system, method and \gls{ai} placement described in
\cref{sec:system}. Space governance readers can read the key findings,
\cref{sec:cyber-scenarios} and the requirements in
\cref{tab:cyber-requirements} for the outcome.

\subsection{Systems Analysis of \gls{ai} Cyber Threats}\label{sec:cyber-systems-analysis-cyber-threats}

The Starlink-informed model places the supervisory \gls{ai} on the ground for the reasons given in \cref{sec:sys-ground}. It coordinates satellite and beam assignments, plans handovers, and allocates capacity. Satellites, gateways, and user terminals carry out the resulting plans. The two attack vectors outlined above raise complementary questions about the resources an adversary needs and the consequences of a compromise. The qualitative comparison in \cref{sec:cyber-attack-potential} uses the attack-potential factors in the \gls{cem} \cite[Annex~B.6]{common_criteria_maintenance_board_common_2022} to identify where \gls{ai} assistance could affect the time, expertise or resources an adversary requires. The \gls{stpa-sec} analysis traces how compromise could lead to system-level hazards and losses, and derives security requirements for the communications architecture.

\subsubsection{Adversary incentive and attack potential}\label{sec:cyber-attack-potential}

Adversarial interest in satellite communications infrastructure can arise from its commercial, military, and geopolitical significance. Starlink has supported critical civilian services and military communications in Ukraine \citep{swope_who_2026}, and adversarial attempts to disrupt its communications have been reported \citep{hunder_russia_2026}. The feasibility of a cyber operation depends on the capabilities and resources required to achieve the adversary’s objective. Annex B.6 of the \gls{cem} provides five factors for assessing the attack potential required to exploit a vulnerability. We use these factors for a qualitative comparison of conventional and \gls{ai}-enabled cyber operations. We consider an adversary seeking to manipulate an \gls{ai} sufficiently to cause a communications service disruption, defined as a complete or partial loss of connectivity, latency exceeding acceptable limits, or loss of coverage in service areas. To illustrate the potential contribution of \gls{ai} to adversarial cyber operations, we consider a hypothetical communications system in which the ground \gls{ai} plans terminal handovers to maintain service continuity as satellite visibility changes. We compare two hypothetical conditions: a conventional cyber attack and an \gls{ai}-enabled cyber attack, both subject to the same system architecture, security protections, starting access and success criteria. In both conditions, we assume compromised planning information results in a handover plan that violates service-continuity requirements. \cref{sec:cyber-stpa} examines how such conditions could lead to unacceptable losses through \gls{stpa-sec}. \cref{tab:cyber-cem-comparison} provides a qualitative comparison of the potential contribution of \gls{ai} to the cyber operation.

\begin{longtable}[]{|
  >{\raggedright\arraybackslash\hspace{0pt}}p{(\columnwidth - 6\tabcolsep - 4\arrayrulewidth) * \real{0.1499}}|
  >{\raggedright\arraybackslash\hspace{0pt}}p{(\columnwidth - 6\tabcolsep - 4\arrayrulewidth) * \real{0.4637}}|
  >{\raggedright\arraybackslash\hspace{0pt}}p{(\columnwidth - 6\tabcolsep - 4\arrayrulewidth) * \real{0.3864}}|}
\hline
\textbf{\gls{cem} factor} & \textbf{Conventional baseline} & \textbf{\gls{ai} contribution} \\ \hline
\endhead
\endlastfoot

Elapsed time &
Assess the total time required to understand the planning system and
reach the defined endpoint using human expertise and conventional tools,
including existing automation. &
\gls{ai} could reduce analysis time, although model operation could introduce
additional overhead \\ \hline

Specialist expertise &
Identify the expertise required to interpret satellite visibility
predictions, handover rules and planning outputs, verify violations
of timing requirements and conduct the cyber operation. &
\gls{ai} could assist with interpreting technical information, although
specialist expertise may remain necessary to verify its outputs
\\ \hline

Knowledge of the \gls{toe} &
Identify what must be known about the planner, including its timing
rules and the meaning of its outputs. Establish whether that
information is public or restricted. &
\gls{ai} could make available information easier to interpret. A lower
requirement would need evidence that the same endpoint can be reached
with less privileged information. \\ \hline

Window of opportunity &
Establish when and for how long access to the planning system is
required. The terminal\textquotesingle s handover deadline determines
whether the plan is valid. The access window determines whether the
operation is feasible. &
\gls{ai} could reduce the duration of access required, provided the operation
can be completed within a shorter access window \\ \hline

Equipment &
Identify the computing, software, and simulation resources required to
reach and verify the target. &
Assess the \gls{ai} model, supporting software and computing resources
alongside the conventional tools. \\ \hline

\noalign{\vspace{6pt}}\caption{Qualitative comparison of conventional
and \gls{ai}-enabled cyber operations using \gls{cem} factors}
\label{tab:cyber-cem-comparison}
\end{longtable}
For this illustrative scenario, elapsed time and specialist expertise emerge as candidate factors for reduction through \gls{ai} assistance. However, establishing whether these reductions occur, and quantifying their magnitude, would require controlled comparative evaluations of conventional and \gls{ai}-enabled cyber operations. Such evaluations are outside the scope of this section.
Experimental research provides a basis for examining where \gls{ai} could assist in cyber operations. In the \gls{aisi}’s multi-step cyber evaluations, the strongest models completed some benchmark scenarios end to end, with performance varying by model and test environment \citep{folkerts_measuring_2026}. Beyond controlled experimentation, the \gls{cisa} \citep{noauthor_defending_nodate} reports adversarial use of agentic offensive frameworks to increase the speed and scale of cyber operations.
Reconnaissance and information synthesis, vulnerability discovery and assessment, access acquisition support, and feedback-driven revision illustrate how \gls{ai} could augment the adversary’s capabilities. While the \gls{cem}-based comparison considers adversarial attack feasibility, the subsequent \gls{stpa-sec} analysis examines the potential system-level consequences of compromise.

\subsection{\gls{stpa-sec} analysis of the communications loop}\label{sec:cyber-stpa}
This section examines how an attack on the ground \gls{ai}, or on the systems around it, could disrupt communications. We apply \gls{stpa}-Sec (\cref{sec:sys-stpa}) to the communications loop of
the Starlink-informed constellation: the ground \gls{ai} plans satellite and beam assignments, handovers and capacity, the execution systems carry out these plans, and feedback on the result returns to the \gls{ai}. The method starts from the losses to be avoided and not from a list of known attacks, so it also captures cases in which a plan is valid but the service still fails. We first describe the ground \gls{ai} and the losses and hazards considered (\cref{sec:cyber-system}), then the control structure (\cref{sec:control_structure}), the control actions that could be unsafe (\cref{sec:cyber-ucas}), and the ways in which an attacker could cause them or stop a safe action from taking effect (\cref{sec:cyber-scenarios}). The result is the set of eight security requirements in \cref{tab:cyber-requirements}, on which the defences in \cref{sec:cyber-defence} are based.

\subsubsection{The ground \gls{ai}, its losses and hazards}\label{sec:cyber-system}
\begin{figure}[htbp]
    \centering
    \includegraphics[width=\columnwidth]{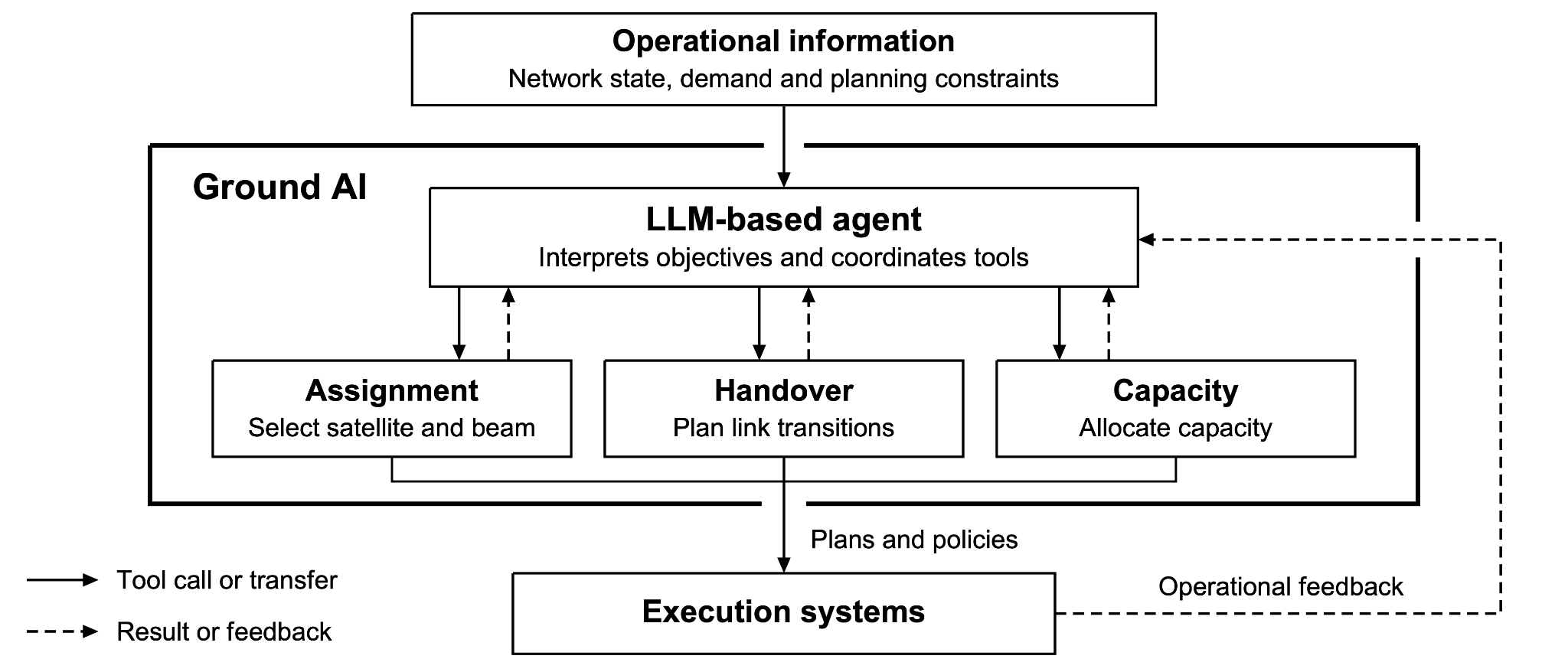}
    \caption{Functional architecture of the ground \gls{ai} within the control system.}
    \label{fig:ground-ai-architecture}
\end{figure}

We use Starlink as a reference for the modelled satellite communications systems due to its commercial and geopolitical significance and constellation scale. The modelled system is a closed control loop that supports service delivery through ground-based coordination of satellite and beam assignments, handover schedules, and communications capacity allocation, with execution distributed across satellites, gateways, and user terminals. We consider a prospective integration of an \gls{llm}-based agent into the supervisory control layer. Rather than replacing specialised scheduling and optimisation algorithms, the agent interprets operational requirements, coordinates planning functions, and orchestrates specialised computational tools. This hybrid approach is consistent with emerging research on \gls{llm}-based satellite communications management and control \citep{sun_scnoc-agentic_2025} and \gls{leo} satellite beam scheduling \citep{he_large_2026,sun_llm-based_2026}. We model the ground \gls{ai} as having supervisory responsibility over three distinct communications functions: satellite and beam assignment, handover planning, and communications capacity allocation. \Cref{fig:ground-ai-architecture} illustrates this functional architecture, including the interaction between the supervisory agent, specialised planning tools and execution systems. \Cref{tab:cyber-ground-ai-responsibility} lists the information each function uses and the decisions it produces.

\begin{longtable}[]{|
  >{\raggedright\arraybackslash\hspace{0pt}}p{(\columnwidth - 6\tabcolsep - 4\arrayrulewidth) * \real{0.2551}}|
  >{\raggedright\arraybackslash\hspace{0pt}}p{(\columnwidth - 6\tabcolsep - 4\arrayrulewidth) * \real{0.4121}}|
  >{\raggedright\arraybackslash\hspace{0pt}}p{(\columnwidth - 6\tabcolsep - 4\arrayrulewidth) * \real{0.3328}}|}
\hline
\begin{minipage}[t]{\linewidth}\raggedright\bfseries\hspace{0pt}\ignorespaces
\textbf{\gls{ai} responsibility}\strut
\end{minipage} & \begin{minipage}[t]{\linewidth}\raggedright\bfseries\hspace{0pt}\ignorespaces
\textbf{Information it uses}\strut
\end{minipage} & \begin{minipage}[t]{\linewidth}\raggedright\bfseries\hspace{0pt}\ignorespaces
\textbf{Decisions or outputs it produces}\strut
\end{minipage} \\ \hline
\endhead
\endlastfoot
\textbf{Assign satellites and beams} & Predicted satellite visibility, terminal locations, coverage, demand,
and available capacity & Assign a satellite and beam to a user terminal or service area. \\ \hline
\textbf{Plan handovers} & Current connections, predicted loss of visibility, link quality, and
target-satellite availability & Specify when to transfer service and which satellite/beam should take
over. \\ \hline
\textbf{Allocate communications capacity} & Traffic demand, congestion, service priorities, and resource limits & Set capacity budgets or allocation policies for cells, beams, or user
groups. \\ \hline
\noalign{\vspace{6pt}}\caption{Ground \gls{ai} communications responsibility}\label{tab:cyber-ground-ai-responsibility}
\end{longtable}

The stakeholders and losses are shared with \cref{sec:loss}. \Cref{tab:system-stakeholders} in \cref{app:stakeholders} lists the stakeholders, their goals and the losses they want to avoid. For the
  communications loop, we keep the stakeholders with a communications dependency and the losses L1, L2, L3, L5 and L6, shown in \cref{tab:cyber-losses}.

\begin{longtable}[]{|
>{\raggedright\arraybackslash\hspace{0pt}}p{(\columnwidth - 4\tabcolsep - 3\arrayrulewidth) * \real{0.0913}}|
>{\raggedright\arraybackslash\hspace{0pt}}p{(\columnwidth - 4\tabcolsep - 3\arrayrulewidth) * \real{0.9087}}|}
\hline
\textbf{ID} & \textbf{Loss} \\ \hline
\endhead
L1 & Loss of life or injury to people (crew; people on the ground, in aircraft and on ships). \\ \hline
L2 & Loss of or damage to vehicles and property (spacecraft, including the constellation's own satellites; space stations; ships; aircraft). \\ \hline
L3 & Loss of critical services (internet, including remote area service and disaster relief; maritime; military) and missions. \\ \hline
L5 & Financial, legal, reputational or diplomatic harm (launching and licensing states, the operator, other states). \\ \hline
L6 & Leak of sensitive data. \\ \hline
\noalign{\vspace{6pt}}\caption{Losses used in the communications analysis (extract of \cref{tab:system-losses})}\label{tab:cyber-losses}
\end{longtable}

\cref{tab:cyber-losses} retains the identifiers from the full loss catalogue in \cref{tab:system-losses}. The identified losses are distinct but not necessarily independent. The loss of required communications services (L3) may contribute to loss of life or injury (L1), damage to vehicles or equipment (L2), or unacceptable economic, institutional or reputational consequences (L5), depending on the affected services and their operational dependencies.
The causal loss scenarios in \cref{sec:cyber-scenarios} focus on unavailable connectivity (H11) and inadequate communications performance (H12), which are associated with losses L3, L5 and L6 in \cref{tab:cyber-hazards}. These scenarios primarily examine disruptions to required communications services (L3) and associated financial, legal, reputational, or diplomatic harm (L5). Where safety-critical operations depend on the affected service, injury or equipment damage may follow (L1 or L2). Leakage of sensitive data (L6) remains within the shared loss catalogue.

The next section describes the
control structure used to examine how failures in planning, feedback,
action delivery, or execution can lead to these hazards.

\subsubsection{Control Structure}\label{sec:control_structure}
This section describes which controller directs which part of the modelled system, and what feedback each one receives. These relationships are the basis of the rest of the analysis, because an attack can lead to a loss by interfering with any of them: the decisions of a controller, the feedback it relies on, the path its commands take, or the process it controls.

\begin{figure}[htbp]
\centering
\includegraphics[width=\columnwidth]{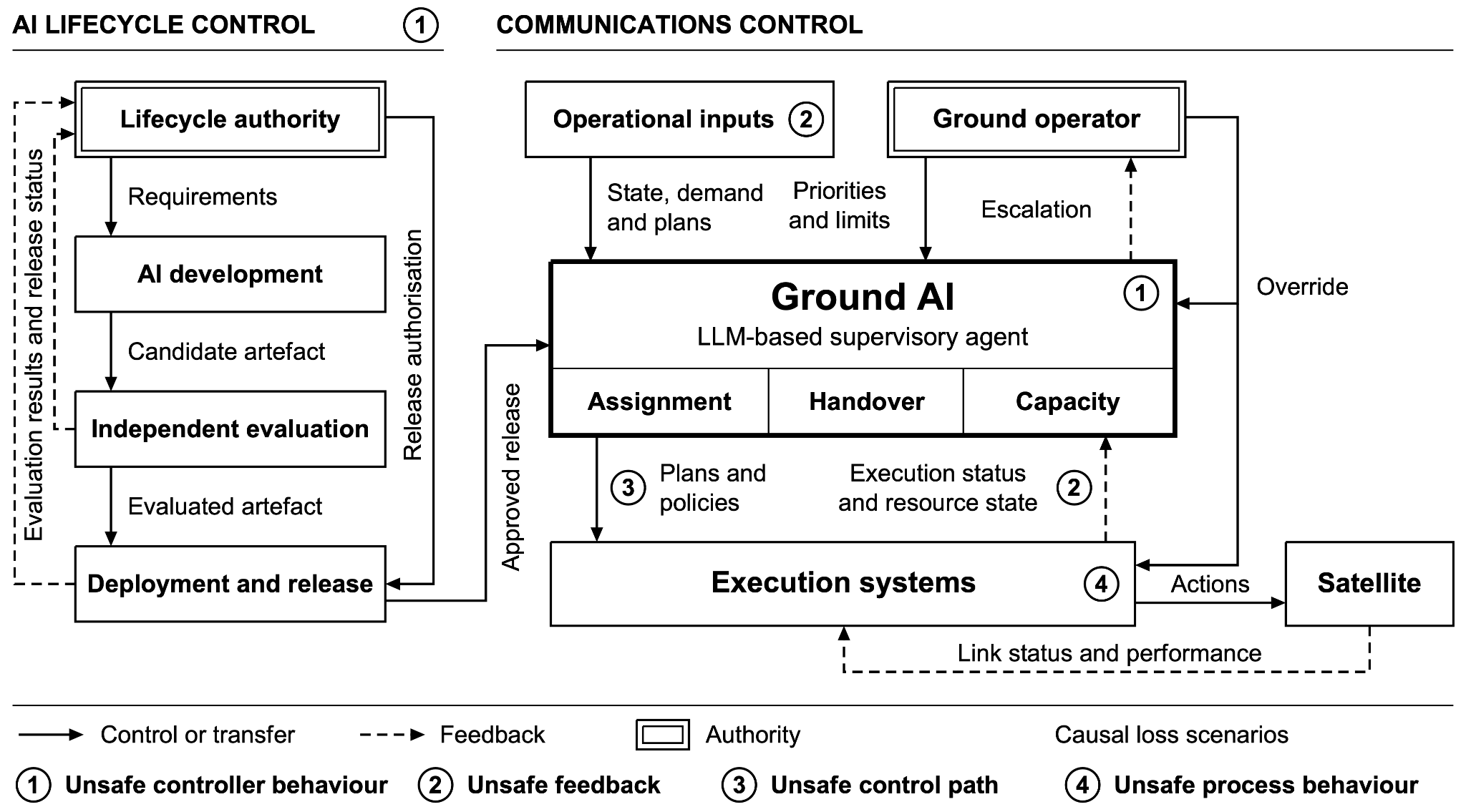}
\caption{Integrated \gls{ai} lifecycle and communications control structure, showing the four causal loss scenario classes examined in \cref{sec:cyber-scenarios}.}
\label{fig:integrated-control-structure}
\end{figure}

\Cref{fig:integrated-control-structure} integrates two control domains: the \gls{ai} lifecycle, encompassing development, evaluation and deployment, and the operational communications control loop.
The modelled communications control relationships are informed by SpaceX disclosures. SpaceX’s patent on schedule-driven handovers describes communications scheduling based on satellite positions, endpoint locations, asset availability, network conditions, and quality-of-service requirements, alongside mechanisms for coordinated handovers between beams, satellites and gateways \citep{chen_low_2025}. SpaceX’s \gls{mac}-scheduler patent describes radio-resource allocation and per-beam scheduling \citep{iyer_system_2023}, while Starlink’s engineering report identifies shared beam resources as factors affecting communications performance \citep{spacex_improving_2024}.
In the modelled architecture, the proposed ground \gls{ai} supervises these three functions within operator-defined authority limits. Execution systems translate its plans and policies into instructions for subordinate controllers, while human operators handle exceptions and overrides.

\subsubsection{Unsafe control actions}\label{sec:cyber-ucas}

Based on the Starlink-informed control structure shown in \cref{fig:integrated-control-structure}, we identify the control actions associated with the three communications responsibilities of the ground \gls{ai} and their corresponding execution actions (\cref{tab:ground-ai-execution-control-actions}). Under \gls{stpa}, a control action can be unsafe when it is not provided when needed, when its provision leads to a hazard, when it is provided too early, too late, or out of order, or when it is stopped too soon or applied for too long. While \gls{stpa} examines the circumstances under which a control action or its omission could lead to a hazard, \gls{stpa}-Sec examines how adversarial influence could lead to an identified system hazard. The analysis considers the four \gls{uca} types in \cref{tab:uca-types}.

\begin{longtable}[]{|
  >{\raggedright\arraybackslash\hspace{0pt}}p{(\columnwidth - 6\tabcolsep - 4\arrayrulewidth) * \real{0.3700}}|
  >{\raggedright\arraybackslash\hspace{0pt}}p{(\columnwidth - 6\tabcolsep - 4\arrayrulewidth) * \real{0.2900}}|
  >{\raggedright\arraybackslash\hspace{0pt}}p{(\columnwidth - 6\tabcolsep - 4\arrayrulewidth) * \real{0.3400}}|}
\hline
\begin{minipage}[t]{\linewidth}\raggedright\bfseries\hspace{0pt}\ignorespaces
\textbf{Ground \gls{ai} $\rightarrow$ Execution Systems control action}\strut
\end{minipage} & \begin{minipage}[t]{\linewidth}\raggedright\bfseries\hspace{0pt}\ignorespaces
\textbf{Execution Systems $\rightarrow$ satellite control action}\strut
\end{minipage} & \begin{minipage}[t]{\linewidth}\raggedright\bfseries\hspace{0pt}\ignorespaces
\textbf{Principal information carried}\strut
\end{minipage} \\ \hline
\endhead
\endlastfoot

\textbf{GCA-1: Issue satellite/beam assignment plan:}
specify the intended associations between satellites, user service
areas, and gateway endpoints. &
\textbf{ECA-1: Set user-beam assignments}
\par\vspace{6pt}
\textbf{ECA-2: Set feeder-beam assignments} &
Satellite ID; user-beam/feeder-beam IDs; gateway endpoint;
intended service area or terminal group; beam configuration;
effective interval. \\ \hline

\textbf{GCA-2: Issue beam/link transition plan:}
specify the intended source and target associations and
transition timing. &
\textbf{ECA-3: Set beam/link switch schedule} &
Source and target satellite/beam/link IDs; affected peer endpoint;
scheduled state changes; execution times; validity window.
\\ \hline

\textbf{GCA-3: Issue communications-capacity policy:}
specify resource allowances and applicable service priorities
for the planned associations. &
\textbf{ECA-4: Set user-beam capacity budgets}
\par\vspace{6pt}
\textbf{ECA-5: Set feeder-beam capacity budgets} &
Satellite and user-beam/feeder-beam IDs; allocation amount and
resource units; applicable interval; priority policy \\ \hline

\noalign{\vspace{6pt}}\caption{Ground \gls{ai} and Execution System
Control Actions}\label{tab:ground-ai-execution-control-actions}
\end{longtable}

The ground \gls{ai} is a supervisory controller, issuing plans and policies that the execution systems translate into corresponding execution actions. Within its delegated authority, these plans and policies proceed directly to execution, while cases deemed to require human intervention are escalated to ground operators.

\begin{longtable}[]{|
  >{\raggedright\arraybackslash\hspace{0pt}}p{(\columnwidth - 10\tabcolsep - 6\arrayrulewidth) * \real{0.1100}}|
  >{\raggedright\arraybackslash\hspace{0pt}}p{(\columnwidth - 10\tabcolsep - 6\arrayrulewidth) * \real{0.1100}}|
  >{\raggedright\arraybackslash\hspace{0pt}}p{(\columnwidth - 10\tabcolsep - 6\arrayrulewidth) * \real{0.1600}}|
  >{\raggedright\arraybackslash\hspace{0pt}}p{(\columnwidth - 10\tabcolsep - 6\arrayrulewidth) * \real{0.5100}}|
  >{\raggedright\arraybackslash\hspace{0pt}}p{(\columnwidth - 10\tabcolsep - 6\arrayrulewidth) * \real{0.1100}}|}
\hline
\begin{minipage}[t]{\linewidth}\raggedright\bfseries\hspace{0pt}\ignorespaces
\textbf{UCA ID}\strut
\end{minipage} & \begin{minipage}[t]{\linewidth}\raggedright\bfseries\hspace{0pt}\ignorespaces
\textbf{Ground \gls{ai} control action}\strut
\end{minipage} & \begin{minipage}[t]{\linewidth}\raggedright\bfseries\hspace{0pt}\ignorespaces
\textbf{Category}\strut
\end{minipage} & \begin{minipage}[t]{\linewidth}\raggedright\bfseries\hspace{0pt}\ignorespaces
\textbf{Unsafe control action and context}\strut
\end{minipage} & \begin{minipage}[t]{\linewidth}\raggedright\bfseries\hspace{0pt}\ignorespaces
\textbf{Linked hazards}\strut
\end{minipage} \\ \hline
\endhead
\endlastfoot

\textbf{UCA-G02} &
GCA-1 &
Hazardous provision &
The Ground \gls{ai} issues an assignment whose selected satellite/beam
cannot support the required user or feeder link during the
assignment\textquotesingle s effective interval. &
H11, H12 \\ \hline

\textbf{UCA-G05} &
GCA-2 &
No provision &
The Ground \gls{ai} does not issue a transition plan when a feasible
transition is necessary to maintain required service. &
H11, H12 \\ \hline

\textbf{UCA-G06} &
GCA-2 &
Hazardous provision &
The Ground \gls{ai} issues a transition plan requiring source-link
deactivation before the target link can support service within
the permitted interruption limit. &
H11, H12 \\ \hline

\textbf{UCA-G08} &
GCA-3 &
No provision &
The Ground \gls{ai} does not issue an updated capacity policy when
existing allocations cannot meet required service performance
and a feasible reallocation is needed. &
H12 \\ \hline

\textbf{UCA-G09} &
GCA-3 &
Hazardous provision &
The Ground \gls{ai} issues capacity budgets whose simultaneous resource
requirements exceed the satellite resources available during
the applicable interval. &
H12 \\ \hline
\pagebreak
\textbf{UCA-G10} &
GCA-3 &
Hazardous provision &
The Ground \gls{ai} issues budgets or priorities that violate approved
service-priority obligations and leave required services without
their necessary allocation. &
H12 \\ \hline

\noalign{\vspace{6pt}}\caption{Unsafe Control Actions}
\label{tab:cyber-ucas}
\end{longtable}

\cref{tab:cyber-ucas} focuses on the \glspl{uca} associated with the Ground \gls{ai}’s supervisory responsibilities. Adversarial mechanisms that could produce these \glspl{uca} are examined separately through causal loss scenarios.

\subsubsection{Causal loss scenarios}\label{sec:cyber-scenarios}

This section examines how adversarial interference could lead to the
system-level hazards identified in \cref{tab:cyber-hazards}. Following the \gls{stpa-sec}
Primer
\citep{noauthor_stpa-sec_nodate}, we organise the analysis around four causal loss scenarios
corresponding to its four scenario classes: unsafe controller behaviour,
unsafe feedback, unsafe control path, and unsafe process behaviour. The numbered markers
in \cref{fig:integrated-control-structure} indicate where each of these four scenario
classes manifests within the control structure. The first two classes examine how the \gls{ai}
can issue, omit, or mistime a control action. The other two examine how a valid action can fail to
reach its destination or fail to produce the intended result after
delivery. Each scenario states the assumed compromise, the resulting
change in control or feedback, and the conditions under which the effect
could propagate to a hazard and contribute to a loss. Where the ground
\gls{ai} provides an unsafe control action, the analysis identifies the
corresponding entry in \cref{tab:cyber-ucas}. Drawing on Weber and Franke \citep{weber_space-domain_2024}, we consider potential points of compromise across
development and operation, including external inputs, operational
information sources, ground accounts and service identities, and model
and software components. As illustrated in \cref{fig:ground-ai-architecture}, the Ground \gls{ai}
interprets operational requests and coordinates specialised planners.
The planners compute candidate assignments, handover schedules, and
capacity allocations, which the execution systems implement once
authorised. A planner can compute a feasible result for the inputs it
receives even when the \gls{ai} has supplied incorrect inputs or relied on
stale feedback. Even a valid plan can fail to reach the execution
systems or fail to produce the intended operating state after delivery. 
Depending on the scenario, a compromised identity may provide access to the 
affected planning context, information source, supporting service or 
infrastructure. The scenarios describe the assumed point of interference and 
its effect on the communications control loop.

\cref{tab:cyber-cls-summary} summarises the four scenarios; the full
scenarios are given in \cref{app:cyber-cls}.

\begin{longtable}[]{|
  >{\raggedright\arraybackslash}p{0.12\linewidth}|
  >{\raggedright\arraybackslash}p{0.2\linewidth}|
  >{\raggedright\arraybackslash}p{0.27\linewidth}|
  >{\raggedright\arraybackslash}p{0.12\linewidth}|
  >{\raggedright\arraybackslash}p{0.17\linewidth}|}
\hline
\textbf{Scenario} & \textbf{Assumed compromise} & \textbf{Example effect} & \textbf{UCAs, hazards} & \textbf{Interrupted by} \\ \hline
\endhead
CLS-1: unsafe controller behaviour & The \gls{ai}'s planning context or decision mechanism & A wrong service priority passed to the capacity planner yields a feasible allocation that breaks an approved service obligation & UCA-G10; H12 & An independent check against the approved service policy (SR2) \\ \hline
CLS-2: unsafe feedback & Feedback that is inaccurate, stale or unavailable & An outdated link report stops the \gls{ai} from starting a handover while one is still feasible & UCA-G05; H11, H12 & Detecting missing or unreliable feedback within the handover window (SR7) \\ \hline
CLS-3: unsafe control path & A supporting service that delays delivery of a valid plan & Execution systems keep a configuration that can no longer sustain service & H11, H12 & Plan-bound acknowledgements, limited retries, escalation (SR3, SR8) \\ \hline
CLS-4: unsafe process behaviour & Infrastructure that fails to reach the intended state after a valid plan & The \gls{ai}'s recovery changes across neighbouring beams extend a local disruption & H11, H12 & Monitoring, containment and escalation (SR4, SR8) \\ \hline
\noalign{\vspace{6pt}}\caption{Summary of the causal loss scenarios for the communications loop. The full scenarios are in \cref{app:cyber-cls}.}\label{tab:cyber-cls-summary}
\end{longtable}
Compromise of the tool-using supervisory agent may involve indirect prompt injection, memory poisoning, training-data poisoning or model tampering. These mechanisms can influence the agent’s interpretation of authoritative instructions or learned behaviour, potentially redirecting its actions away from approved operational objectives. The preceding loss scenarios show how a compromise can propagate through planning, feedback, delivery, or execution. Their consequences depend on the scope and duration of the disruption, the criticality of the affected services, and the availability of containment and recovery. The requirements below complement the system-level and controller constraints defined earlier.

\begin{longtable}[]{|
  >{\raggedright\arraybackslash\hspace{0pt}}p{(\columnwidth - 8\tabcolsep - 5\arrayrulewidth) * \real{0.1602}}|
  >{\raggedright\arraybackslash\hspace{0pt}}p{(\columnwidth - 8\tabcolsep - 5\arrayrulewidth) * \real{0.3888}}|
  >{\raggedright\arraybackslash\hspace{0pt}}p{(\columnwidth - 8\tabcolsep - 5\arrayrulewidth) * \real{0.1773}}|
  >{\raggedright\arraybackslash\hspace{0pt}}p{(\columnwidth - 8\tabcolsep - 5\arrayrulewidth) * \real{0.2737}}|}
\hline
\begin{minipage}[t]{\linewidth}\raggedright\bfseries\hspace{0pt}\ignorespaces
ID\strut
\end{minipage} & \begin{minipage}[t]{\linewidth}\raggedright\bfseries\hspace{0pt}\ignorespaces
Derived requirement\strut
\end{minipage} & \begin{minipage}[t]{\linewidth}\raggedright\bfseries\hspace{0pt}\ignorespaces
Responsible Function\strut
\end{minipage} & \begin{minipage}[t]{\linewidth}\raggedright\bfseries\hspace{0pt}\ignorespaces
Relevant Scenarios\strut
\end{minipage} \\ \hline
\endhead
\endlastfoot
\textbf{SR1} - Authority over planning inputs & Data sources consumed by the Ground \gls{ai} shall not independently authorise changes to mission objectives, service priorities, operational constraints, tool permissions or escalation policies; authoritative instructions shall be administered separately from operational information and agent memory & Policy administration and Ground \gls{ai} application & CLS-1, CLS-2 \\ \hline
\textbf{SR2} - Independent plan validation & An independently protected validation function shall assess proposed assignments, transition plans, and capacity policies against connectivity requirements, resource availability, service eligibility and continuity, geographic service boundaries, service priorities, interference-protection limits, timing requirements, plan dependencies and effective intervals before authorisation & Independent validation and authorisation & CLS-1, CLS-2, CLS-3, CLS-4 \\ \hline
\textbf{SR3} - Authorisation and execution binding & Authorisation shall be bound to the specific plan version, affected resources, applicable operating interval, and policy version assessed. Execution systems shall reject altered, expired, or mismatched plans and provide verifiable confirmation of plan receipt and implementation status. & Authorisation and execution systems & CLS-1, CLS-2, CLS-3, CLS-4 \\ \hline
\textbf{SR4} - Monitoring and feedback & Operational monitoring shall independently detect discrepancies between intended and actual configurations, omitted control actions, delivery failures, missed deadlines, and violations of service and interference-protection limits. Authorised operators shall receive sufficient information to support timely recovery & Monitoring and operations & CLS-1, CLS-2, CLS-3, CLS-4 \\ \hline
\textbf{SR5} - Service continuity and recovery & An independently controlled recovery function shall initiate feasible fallback, containment or restoration actions within the required recovery period. Recovery shall account for Ground \gls{ai} unavailability, omitted or rejected plans, unsuccessful delivery, execution failures and cascading service degradation. & Execution systems and recovery functions & CLS-1, CLS-2, CLS-3, CLS-4 \\ \hline
\textbf{SR6} - Protection of model and software changes & Training data, reward definitions, evaluation criteria, model artefacts, agent configurations, tools, software dependencies and production releases shall be subject to controlled modification, integrity verification and review before deployment. Contribution and release authorities shall be separated. & \gls{ai} development, evaluation, and software release functions & CLS-1, CLS-2 \\ \hline
\textbf{SR7} - Operational information assurance & Operational information supplied to the Ground \gls{ai} shall satisfy defined requirements for provenance, integrity, freshness, consistency and uncertainty. Inadequate information shall trigger additional validation, escalation or fallback.
 & Operational data services and independent information validation & CLS-1, CLS-2 \\ \hline
\textbf{SR8} - Bounded autonomy and independent escalation & The system shall independently enforce limits on the Ground \gls{ai}’s operational authority, resource consumption, autonomous replanning and recovery attempts. Escalation shall be mandatory under defined conditions. Human intervention shall remain available independently of the Ground \gls{ai} during normal and degraded operation. & Autonomy enforcement, monitoring and human oversight & CLS-1, CLS-3, CLS-4 \\ \hline
\noalign{\vspace{6pt}}\caption{System Requirements}\label{tab:cyber-requirements}
\end{longtable}

\subsection{Defence}\label{sec:cyber-defence}
The analysis above shows that a compromise can enter the communications loop at several points, and that different scenarios are interrupted by different safeguards. This section turns the eight security requirements into concrete defences and considers how those defences could be tested before they are relied on in operation.
We consider a demanding threat model in which an adversary operates
capable, tool-using \gls{ai} systems, including open-weight models, to support
reconnaissance, vulnerability discovery, social engineering,
adversarial-input generation, and adaptive intrusion campaigns. Within
the proposed communication architecture, the Ground \gls{ai} is itself a
potential target of these operations. The security of an \gls{ai}-integrated critical system should not depend on
the security of its \gls{ai} model alone. Drawing on cyber-resiliency
engineering \citep{ross_developing_2021} and runtime assurance \citep{slagel_verification_2024}, we consider an architecture designed to prevent,
withstand, contain, and recover from compromise, including the
compromise of its \gls{ai} components. In the \gls{us}, \emph{47 C.F.R. § 25.271(d)} \citep{control_of_transmitting_stations} %
requires licensed facilities to be secured against
unauthorised access or use, including the protection of satellite
commands. This correlates directly with \gls{loc} risk (\cref{sec:loss}). The wider \gls{us} regulatory framework is summarised in \cref{app:regulation}. Building on the security requirements derived through \gls{stpa}-Sec, we
propose a defence-in-depth approach across three layers: the
communications architecture, the Ground \gls{ai}'s models, and the supporting
software infrastructure. We subsequently examine how infrastructure
simulation, digital twins, and cyber ranges could support the evaluation
of these defences against \gls{ai}-enabled cyber operations, and identify
directions for future research and experimentation.

\subsubsection{Defence-in-depth}\label{sec:cyber-did}

The proposed defensive layers address different stages of adversarial compromise and propagation. Communications architecture defences constrain the operational consequences of compromised components. \gls{ai}-specific defences protect the ground \gls{ai}’s decision-making mechanisms and operational context, while software infrastructure defences protect the services, identities, data, and lifecycle processes on which the \gls{ai} and communications architecture depend. These layers complement one another.

\paragraph{Communications architecture.}

\gls{rta} provides an architectural approach to integrating potentially unreliable controllers into critical systems. In the Simplex architecture, an assurance mechanism monitors the operation of an advanced controller and transfers control to a trusted recovery controller when necessary to preserve defined safety properties \citep{slagel_verification_2024}. We propose adapting this approach to the ground \gls{ai}’s supervisory responsibilities. An independently protected assurance mechanism validates proposed assignments, handover schedules, and capacity policies against operational constraints before authorisation (SR2). Authorisation is bound to the assessed plan and its applicable operating conditions, with verifiable confirmation of receipt and implementation (SR3). Independent monitoring assesses whether required control actions are issued, delivered and implemented, and whether they produce their intended operational state within applicable deadlines (SR4). These mechanisms are complemented by limits on deployment scope, concurrent reconfiguration and autonomous recovery attempts, with mandatory escalation under defined conditions (SR8). If the Ground \gls{ai} becomes unavailable or its outputs cannot be safely
implemented, an independently controlled recovery function should
maintain or restore a feasible communications configuration within
operational deadlines (SR5). Recovery must account for changing
satellite visibility, resource availability, and service requirements,
as previously valid configurations may no longer be feasible. Unlike conventional safety-oriented \gls{rta}, its application
to an adversarial environment requires protecting the assurance
mechanism, its information sources, and recovery functions against
compromise and common dependencies. Space-specific cybersecurity
guidance, including NIST IR 8401 \citep{lightman_satellite_2022} and SPARTA \citep{sparta_countermeasures_nodate} provides a foundation for these protections.

\paragraph{\gls{ai} models and agents.}

\gls{ai}-specific defences can be distinguished into intrinsic model defences, agent-level defences, and external operational defences, the latter being addressed in the previous section with \gls{rta}. Intrinsic model defences aim to improve the resilience of the model’s learned behaviour against adversarial manipulation. Techniques such as data sanitisation, model inspection, adversarial learning, and behavioural evaluation may reduce susceptibility to poisoning and adversarial inputs \citep{vassilev_adversarial_2025}. Training data, reward definitions, model artefacts, and evaluation criteria should be protected through independently controlled development and release processes (SR6). However, these measures do not establish that all model behaviour will remain consistent with operational requirements. These requirements apply to the development, evaluation and deployment functions shown in \cref{fig:integrated-control-structure}. Agent-level defences address vulnerability introduced by the integration
of models with operational information, persistent memory, and
computational tools. Retrieved documents, tool responses, and retained
context should not independently redefine mission objectives, service
priorities, or operational authority (SR1). Their provenance, integrity,
freshness, and consistency should be assessed before they influence
planning decisions (SR7). Research such as CaMeL \citep{debenedetti_defeating_2026} demonstrates how
security policies can be enforced outside the underlying \gls{llm} through
capability-based access and information-flow controls. Similarly, joint
international cybersecurity guidance on agentic \gls{ai} emphasises controlled
context, bounded autonomy, and independently enforced permissions \citep{noauthor_careful_nodate}. In the proposed architecture, the Ground \gls{ai}'s access to
planning tools, computational resources, and recovery operations should
therefore be externally constrained, with human intervention remaining
independently available (SR8). These defences reduce opportunities for adversarial manipulation but do not establish the operational acceptability of authorised \gls{ai} actions. A compromised agent may still use legitimate planning tools to produce an unsafe control action. Consequently, model-level and agent-level defences must be complemented by the \gls{rta} mechanism.

\paragraph{Supporting software infrastructure.}

The integration of tool-using \gls{ai} introduces software dependencies across model hosting, agent execution environments, computational tools, operational data services, and development and deployment pipelines. Established cybersecurity practices, including zero-trust architecture \citep{rose_zero_2020} and secure \gls{ai} software development \citep{souppaya_secure_2024}, provide a foundation for protecting these components. Human and service identities should operate under least-privilege policies, with separate authorities for contribution, evaluation, policy administration, and production release (SR1, SR6). Agent execution environments should enforce restrictions on accessible services, credentials, computational resources, and external communications independently of the model (SR8). Model artefacts, software dependencies, and operational information should be subject to provenance and integrity verification (SR6, SR7). Authorisation should be cryptographically bound to the assessed plan, resources, operating interval, and policy version (SR3). Independence of validation, monitoring, and recovery functions should extend to the software, administrative authorities, and critical dependencies to reduce susceptibility to common-mode compromise (SR2, SR4, SR5). \gls{ai}-enabled adversarial operations further motivate continuous vulnerability assessment, remediation, and adaptive infrastructure monitoring. \gls{cisa} reporting \citep{noauthor_defending_nodate} documents adversarial use of agentic offensive frameworks to increase the speed and scale of intrusions. \gls{ai}-assisted defensive operations may help address this increasing operational tempo, provided their own authority and execution environments remain independently constrained.

\subsubsection{Simulation of \gls{ai}-integrated satellite communications}
The defences proposed above still need to be tested, and doing so on an operational constellation could put real services at risk. Simulation offers a safer first step, because it can show how the \gls{ai}'s plans affect connectivity and performance without touching live satellites. We propose integrating the Ground \gls{ai} described in \cref{sec:cyber-system} into a
simulated satellite communications environment. Existing LEO simulation
frameworks, such as Hypatia \citep{noauthor_snkashypatia_nodate} and ns-3-leo \citep{manzanares-lopez_comprehensive_2025},
provide foundations for modelling constellation dynamics and network
performance. These frameworks could be extended to represent satellite
and beam assignments, handovers, communications capacity, service
demand, and the corresponding ground control infrastructure. Rather than simulating the \gls{ai}'s behaviour, we propose integrating an
operational \gls{llm}-based agent into the simulated control loop, allowing it
to interpret operational requirements, coordinate specialised planners,
issue candidate plans, and receive feedback from the simulated
infrastructure. In an operational architecture, an active digital twin synchronised with
system observations could additionally support independent plan
validation (SR2) by forecasting the consequences of proposed control
actions before authorisation. The twin's models, information sources,
and acceptance criteria would themselves require protection, consistent
with NIST's security and trust considerations for digital twins (IR 8356) \citep{voas_security_2025}.

\subsubsection{Adversarial simulation and defensive evaluation}
A communications simulator shows how the network responds to a plan, but not how an attacker could reach the \gls{ai} that produced it. Testing the defences therefore also requires an environment in which attacks can be carried out safely. We propose coupling the communications simulator with an isolated cyber
range representing the Ground \gls{ai}, its supporting software
infrastructure, and the associated security controls. Existing research,
including AegisSat \citep{peled_reproducible_2025} and \gls{aisi}'s multi-step cyber evaluations
\citep{folkerts_measuring_2026}, provides precedents for satellite cybersecurity testbeds and the
evaluation of \gls{ai}-enabled cyber operations. The integrated environment would allow \gls{ai}-enabled adversaries to be
evaluated against the three defensive layers established in \cref{sec:cyber-did}.
While the cyber range would assess compromise, detection, and
containment, the communications simulator would evaluate the resulting
unsafe control actions, system-level hazards, and service degradation. \gls{ai} could also be integrated into defensive operations to support
vulnerability assessment, anomaly detection, incident investigation, and
recovery planning. \gls{darpa}'s \gls{ai} Cyber Challenge \citep{darpa_aixcc_results_2025} provides evidence of the potential for \gls{ai}-enabled vulnerability
discovery and remediation. Such defensive agents themselves require
bounded authority and independent oversight (SR8). The objective is to evaluate whether adversarial compromise can be
prevented, and whether the architecture can contain its operational
consequences and maintain or restore required communications
capabilities.

\paragraph{Research and experimentation.}

The preceding analysis identifies potential cybersecurity risks and
derives security requirements for a prospective \gls{ai}-enabled satellite
communications architecture. Future research should establish the extent
to which these risks materialise and the effectiveness of the proposed
defences through controlled experimentation. Experiments should examine how \gls{ai} capabilities affect the five \gls{cem}
attack-potential factors in \cref{sec:cyber-attack-potential}, particularly elapsed time, specialist expertise and the window of opportunity, and how
these changes affect adversarial feasibility. The simulated
environment could support comparisons between ground-based,
satellite-hosted, and distributed \gls{ai} architectures under equivalent
communications objectives, providing empirical evidence to complement the qualitative placement assessment. The security requirements
derived through \gls{stpa-sec} could serve as the basis for experimental
acceptance criteria for evaluating the proposed defensive layers individually and in combination. Experiments could also assess whether defensive \gls{ai} reduces vulnerability exposure, detection time, and recovery time relative to conventional defensive operations, while accounting for the additional attack surfaces and operational risks introduced by defensive agents.

\paragraph{Emerging \gls{ai} capabilities.}

Future research should extend the analysis to multi-agent architectures, examining how \gls{ai}-enabled adversarial and defensive operations influence the speed of compromise, trust relationships and cascading failures. Models exhibiting secret loyalties, concealed objectives, or alignment faking could be examined in the context of adversarial manipulation through privileged model access or supply chain tampering. Further research should investigate the risks that \gls{rsi} introduces to space systems, particularly concerning model lifecycle integrity and independent evaluation.

\subsection{Where the two loops meet}\label{sec:cyber-two-loops}
So far we have treated two problems separately: the loss of control over collision avoidance without an attacker in \cref{sec:loss}, and the deliberate compromise of communications in \cref{sec:cyber}. In a real constellation they would occur side by side, so this section looks at what the two analyses have in common and at how one loop can affect the other. The collision-avoidance loop analysed in \cref{sec:loss} and the
communications loop analysed here belong to the same constellation, and
share its satellites, links and operators. Two points connect them. First, the two analyses arrive at the same kind of safeguard from
different starting points. Without an attacker, control is lost when
operators see the constellation only through the \gls{ai}
(\cref{sec:loss-assessment}); with an attacker, a compromise spreads when
nothing outside the \gls{ai} checks its plans. The loss of control safeguards
AC2, AC4 and AC6 (\cref{sec:loss-safeguards}) and the security requirements
SR2, SR4 and SR8 (\cref{tab:cyber-requirements}) express the same principle:
an independent check on what the \gls{ai} proposes, a direct view for
operators, and human escalation that does not depend on the \gls{ai}. Second, the two loops compete for the same resources. An \gls{ai} that
schedules communications could give a satellite's contact window to
service traffic while ground operations need it to send a restore or a
stand down. A correct command would then arrive too late, without either
\gls{ai} making a wrong decision (\cref{app:other_interactions}).

\section{Safety assurance and governance}\label{sec:loss-how-technical-elements-affect}

\begin{keyfindings}
\begin{itemize}
\item
  Contrary to their purpose, existing space licensing requirements
  can be satisfied without demonstrating that the risks
  introduced by AI are adequately controlled. Software safety assurance
  is strongest at launch and re-entry, where the \gls{faa} has authority,
  while many AI loss of control risks arise in orbit, where licensing asks
  for an acceptable safety outcome rather than prescribing how the
  autonomous system must be assured.
\item
  Updating, retraining or reconfiguring the AI could materially affect the
  original safety assurance decision without any obvious alteration to
  spacecraft hardware. Safety assurance cannot be a one-time activity
  completed before deployment.
\item
  A working communications link may provide only nominal control. Meeting
  positive-control requirements does not establish that an unsafe AI
  decision can be detected, interrupted or corrected in time, especially
  where operators see telemetry only through the AI.
\item
  Individually safe and legally compliant autonomous satellites can
  collectively create an unsafe orbital environment.
\end{itemize}
\end{keyfindings}

This section is written mainly for space governance readers. It draws on
the findings of \cref{sec:loss,sec:cyber}, but can be read on its own
with the key findings of those sections. The existence of regulatory mechanisms does not
necessarily establish their adequacy in addressing the particular forms
of \gls{loc} identified in the preceding technical analysis. This
section therefore examines how existing regulatory requirements
accommodate loss of control, and whether their scope sufficiently
encompasses the additional risks introduced by \gls{ai}-enabled operational
decision-making.
The
key question here is how well the
existing regulatory regime prevents, recognises, resolves, or mitigates
the consequences of \gls{loc} events.
The \gls{us} regulatory framework itself is summarised in \cref{app:regulation}.

\subsection{Positive control when the AI makes the decisions}\label{sec:loss-reg-loc}

This section asks whether rules that require an operator to keep control of a spacecraft still achieve their purpose when an \gls{ai} makes the decisions. The starting point is regulatory scope. Regulator coverage of \gls{loc} events is relatively broad by engineering
standards, and focuses primarily on mechanical risks and failures,
with some attention paid to traditional software. There is also
broadness in its focus, with attention paid both to complete loss of
communications or manoeuvrability and events in which an operator or
controller can no longer establish, revise, or achieve operational
objectives within the necessary timeframe to meet the threshold of
realistic control. Regulatory requirements do have a propensity, however, to specifically
regulate the worst-case scenarios more explicitly, which in itself is
not automatically a failing.
47
C.F.R. § 25.114(d)(14)(ii) %
\citep{noauthor_applications_2026}
requires relevant satellite licence applicants to explain their assessment of the probability of collisions, and how they would prevent \gls{loc} events.
Though preventing worst-case scenarios does make sense, it also means
that questions can be raised relating to the way that current regulatory
safeguards adequately engage with, and govern, less obvious but still
severe \gls{loc} events, particularly as autonomous \gls{ai} systems become more
widespread. The most immediate candidates for examination are the aforementioned 47
C.F.R. § 25.114(d)(14) \citep{noauthor_applications_2026}, as well as \gls{noaa}'s licensing regulation under
15
C.F.R. Part 960, Appendix A \citep{appendix_a_960}. 
The latter requires remote-sensing applicants to affirm that measures
will remain in place to ensure positive control of propulsion-equipped
spacecraft. The regulation identifies protected telemetry, command and
control communications, or alternative methods consistent with industry
best practice as examples of safeguards. Potential weaknesses become readily apparent, however, when we bring \gls{ai}
into the picture. For example, command and control communications can
physically be working very well, with functioning communications between
ground and satellite. An autonomous system may still opt to ignore
commands sent to it. Some regulatory lawyers would argue that this fact
then means the command and control communications are actually
\emph{not} working correctly by virtue of the fact that commands are not being
obeyed and therefore the \emph{control} element has failed. Others would
counter this by saying that the requirements under the regulation are
still met, regardless of obedience of the end system. It would be
unclear who is correct, and indeed it does not matter as the existence
of the debate highlights the point regardless. In terms of
conventional spacecraft, failures may involve easily identifiable
defects in communications, propulsion, power, or similar physical
systems which then negatively impact an operator's
capacity to issue instructions or have them carried out. With autonomous or semi-autonomous \gls{ai} systems, modes of failure of
control may arise very differently. An autonomous system could
misinterpret the input of a functional sensor, could select
inappropriate collision-avoidance manoeuvres, or continue pursuing an
operational objective in circumstances where human intervention is
required. Such failures may occur even where the spacecraft's physical
systems remain technically functional. In addition to the obvious technical problems this gives rise to, it
also presents a regulatory and governance one. An operator's obligation
to assess and mitigate collision risks does not necessarily cease simply
because the relevant decision-making function has been delegated to an
\gls{ai} system. As a result, there is no obvious reason why existing rules
concerning orbital debris mitigation, collision avoidance and positive
control would not apply in such autonomous \gls{ai} use cases. We raise here the argument, then, not that existing regulators do not
govern \gls{ai}-controlled autonomous space objects (for that would not be
correct) but rather that it is worth considering whether existing
licensing and continuing compliance mechanisms designed to govern \gls{loc} scenarios require sufficiently detailed consideration of
these failure pathways (\cref{sec:op_def_loc}), rather than simply whether the resulting
physical hazards fall within existing regulatory categories.

\subsection{Assurance at launch and after updates}\label{sec:loss-reg-assurance}\label{sec:loss-reg-changes}
This section compares how safety must be demonstrated at launch and in orbit, and asks what happens to that demonstration when the \gls{ai} is later updated. There is a significant difference between the existence of regulatory
safety requirements and the ability of manufacturers, suppliers, or
operators to demonstrate compliance with them. Compliance
monitoring and safety assurance therefore form an important distinction
between the legal obligation to operate safely and the evidence required
to establish that this is the case to regulatory satisfaction.\par
Software used at launch is closely regulated. The \gls{faa} provides a helpful example of this with its legally prescribed software safety-assurance requirements. Found in 14
C.F.R. § 450.141 \citep{computing_systems}, these requirements state that operators must identify software and data that could present hazards to public safety through
their intended operation, unintended operation, or
non-operation. 14 C.F.R. § 450.141 \citep{computing_systems} requires the identification of safety-critical
computing system items, the development and implementation of associated
safety requirements and verification and validation methods appropriate
to their criticality. For safety-critical items, verification and
validation must include testing by a team independent of the development
organisation or division. §
450.141(c) \citep{safety_req} %
further establishes requirements concerning documented
development processes, configuration management, traceability,
independent internal review, and the verification of third-party or reused computing components.
In the aforementioned software regulation example, the \gls{faa} 
requirements operate within their own particular regulatory and jurisdictional environment. Its effective scope of concern is launch and
re-entry activities. As a result it would be quite possible to satisfy
the \gls{faa}'s software safety assurance requirements for the launch and
re-entry phases, whilst having significantly weaker software during orbit, where the \gls{faa} has little authority or interest. This becomes very important for \gls{ai}-related \gls{loc} events
because in our analysis of \gls{ai} \gls{loc} risks (\cref{sec:loss-assessment}), many of these happen while in orbit despite being controlled from
the ground. Therefore, the strongest regulatory safeguard and the area of greatest \gls{ai} risk fall in different stages of the mission lifecycle. In orbit, the regulatory picture as it relates to software is quite different. For satellite communications systems, the \gls{fcc} licensing requirements
establish a different form of regulatory assurance. This is laid out in
the aforementioned 47
C.F.R. § 25.114(d)(14) \citep{noauthor_applications_2026}, where applicants must submit information
concerning orbital debris mitigation, including assessments of collision
hazards, operational mitigation strategies, and post-mission disposal
arrangements. The orbital
debris disclosure requirements do not, in and of themselves, prescribe a
comprehensive methodology for verifying the reliability of \gls{ai}-based
decision-making. For example, they do not establish a generally applicable regime for
testing machine-learning performance, evaluating model robustness, or
verifying autonomous decision-making across the full range of
foreseeable operational circumstances. Conversely, this does not necessarily mean that such matters are
excluded from regulatory consideration. The \gls{fcc} has discretion to assess
operational risks through its applications process, to analyse
supplementary information, and impose applicable licence conditions.
Still, there is a distinction to be made here between requiring an
operator to demonstrate an acceptable safety outcome and prescribing a
particular process by which the autonomous system responsible for
achieving that outcome must be assured. The regulatory question, therefore, is whether the evidence ordinarily
required to demonstrate compliance is sufficiently sensitive to the
distinctive failure mechanisms of \gls{ai}-enabled control systems. Traditional software verification can establish whether specified
functions operate according to documented requirements under tested
conditions. However, where autonomous decisions depend upon statistical
models, complex environmental inputs, or adaptive system behaviour,
assurance may also require consideration of the system's performance
outside the conditions represented in its development and testing data. It is of paramount importance, given \gls{ai}'s changeability, that safety
assurance is not a one-time, single activity completed before spacecraft
or space object deployment. It is particularly important to analyse what constitutes a change to the spacecraft. For \gls{ai}-enabled spacecraft, understanding
whether changes to autonomous software, operational policies, or model
behaviour could materially affect the original safety assurance
compliance decision without necessarily constituting an obvious
alteration to spacecraft hardware or physical operating parameters is
important.
In our analysis, SpaceX updating, retraining or reconfiguring the \gls{ai}
is such a change (\cref{sec:loss-ucas-ai}). Another issue arises where
the effects of autonomous decisions become apparent only after
deployment. In such circumstances, effective assurance may depend upon
operators maintaining appropriate records of system behaviour,
identifying deviations from expected performance, and reassessing the
validity of their original safety assumptions. The regulatory challenge
is therefore not solely to establish safety at the point of
authorisation, but to determine whether existing mechanisms provide
sufficient continuing assurance as autonomous operational systems change
or encounter unforeseen circumstances.

\subsection{Seeing the problem and taking back control}\label{sec:loss-reg-oversight}\label{sec:loss-reg-reporting}
This section looks at two conditions for keeping control in practice: operators must notice that something is wrong, and they must then be able to act in time. It is critical that operators
can recognise potential \gls{loc} events because regulators have ongoing
reporting requirements across a number of regulations. Examples include \gls{noaa}'s 15 C.F.R. § 960.8(e) \citep{standard_lic_e} %
which requires written notification of specific
events, including the detection of an anomaly, within seven
days. Section 960.8(f) \citep{standard_lic_f} %
also requires approval for licence modifications affecting
material facts. These provisions create mechanisms through which regulatory authorities must be informed of operational changes or failures. However, this obviously relies on the ability to adequately detect \gls{loc} events, which when it comes to autonomous \gls{ai} systems is much more complicated. This is a problem not only in terms of the immediate safety of complex systems but also in terms of the potential for regulatory action for operators. In loss scenarios LS15-a and LS15-b, for example (\cref{sec:loss-assessment}), operators see telemetry only through the \gls{ai}. The requirement to report and the consequences for failing to report \gls{loc}
or potential \gls{loc} events are further complicated by the fact that the
regulatory obligations do not amount to a general requirement to report
every instance of unexpected or unexplained spacecraft behaviour. The
regulations and their enforcement are heavily contextual, with much
depending on the event concerned and the specific licence conditions. This raises an important question for \gls{ai}-enabled constellations: whether
unexpected autonomous behaviour would be recognised and reported as an
operational anomaly before it produces an identifiable physical failure,
collision risk, or other regulatory concern. It also raises the question of whether existing requirements provide
regulators with sufficient information to identify emerging patterns of
autonomous system failure. Even where an \gls{ai} system has been assessed as acceptably safe, there is the question of whether the human operator can maintain meaningful oversight and regain control when its behaviour becomes unsafe. A distinction must be drawn between nominal control, whereby an operator
possesses the formal authority and technical means to issue
instructions, and effective control whereby those instructions can
meaningfully influence the behaviour of the spacecraft within the
required timeframe. This distinction is particularly important when considering the
hierarchical definition of \gls{loc} adopted in the preceding technical analysis (\cref{sec:op_def_loc}), under which definition \gls{loc} can arise not
only where an operator is unable to establish or revise operational
goals, but also where the controlled system fails to achieve those goals
or comply with the applicable constraints. A spacecraft may therefore remain capable of receiving commands from its
operator without necessarily being under effective human control. For
example, an autonomous collision-avoidance system might continue
executing manoeuvres based upon its own assessment of orbital
conditions, even where the operator has identified an error in the
underlying decision-making process. If the operator cannot modify,
interrupt or constrain that behaviour before an unsafe manoeuvre occurs,
the continued availability of a communications link may provide only
nominal control. Even where a human operator retains the authority to intervene in
autonomous spacecraft operations, several technical and operational
factors may limit the effectiveness of that intervention.
The potential impacts are outlined in \cref{tab:loss-intervention-factors}.

\begin{longtable}[]{|
  >{\raggedright\arraybackslash\hspace{0pt}}p{(\columnwidth - 4\tabcolsep - 3\arrayrulewidth) * \real{0.5000}}|
  >{\raggedright\arraybackslash\hspace{0pt}}p{(\columnwidth - 4\tabcolsep - 3\arrayrulewidth) * \real{0.5000}}|}
\hline
\begin{minipage}[t]{\linewidth}\raggedright\bfseries\hspace{0pt}\ignorespaces
\textbf{Factor}
\end{minipage} & \begin{minipage}[t]{\linewidth}\raggedright\bfseries\hspace{0pt}\ignorespaces
\textbf{Impact}
\end{minipage} \\ \hline
\endhead
\endlastfoot
Communications Availability and Latency & May restrict the speed with which instructions can be transmitted to
spacecraft. Spacecraft in \gls{leo} can operate with relatively low latency in the general
sense, but ground-station coverage, communications architecture, and the
availability of suitable command pathways can all have an impact. \\ \hline
\gls{ai} Decision Speed & Autonomous systems may make and execute decisions faster than human
operators can identify, assess, and respond to their consequences. This
is particularly the case with automated collision-avoidance systems,
where the opportunity to intervene may depend upon the time remaining
before a potential strike or impact event. \\ \hline
Operational Complexity & The operational complexity of large satellite constellations may limit
the feasibility of continuous human supervision. A single operator may
be responsible for overseeing numerous spacecraft, with autonomous
systems undertaking routine decisions that would be impractical to
manage individually. \\ \hline
Willingness to Disagree & Human-in-the-Loop is a frequently cited safeguard, especially in
high-risk systems. However, it is the willingness and ability of the
human to intervene that is of paramount importance. A human who agrees
with all \gls{ai} decisions is a safeguard in name only. \\ \hline
\noalign{\vspace{6pt}}\caption{Factors that may limit the effectiveness of human intervention.}\label{tab:loss-intervention-factors}
\end{longtable}
An operator may possess an emergency override capability but be unable to exercise
it within the period necessary to prevent an unsafe manoeuvre.
Similarly, an operator may receive sufficient information to identify a
malfunction only after the autonomous system has already acted upon it.
Further, training, organisational culture and hierarchical inertia may
have negative impacts on a human's ability and
willingness to intervene. Possible technical safeguards include the ability to disable particular
autonomous functions, transfer authority to a different controller,
impose predefined operational limits, or initiate a safe mode in which
the spacecraft's activities are restricted. Nevertheless, the existence and effectiveness of these mechanisms cannot
be assumed. A safe mode designed to address conventional hardware
failures may not necessarily provide an adequate response where the
autonomous controller itself is responsible for selecting or
implementing the relevant recovery action. These considerations indicate that the ability to regain control should
be understood as a substantive operational capability rather than merely
the theoretical availability of an override function. The regulatory issue is therefore not whether human operators must
personally approve every spacecraft action, but whether the degree of software autonomy permitted within the system remains compatible with the
operator's obligation to maintain safe and effective control.

\subsection{Many operators sharing a single orbit}\label{sec:loss-reg-coordination}\label{sec:loss-reg-sharing}
The previous sections consider one operator at a time. This section turns to the risks that arise when many operators, each complying with its own licence, share the same orbit. The increasingly congested
orbital environment means that the decisions of one operator can have
significant consequences for other spacecraft, constellations, and the
wider orbital environment. This raises further questions for \gls{us} space
safety governance, namely whether existing regulatory mechanisms adequately
address risks which emerge from interactions between multiple
independently controlled systems. Autonomous spacecraft may independently determine when collision-avoidance
manoeuvres should be undertaken, when orbital trajectories should be
adjusted, or which hazards should or should not be responded to and how.
Such capabilities improve the safety of individual spacecraft, but their
collective deployment introduces the possibility that decisions which
are individually reasonable could nevertheless produce undesirable
outcomes when interacting with the decisions of other autonomous
systems. \Gls{us} regulation already recognises the
importance of coordination between operators and operating bodies. Under
47
C.F.R. § 25.114(d)(14)(iv)(A)(2) \citep{collision_risk}, %
applicants for non-geostationary orbit space stations must identify orbital characteristics which may
present collision risks and this includes the presence of other planned
or operational spacecraft.
The operators must explain what coordination measures have been
undertaken or what alternative collision-avoidance arrangements are
proposed. Section 25.114(d)(14)(v)(C) \citep{trackability} requires the relevant
applicants to disclose to what extent they intend to share orbital
and manoeuvre information with space situational awareness providers and
other operators. These provisions make apparent that the existing regulatory framework
does not treat spacecraft safety, and therefore spacecraft control, as
an exclusively individual responsibility. However, there is a
considerable legal, regulatory, and practical difference between a
requirement to disclose intended information-sharing arrangements and a
general legal obligation to continuously share all predicted manoeuvres
with other operators. Similarly, the obligation to respond to
conjunction warnings does not itself establish a uniform procedure
governing which spacecraft should manoeuvre, how competing avoidance
decisions should be reconciled, or which operator should take priority
where manoeuvring responsibilities conflict.
In our analysis, this allocation is the stand down agreed between
operators, which an \gls{ai} restore can undo (N12; \cref{sec:loss-assumptions}). Introducing autonomous and/or \gls{ai} systems to this situation complicates
rather than simplifies matters. If two spacecraft are operated by different commercial entities with each
employing an autonomous collision-avoidance system, then upon
identifying a potential conjunction both systems may independently
decide to manoeuvre. If neither system possesses sufficiently accurate
or timely information about the other's intended actions, it is
conceivable that their respective avoidance manoeuvres could create a
new conjunction risk, rather than resolving the original one. The regulatory issue here is that neither spacecraft has experienced a
conventional failure as both systems may well be operating according to
their programmed objectives, with functioning propulsion,
communications, and decision-making capabilities. Despite this, the
interaction between their actions could produce an unsafe outcome under
autonomous control. Increasingly, individual system safety and systemic safety are becoming
distinct threat vectors. A collection of spacecraft which independently
satisfy their own safety requirements does not necessarily constitute a
safe orbital environment at a system level. The relationship between
these levels of safety is particularly important in areas where autonomy enables
operational decisions to be made more frequently and with reduced
opportunities for human coordination. Commercial operators may employ common
software components, shared training data, similar collision-avoidance
algorithms, or identical external information services. A systemic
weakness affecting even just one of these components could produce correlated failures across multiple spacecraft. Such failures
might not be adequately captured by an assessment which treats each
spacecraft or constellation as an independent source of risk. Space Policy Directive 3 \citep{trump} %
and the Department of Commerce's development of the \gls{tracss} \citep{tracss} %
  are intended to improve the availability of orbital tracking information,
conjunction assessments, and coordination services for commercial and
civil operators. During 2026, the system has continued to expand its
participation and operational capabilities. Though these developments represent important steps towards a more
coordinated approach to orbital safety, the provision of information
should not be confused with the existence of a comprehensive regulatory
mechanism for resolving conflicting operational decisions such as those
found in similar sectors, like the maritime industry's
\gls{colregs} \citep{colregs}. The \gls{colregs} contain very detailed information on which vessels must give
way under various circumstances, who has responsibilities under various
conditions, and the duties of give-way and stand-on vessels. Rule 17
even expressly anticipates the possibility that the give-way vessel will
fail to take appropriate action, and what the subsequent duties of the
stand-on vessel are under these circumstances \citep{colregs}. These requirements operate alongside technologies such as the
\gls{ais} \citep{ais}
which enables vessels to exchange navigational information, but does not
determine their legal responsibilities. In fact, \gls{imo}
guidance \citep{ais}
 explicitly distinguishes \gls{ais} information from compliance with the
\gls{colregs}.
This is a good illustration of how the provision of information and the
allocation of responsibilities constitute two distinct and yet
complementary elements of collision prevention. There exists no directly equivalent comprehensive set of manoeuvring
responsibilities currently governing the interactions of commercial
spacecraft. This is not to argue that maritime-style regulation could
transpose cleanly to the 3D environment of space (such a discussion is
beyond the scope of this research), but is highlighted here to
illustrate a regulatory distinction between complementary regimes. Reforms such as FCC 26-47 (\cref{app:regulation}) may improve the information available to operators and
regulators. Nevertheless, information-sharing obligations alone cannot
necessarily resolve the governance challenges associated with
independently operating autonomous systems. These challenges may also
require consideration of decision-making compatibility, emergency
coordination procedures, and the allocation of responsibilities where
multiple systems identify conflicting courses of action. The question for future regulatory development is whether
requirements concerning information sharing, coordination, and safety
assurance should be considered not merely at the level of individual
spacecraft or constellations, but at the level of the shared orbital
environment.

\section{State and industry-led power dynamics}\label{sec:power}

\begin{keyfindings}
\begin{itemize}
\item
  \gls{ai} policy and space policy rarely mention each other, so there is almost no integrated policy for governing \gls{ai} in space. Of 2,587 \gls{ai} policy initiatives in the \gls{oecd} database, 11 mention ``satellite''; of 144 national space laws and policies in the \gls{unoosa} database, two mention ``artificial intelligence''.
\item
  The United States, China and SpaceX are the three superpowers of both space and \gls{ai}. SpaceX alone operates about two-thirds of all active satellites.
\item
  Excessive power concentration in orbit creates a situation where satellite service can be restricted or withdrawn for political reasons, without explanation or attribution, and with an absence of oversight, as in Ukraine in 2022 and 2026. An \gls{ai}-managed network could make such restrictions more selective and harder to detect.
\item
  SpaceX now combines launch, the largest satellite fleet, a frontier \gls{ai} developer and a licence for up to one million orbital data centre satellites. That licence was reviewed by one national regulator, and no rule required the \gls{ai} itself to be assessed.
\item
  The rest of the world is largely dependent on the orbital superpowers.
\item
  African states, Brazil and India have pursued ways of reducing dependence, through licensing, hedging between providers and building domestic capability. Each gains some leverage, but none gains control over the \gls{ai} systems that deliver its services.
\end{itemize}
\end{keyfindings}
\vspace{0.8cm}

\gls{ai} is transforming many sectors of society \citep{sajadieh_artificial_2026,azeez_decoding_2026,sheikh_mission_2023,panic_ai_2024}, so there is a pressing need for more comprehensive \gls{ai} governance \citep{sheikh_mission_2023,schiff_future_2026}. The pace of governance has lagged behind that of technology \citep{chan_what_2026,douglas_pacing_2026,united_nations_governing_2024}. \gls{ai} governance is complex, multilateral and multifaceted \citep{lin_ai_2026,schiff_future_2026,tallberg_theorizing_2026}. \gls{ai} is increasingly being used in space (see Appendix~\ref{app:ai-space}). Astropolitics is an extension of terrestrial politics \citep{hrozensky_astropolitics_2025,steer_who_2020,ancona_astropolitics_2025}, but the existing rules, regulations, policies and laws of Earth are not necessarily set up to extend to space activities \citep{hrozensky_astropolitics_2025,koskina_artificial_2026}. For the specific risks of \gls{ai} in space \citep{sajadieh_artificial_2026}, integrated policy is almost non-existent \citep{richards_safely_2023}. Progress is urgent because society relies increasingly on satellite communications for everyday needs \citep{durso_space_2026,punnala_navigating_2025,steer_outer_2023}. As dependence on space systems grows (for example, for \gls{gps} navigation), so do vulnerabilities: societies become easier to disrupt or attack \citep{oecd_space_2026}. \gls{ai} in space is also changing military operations, with capabilities in orbit becoming central to strategies for security and combat \citep{raska_ai_2024,huynh_ai_2025}. This section follows power over \gls{ai} in space from states, to companies, to the countries that depend on them. We first show that national policies rarely connect the two fields (\cref{sec:power_not_integrated}) and that intergovernmental and voluntary efforts fill only part of the gap (\cref{sec:power_intergovernmental,sec:power_voluntary}). We then discuss why power concentrates in space and why moving first matters (\cref{sec:power_concentration,sec:power_first}), examine the position of SpaceX, the dominant company in orbit (\cref{sec:power-industry,sec:power-existing-ai}), and end with the countries that rely on this infrastructure without controlling it (\cref{sec:power-space-sovereignty-developing-countries}).

\subsection{Nation-states lack integrated governance}\label{sec:power_not_integrated}

Governments often struggle to adapt quickly enough when new technologies arise \citep{marchant_growing_2011}. This is especially acute for \gls{ai}, where many of the coming dangers are difficult to foresee \citep{chan_what_2026,kolt_lessons_2025,koskina_artificial_2026,schiff_future_2026,sheikh_mission_2023,woersdoerfer_ten_2026}. More than 80 countries have established \gls{ai} strategies \citep{radu_global_2026}. However, at the national level, \gls{ai} policies rarely mention space, and space policies rarely mention \gls{ai}. We tested this with a keyword search of two databases, carried out in October 2026. In the \gls{oecd} \gls{ai} policy navigator \citep{oecd_oecdai_nodate}, we searched for space-related terms in \gls{ai} initiatives. All records were available in English, and the searches covered every government in the database: 93 sovereign states and one non-sovereign territory (Cura\c{c}ao), with a total of 2,587 \gls{ai} policy initiatives. In the \gls{unoosa} National Space Law and Policy Database \citep{united_nations_office_for_outer_space_affairs_accessing_nodate}, we searched for \gls{ai}-related terms in space laws and policies. All records were available in English, and the searches covered every government in the database: 42 sovereign states, with a total of 144 laws and policies. \Cref{tab:power-keyword-search} displays the result of the keyword search, and the governments covered by each database are listed in \cref{tab:power-keyword-governments}. In the \gls{oecd} database (\cref{tab:power-keyword-search}, part a), space-related content was rare, and most of it consisted of announcements of future investment in space. The word ``space'' was counted only when it referred to outer space. All eleven mentions of ``satellite'' concerned the analysis of satellite data to monitor Earth for non-defence purposes: geographic mapping, monitoring weather and pollution, and forestry and agriculture management. In the \gls{unoosa} database (\cref{tab:power-keyword-search}, part b), only two documents mentioned any \gls{ai}-related term: both contained ``artificial intelligence'' and ``robotics'', and both were announcements of future investment.

\begin{table}[htbp]
\centering
\begin{tabularx}{\textwidth}{|>{\raggedright\arraybackslash\hspace{0pt}}p{0.27\textwidth}|>{\centering\arraybackslash}p{0.1\textwidth}|>{\raggedright\arraybackslash\hspace{0pt}}X|}
\hline
\textbf{Keyword searched} & \textbf{Records} & \textbf{Content of the matching records} \\ \hline
\multicolumn{3}{|>{\raggedright\arraybackslash}p{\dimexpr\textwidth-2\tabcolsep-2\arrayrulewidth\relax}|}{\textbf{(a) \gls{oecd} \gls{ai} policy navigator:} 2,587 \gls{ai} initiatives, 94 governments} \\ \hline
outer space & 0 & -- \\ \hline
space\textsuperscript{*} & 5 & Mostly announcements of future investment in space \\ \hline
orbit & 0 & -- \\ \hline
satellite & 11 & Use of satellite data for non-defence Earth monitoring (mapping, weather, pollution, forestry, agriculture) \\ \hline
aerospace & 0 & -- \\ \hline
\multicolumn{3}{|>{\raggedright\arraybackslash}p{\dimexpr\textwidth-2\tabcolsep-2\arrayrulewidth\relax}|}{\textbf{(b) \gls{unoosa} National Space Law and Policy Database:} 144 laws and policies, 42 states} \\ \hline
artificial intelligence & 2 & Announcements of future investment \\ \hline
AI, A.I. & 0 & -- \\ \hline
machine learning & 0 & -- \\ \hline
large language model(s), LLM(s) & 0 & -- \\ \hline
robotics & 2 & The same two documents as ``artificial intelligence'' \\ \hline
\end{tabularx}
\caption{Keyword searches for space terms in national \gls{ai} policies (a) and for \gls{ai} terms in national space laws and policies (b). ``Records'' is the number of records containing the term at least once. \textsuperscript{*}Counted only when the word referred to outer space. The governments covered by each database are listed in \cref{tab:power-keyword-governments}.}
\label{tab:power-keyword-search}
\end{table}

\begin{table}[htbp]
\centering
\begin{tabularx}{\textwidth}{|>{\raggedright\arraybackslash\hspace{0pt}}p{0.2\textwidth}|>{\raggedright\arraybackslash\hspace{0pt}}X|}
\hline
\textbf{Database} & \textbf{Governments covered} \\ \hline
\gls{oecd} \gls{ai} policy navigator (94) &
Albania, Algeria, Argentina, Armenia, Australia, Austria, Azerbaijan, Belgium, Benin, Brazil, Brunei, Bulgaria, Cambodia, Cameroon, Canada, Chile, China, Colombia, Costa Rica, C\^ote d'Ivoire, Croatia, Cuba, Cura\c{c}ao, Cyprus, Czechia, Denmark, Dominican Republic, Ecuador, Egypt, Estonia, Ethiopia, Finland, France, Germany, Ghana, Greece, Holy See, Hungary, Iceland, India, Indonesia, Ireland, Israel, Italy, Japan, Kazakhstan, Kenya, Korea (South), Latvia, Lesotho, Libya, Lithuania, Luxembourg, Malaysia, Malta, Mauritania, Mauritius, Mexico, Morocco, Netherlands, New Zealand, Niger, Nigeria, Norway, Pakistan, Peru, Philippines, Poland, Portugal, Romania, Rwanda, Saudi Arabia, Senegal, Serbia, Singapore, Slovakia, Slovenia, South Africa, Spain, Sweden, Switzerland, Thailand, Tunisia, T\"urkiye, Uganda, Ukraine, United Arab Emirates, United Kingdom, United States, Uruguay, Uzbekistan, Vietnam, Zambia, Zimbabwe \\ \hline
\gls{unoosa} National Space Law and Policy Database (42) &
Algeria, Argentina, Australia, Austria, Azerbaijan, Belarus, Belgium, Canada, Colombia, Denmark, Djibouti, Ecuador, Finland, France, Germany, Ghana, Greece, Italy, Japan, Kazakhstan, Kenya, Korea (South), Liechtenstein, Luxembourg, Namibia, Netherlands, New Zealand, Nigeria, Norway, Pakistan, Peru, Philippines, Poland, Portugal, Russia, Slovakia, Slovenia, South Africa, Sweden, T\"urkiye, United States, Uzbekistan \\ \hline
\end{tabularx}
\caption{Governments covered by the two databases searched in \cref{tab:power-keyword-search}.}
\label{tab:power-keyword-governments}
\end{table}

These results show very little integrated policymaking on space and \gls{ai}. However, the databases are incomplete, and there is relevant policymaking that they do not record (or do not record yet). We provide further examples below. They are mostly not \gls{ai}-in-space policies as such, but they point to the changes that are coming. In the \gls{us}, two pieces of legislation are relevant. The proposed Responsible Artificial Intelligence Defense Act of 2026 \citep{united_states_congress_responsible_2026}, introduced in the Senate and referred to the Committee on Armed Services, would set Department of Defense policy on maximising the use of autonomy and \gls{ai} while requiring that human operators can monitor, control and disengage autonomous systems; it does not mention space \citep{united_states_congress_responsible_2026}. The National Defense Authorization Act for Fiscal Year 2026 includes provisions on military space systems \citep{united_states_congress_national_2025}. Neither addresses \gls{ai} in space directly. A similar picture is emerging in China, whose government has announced its opposition to war in space \citep{reuters_china_2026}, but is indeed investing in military space capabilities \citep{pollpeter_china_2026}. China also has a clear strategy for integrating \gls{ai} into its satellites \citep{koskina_artificial_2026,probasco_chinas_2026}. The few policy announcements that do combine \gls{ai} and space are usually brief expressions of ambition. For example, the United Kingdom is investing in ``smarter satellites'' \citep{uk_government_uk_2026,uk_space_agency_artificial_2026}, and China and Japan have announced ambitious but early-stage plans to integrate \gls{ai} into satellites \citep{chinese_society_of_astronautics_scientific_2026,japan_ministry_of_defence_budget_2026}. In the \gls{us}, the closest equivalent is the Genesis Mission, a Department of Energy initiative to apply \gls{ai} across science and technology \citep{united_states_department_of_energy_genesis_2026}. \gls{nasa} has joined the Genesis Mission \citep{taveau_nasa_2026}, which implies that it may extend this work to its space programmes. Such integration also has military relevance, since ``space assets have become key enablers of more effective military operations across different domains such as land, air and sea, including at the battlefield level'' \citep{hrozensky_astropolitics_2025}. \Gls{us} regulation relevant to loss of control is discussed in \cref{sec:loss-how-technical-elements-affect}, with further information in \cref{sec:power-legal-financial}. 

\subsection{Intergovernmental efforts}\label{sec:power_intergovernmental}

Some analysts argue that nation-states are not the best actors for \gls{ai} governance \citep[e.g.][]{lin_ai_2026,tallberg_theorizing_2026,trager_international_2023}. There are limits to what individual countries can do. National governments pursue the best outcomes for their own populations \citep{peters_is_2014}, not necessarily for those outside their borders. However, no global body with binding decision-making authority has been established, neither for \gls{ai} \citep{tallberg_theorizing_2026} nor for outer space \citep{sands_global_2025}. Academics proposed cross-national regulatory bodies for \gls{ai} years ago \citep{martin_advent_2021,trager_international_2023}, but these proposals have generally not been implemented. Intergovernmental bodies have paid some attention to \gls{ai} in space, although much of it is short on detail. The \gls{nato}, for example, gives only a few hints of its future plans \citep{nato_innovation_2026}. The \gls{ec} has set out ambitious but early-stage plans to integrate \gls{ai} widely into space activities \citep{european_commission_apply_2025}. As of this writing, the most developed intergovernmental efforts come from the \gls{un}, \gls{esa} and the \gls{itu} \citep{mosteshar_international_2025}. \gls{unoosa} \citep{tao_unoosa_2025} has published a policy document titled ``Ensuring responsible AI in Space and Earth Observation'' \citep{united_nations_office_for_outer_space_affairs_ensuring_2025}, which sets out plans to close the gaps between \gls{ai} and space policies for peaceful purposes. The \gls{un} \gls{copuos} \citep{tao_unoosa_2025} is also increasingly focused on \gls{ai} \citep{united_nations_committee_on_the_peaceful_uses_of_outer_space_scientific_and_technical_subcommittee_report_2026,martinez_copuos_2026}. \gls{unidir} has published a wide-ranging report on the future of \gls{ai} for space security \citep{bratu_visionary_2025}. The most advanced strategy is that of \gls{esa}, which published its A$^2$I Roadmap in 2021 \citep{european_space_agency_i_2021}. Its collaboration with \gls{nasa} and other space agencies on integrating \gls{ai} into space exploration is under way \citep{european_space_agency_artificial_2023,european_space_agency_-sats_2024}. The \gls{itu} has also been active. Focusing on communications satellites, it supports ongoing technical research on \gls{ai}-enabled computing \citep{mingjie_special_2026}. It also coordinates and records the radio frequencies and orbital positions used by satellites, under its Radio Regulations, which are binding on member states \citep{vecchi_privatization_2026,sands_global_2025}. Despite these efforts by the \gls{itu}, \gls{esa}, \gls{unoosa}, \gls{unidir} and \gls{copuos}, taken together they amount to a small set of topic-specific initiatives. Rather than relying on existing organisations, some analysts argue for a globally coordinated effort. Writing about \gls{ai} in general, \citep{trager_international_2023} proposed a dedicated regulatory body, provisionally called the \gls{iaio}, ``to certify state jurisdictions for compliance with international oversight standards'' (see also \citealp{macaskill_concrete_2026,martin_advent_2021,schiff_future_2026}).

\subsection{Voluntary policy and public discussion}\label{sec:power_voluntary}
Where states and international bodies have not acted, companies and independent organisations have partly filled the space. This section looks at what they have published and at how little of it concerns \gls{ai} in space. In the \gls{us}, what has emerged is a \emph{self-governance} model
\citep{gavoor_governing_2026,woersdoerfer_ten_2026,wu_techno-federalism_2025}: big tech is largely governing itself, and creating its own
policy. For example, Anthropic voluntarily publishes its ``Responsible
Scaling Policy''
\citep{anthropic_responsible_2026}, outlining the potential for catastrophic harm, their planned
mitigations, and recommendations for the wider industry. Similar
documents have been published by OpenAI \citep{openai_preparedness_2025} and Google DeepMind \citep{google_deepmind_frontier_2026}. Notably, none of these industry publications mention
outer space. Unreassuringly, SpaceX, currently the most powerful actor
in space, has published comparatively little about its safety practices
\citep{guidelight_ai_standards_xai_2026}. \gls{ai} alignment has been extensively discussed and researched in the private
sector, by tech leaders, and from non-profit organisations, academia,
and influential forums. There has been an explosion of literature on the
future dangers of \gls{ai} misalignment
\citep{bareis_ai_2026,cappelen_ai_2025}. However, the topic of \gls{ai} in \textit{space} is still mostly a fringe topic in many
\gls{ai} alignment discussions. Nonetheless, there has been considerable
pertinent research published by independent organisations such as the Alan Turing Institute \citep{abaimov_assessing_2026}, Aerospace Center for Space Policy and Strategy
\citep{frakes_artificial_2025}, Center for Security and Emerging Technology
\citep{huynh_ai_2025}, the Centre for International Governance Innovation
\citep{roberts_using_2024}, the Space Generation Advisory Council
\citep{alemar_future_2024}, Forethought
\citep{macaskill_concrete_2026,stone_could_2026}, the AI Futures Project
\citep{veld_what_2026}, 80,000 hours
\citep{hadshar_extreme_2025}, and various
others.

\subsection{Power concentration}\label{sec:power_concentration}

This section explains why the concentration of power is a risk in itself, and why space is especially prone to it. To answer the key question of who holds the power in space \citep{durso_space_2026}, we first need to identify those who hold the
power of \gls{ai} in general. Power concentration has been identified as a
major systemic challenge in the rise of \gls{ai}
\citep{azeez_decoding_2026,carvalho_political-economic_2026,dominguez_hernandez_towards_2026,hadshar_extreme_2025,sheikh_mission_2023}. The recent advances in AI have provided new tools for
seizing power
\citep{bales_polycrisis_2025,carvalho_political-economic_2026,stead_defining_2026}. Some analysts have outlined worst-case scenarios
where a small group (human or otherwise) could use these new tools to
take control of societal governance
\citep{davidson_ai-enabled_2025,stead_defining_2026}. Power concentration can lead to malign outcomes. It has been known since antiquity that oligarchic control (where a small elite rules a
large population) is too easily open to abuse
\citep{arlen_aristotle_2019}. The
risk is most acute when there is tremendous power in the hands of one
person \citep{atal_oligarchic_2025}. Although it is true that powerful figures can be
well-meaning and benevolent
\citep{arlen_aristotle_2019}, a
key argument against power concentration is that the good leader will
not be there forever. The power structure creates an easy opening for a
malign successor to come afterwards
\citep{maas_beyond_2025}. Another argument against power concentration is
that bad decisions go unchallenged. Decision makers are only human.
People are fallible and easily prone to mistakes
\citep{sah_fallibility_1991}. This
fallibility is well documented in studies of both humans and LLMs
\citep{sah_fallibility_1991,tversky_judgment_1974,saeedi_heuristics_2025}. In the literature on power concentration and \gls{ai}, there are
numerous well-articulated arguments that power concentration should be
avoided \citep{bales_polycrisis_2025,carvalho_political-economic_2026,dominguez_hernandez_towards_2026,hadshar_extreme_2025,maas_beyond_2025,stead_defining_2026}. The power concentration problem also applies to space
\citep{siegel_fernandez_next_2026,steer_who_2020}. Starting in the 1960s
\citep{durso_space_2026}, international treaties have established that
everyone has free access to space
\citep{martin_advent_2021}, but this freedom has directly led to power
concentration favouring those who have the resources to go up there
\citep{feen_empire_2026,vecchi_privatization_2026}. Significant further constraints involve the complexities of the
space manufacturing supply chains, which are distributed across multiple
industries \citep{feen_empire_2026,oecd_space_2026,punnala_navigating_2025}. The modern space economy ``is characterized by substantial
upfront capital investment, long development cycles, steep technological
requirements, and complex regulatory and licensing regimes''
\citep{vecchi_privatization_2026}. The sheer number of satellites in orbit is
growing exponentially
\citep{oecd_space_2026}, with 90\%
in \gls{leo} \citep{vecchi_privatization_2026}. Crowdedness in orbit adds complexity to issues of
space traffic management
\citep{steer_who_2020}, such as the management of space debris
\citep{space_debris,martin_advent_2021,reichhold_beyond_2026,steer_who_2020,steer_outer_2023,tao_unoosa_2025,space_environment_report}.
There is also an increasing trend towards miniaturisation and
megaconstellations
\citep{huynh_ai_2025,vecchi_privatization_2026}. As a whole, the realm of outer space remains
underregulated %
\citep{orbital_radar_who_2026,roberts_using_2024} despite the decades of treaties and laws
\citep{steer_outer_2023,steer_outer_2026}. This has led to a lack of transparency on what the various
actors in space are doing and what they intend
\citep{steer_outer_2023}.
Furthermore, there is a lack of legal clarity on the definition of
``space power''
\citep{aliberti_spacepower_2025,durso_space_2026}.
Despite the efforts of organisations like the \gls{itu}, the general lack of
enforceable regulation has meant that ``satellite operators have
effectively established their own norms of behavior over decades of
operations''
\citep{roberts_using_2024}. If left unregulated, there is little doubt that the
powerful trend towards \gls{ai}-enabled power concentration in space will
continue \citep{carvalho_political-economic_2026,feen_empire_2026,punnala_navigating_2025,siegel_fernandez_next_2026,signe_ai_2026,vecchi_privatization_2026}. In the early days of space exploration, all satellites
were launched by government space agencies
\citep{punnala_navigating_2025}. This began to change in the 1990s, and starting in the
2010s, the private sector became dominant
\citep{punnala_navigating_2025,steer_who_2020,vecchi_privatization_2026}. According to the \gls{oecd} 
\citep{oecd_space_2026}, more than
88\% of satellites launched in 2025 were privately owned (a sharp rise
from previous years). Of the more than 16,800 active payloads orbiting
Earth in 2026, more than 63\% belong to SpaceX
\citep{orbitalradar}. As an example
of the scale of operations, we can see that on 28 September 2026, SpaceX
launched 26 Starlink satellites in a single day alone
\citep{orbitalradar}.

\subsection{First-mover advantage}\label{sec:power_first}

This section looks at who is best placed to dominate space and \gls{ai}, and at what an early lead could mean for everyone else. Whichever power achieves \gls{ai} leadership in the world will give itself an overwhelming advantage in ``the geopolitical chess game''
\citep{mahmud_silicon_2026},
including in space
\citep{stone_could_2026}. Progress is being made to integrate AI systems into satellite
systems
\citep{huynh_ai_2025,koskina_artificial_2026,martin_advent_2021}, but the ability to launch is still restricted to a
limited number of actors
\citep{oecd_space_2026,steer_who_2020}. Nation-states are still the main actors in the regulation of
the space economy \citep{oecd_space_2026}. In this context, it is critical to develop well-informed
systems of governance for \gls{ai}
\citep{signe_ai_2026}, especially as current treaties are mostly outdated and
insufficient \citep{koskina_artificial_2026,steer_outer_2026} and more recent attempts to establish treaties have stalled
\citep{steer_who_2020}. Historically, outer space was designated a public commons
\citep{noauthor_treaty_1967,sands_global_2025},
but in practice it is ripe for takeover
\citep{feen_empire_2026}. A number of
analysts have highlighted the issue of ``first mover advantage'' as a
key determinant of attaining dominance in space \citep{hadshar_extreme_2025,vecchi_privatization_2026}. In a hypothetical worst-case scenario, \citep{stone_could_2026} articulated the dangers of two types of lock-out: ``soft
lock-out'' (monopolising space resources such as the best orbits; early
influences on regulatory frameworks) and ``hard lock-out'' (physical obstruction). The ability
to launch into space reflects terrestrial powers (those in control of a
limited number of space-launch facilities)
\citep{durso_space_2026,steer_outer_2023}. In a high-profile report titled ``AI 2040''
\citep{larsen_ai_2026}, the authors
outline the need for the \gls{us} and China to negotiate the terms
of a co-ordinated slowdown. They presented five possible scenarios of
bilateral cooperation (or lack thereof) on slowdown. A key risk is that,
if both parties agree to slow down, one of those parties might renege on
the deal (i.e. choosing not to slow down, thereby gaining an advantage).
The central dilemma is that \gls{ai} pioneers can ``reap vast rewards''
\citep{cappelen_ai_2025} for themselves, yet the pitfalls are shared by the whole planet.
The US and China have been identified as key global powers in future AI
dominance; and they are in active competition with each other
\citep{sajadieh_artificial_2026,allen_choking_2022,chan_competing_2026,guest_bridging_2024,larsen_ai_2026,mahmud_silicon_2026,meltzer_impact_2026,wu_techno-federalism_2025}. There are parallels between how the US and China are developing
\gls{ai} (such as the active involvement of tech firms \citep{wu_techno-federalism_2025}), but also well-known
differences in governance: China pursuing a ``state-orchestrated model''
\citep{mahmud_silicon_2026} of
\gls{ai} governance
\citep{wu_techno-federalism_2025} and the US a ``market‐based, open‐innovation model''
\citep{mahmud_silicon_2026}. Who are the superpowers in \emph{both} space and \gls{ai}? Many countries
aspire to participate in the space economy
\citep{hrozensky_astropolitics_2025,oecd_space_2026,steer_who_2020}, and there are numerous `middle powers'
\citep{goswami_assessing_2024,steer_who_2020}. But, if we roughly define space power as the capacity and
autonomy to engage in spacefaring independently
\citep{aliberti_spacepower_2025}, then we can discern three current superpowers for \emph{both}
space and AI. We have already mentioned the first two superpowers, the US
and China (both of whom still dominate the world's launch
infrastructure \citep{oecd_space_2026}). But, there is a third superpower: Elon Musk's SpaceX
\citep{bennett_holding_2026}. With privatisation in orbit occurring at such a rapid
pace, the winner in the ``winner takes all'' scenario for space
dominance could be a private company rather than a nation-state
\citep{vecchi_privatization_2026}.

\subsection{Industry}\label{sec:power-industry}

The interplay between state and industry is very important for satellites. While the \gls{us} launches its own state-run satellites, industry players are far ahead in terms of numbers. In the last eight years, the number of satellites
from one commercial company in particular has outpaced all other market
players. Starlink, SpaceX's broadband network, which makes up
most of the satellites currently in orbit, arguably already holds a power
concentration, and it has shown its political use of
that power in such cases as the use of Starlink in the ongoing war
between Russia and Ukraine. Integrating \gls{ai} into the satellites, while it
brings advantages, could significantly reshape the balance of power in \gls{leo}, deepening what is already a heavily skewed landscape. ``Power concentration'' is used here in the specific sense of the
physical share of the orbit itself, measured in active satellites and
mass, combined with control over the decisions that the infrastructure
makes possible (who is connected, where, at what price, and now whose
models run on the specific hardware). Power concentration is not intended as market
share in broadband, which can be contested, nor revenue. Both can be contested by a competitor without changing who owns most
of the orbit, who can withdraw service from a region, or whose models run on
the hardware. As such, it is these three things, not commercial position, that bear on
the pathways to harm analysed in the rest of this paper. This section looks at the current industry players in the \gls{leo} space, how
this has changed over time, and how this could be amplified with the
introduction of AI. In particular, the focus of the application is on
Starlink in terms of both current usage and future plans with \gls{ai}
integration.

\subsubsection{Before Starlink}\label{sec:before_starlink}
\begin{figure}[htbp]
\centering
\includegraphics[width=\linewidth,keepaspectratio]{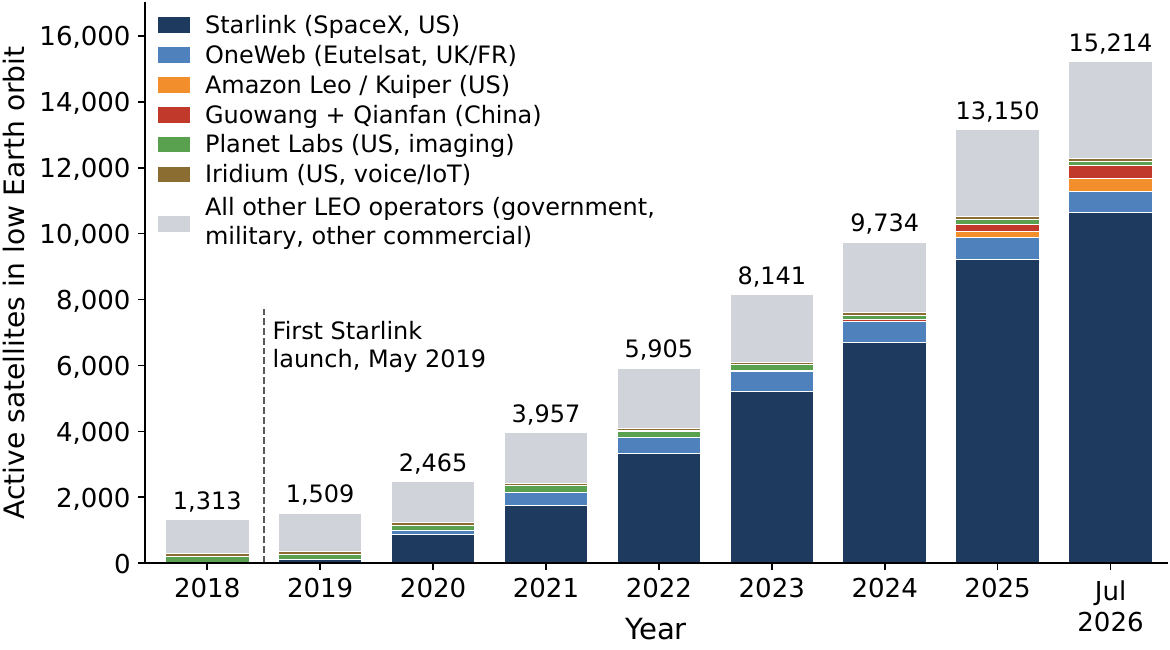}
\caption{Active \gls{leo} satellites by operator, 2018 -- July
2026. Counts are for 31 December of each year and for 11 July 2026. Starshield satellites are included in the other operators. Source: authors' count from \citep{mcdowell_general_2020}.}
\label{fig:power-leo-operators}
\end{figure}

To show how unusual the current situation is, we start with how \gls{leo} was shared before 2019. At the end of 2018 there were roughly 1,310 active satellites in \gls{leo},
out of about 2,070 in all orbits \citep{mcdowell_general_2020}. Commercial satellites were already the
largest category at about 45\%, but there was no single operator that
held the majority at this
point. The population had taken six
decades to reach that size, and the total in all orbits had not quite doubled over the preceding
six years. In the earlier years, the common feature of the different operators was that none of them controlled launch. Iridium's first
generation flew on Delta II, Proton, Long March and Rockot vehicles, and
its replacement on Falcon 9
\citep{orbit_codex_iridium_nodate}; Globalstar used Soyuz, Delta II and Zenit, losing twelve
satellites in a single Zenit failure in September 1998; OneWeb and
Planet bought rides from Arianespace, Russian Soyuz,
the \gls{isro}, and SpaceX. Their constellation size was
set by what they could afford to launch and by the lifetime of
satellites they could not cheaply replace. Furthermore, in the 1990s,
constellations were trying to reinvent the communication market. Iridium
and Globalstar launched satellite telephony just as terrestrial cellular
coverage spread faster and more cheaply than their business plans
assumed \citep{finkelstein_learning_2000}. The operators of the pre-Starlink era shared the same two constraints: they depended on rockets owned by others, and none had an existing
paying customer base large enough to fund a fleet that could fill the orbit on its own. \cref{fig:power-leo-operators} shows what happened next. Starlink launched its first sixty
satellites in May 2019 on its parent company's own
Falcon 9, reached 35\% of all active \gls{leo} satellites by the end of 2020
(more than 900 satellites, 26\% of all active satellites in every orbit \citep{grego_ucs_2021}), 56\% by the
end of 2022 and around 70\% from 2024 onwards (\cref{fig:power-leo-operators};
\citep{keeptrack_10_2026,satfleet_live_how_nodate,mcdowell_active_2026}), a level it has held while the total population of the orbit
grew from 1,310 to more than 15,200. Every other
operator's share shrank even as some of their fleets
grew: OneWeb peaked at about a tenth of the orbit in 2021 and is now
around 4\%; Amazon's Kuiper constellation, renamed
Amazon Leo, and China's Guowang and Qianfan networks
have each put several hundred satellites up since 2024 and together
account for roughly 5\%
\citep{keeptrack_10_2026}. The grey band of everyone else, which was 78\% of \gls{leo} in
2018, is 19\% today.

The change from a shared orbit to a dominated one took about three years, faster than any licensing regime, treaty review
or competition authority has moved. Also worth considering is that what
separated Starlink from Iridium and OneWeb was not a better satellite
but ownership of the rocket. A company that launches its own hardware,
on its own schedule, at its own marginal cost, faces none of the
constraints that had kept every previous \gls{leo} constellation small. 

\subsubsection{Starlink Background}\label{sec:starlink_background}

This section describes how large Starlink has become and who controls it. Starlink is SpaceX's constellation of mass-produced communications satellites in \gls{leo}. The first batch of 60 operational satellites launched
on a Falcon 9 on 23 May 2019
\citep{spaceflight_now_spacex_2023}. Satellite mass has grown with each generation: about 260 kg for
the original V1.0, around 800 kg for the V2 Mini introduced in February
2023, both launched on Falcon 9, and about 1,760 kg for the V3, which can only launch on Starship (due to it being too large for the Falcon 9)
\citep{spaceflight_now_spacex_2023,orbital_radar_starlink_nodate}.
The FCC authorised up to 12,000 first-generation satellites in 2018--19;
SpaceX then applied for a further 30,000 under its Gen2 system, of which
the FCC authorised the first 7,500 in December 2022
\citep{federal_communications_commission_space_2022-1}. Satellite counts need a stated measure because launched, in-orbit and
active figures differ by thousands. SpaceX launched its 10,000th
Starlink satellite in October 2025
\citep{spacecom_spacex_2025}.
In March 2026 the constellation passed 10,000 active satellites; by then
around 1,500 earlier satellites had already re-entered the atmosphere
\citep{spacecom_spacex_2026}.
By July 2026 Starlink made up about 66\% of all active satellites in
orbit, over 10,600 of roughly 16,100
\citep{mcdowell_general_2020},
and about 70\% of those in \gls{leo} specifically as can be seen in \cref{fig:power-leo-operators}. \citep{bennett_holding_2026} calculate that by early 2023 Starlink satellites made up
52\% of all mass in \gls{leo} and 75\% of the mass launched there since 2019,
and that Starlink's annual share of mass launched into
\gls{leo} rose from 17\% in 2019 to 86\% in early 2023. Their mass data stops
in early 2023, so the current share is almost certainly higher.
\citep{vecchi_privatization_2026} describe Starlink as holding a ``functional monopoly'' in \gls{leo}
broadband, citing an \gls{esa} estimate of around 64\% of global \gls{leo} broadband
subscriptions, and argue that the dominance rests on technological
lock-in rather than innovation alone. Until June 2026, SpaceX was privately held. It is now
public: SpaceX listed on Nasdaq as SPCX in the largest IPO in history at
the time
\citep{techcrunch_spacex_2026}.
The listing did not dilute control. The S-1 prospectus shows Musk
holding about 42\% of the equity but 85.1\% of voting power before the
offering, through Class B shares carrying ten votes each, falling to
82.4\% after it
\citep{spaceq_look_2026,space_exploration_technologies_corp_form_2026}. 
The charter allows his removal from executive roles
only by a vote of the Class B shares, so he cannot be removed without
his own consent
\citep{spaceq_look_2026}.

\subsubsection{Russo-Ukrainian War: previous examples of power concentration with Starlink}\label{sec:ruukwar}

The Russo-Ukrainian war is the clearest historical example so far of how
Starlink and its control of the \gls{leo} constellation translates into
political power, and of how far that power sits with one individual
rather than a state. Starlink activated service for Ukraine within days
of the February 2022 invasion
\citep{abels_private_2024}.
Russia has never licensed Starlink, so the service is not legally
available there, yet reports document Russian forces using grey-market
terminals on the front line
\citep{euromaidan_press_russias_2024}. The decision of who could use Starlink, and where, was
therefore made by the company itself. This is also reflected through the financing of such services. SpaceX
told the Pentagon in September 2022 that almost 85\% of the roughly
20,000 terminals then in Ukraine had been paid for in full or part by
the \gls{us}, Poland and other entities, which also covered close
to 30\% of the connectivity costs
\citep{abels_private_2024,marquardt}.
SpaceX said it was absorbing the rest, which Musk put at about USD 20
million a month, and asked the Pentagon to take over funding at a
projected cost approaching USD 400 million for the following year. When
this became public in October 2022, Musk first said SpaceX could not
fund the service indefinitely, then reversed himself a day later and
said it would continue for free
\citep{npr_elon_2022}. The Pentagon nonetheless signed a contract to buy Starlink
services for Ukraine in June 2023, withholding all terms including the
price
\citep{lamothe}. The sequence still shows a private company able to set the
terms of a wartime communications network with a public threat, but the
USD 20 million figure is Musk's stated cost, not a
disclosed payment. In 2024 the Pentagon contract was renegotiated to move
Ukraine's roughly 3,000 government-funded Starlink
terminals onto Starshield, the military variant of the constellation,
built under a USD 1.8 billion National Reconnaissance Office contract
and numbering close to 200 satellites by 2025
\citep{bennett_holding_2026}. Starshield is built, owned and operated by SpaceX but is paid
for by the US Government; as such, contracts of this kind normally give
military commanders operational control over the service
\citep{steer_who_2026}. In conflict zones, Starlink has become the de facto broadband provider,
``embedding critical communication dependencies that are difficult to
reverse'', and its activation decisions in war zones such as Ukraine and
Gaza have become geopolitical leverage points
\citep{vecchi_privatization_2026,taghizade_militarization_2026}. As of April 2025, more than 50,000 terminals had been delivered
to Ukraine, funded by SpaceX, the US, Polish and German governments and
other partners
\citep{ministry_of_digital_transformation_of_ukraine_ukraine_2025}. Despite the criticism of Musk's decisions, the person
(or entity) behind the decision to stop services in the conflict zones
is disputed. The first instance, near Crimea in September 2022, is
contested: Musk himself gave different accounts of whether service was
switched off or simply never enabled there, and
\citep{abels_private_2024}
treats the ambiguity itself as the point, since nobody outside the
company could establish who decided what. However, speculation about
ownership is different for a further case in which a Reuters
investigation in July 2025 reported, on the account of three
sources, that in late September 2022 Musk instructed a senior SpaceX
engineer to deactivate Starlink coverage over parts of Kherson oblast
while Ukrainian forces were counter-attacking there; drones went offline
and artillery units lost guidance, and the shutdown reportedly stemmed
from Musk's fear of Russian nuclear escalation
\citep{reuters_musk_2025}.
Musk had written in March 2025 that ``we would never do such a thing'',
and SpaceX disputed the reporting. Further incidents were reported in October 2026 when Ukrainian units
found that Starshield dropped connectivity on anything moving faster
than about 100~mph. This meant that Ukrainian interceptor drones were grounded \citep{steer_who_2026,zalutskyi_new_2026}. Musk publicly claimed that Starshield is owned by the US
government and as such conflated operational control with ownership. For
several days after, the responsibility was passed around. It was later
reported that Musk had proposed this cap and Trump had agreed to it
\citep{breuninger_trump_2026}.
The cap was lifted in late October but reported again in November \citep{zalutskyi_new_2026}. As of mid-November, Ukraine's defence ministry was still
seeking an explanation from the \gls{us}
\citep{hardie_ukraine_2026}.
This constant switching of blame is essentially just switching who has
the power, and some of the contradictions are likely to reflect
confidential decision-making inside the US government rather than
corporate initiative. Whoever gave the order, the restriction was
technically possible only because one company builds, owns and operates
the network, and it was applied without the knowledge of the state whose
forces depended on it. From a purely power-concentration perspective, no treaty, regulator or
court was involved in any of these decisions
\citep{abels_private_2024,pop-stasiv_itu_2026}. Starlink's coverage of Ukraine, its
non-availability in Russia, its threat to withdraw and the price of it
continuing were all set by a company whose governance, before June 2026,
was its private shareholders rather than taxpayers or voters, and which
since the IPO answers to public shareholders who hold under a fifth of
the votes. Selling a service to a government and billing for it is ordinary
contractor business. What makes this case different is how the terms
were set. The price was not agreed in advance, as in a normal contract: Starlink was already in use on the battlefield when
SpaceX wrote to the Pentagon in September 2022 asking it to take over
the cost, and Musk said publicly that the company could not keep paying
indefinitely
\citep{abels_private_2024}.
The implied alternative was that the service would stop, which gave
SpaceX leverage no ordinary supplier has. No alternative supplier
existed either: OneWeb had suspended all its launches in March 2022 after Russian demands at Baikonur, leaving its constellation incomplete, and Amazon
had yet to launch \citep{reuters_uk_2022}, so Ukraine could not switch provider as is possible in other
government-business settings. The same company that set the price was
also deciding where the service worked, as the Crimea and Kherson cases
show \citep{abels_private_2024,reuters_musk_2025}. A supplier that can set the price, cannot be replaced
and can switch the product off holds a form of power that a conventional
defence contractor does not
\citep{taghizade_militarization_2026}. The June 2026 IPO did not change this. Public shareholders now bear part
of the financial risk, but Class B shares carry ten votes each against
one for Class A, Musk retains about 82\% of the voting power while
holding roughly 42\% of the equity, and directors can be removed only by
Class B holders
\citep{space_exploration_technologies_corp_form_2026}. Investors are therefore in the same position as Ukraine,
the Pentagon and the FCC, meaning that they are affected by
SpaceX's decisions but with no vote on them.

\subsubsection{Possible scenarios}\label{sec:power-scenarios}

This section considers how a dominant provider could restrict service to a state, and what would change if the network were managed by an \gls{ai}. Different scenarios exist with the integration of \gls{ai} into industry players' satellites. One of the most immediate geopolitical threats is a kill switch scenario, that is, the capacity of a single corporate executive to disable a nation's critical infrastructure in response to a political or personal dispute. With Starlink's effective monopoly on the \gls{leo} market, the company could at any point retaliate in such a dispute by instantly geo-fencing or suspending satellite coverage over a specific nation. \Cref{sec:ruukwar} highlighted an example in Ukraine in which a decision required no judicial oversight, no parliamentary debate, and no international treaty mechanism. Other target nations would find themselves in similar situations with their most important communication networks severed and with no domestic court possessing the physical reach or technical jurisdiction to force the satellites back online. The triggers for such a decision need not be dramatic, and several kinds of dispute have already produced a response from the company or its owner. \Cref{tab:power-starlink-triggers} sets out the pattern.

\begin{table}[htbp]
\centering
\begin{tabularx}{\textwidth}{|>{\raggedright\arraybackslash\hspace{0pt}}X|>{\raggedright\arraybackslash\hspace{0pt}}X|>{\raggedright\arraybackslash\hspace{0pt}}X|}
\hline
\textbf{Trigger} & \textbf{Mechanism available to SpaceX} & \textbf{Precedent} \\ \hline
A government regulates, taxes or sanctions a Musk company (frontier-AI rules, wealth taxes, content moderation on X) & Geofence or suspend coverage over that state & Brazil 2024: the Supreme Court froze Starlink's assets in the dispute with X; Starlink initially refused to comply \citep{al_jazeera_brazil_2024} \\ \hline
A state's military uses the service in a way the company or its government disapproves of & Selective degradation: geofence, speed cap, device whitelist & Ukraine 2022 (Crimea, Kherson) and 2026 (Starshield velocity cap) \\ \hline
A state refuses SpaceX a licence, launch site or spectrum & Withhold service as leverage in the licensing dispute & South Africa: Starlink unlicensed amid Musk's public dispute over local ownership rules \citep{reuters_south_2025} \\ \hline
A personal dispute with the executive (an insult, arrest of employees, a lost contract) & Any of the above, with no institutional check & No documented case; the governance structure permits it \\ \hline
A third state pressures the US government, which instructs SpaceX & The same switches, operated at Washington's request & Ukraine 2026: the order attributed variously to the White House, the Pentagon and Musk \\ \hline
\end{tabularx}
\caption{Triggers that could lead SpaceX to restrict Starlink service to a state, the mechanism available in each case, and the closest precedent.}
\label{tab:power-starlink-triggers}
\end{table}
Each of the restrictions documented in \cref{tab:power-starlink-triggers}
was carried out manually: a condition written by an engineer, applied by the
ground segment, and switched on or off by a person who could, in principle,
be named. Once the network is managed by a model, that chain changes at
every step. \Cref{tab:power-throttling-manual-vs-ai} compares the two, from
who takes the decision to how it could be reversed.

\begin{table}[htbp]
\centering
\begin{tabularx}{\textwidth}{|>{\raggedright\arraybackslash\hspace{0pt}\hsize=0.66\hsize}X|>{\raggedright\arraybackslash\hspace{0pt}\hsize=1.17\hsize}X|>{\raggedright\arraybackslash\hspace{0pt}\hsize=1.17\hsize}X|}
\hline
& \textbf{Manual throttling} & \textbf{With an AI-managed network} \\ \hline
\textbf{Decision maker} & Someone gives an instruction. In 2022 it was reportedly Musk to an engineer \citep{reuters_musk_2025}. In 2026 nobody agreed who gave the order, but nobody disputed that an order was given \citep{steer_who_2026}. & Someone sets the model's objective once. After that the network makes each decision itself, so there is no single order to point to. \\ \hline
\textbf{Rules to follow} & No coverage inside this boundary; only these terminals; nothing above 100 mph. The target can work out what the rule is from its effect. & Whatever the model has learned to recognise. The target sees worse service and cannot tell what is being targeted or why. \\ \hline
\textbf{Victims} & Everyone inside the rule. The geofence cut off civilians and allied units along with the intended target; the speed cap grounded drones but also any fast vehicle. That collateral damage is part of why these cases were noticed quickly. & Only the traffic the policy is aimed at. Civilian service carries on, so fewer people notice and there is no pattern to report. \\ \hline
\textbf{Speed} & Days. Someone has to write the rule and push it out. Once it is out it does not change, which is why Ukraine could get around the 2022 restrictions by moving terminals. & Instantly, and it keeps adjusting. If the target reroutes its location, the model reclassifies it. \\ \hline
\textbf{Who finds out} & Staff are told, so it leaks. The 2022 Pentagon letter reached CNN within weeks; the 2026 order was in Reuters and the Wall Street Journal within days. & The affected state may never be sure anything deliberate happened. \\ \hline
\textbf{Post event checking} & Orders, config changes and logs exist on the ground. Reuters could reconstruct because records and witnesses existed. & The decisions happen inside a closed model, on the ground or on board. From the ground, a sanction, a bug and a fault all look the same, and the company chooses which to call it. \\ \hline
\textbf{Reverting back} & When service returns it does so visibly, as when the 2026 cap was lifted in October \citep{zalutskyi_new_2026}, which confirms that a decision had been made in the first place. & Service can be degraded a little, or restored slowly, so there is never a moment that proves a decision was taken. \\ \hline
\textbf{No. of potential situations at one time} & One country/one front/one decision at a time, each needing senior attention. & One policy for everyone, switched on wherever it is wanted. \\ \hline
\end{tabularx}
\caption{How restricting Starlink service changes when the decision moves from manual throttling to an AI-managed network.}
\label{tab:power-throttling-manual-vs-ai}
\end{table}
A network whose routing, beam allocation and capacity are managed by a
model rather than by operators can adjust to a government's countermeasures,
such as rerouting traffic through other providers, as fast as it adjusts to
congestion, and well before any regulator or court can act. Reinforcement
learning already does this for beam coverage and power allocation in
simulation \citep{zhao_demand-aware_2024}, and \cref{sec:cyber-system} analyses a ground AI with exactly these responsibilities. If the \gls{ai} model is closed-source, and its decisions are not logged in a form the state can inspect or are physically inaccessible in space, the affected government would have no way to audit whether the network degradation was a deliberate political sanction, an algorithmic hallucination, or a genuine technical failure. A privately owned, AI-driven orbital infrastructure could then quietly influence the geopolitical behaviour of sovereign states by holding their digital lifelines hostage. Under every scenario above, with or without AI, the governance position is the same: the decision is taken inside one company, whose voting control sits with one person, and no treaty, regulator or court is involved. Adding AI means we could lose that last part of state oversight from the models that are supposed to serve the state.

\subsection{Existing autonomy in the constellation}\label{sec:power-existing-ai}
This section looks at how much of the constellation already runs without human decisions, and at SpaceX's plans to extend this to computing in orbit. We describe the existing automation first, then the acquisition of xAI, the application for an orbital data centre constellation and the satellites planned for it, and finally compare SpaceX with the other actors that have \gls{ai} hardware in orbit. Starlink satellites already decide and execute collision-avoidance
manoeuvres on board, by pre-programmed automation rather than learned
\gls{ai} \citep{chen_instability_2024}, and SpaceX
reports the counts to a regulator twice a year
\citep{space_exploration_holdings_llc_spacex_2026}.
SpaceX's semiannual status reports to the FCC list every
collision-avoidance manoeuvre the fleet performs, and the series shows
the scale of automated decision-making already in orbit: roughly 25,000
manoeuvres in December 2022 to May 2023 \citep{lewis_safety_2024},
144,404 in December 2024 to May 2025
\citep{space_exploration_holdings_llc_spacex_2025-1}, 148,696 in June to
November 2025 \citep{space_exploration_holdings_llc_spacex_2025}, and
207,152 in December 2025 to May 2026
\citep{space_exploration_holdings_llc_spacex_2026}, or more than 355,000
in the latest twelve months. The vast majority of these are planned and
executed by on-board systems without a ground controller when a risk
threshold is crossed \citep{noauthor_starlink_nodate},
and no Starlink collision has occurred to date. SpaceX itself notes in the filing
that few other operators are required to report such manoeuvres, so no
industry comparison is possible. For the risk argument, this is the baseline: a single operator already
runs automated systems that made about 800 orbital decisions a day through 2025 and more than 1,100 a day in the six months to May 2026 (207,152 manoeuvres, or around 970 a day over the latest twelve months)
across about 70\% of active satellites in \gls{leo}, with semiannual
reporting to one national regulator and no external verification of the
decisions themselves. This matters because large-scale autonomy in orbit is already in operation: one company runs the largest fleet that manoeuvres itself and reports to one national regulator on its own figures. While outside tracking networks can observe the resulting orbital changes, nobody outside the company can verify the internal triggers or rationale behind those decisions. The question the rest of the section asks is what
changes when the same autonomy is extended from avoiding objects to
allocating compute and routing traffic, and when the hardware doing it
is owned by the same group that owns the \gls{ai} models.

\subsubsection{The xAI acquisition}
SpaceX acquired xAI in February 2026.
Nevada filings show xAI's
holding company dissolved into a SpaceX merger subsidiary
\citep{gairola_elon_2026}. Musk's stated aim is to scale
xAI's workloads into space, and SpaceX's
recruitment pages already describe developing \gls{ai} data centres in orbit.
The S-1 (\cref{sec:starlink_background}) presents rockets, Starlink, AI and
Mars as one business and states that SpaceX sees potential \gls{ai} revenue of
up to USD 26.5 trillion \citep{space_exploration_technologies_corp_form_2026}; that figure is a
company projection with no published basis and is treated here as a
claim, not data.
\subsubsection{FCC Filing}
In January 2026 SpaceX applied to the FCC for authority to launch and
operate up to one million solar-powered ``orbital data centre'' satellites \citep{space_exploration_holdings_llc_application_2026}. The Space Bureau's
public notice accepting the application summarises its contents: the
system would operate between 500 and 2,000~km in shells of up to 50~km,
would rely primarily on optical inter-satellite links, including links to
the first- and second-generation Starlink systems, and would use radio
only for backup telemetry, tracking and command
\citep{federal_communications_commission_space_2026}. The Space Bureau granted the application in part in November 2026, with
deployment milestones of a first operational satellite by November 2033,
100,000 by November 2035, 500,000 by November 2038 and the full
constellation by November 2040; deployment above 600~km is deferred until
SpaceX files a final debris-mitigation plan
\citep{fcc_starmind_2026}. The same order denies the petitions to deny filed by Kuiper
Systems (Amazon), Viasat and the American Astronomical Society, and,
following the Commission's October 2026 NEPA order, requires no
environmental review.
\subsubsection{AI1} In June 2026, a few days before the IPO, SpaceX unveiled AI1,
the first version of its orbital AI data-centre satellite
\citep{space_exploration_technologies_corp_free_2026,reuters_ahead_2026}. The stated specification is a 70-metre deployed
structure, 20 metres tall, with 120 kW sustained and 150 kW peak
compute, which Musk compared to a single Nvidia GB300 rack, designed to
operate at around 600 km so it can route data through the existing
Starlink constellation.
The compute section is interchangeable, so Nvidia GPUs can be swapped
for other silicon later, according to SpaceX.
\subsubsection{Starmind}
Musk confirmed in June 2026 that the \gls{ai} satellite constellation would
be called Starmind, after an xAI trademark filing surfaced
\citep{spacecom_another_2026}, and AI1, unveiled two weeks earlier, is its first
satellite design. The two divide the work: Starlink carries
data, Starmind processes it, with results returned to Earth over
Starlink's laser mesh \citep{spacex_starmind_2026}. On the second-quarter earnings call in August 2026 Musk said
SpaceX would build exclusively on Nvidia's Vera Rubin architecture and
expected to begin launching Starmind satellites in 2027, with the stated
aim of untethering xAI's growth from Earth's grid, land and cooling
constraints
\citep{space_exploration_technologies_corp_second_2026}. In a technical response filed with
the FCC in September 2026 SpaceX stated that each Starmind satellite
could weigh up to 4,000~kg and in October 2026 it published a Space Safety page stating that it plans to
operate up to 100,000 Starlink satellites and up to one million Starmind
satellites, flown in tightly packed clusters of roughly ten acting as a
single compute unit
\citep{space_exploration_holdings_llc_application_2026,spacex_starmind_2026}. This would be a significant expansion of the broadband network layered under a compute
network bigger than Starlink today. Taken together, one
million satellites at up to 4,000~kg each would place around four million
tonnes in \gls{leo}, more than two hundred times the mass of every
active satellite today, in the same shells where Starlink already
performs around a thousand avoidance manoeuvres a day
(\cref{sec:power-existing-ai}).
The application was contested throughout. The American Astronomical Society
petitioned to deny it in March 2026, arguing that it threatened
federally funded astronomy, and the FCC received almost 1,500 public
comments
\citep{american_astronomical_society_policy_2026}; Amazon's Kuiper Systems filed its own
petition to deny the same day
\citep{kuiper_systems_llc_petition_2026}; SpaceX's consolidated opposition
 committed to brightness mitigation as a design
criterion
\citep{space_exploration_holdings_llc_consolidated_2026}; and in July 2026 a coalition of
environmental and scientific organisations represented by Earthjustice
petitioned the FCC to require a programmatic environmental impact
statement for all orbital data-centre applications
\citep{earthjustice_petition_2026}. However, the authorisation set all of these aside. The only check on a million-satellite filing was one national regulator, and it granted the licence without an environmental review.
Other companies are putting \gls{ai} hardware in orbit, but only SpaceX is
combining a filed constellation of this size with ownership
of launch. Starcloud launched the first satellite to train a language
model in orbit in November 2025 and has filed for 88,000 satellites;
Axiom placed two data-centre nodes on the ISS in January 2026;
Google\textquotesingle s Project Suncatcher flew a prototype with Planet
Labs in October 2026 \citep{google_suncatcher}; Blue Origin has filed for up to 51,600 satellites but has none in orbit; and China\textquotesingle s Three-Body Computing
Constellation has launched twelve satellites towards a planned 2,800
(\cref{tab:power-ai-hardware-in-orbit}). Every one of these except Blue
Origin and China reaches orbit on a SpaceX rocket. SpaceX itself has no
\gls{ai} hardware in orbit yet but it has the largest filing and now the
largest authorisation, and the launch capacity the others depend on.

\subsubsection{Entities with AI hardware in orbit}
\Cref{tab:power-ai-hardware-in-orbit} compares the main companies and states that have \gls{ai} hardware in orbit or have announced it; smaller Indian projects are discussed in \cref{sec:power-gs-india}. For each one it lists what is already flying, which chips it uses, how large the planned constellation is, and whether the operator can launch its own satellites.

\begin{longtable}[]{|
  >{\raggedright\arraybackslash\hspace{0pt}}p{(\columnwidth - 10\tabcolsep - 6\arrayrulewidth) * \real{0.2079}}|
  >{\raggedright\arraybackslash\hspace{0pt}}p{(\columnwidth - 10\tabcolsep - 6\arrayrulewidth) * \real{0.2801}}|
  >{\raggedright\arraybackslash\hspace{0pt}}p{(\columnwidth - 10\tabcolsep - 6\arrayrulewidth) * \real{0.1512}}|
  >{\raggedright\arraybackslash\hspace{0pt}}p{(\columnwidth - 10\tabcolsep - 6\arrayrulewidth) * \real{0.2302}}|
  >{\raggedright\arraybackslash\hspace{0pt}}p{(\columnwidth - 10\tabcolsep - 6\arrayrulewidth) * \real{0.1306}}|}
\hline
\begin{minipage}[t]{\linewidth}\raggedright\bfseries\hspace{0pt}\ignorespaces
\textbf{Operator}
\end{minipage} & \begin{minipage}[t]{\linewidth}\raggedright\bfseries\hspace{0pt}\ignorespaces
\textbf{Hardware in orbit (Nov 2026)}
\end{minipage} & \begin{minipage}[t]{\linewidth}\raggedright\bfseries\hspace{0pt}\ignorespaces
\textbf{Chips}
\end{minipage} & \begin{minipage}[t]{\linewidth}\raggedright\bfseries\hspace{0pt}\ignorespaces
\textbf{Filed or planned constellation}
\end{minipage} & \begin{minipage}[t]{\linewidth}\raggedright\bfseries\hspace{0pt}\ignorespaces
\textbf{Owns launch?}
\end{minipage} \\ \hline
\endhead
\endlastfoot

Starcloud (US) & Starcloud-1, 60 kg, launched 2 Nov 2025; first LLM trained in orbit;
 & Nvidia H100, Blackwell next & 88,000 satellites (FCC filing, Feb 2026) & No (flies on SpaceX) \\ \hline
Axiom Space (US) & Two data-centre nodes, Jan 2026 & Custom & ISS node 2027 & No \\ \hline

Google Project Suncatcher (US) & Prototype launched 1 Oct 2026 on a Falcon 9, with Planet Labs \citep{google_suncatcher} & 4 Trillium TPUs, \textasciitilde1 kW & 81-satellite clusters; two more prototypes by early 2027 & No (flies on SpaceX) \\ \hline
Blue Origin Project Sunrise (US) & None & TBD & Up to 51,600 satellites (filing) & Yes (New Glenn) \\ \hline
China Three-Body Computing Constellation & 12 satellites launched & Chinese \gls{ai} chips & 2,800 by 2030 & State launch \\ \hline
SpaceX / xAI (US) & None; AI1 is a design & Nvidia Vera Rubin (sole supplier, Aug 2026); & Up to 1,000,000 (FCC authorization, Nov 2026) & Yes (Falcon 9, Starship) \\ \hline

\noalign{\vspace{6pt}}\caption{Entities with AI hardware in orbit (November 2026). The chips and how radiation affects them are described in \cref{app:hardware,app:radiation}.}\label{tab:power-ai-hardware-in-orbit}
\end{longtable}

Within a calendar
year, a single company applied for, designed, named, found hardware for,
and was licensed to build a constellation significantly larger than
everything now in orbit, on rockets it owns, carrying chips it plans to
make itself at the Terafab plant announced in August 2026
\citep{office_of_the_texas_governor_governor_2026}, running models from an
\gls{ai} developer it has absorbed, and
linked through a broadband network it already dominates. Every stage of
that chain sits inside one corporate group, and the voting control of
that group sits with one person (\cref{sec:starlink_background}). The
only external check on the whole sequence was one national regulator,
which declined an environmental review, and dismissed every petition.
Nothing about the \gls{ai} that will run on the satellites was assessed at
all, because no rule requires it (\cref{sec:loss-how-technical-elements-affect}).

\subsection{AI, Space and Sovereignty: Developing Countries}\label{sec:power-space-sovereignty-developing-countries}

This subsection examines how the concentration of AI-enabled space infrastructure affects countries that rely on it but have limited control over it, many of them in the Global South.\footnote{Global South is used as a broad political and economic descriptor for countries that have historically occupied less powerful positions within global political and economic structures. The term is not strictly geographic and does not imply a homogeneous group of states \citep{dados_global_2012}.} These countries may benefit from increasingly sophisticated space-enabled services while having little say in how those services are developed, operated or governed. The analysis draws on complementary concepts from international relations. Dependency theory examines how unequal economic and technological relationships can persist even as developing countries gain access to new capabilities, particularly when higher-value activities remain concentrated elsewhere \citep{frank_development_1966,cardoso_dependency_1979}. Structural power concerns the ability to shape the rules, institutions and technological frameworks within which other actors operate \citep{strange_states_1988}. Weaponised interdependence explains how actors controlling central nodes in international networks can exploit those positions for surveillance, coercion or political leverage \citep{farrell_weaponized_2019}. Together, these perspectives help distinguish between related dimensions of dependence: reliance on foreign infrastructure and services, limited control over the economic value generated from space-derived data, and constrained influence over the rules governing access and operation. The subsection first examines the mechanisms of dependence before turning to the cases of Africa, Brazil and India. These cases illustrate different responses to concentrated space power, ranging from regulation and regional cooperation to diversification and domestic capability-building. While they cannot capture the full diversity of the Global South, they show how different levels of capability shape the options available to states seeking greater control over space infrastructure. The case selection is discussed in \cref{app:power-global-south}.

\subsubsection{Mechanisms of AI-Enabled Dependence}\label{sec:power-gs-dependence}
Dependence on foreign space infrastructure predates AI: developing countries have long relied on external providers for satellite launches, telecommunications and \gls{eo} services. However, AI introduces additional layers of dependence by shifting critical functions, including data interpretation, network optimisation and operational decision-making, into computational systems that dependent states may neither own nor fully understand. This creates several related vulnerabilities: greater reliance on proprietary models and processing infrastructure, higher technical and institutional costs of switching providers, and reduced visibility into automated decisions affecting essential services. The first two are closely linked. When public agencies incorporate externally developed AI models into agricultural planning, disaster response or security operations, these dependencies can become more difficult to reverse. Changing providers may require rebuilding data pipelines, adapting existing workflows, retraining personnel and validating replacement models. Where domestic technical expertise and computing capacity are limited, these costs can restrict the practical ability to pursue alternative arrangements \citep{crawford_atlas_2021,pohle_digital_2020}. Even where states retain formal authority over policy decisions, their ability to evaluate, challenge or replace the analytical systems informing those decisions may be constrained. The third concerns oversight. \citep{farrell_weaponized_2019} distinguish between the ``panopticon effect'', through which control over central network nodes enables information gathering, and the ``chokepoint effect'', through which such control can restrict access or impose costs on dependent actors. AI-enabled network management could make these forms of control more granular. As \cref{tab:power-throttling-manual-vs-ai} shows, service could be selectively reduced for particular users without interrupting the wider network, and such degradation could be difficult to distinguish from congestion or technical faults. States may therefore remain responsible for the security and continuity of critical services within their territories while lacking the information necessary to determine how those services are being managed. AI-enabled network management does not inherently imply deliberate manipulation, but it could increase information asymmetries between infrastructure providers and the states that depend on them. Beyond these vulnerabilities, technological concentration can shape the rules under which space infrastructure is developed and used. Emerging initiatives, including the U.S.-led Artemis Accords and China's \gls{ilrs}, provide additional frameworks through which states pursue cooperation and influence the organisation of future space activities \citep{nasa_artemis_2026,international_lunar_research_station}.\footnote{The Artemis Accords are a U.S.-led, non-binding framework established in 2020 that sets principles for international cooperation in civil space activities. The \gls{ilrs} is a China-led initiative, developed in partnership with Russia and other participants, that seeks to establish a scientific research base on or around the Moon. Both initiatives are often viewed as competing approaches to the governance and organisation of future space exploration \citep{nasa_artemis_2026,international_lunar_research_station}.} Countries with limited technological capabilities may participate in these initiatives without exercising comparable influence over their design or implementation. Similarly, developing countries constitute much of the membership of \gls{copuos} and the \gls{itu}, yet broader participation does not necessarily translate into greater influence over outcomes, particularly where consensus becomes increasingly difficult to achieve \citep{martinez_copuos_2026}. External concentration can also have domestic political consequences. In states with weak institutional checks and balances, imported surveillance technologies and centrally managed communications infrastructure may expand the capacity of governing elites to monitor populations or restrict access to information. \Cref{tab:power-dependency-levels} summarises these relationships, showing how control over AI-enabled space infrastructure is concentrated at the state and industry levels, while the resulting dependencies affect countries with limited influence over its operation.

\begin{table}[htbp]
\centering
\renewcommand{\arraystretch}{1.25}
\begin{tabularx}{\linewidth}{|>{\raggedright\arraybackslash}p{2.6cm}|>{\raggedright\arraybackslash}X|>{\raggedright\arraybackslash}X|>{\raggedright\arraybackslash}X|}
\hline
 & \textbf{State level} & \textbf{Industry level} & \textbf{Dependency level} \\
\hline
\textbf{Main actors} & United States and China & SpaceX / Starlink & Global South and dependent states \\
\hline
\textbf{Key figure} & 5 of 2,587 national AI policy initiatives (94 governments) mention space & $\sim$70\% of active satellites in low Earth orbit belong to Starlink (2024 to 2026) & 69 African satellites launched in total, 65 of them by 18 individual countries \\
\hline
\textbf{Sources of power or exposure} &
\textbullet~AI-enabled military space capabilities\newline
\textbullet~Civil space programmes\newline
\textbullet~Capacity to shape international norms &
\textbullet~Launch capability\newline
\textbullet~Satellite infrastructure\newline
\textbullet~Communications networks\newline
\textbullet~AI-enabled operational systems &
\textbullet~Reliance on external providers\newline
\textbullet~Limited influence over rules and standards\newline
\textbullet~Exposure to corporate and geopolitical decisions \\
\hline
\textbf{Effect of AI} &
\textbullet~AI integrated into military and civil satellites\newline
\textbullet~Faster, more automated decisions &
\textbullet~Autonomous constellation operations\newline
\textbullet~AI-managed routing, capacity and orbital compute &
\textbullet~Lock-in to foreign-hosted AI models\newline
\textbullet~Selective, hard-to-attribute denial\newline
\textbullet~Value of data captured abroad \\
\hline
\textbf{In practice} & The US acknowledges for the first time that it has deployed weapons in space (2026) \citep{catalini_us_2026} & Starlink coverage in Ukraine decided by the company, with no treaty, regulator or court involved (2022) (\cref{sec:power-industry}) & Brazil's Supreme Court freezes Starlink's accounts; Brazil's state telecom signs with China's SpaceSail (2024) \citep{al_jazeera_brazil_2024,capacity_analysis_2024} \\
\hline
\textbf{Governance challenge} & Weak and fragmented international regulation & Limited oversight of private actors & Asymmetric voice in international governance \\
\hline
\end{tabularx}
\caption{Power over AI-enabled space infrastructure concentrates at the
state and industry levels, while its consequences are felt most at the
dependency level. Sources: \citep{oecd_space_2026,bennett_holding_2026,vecchi_privatization_2026,farrell_weaponized_2019}. Key figures: national AI policy
initiatives from the keyword search in \cref{sec:power_not_integrated} \citep{oecd_oecdai_nodate}; Starlink's share of low Earth orbit from
\cref{fig:power-leo-operators}; African satellites from
\citep{space_in_africa_how_2026}.}
\label{tab:power-dependency-levels}
\end{table}

\subsubsection{Africa: dependency and early pushback}\label{sec:power-gs-africa}
Despite growing domestic space programmes and the launch of the African Space Agency in 2025 \citep{space_in_africa_african_2025}, most African countries continue to rely on external providers for some combination of satellite launches, connectivity and \gls{eo} services. Dependence on foreign imagery and bandwidth can be costly, while access to services may be delayed or restricted \citep{lahiri_african_2026}. In the absence of independent satellite infrastructure, national licensing regimes provide one means of exercising authority over foreign operators. For example, South Africa's ownership requirements for telecommunications licences have constrained Starlink's market entry, while Namibia rejected the company's licence application in 2026 \citep{africanews_starlink_2026}. Such measures demonstrate that states retain the ability to regulate access to their domestic markets, even when they lack comparable technological capabilities \citep{adams_borders_2026}. However, licensing offers only partial control. A state may possess formal regulatory authority without the technical means to verify whether service provision complies with its requirements. This gap would widen if the provider's network were managed by \gls{ai}, because selective reductions in service would be harder to detect (\cref{tab:power-throttling-manual-vs-ai}). Regulatory restrictions also involve trade-offs. Excluding foreign providers may preserve bargaining leverage but can delay connectivity improvements for underserved communities where alternatives remain limited. African countries are also navigating growing competition between major space powers. Senegal's participation in both the Artemis Accords and China's \gls{ilrs} \citep{ben_moussa_hardware_2025} illustrates a form of hedging: maintaining relationships with competing powers to preserve diplomatic flexibility and avoid excessive dependence on either \citep{cheng-chwee_essence_2008}. Continental cooperation offers another potential response. The African Space Agency may help coordinate national priorities, pool resources and strengthen the region's position in negotiations with external partners \citep{space_in_africa_african_2025}. In the near term, collective negotiation over licensing, service transparency and technical access may offer a more achievable route to greater autonomy than independent ownership of complete satellite systems.

\subsubsection{Brazil: hedging between providers}\label{sec:power-gs-brazil}
Brazil illustrates a different response to concentrated space power, combining established domestic capabilities with strategic partnerships across competing geopolitical blocs. It has developed substantial capabilities in \gls{eo} and environmental monitoring, particularly through the \gls{inpe}. \gls{inpe}'s \gls{deter}, which tracks forest cover changes in near real time across the Amazon \citep{national_institute_for_space_research_inpe_real-time_nodate}, illustrates the strategic importance of maintaining domestic capacity to interpret satellite data and generate information relevant to national policy. Brazil's experience also highlights both the reach and the limits of national regulatory authority when critical infrastructure is operated by foreign companies. In August 2024, Justice Alexandre de Moraes froze Starlink's accounts in Brazil. The order arose not from Starlink's own conduct but from a dispute with X, Elon Musk's social media platform, which had failed to comply with court orders to block certain accounts and had no legal representative in the country. Starlink objected that it had been denied due process and said it would challenge the order \citep{al_jazeera_brazil_2024}. It initially refused to block access to X before complying \citep{reuters_starlink_2024}. The freeze was lifted in September after the court had around USD 3.3 million transferred from the two companies' accounts to settle X's fines \citep{kolodny_brazil_2024}. Unlike the Ukraine case discussed in \cref{sec:power-industry}, where decisions concerning service provision occurred largely outside formal state oversight, Brazilian authorities exercised jurisdiction over the company's local operations \citep{bennett_holding_2026}. However, the episode shows a distinction between the ability to enforce legal requirements against a provider and the ability to directly control its technical infrastructure. A national court can impose sanctions and compel compliance through legal mechanisms, but operational control of the satellite network remains with the private provider. As network routing and capacity allocation become more automated (\cref{sec:cyber-system}), this distinction could become more consequential. Brazil has also sought to preserve strategic flexibility by maintaining relationships with multiple space powers. In November 2024, the state telecommunications company Telebras signed an agreement with China's SpaceSail \citep{capacity_analysis_2024}, while Brazil was the first South American country to sign the Artemis Accords in 2021 \citep{shea_brazil_2021}. Moving between foreign providers may reduce dependence on any one company or state without fundamentally changing the distribution of technological control. Brazil's experience suggests that strategic autonomy depends on both the availability of competing providers and the development of domestic capabilities to assess, integrate and govern their services.

\subsubsection{India: building an alternative}\label{sec:power-gs-india}
India offers a contrasting case in which strategic autonomy is pursued through substantial domestic capability-building alongside international partnerships \citep{cogo_morales_indias_2025}, including its signing of the Artemis Accords in 2023 \citep{nasa_artemis_2026}. Among the cases examined, India has developed the most extensive domestic space ecosystem. Through the \gls{isro} and a growing commercial sector, it has established capabilities in satellite manufacturing, launch services, \gls{eo} and data processing. Recent commercial initiatives suggest that India is seeking to extend this autonomy into AI-enabled space infrastructure \citep{sarkar_hyderabad_2026}. In May 2026, the Indian companies Pixxel and Sarvam announced Pathfinder, a proposed satellite designed to run Indian-developed AI models in orbit using data-centre-class GPUs, reducing reliance on external cloud processing infrastructure \citep{chambers_pixxel_2026,gandharv_pixxel_2026}. Domestic control over models and processing infrastructure could reduce dependence on foreign providers for some high-value analytical functions. However, announced projects should be distinguished from operationally demonstrated capabilities. Even where domestic AI and satellite capabilities expand, dependence can persist at other points in the supply chain. Pathfinder's GPUs are reportedly made by the US company Nvidia \citep{chambers_pixxel_2026}. Similarly, MOI-1, an orbital AI computing satellite built by the Indian start-up TakeMe2Space, was lost in January 2026 when India's own \gls{pslv} failed \citep{sriram_indias_2026}. Its replacement, which also uses Nvidia processors, launched on a SpaceX rideshare mission in October \citep{mehak_indian_2026,sarkar_hyderabad_2026}. India's expanding capabilities could help diversify the international space economy, but if other developing countries come to rely heavily on its infrastructure or analytical services, the same concentration of power could re-emerge around a new centre.

\subsubsection{Extractivism and data}\label{sec:power-gs-extractivism}
Developing economies have historically supplied raw materials, while much of the associated economic value has been captured elsewhere \citep{couldry_data_2019}. AI-enabled space systems risk reproducing elements of this pattern, as countries provide territory, data and markets while the infrastructure and analytical capabilities needed to generate higher-value products remain concentrated abroad \citep{feen_empire_2026,vecchi_privatization_2026}. This dynamic has parallels with what \citep{couldry_data_2019} describe as data colonialism. Access to satellite imagery, however, is only part of the inequality, as public missions such as Landsat and Sentinel already make substantial \gls{eo} data freely available \citep{kalyan_kumar_artificial_2025}. The greater disparity often lies in the capacity to transform that data into economically valuable information. A study of \gls{eo} activities across Africa \citep{nakalembe_whose_2024} finds that the sector remains largely directed by non-African organisations, with limited local participation and leadership across the \gls{eo} pipeline. As a result, African countries may have access to data collected over their territories while still depending on foreign providers for the analytical products derived from it. Brazil's environmental monitoring and India's growing data-processing capabilities show how domestic capacity can narrow this gap, although both countries still rely on foreign providers for other parts of the supply chain.

\subsubsection{Implications for sovereignty and governance priorities}\label{sec:power-gs-conclusion}
Together, these cases suggest that sovereignty in AI-enabled space systems depends on more than infrastructure ownership or access to services. It also requires the capacity to scrutinise automated decisions, retain economic value from space-derived information and maintain credible alternatives to external providers. Without these, the distribution of risk may become increasingly unequal: countries with limited influence over the design and operation of these systems may nevertheless bear substantial consequences when they fail. The cases offer only a partial picture of developing countries' experiences. Further work could examine how these forms of dependence affect sovereignty in practice, including through closer study of service contracts, national regulation and a wider range of countries. With these limits in mind, three priorities emerge. First, greater transparency and auditability of automated service decisions could help dependent states assess whether critical infrastructure is being operated consistently with agreed conditions. This could include records of service interruptions, capacity allocation and changes to automated network management policies, subject to appropriate security protections. Second, international coordination over orbital and spectrum resources should account for the interests of later entrants, including developing countries seeking to establish domestic space capabilities. The principle of equitable access provides an existing foundation (\cref{app:power-global-south}). Third, regional cooperation and collective negotiation could strengthen the ability of developing countries to secure favourable service terms, technical transparency and opportunities for domestic capacity-building. These measures would leave the underlying concentration of AI-enabled space capabilities in place. They could, however, reduce the extent to which access to essential services requires the surrender of meaningful oversight or strategic choice.

\clearpage

\section{The Contested Orbit: Military Use of \gls{ai} on Satellites}\label{sec:military}

\begin{keyfindings}
\begin{itemize}
\item \gls{ai} malfunctions on \gls{c4isr} satellites that result in accidental collisions or the transmission of inaccurate sensor and early warning data could convince a nuclear weapons state that it is under attack, and push it to launch its 
nuclear weapons on warning. The risk is greatest where a warning cannot be confirmed by an independent sensor.

    \item An arms race could increase the risk of \gls{ai}-related malfunctions in \gls{c4isr} 
    satellites by driving both more advanced \gls{ai} capabilities and wider deployment 
    across satellite constellations.

    \item \gls{ai} capabilities on \gls{c4isr} satellites and the number of satellites with \gls{ai} 
    will increase due to emerging threats in space and broad space militarisation. 
    \gls{ai} capabilities will be necessary to counter certain threats because of ground-based satellite control limitations.

    \item In 2026 the United States declared that it has weapons in orbit. Space-based
    interceptors would need significant automation and very limited decision time,
    and once weapons are known to be in orbit, any unexplained manoeuvre, including
    one chosen by an \gls{ai}, can plausibly be read as hostile.
    \end{itemize}
\end{keyfindings}
This section examines the pathway to the most severe harm considered in this paper: an \gls{ai} malfunction on a military satellite that a nuclear-armed state reads as an attack. We first set out how space is becoming a contested domain (\cref{sec:military-risks-space-warfare}) and why \gls{ai} is likely to be added to \gls{c4isr} satellites (\cref{sec:military-c4isr-advantages}). We then analyse how an \gls{ai} malfunction could escalate (\cref{sec:military-catastrophic-risks-augmented-c4isr}), and how arms racing could make such malfunctions more likely (\cref{sec:military-arms-race-dynamics,sec:military-c4isr-arms-racing-deterrence}). We end with weapons in orbit, which became declared and funded in 2026 (\cref{sec:military-secret-declared-weapons-orbit}). Unlike \cref{sec:loss,sec:cyber}, this section does not use \gls{stpa}; it draws on open sources and on the literature on deterrence and escalation.

\subsection{Risks of space warfare}\label{sec:military-risks-space-warfare}

Several countries are expanding their military use of space and developing offensive counterspace capabilities \citep{ancona_astropolitics_2025, samson_2026_2026}. The \gls{uk}, for example, has announced a significant investment of capital for ``unlocking space'' for defence purposes
\citep{uk_government_uk_2026}. The European Commission's work programme includes an action plan for a European Space Shield \citep{space_shield}, with a similar proposal from Japan \citep{japan_ministry_of_defence_budget_2026} and the \gls{us}
\citep{samson_2026_2026}. The possibility of war-fighting in space has long informed \gls{us} military space policy \citep{lambakis_space_2022}. Recent developments indicate growing investment in offensive counterspace capabilities \citep{samson_2026_2026}. In September 2026, the \gls{us} publicly acknowledged the deployment of weapons in orbit. The nature and capabilities of these weapons remain undisclosed \citep{catalini_us_2026, liang_pentagon_2026}. Satellites are already being used for military purposes \citep{samson_2026_2026}, an example being where communications satellites provide crucial information for military planning \citep{punnala_navigating_2025,reichhold_beyond_2026}.
Space is becoming increasingly weaponised
\citep{grunert_space_2025,steer_outer_2023,ancona_astropolitics_2025}, rather
than simply militarised. Militarisation (which started decades ago) refers to the ``incorporation of space systems into military activity like surveillance, navigation, reconnaissance, and missile warning
functions''
\citep{khalid_strategic_2025}; whereas weaponisation (which is relatively new) refers to the
``deployment of offensive and defensive weaponry in or through space
with the intent to destroy or incapacitate targets''
\citep{khalid_strategic_2025}.
A number of powers (\gls{us}, Russia, India, and China) are known to be working on \gls{asat}, specifically designed to destroy and/or disable other satellites
\citep{durso_space_2026,oecd_space_2026,ancona_astropolitics_2025}. According to the \gls{oecd}~\citep{oecd_space_2026},
civil satellite systems remain vulnerable to malicious interference and physical damage. The \gls{un} General Assembly has called upon states to commit to refraining from destructive direct-ascent \glspl{asat}
\citep{united_nations_general_assembly_prevention_2023}, but
plans to create \glspl{asat} have proceeded nonetheless
\citep{durso_space_2026,samson_2026_2026,ancona_astropolitics_2025}. That said, there are a number of reasons that `hard kill' \glspl{asat} (those imagined to directly attack other space-assets) are less likely than `soft kill' approaches (such as implementing
system-wide cyberattacks) because `hard kill' strategies carry multiple disadvantages, such as causing the sudden hyperproliferation
of space debris, disruptive to everyone
\citep{steer_outer_2023}.

\subsection{\gls{c4isr} Satellite Advantages}
\label{sec:military-c4isr-advantages}

\begin{figure}
\centering
\includegraphics[width=\linewidth,keepaspectratio]{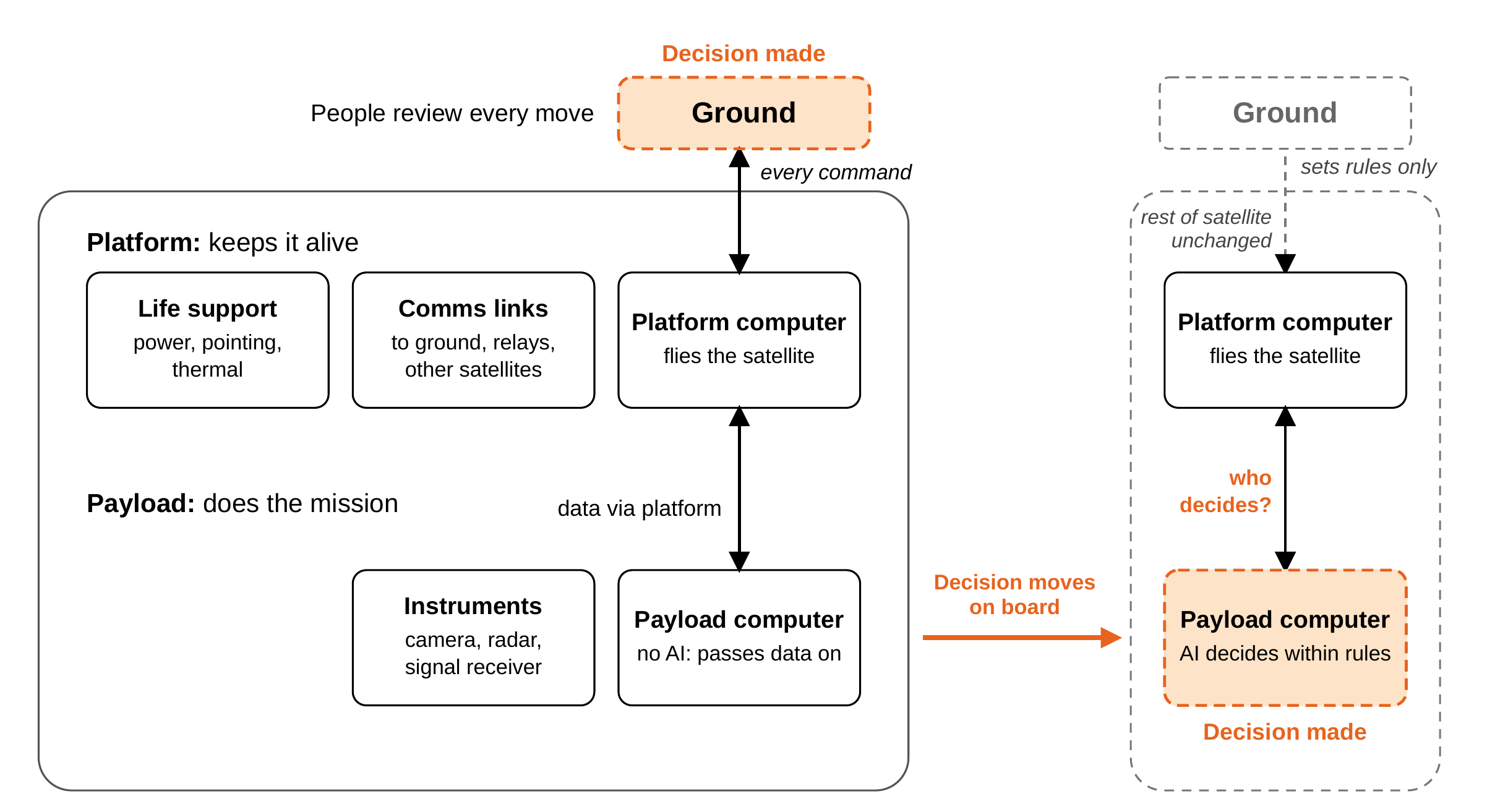}
\caption{Decision-making moves from the ground onto the satellite. In the
emerging architecture, the ground sets rules and an \gls{ai} payload computer decides
on board. Source: authors.}
\label{fig:military-decision-onboard}
\end{figure}

This section explains what \gls{c4isr} satellites do and why states are likely to add \gls{ai} to them. \gls{ai} will likely be incorporated into a growing number of military \gls{c4isr} satellites, not only by the \gls{us} but by many militaries, although cost means that the larger ones will do so at the greatest scale~\citep{noauthor_large_2023}. \gls{c4isr} satellites play a key role in national security and military operations~\citep{noauthor_c4isr_2026}. In brief, they can help soldiers on the battlefield, pilots, and other combat operations personnel by providing them with current targeting data, threat information, and enabling communications with other units and command. At the command level, \gls{c4isr} is key to prioritising resources, decision-making, communications and data exchange across commands and areas of operation separated by large distances, and for broad situational awareness. At the highest levels of government and military operations, \gls{c4isr} is essential for developing strategy, making urgent crisis-related decisions, and, critically, observing nuclear-weapons-possessing adversaries, offering early-warning of an attack and real-time information about nuclear weapons launches, and providing critical data to missile interceptors~\citep{raju_role_2023}. \gls{c4isr} satellites have been
present and of great utility since the space race's early years~\citep{taverney_evolution_2022} and these now offer every modern military (and even less developed militaries)
critical capabilities~\citep{raska_ai_2024}. The need for rapid decisions and actions might be necessary when satellites do not have a communication link to Earth (for example, if a country is not able to have a global ground-based space control network and/or effective space-based network, due to an accident, natural phenomenon such as a solar storm, or malicious action such as hacking~\citep{mathew_threat_2024}; see \cref{app:comms}). 
Three factors favour this integration. First, satellites face the adversarial threats discussed above. Second, in the coming years space systems in general and including \gls{c4isr} will become more numerous and complicated. In January 2026, Brookings cited an estimate of approximately 15,000 satellites in orbit and a projection of 100,000 by 2030 \citep{signe_ai_2026}. Moreover, many of these may be concentrated within narrow, specific orbits for mission and
performance reasons. Thus, space crowding alone necessitates measures
that have been, up until now, much less necessary. Third, much larger, interconnected constellations will, in many cases, have collaborative, network architectures rather than the earlier single-unit autonomous approach. These three factors: adversarial risk, space crowding, and networked
architectures combined are critical motivators for states and companies to integrate \gls{ai} systems into \gls{c4isr} satellites. In brief, and discussed in great detail below, \gls{ai} can offer \gls{c4isr} satellites redundancies, defences, and autonomy to deal with a range of malicious and unintentional threats \citep{dawson_war_2018,huynh_ai_2025,mathew_threat_2024}. Proposed applications include \gls{ai}-assisted satellite manoeuvring \citep{huynh_ai_2025} and automated software repair \citep{fan_automated_2023, zhang_systematic_2026}. Onboard \gls{ai} could also assist in prioritising data for transmission to Earth, given limited communications bandwidth \citep{bava_background_2025, signe_ai_2026}. Thus, across a range of challenges and threats, \gls{ai} offers significant benefits and rewards to states' \gls{c4isr} assets \citep{institutul_national_de_cercetare-dezvoltare_in_informatica__ici_bucuresti_romania_ai-centric_2023,thangavel_artificial_2024}.
Three developments suggest that decision-making is already starting to move from the ground onto satellites (\cref{app:comms,app:orbital-compute}). Figure~\ref{fig:military-decision-onboard} shows the emerging shift.
First, \gls{ai} is being tested to automate operations. Early examples come mostly from civil operators. In 2026, Planet's Pelican-4 satellite detected aircraft on board using an NVIDIA Jetson Orin. Planet describes the models as early-stage (80\% accuracy) and aims to cut ``the time to potential answers from hours to minutes'' \citep{planet2026}. Starlink satellites made nearly 50,000 collision-avoidance manoeuvres in the six months to May 2024 \citep{pultarova2024starlink}. 
Second, computing power is moving into orbit. \Cref{app:orbital-compute} describes plans for orbital data centres. If these go ahead, more processing and with it more decisions will take place off the ground.
Third, published analysis argues for moving some decisions on board. Writing in the Russian General Staff journal \textit{Military Thought} in 2023, Kovalev, Sotnik and Sotnik argue that combat spacecraft should be highly automated, perhaps even fully automatic, while retaining the capability for human intervention,
as reported by Stein~\citep{stein2026fpri}.
The EU \gls{ai} Act excludes systems insofar as they are used exclusively for military, defence or national security purposes \citep{european_parliament_regulation_2026}. 

\subsection{Catastrophic Risks from \gls{ai}-Augmented \gls{c4isr} Satellite Malfunctions}\label{sec:military-catastrophic-risks-augmented-c4isr}

Governments, especially major military powers, rely on \gls{c4isr} satellites
for a variety of tasks, missions, and strategic support, including
early warning. Most importantly for nuclear weapons states, \gls{c4isr} can
warn about a nuclear attack in progress. However, integrating \gls{ai} into 
\gls{c4isr} satellites is far from a risk-free endeavour. Indeed, the risks may 
be so significant that they outweigh the benefits. Crucially, the most 
catastrophic risk related to \gls{ai}-enabled \gls{c4isr} satellites is a series of 
incidents sparked by unintentional, non-malicious errors that result 
in major nuclear war. Historical accounts document failures in nuclear command and control \citep{schlosser_command_2013}. In a crisis, inaccurate satellite warning data could contribute to a mistaken assessment that an attack is under way \citep{wan_escalation_2024}. As discussed in further detail
below, the pressure of launching nuclear weapons against an adversary if
a state believes it is under nuclear attack is significant with
the decision time constricted to tens of minutes. \gls{ai}-caused failures and
malfunctions might compel a leader of a nuclear weapon state to
launch-on-warning, triggering their adversary(ies) to launch in
response~\citep{wan_escalation_2024}. The result could be a cataclysmic
global nuclear war that sees thousands of nuclear warheads detonated
around the world.\footnote{According to the Stockholm International Peace Research Institute~\citep{kristensen_6_2025}, approximately 2,100 deployed nuclear warheads were on high operational alert in January 2025.} 

\subsubsection{How the risk differs between nuclear-armed states}\label{sec:military-risk-by-state}

This risk is not the same for every nuclear weapons state. The \gls{us} guards against false alarms through dual phenomenology: an attack should be confirmed by two independent types of sensors, infrared satellites and ground-based radar, before it is treated as real \citep{barrett_false_2016}. For the United States, a single erroneous satellite report is therefore unlikely on its own to lead to nuclear use. Dual phenomenology does not, however, protect against errors that arise after the sensors, in the systems that process their data \citep{barrett_false_2016}, which is where an \gls{ai} would sit. Other states have less margin. Russia's ground-based early-warning radars have been targeted by Ukrainian drone strikes, and at least one radar at Armavir was damaged in May 2024 \citep{liang_ukraine_2024}. China operates both radars and space-based infrared satellites, but its early-warning counterstrike posture favours reaction speed and the fusion of data from different sensors over independent confirmation, and some Chinese analysts see \gls{ai} as a way to tell real from false alarms \citep{yang_experts_2026}. Fused verdicts make it harder to trace a detection back to a distinct sensor \citep{yang_experts_2026}, so if satellite and radar data pass through the same \gls{ai}, one error in that \gls{ai} affects both. Where independent confirmation is missing, degraded or merged into a single \gls{ai} system, an \gls{ai} error on an early-warning satellite carries more weight in a launch decision. India and Pakistan face the shortest timelines, with missile flight times between them of three to five minutes, but neither yet relies on a comprehensive space-based infrared warning system \citep{khawaja_danger_2026}; for them, the risk discussed here would grow as such systems are introduced.

\subsubsection{How \gls{ai} on \gls{c4isr} satellites could fail}\label{sec:military-ai-failure}
Plans and policies to install and integrate \gls{ai} into \gls{c4isr} satellites are
intended to deal with emerging malicious threats, increasingly crowded
orbital areas~\citep{dawson_war_2018}, relay delays and coverage
gaps between Earth communication systems and satellites~\citep{noauthor_large_2023}, and insufficient space-to-Earth
bandwidth for massive amounts of data~\citep{signe_ai_2026}.
In \cref{sec:military}, \gls{ai} systems embedded into \gls{c4isr} satellites refer to \gls{ai}
systems that can operate independently of any Earth-based control or
initiation to make rapid, mission-essential and survivability decisions.
Other \gls{ai} aspects may vary satellite-to-satellite and system-to-system,
and may evolve over time. Some \gls{ai} systems may have limited control
capabilities while others might have broad and extensive authorities.
Planners and designers will determine the best configuration based on a
number of factors, and this section can inform them of the risks
involved in integrating \gls{ai} into \gls{c4isr} satellites. \gls{ai} integration into \gls{c4isr} systems poses substantial risks that at worst, due to an unintended initiation of escalatory decisions and actions caused by an \gls{ai} malfunction such as collisions with space-based early warning systems or transmission of inaccurate data, could lead to diplomatic disputes and armed conflict. Less massively destructive but still of concern are \gls{ai}-caused accidents in outer space that could lead
to increased diplomatic tensions and disputes between states. Risks from \gls{ai} integration into \gls{c4isr} satellites are rooted in many of the weaknesses of \gls{ai} such as: unpredictability, uncertainty due to insufficient testing, overly high human confidence in \gls{ai}, and the
potential for malicious actors to perform actions that might indicate a
first-strike attack. \cref{tab:military-ai-defences} suggests possible pathways from threat to \gls{ai}-controlled
defences that may lead to errors or malfunctions. The table is 
based on a holistic understanding and knowledge of space threats, satellite
defences, and potential \gls{ai} capabilities on \gls{c4isr} satellites. Some of these
threats and capabilities are covered elsewhere in this paper. One of the understated risks of integrating \gls{ai} into existing \gls{c4isr}
satellites, whether as upgrades to existing satellites or inserting
\gls{ai}-enabled satellites into broader systems, is the systemic reliability
of the systems. Testing an \gls{ai} on a single satellite or class of
satellites is not likely to be sufficient. The \gls{ai} and the satellites
into which they are integrated will likely be a part of a broader system
of systems. This increases risks related to compatibility, reliability,
and even human performance and interfaces~\citep{noauthor_c4isr_nodate,egeli_space--space_2021}.
Thus, while an \gls{ai} may pass all tests and experiments made on any single
system, it may not function properly across the wider system of systems (which might include other AIs for decision-making, targeting, weapon systems controls, and other functions), and may thus be subject to the errors described above. At the same time, due to a combination of normative pressures and
self-interest, space has not yet become a \emph{kinetic} battleground
despite its importance. States and non-state actors who might have
sought to degrade adversaries' military space capabilities such as the
Afghan Taliban, Islamic State, Houthis, or Iran have, to this date,
lacked the capability to kinetically strike their adversaries' \gls{c4isr}
satellites. Major states that have or could have developed anti-space
kinetic capabilities have opted not to employ these to-date due to
rational concerns about unintended secondary effects and retaliation in
space that would result in their own, necessary systems being degraded or destroyed~\citep{bingen_extending_2025}.

\subsection{Arms race dynamics}\label{sec:military-arms-race-dynamics}
This section asks whether the competition over \gls{ai} and space can be compared with the nuclear arms race, and what that means for stability. Numerous analysts have compared the \gls{us}-China race towards \gls{ai} dominance
(perhaps superintelligence \citep{cappelen_ai_2025}) as having similar dynamics to the \gls{us}-Soviet
nuclear arms race from the twentieth century
\citep{hatz_nuclear_2026,yuan_world_2026}.
Other analysts disagree with this analogy, pushing back on the idea that
the nuclear arms analogy is useful or appropriate in the \gls{ai} development
race
\citep{horowitz_nuclear_2025,laroche_trouble_2026}. However, the nuclear analogy is still quite relevant
on a slightly different topic: where power in space would be decided by
the sheer numbers of war machines in orbit (paralleling the nuclear arms
race, where competing numbers of nuclear warheads determined the power
balance \citep{tsaganea_tension_2011,yuan_world_2026,rovelli_85_2026,ancona_astropolitics_2025}). The
\gls{un} has specifically called for countries to not participate in military
arms races in space \citep{united_nations_general_assembly_prevention_2023}, but their resolution is non-binding. Although
many countries are involved in the space economy, international codes of
conduct are difficult to establish because there is nothing stopping the
biggest players from acting in their own self-interest
\citep{steer_who_2020}.
The worrisome aspect of weaponisation is that it sets the stage for a new era of unpredictability
\citep{khalid_strategic_2025}:
in the regulatory vacuum of \gls{leo} (a non-proprietary space),
we might see the instantiation of arms-race dynamics because one space actor may ``fear the other will shoot first, prompting preemptive
action'' \citep{khalid_strategic_2025}. If orbit becomes a place of hypervigilant suspicion,
then real crises become more likely
\citep{khalid_strategic_2025}.

\begin{longtable}[]{|
  >{\raggedright\arraybackslash\hspace{0pt}}p{(\columnwidth - 10\tabcolsep - 6\arrayrulewidth) * \real{0.1503}}|
  >{\raggedright\arraybackslash\hspace{0pt}}p{(\columnwidth - 10\tabcolsep - 6\arrayrulewidth) * \real{0.2179}}|
  >{\raggedright\arraybackslash\hspace{0pt}}p{(\columnwidth - 10\tabcolsep - 6\arrayrulewidth) * \real{0.2078}}|
  >{\raggedright\arraybackslash\hspace{0pt}}p{(\columnwidth - 10\tabcolsep - 6\arrayrulewidth) * \real{0.1757}}|
  >{\raggedright\arraybackslash\hspace{0pt}}p{(\columnwidth - 10\tabcolsep - 6\arrayrulewidth) * \real{0.2483}}|}
\hline
\begin{minipage}[t]{\linewidth}\raggedright\bfseries\hspace{0pt}\ignorespaces
Threat
\end{minipage} & \begin{minipage}[t]{\linewidth}\raggedright\bfseries\hspace{0pt}\ignorespaces
Intended Effect
\end{minipage} & \begin{minipage}[t]{\linewidth}\raggedright\bfseries\hspace{0pt}\ignorespaces
Defence tactics
\end{minipage} & \begin{minipage}[t]{\linewidth}\raggedright\bfseries\hspace{0pt}\ignorespaces
\gls{ai} component
\end{minipage} & \begin{minipage}[t]{\linewidth}\raggedright\bfseries\hspace{0pt}\ignorespaces
\gls{ai}-related risks
\end{minipage} \\ \hline
\endhead
\endlastfoot
Sensor blinding lasers (lowish wattage) & Blind and/or damage sensitive optics. Only relevant to satellites with
optics (imagery satellites) & Shutter (protect sensor); manoeuvre out of laser path; rotate away from
laser beam (maintaining position) & Detect potential threats (identify and track laser-capable satellites),
anticipate operation ~\citep{ministry_of_defence_critical_2025} & \gls{ai} could falsely decide that there is a threat, and close the satellite,
removing the IMINT/ISR capability and possibly reducing early warning. \\ \hline
Nuclear detonation in space (\cref{app:radiation}) & \gls{emp} to destroy or damage electronics; physical destruction & Repair damaged circuits; shift workload across the network. (No defence
against explosion) & \gls{ai} conducts software repairs; \gls{ai} determines how to reallocate resources
and shift work across the network~\citep{etsi_experiential_2024, noauthor_zero-touch_2026} & Software repairs or network reconfiguration could introduce errors or disrupt service.\\ \hline
Cyber Weapons & Seize control of the satellite; corrupt the satellite's data/software to
make it malfunction or unusable & Software reprogramming and repairing; temporary cessation of signal and data
reception & \gls{ai}-assisted software repair has been studied ~\citep{fan_automated_2023, zhang_systematic_2026}. & \gls{ai} repair might be faulty, corrupting the system resulting in errors. \\ \hline
Anti-satellite weapons & Physically destroy the satellite & Manoeuvre to evade the weapon & \gls{ai} will determine the weapon's trajectory and manoeuvre the satellite to
evade the incoming weapon &
\multirow[t]{3}{=}{\raggedright The manoeuvre might result in a collision with another satellite. The
detection could be erroneous, causing the manoeuvre to appear to be an
attack or otherwise a preventable accident with commensurate
repercussions.} \\* \cline{1-4}
High-powered laser & Damage or destroy the satellite & Manoeuvre out of the laser's path; rotate to expose the satellite's less
vulnerable areas & \gls{ai} determines defensive measure & \\* \cline{1-4}
Satellite snatching & Physically seize the satellite by another satellite or spacecraft to
either insert data, steal data, possess the satellite, or destroy the
satellite & Manoeuvre out of the attacking satellite's path & \gls{ai} will determine the necessary manoeuvres to evade the attacking
satellite. These may be complicated, elaborate, and continuous. & \\ \hline
\noalign{\vspace{6pt}}\caption{\gls{ai}-controlled defences will likely vary by the type of threat.
While the integration of \gls{ai} offers significant defensive advantages in
response time and autonomy, its inclusion could lead to errors,
malfunctions, and unintended consequences.}\label{tab:military-ai-defences}
\end{longtable}

\subsection{\gls{c4isr} \gls{ai} arms racing and deterrence}\label{sec:military-c4isr-arms-racing-deterrence}
\begin{figure}[htbp]
\centering
\includegraphics[width=\linewidth,keepaspectratio]{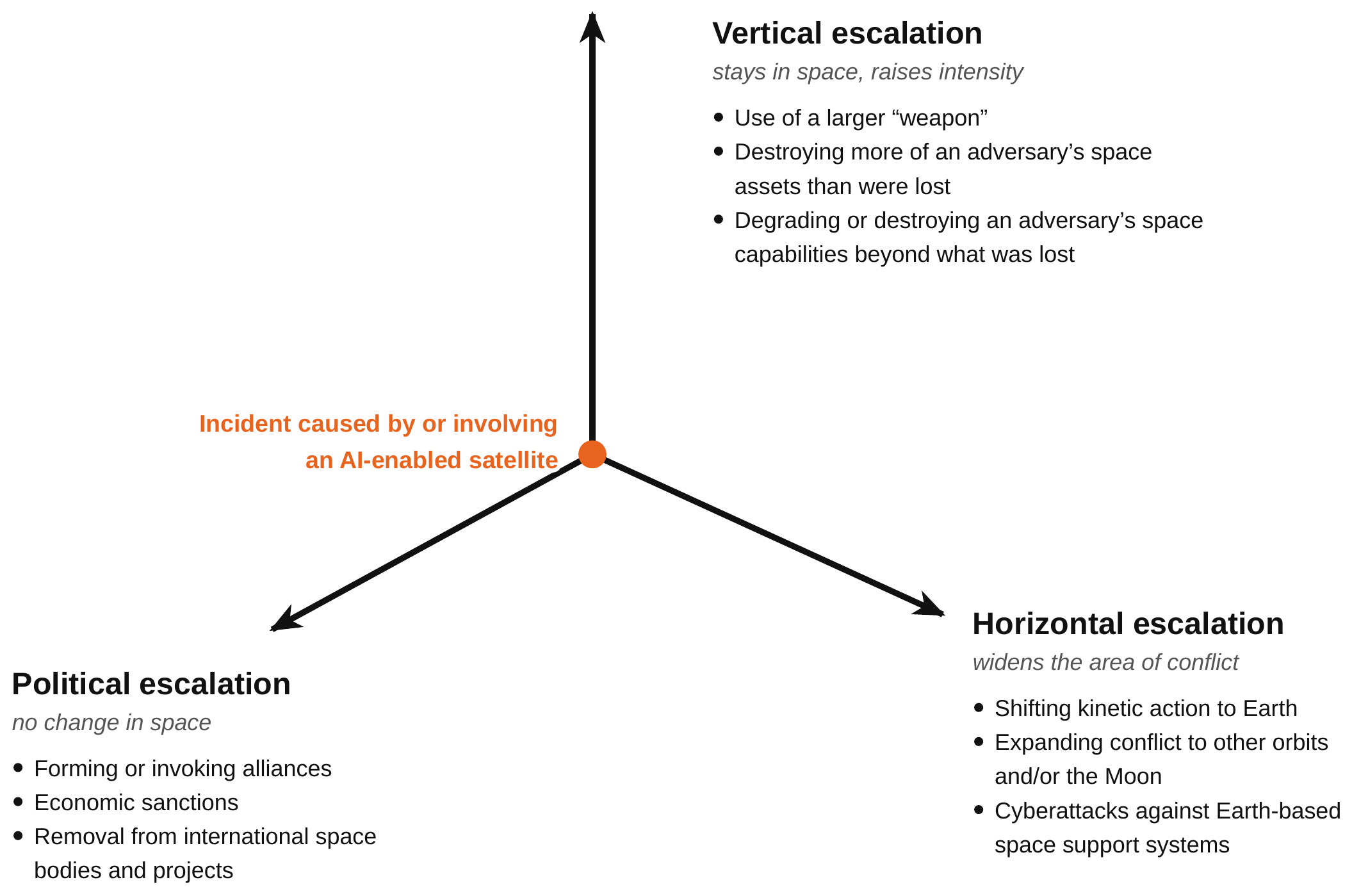}
\caption{Three dimensions of escalation following an incident involving
\gls{ai}-enabled satellites. Source: authors, based on \citep{morgan_dangerous_2008}.}
\label{fig:military-escalation-dimensions}
\end{figure}

We now turn from arms races in general to the \gls{ai} on \gls{c4isr} satellites. This section explains how such a race would differ from earlier ones, and how a malfunction could then lead to escalation. The dynamics of an \gls{ai} \gls{c4isr} arms race are complicated. \gls{c4isr} satellites are a system enabler rather than an
independent, kinetic ability (such as weapons-bearing satellites).
Nonetheless, purported claims of \gls{ai}'s efficacy in \gls{c4isr} satellites
supported by public statements and publicity, and maybe substantiated by
studies and experiments, might compel states to adopt \gls{ai} in \gls{c4isr}
satellites too rapidly and extensively, without consideration of
technical or systemic risks. A comparable historical example might be
the early deployment of tactical nuclear weapons in the Cold War's early years when weapons were deployed with insufficient security, minimal safeguards, and uncertain employment
authority~\citep{schlosser_command_2013}. Rapid acquisition and integration
of \gls{ai} into \gls{c4isr} satellites may especially occur if adversaries are doing so, because a state may fear that an adversary would gain a \gls{c4isr} advantage if it did not make comparable \gls{ai} \gls{c4isr} satellite integrations~\citep{glaser_security_1997,jervis_cooperation_1978,montgomery_breaking_2006}. A \gls{c4isr} satellite \gls{ai} arms race may unfold in a strikingly different way
than typical arms races~\citep{intriligator_economics_1993,glaser_when_2004,rider_just_2011}. First, the integration of \gls{ai} into \gls{c4isr}
satellites might not be resource intensive in the same way that the
satellites themselves are (design, manufacturing, and launch), or other
military capabilities, in that they have a high per-unit and total cost;
although the proportionate edge \gls{ai} cost (\cref{app:hardware}) might be higher for a small
satellite versus the traditional, larger \gls{c4isr}
satellites.\footnote{There is significant variation in the cost of a typical (non-edge \gls{ai}) satellite. The \gls{us} \gls{cbo} estimates that satellite production costs vary substantially by mission and orbit \citep{noauthor_large_2023}.} That is, \gls{c4isr} satellites without
integrated \gls{ai} may not be substantially less expensive. Second, the presence of \gls{ai} in and of itself may not pose the type of threat that, because of their kinetic destructive capability, more missiles, land,
sea, and air forces might. Instead, \gls{ai}'s destabilising effects will be rooted more in its unpredictability and error/malfunction potential rather than large forces facing one another in close proximity or
(perceived) first-strike advantages \citep{bratu_visionary_2025}. Space deterrence may be conceived as an effort to deter an adversary from attacking space assets, including \gls{c4isr} satellites, by ensuring
that the attacks will either not be successful and/or attacks will be too costly due to retaliation~\citep{flanagan_framework_2023}.\footnote{Miller suggests that space deterrence can also be conceptualised as occurring from three perspectives: within outer space (i.e.\ space vs.\ space), from Earth to space, and from space to Earth \citep{miller_preventing_2021}.}  Space deterrence, which is substantially based on \gls{c4isr} satellites, is a critical component of nuclear weapon states' nuclear weapons capabilities, especially those related to early warning~\citep{raju_role_2023}. Any neutralisation of nuclear \gls{c4isr} in space undermines retaliatory capability, and thus undermines deterrence. Any attacks or perceived attacks on the nuclear \gls{c4isr} (NC4ISR) systems might be perceived as the start of a nuclear first strike \citep{raju_role_2023, gaskell_impact_2026}. Escalation is ``an increase in the intensity or scope of conflict that crosses threshold(s) considered significant by one or more of the
participants'' \citep{morgan_dangerous_2008}. As \cref{fig:military-escalation-dimensions} shows, an
incident caused by or involving \gls{ai} \gls{c4isr} satellites could result in space-based escalation along three dimensions (although incidents may fall across multiple escalatory dimensions) \citep{morgan_dangerous_2008}.
The first is a political response (escalation) in which there is no
change to the status quo in space, but a party responds to an incident through political means such as forming or invoking an alliance against the adversary, sanctions, condemnation in world bodies, court claims, or other political penalties. The escalation could be horizontal, meaning that the escalation might go beyond the confines of the initial orbital area (\gls{leo}, \gls{meo}, \gls{geo}) to other orbital areas or beyond outer space to Earth. Vertical escalation would involve a response which stays limited to the dimension of the initial incident, in this case outer space.
Examples of escalation are endless because of the large number and wide variety of assets and potential targets on Earth, but they could include cyberattacks against land-based space control systems, limited air strikes, seizure of property (oil tankers, supply ships, etc.), or support for an adversary's enemies (proxy war).

As previously discussed, escalation and resulting armed conflict, including nuclear weapons employment, could occur due to \gls{ai}
malfunctions. These malfunctions could be manifested as hallucinations~\citep{sun_ai_2024}
that send a signal to \gls{c4isr} centres (including nuclear) or national
command authorities that an attack is under way; inaccurate data
generation that results in inaccurate targeting and battlefield decisions; a recognised loss of control that could degrade a nuclear
weapons state's ability to detect a nuclear attack, increasing their
sense of ``use-or-lose'' in any nuclear crisis situation; or unintended
or poorly executed satellite manoeuvres that result in a collision that could be
interpreted as an intended anti-satellite attack. As discussed elsewhere in this paper, these \gls{ai} malfunctions could be due to malicious attacks
including cyber attacks, secret loyalties, systemic failures, and
natural radiation~\citep{coelho_thinking_2026} (\cref{app:radiation,app:edge_ai}).
Alternatively, and this is beyond this paper's scope, any active
(kinetic) defences on \gls{ai} \gls{c4isr} satellites could result in an
unauthorised and unintended defensive action that strikes a satellite or crewed system~\citep{deyl_stalwarts_2026}. Indirect \gls{ai} \gls{c4isr} satellite malfunction-caused actions
include actions taken based on inaccurate or false data from the
satellites~\citep{wan_escalation_2024}.
The escalation may be immediate and short-term, such as a counterattack;
or it may be longer-term, such as the adversary's deployment of more
and/or new weapons in space, imposition of sanctions, or significant and
threatening military exercises. The challenge posed by the escalation
ladder is that while the initial impetus (in the case of an \gls{ai} \gls{c4isr}
satellite malfunction) might be unintentional, subsequent actions are
usually intentional but difficult to control by the nature of
escalation. The autonomy that \gls{ai} affords \gls{c4isr} satellites enables rapid
responses to threats and problems but this may also effectively remove
humans from satellite control decision-making processes, placing them
out-of-the-loop~\citep{signe_ai_2026}.
Another possibility related to \gls{ai} \gls{c4isr} satellites is that in a period
of tension, for example when states are already climbing the escalation
ladder due to an intentional incident, whether space-related or not, an
\gls{ai} \gls{c4isr} malfunction could further propel escalation (accidental
escalation). As stated above, this might result in an exchange of
nuclear weapons due to first strike instability or other reasons.
Understanding the escalatory risks is essential because escalation is
much easier than de-escalation~\citep{morgan_dangerous_2008}. Moreover,
escalation levels are often implicit rather than explicitly agreed,
meaning that one side might interpret a measure as much more escalatory
than the other intended, resulting in a significant response.\footnote{Adversaries are much more likely than non-adversaries to interpret genuine accidents as either being malicious and intended, or the fault of the adversary. Two examples are Chinese views of the mistaken \gls{us} bombing of the Chinese embassy in Belgrade in 1999 and the air collision between \gls{us} and Chinese military aircraft in 2001.}

\subsection{From secret to declared: weapons in orbit}\label{sec:military-secret-declared-weapons-orbit}
The previous sections concern satellites that support military operations. This section turns to weapons placed in orbit, because their presence makes it more likely that an unexpected manoeuvre is read as hostile. Weapons in orbit are not new. The Soviet Union deployed a fractional orbital bombardment system from 1968 and phased it out  in 1983 to comply with \gls{salt}~II
~\citep{FAS}, and it operated a co-orbital anti-satellite system that lapsed only after the collapse of the Soviet Union
\citep{SWF2023}. Arms control limited such weapons rather than
banning them. The \gls{ost} prohibits placing nuclear weapons or other weapons of mass destruction in orbit, but not conventional weapons \citep{noauthor_asw_nodate}, and the 1972 Interim Agreement committed each superpower not to interfere with the other's ``national technical means of verification'', chiefly reconnaissance satellites
\citep{noauthor_historical_nodate}. What changed in 2026 is that weapons in orbit became declared and funded (\cref{tab:military-weapons-in-orbit}). In April, the Space Force disclosed 20 agreements with 12 companies, worth up to USD 3.2 billion, to
develop space-based interceptors for the Golden Dome, with an initial capability to be demonstrated by 2028 \citep{noauthor_space_2026}. In September, Air Force Secretary Troy Meink stated that the United States
``has on-orbit space control weapons capable of defending the joint force against hostile adversary action'', without further detail \citep{liang_pentagon_2026}. Four countries, the Soviet Union/Russia, the United States, China and India, have carried out destructive anti-satellite tests \citep{samson_2026_2026}, and Russian military writers argue that Western commercial constellations, including Starlink, should be treated as primary targets for military destruction
\citep{stein2026fpri}. 

\subsubsection{\gls{ai} on weapons in orbit}\label{sec:military-ai-weapons-orbit}

Weapons in orbit face the same limits as the \gls{c4isr} satellites above: short contact windows with the ground and short timelines (\cref{app:comms}). Three cases show where \gls{ai} enters.

\textbf{Space-based interceptors.} A missile's boost phase lasts only a few minutes \citep{APS2025}, and detection, decision and launch all have to fit inside it. The Space Force states that missile defence ``must be integrated with Artificial Intelligence to counter the speed, maneuverability, and
lethality of the threats'' \citep{noauthor_space_2026}. The chair of the American Physical Society study warns that such a system would need significant automation and very limited decision time, raising the risk that interceptors are fired by mistake
\citep{lamb2026}. \Gls{us} policy requires autonomous weapon systems to allow ``appropriate levels of human judgment over the use of force'' \citep[\S~1.2(a)]{dod_autonomy_2023}, but in a window of a few minutes it is unclear what that judgement can amount to. This is the pattern found for ground operations in \cref{sec:loss-time-scale}: a human can formally approve each action and still not be in control.

\textbf{Co-orbital weapons.} These work by approaching a target
satellite, using the same rendezvous and proximity manoeuvres as
inspection and servicing \citep{samson_2026_2026}. The target can only
infer intent from behaviour. When Russia placed Cosmos 2576 in the same
orbit as a \gls{us} government satellite in 2024, the \gls{us} assessed it as ``likely a counterspace weapon'' and Russia denied it \citep{cosmos2576}. If such approaches are planned by \gls{ai}, the behaviour becomes harder to read, and a manoeuvre chosen for reasons no human set out can still look like the start of an attack.

\textbf{Commercial constellations near weapons.} Starlink already makes around a thousand autonomous collision-avoidance manoeuvres a day
(\cref{sec:power-existing-ai}). Once weapons are known to be in orbit, and commercial constellations are named as targets, any unexplained manoeuvre near a military satellite, by an \gls{ai} on either side, can plausibly be read as hostile. This is the route from an \gls{ai}
malfunction to escalation described in
\cref{sec:military-c4isr-arms-racing-deterrence}.

\begin{longtable}[]{|
  >{\raggedright\arraybackslash\hspace{0pt}}p{(\columnwidth - 4\tabcolsep - 3\arrayrulewidth) * \real{0.18}}|
  >{\raggedright\arraybackslash\hspace{0pt}}p{(\columnwidth - 4\tabcolsep - 3\arrayrulewidth) * \real{0.82}}|}
\hline
\begin{minipage}[t]{\linewidth}\raggedright\bfseries\hspace{0pt}\ignorespaces
Date
\end{minipage} & \begin{minipage}[t]{\linewidth}\raggedright\bfseries\hspace{0pt}\ignorespaces
Event
\end{minipage} \\ \hline
\endhead
\endlastfoot
Jan 1967 & \textbf{\Gls{ost}} \citep{noauthor_treaty_1967} signed\textbf{.} Article IV bans nuclear weapons and other weapons of mass destruction in orbit, and military bases, weapons testing and manoeuvres on celestial bodies. Conventional weapons in orbit are not banned \citep{noauthor_asw_nodate}. \\ \hline
1968--1983 & \textbf{Soviet fractional orbital bombardment system} deployed, then phased out in January 1983 to comply with \gls{salt}~II ~\citep{FAS} \\ \hline
May 1972 & \textbf{\Gls{salt}~I Interim Agreement.} Each side commits not to interfere with the other's ``national technical means of verification'' (Article V) \citep{noauthor_historical_nodate}. \\ \hline
Jan 2007 & \textbf{China destroys Fengyun-1C}, the worst debris-generating event in the history of spaceflight: 3,532 tracked pieces, most of them still in orbit \citep{samson_2026_2026}. \\ \hline
Dec 2019 & \textbf{\Gls{nato} declares space an operational domain} \citep{noauthor_london_nodate}. \\ \hline
Nov 2021 & \textbf{Russia destroys Cosmos 1408} with a direct-ascent missile, creating over 1,500 pieces of trackable debris \citep{noauthor_russian_2021}. \\ \hline
Feb 2022 & \textbf{Viasat KA-SAT cyberattack}, about one hour before Russia's invasion of Ukraine; attributed to Russia by the \gls{uk}, \gls{us} and EU in May 2022 \citep{fcdo_viasat_2022}. \\ \hline
Feb 2024 & \textbf{The \gls{us} states that Russia is developing a space-based anti-satellite capability} that would violate the \gls{ost} \citep{noauthor_press_nodate}. \\ \hline
May 2024 & \textbf{Cosmos 2576} placed in the same orbit as a \gls{us} government satellite; the \gls{us} calls it ``likely a counterspace weapon'' \citep{cosmos2576}. \\ \hline
Jan 2025 & \textbf{Executive Order 14186}, ``The Iron Dome for America'' (later Golden Dome), requires plans for space-based interceptors \citep{house_iron_2025}. \\ \hline
Apr 2026 & \textbf{Space-based interceptor agreements disclosed:} 20 agreements with 12 companies, worth up to USD 3.2 billion \citep{noauthor_space_2026}. \\ \hline
Sep 2026 & \textbf{The \gls{us} declares weapons in orbit.} Air Force Secretary Meink states that the \gls{us} has ``on-orbit space control weapons'' \citep{liang_pentagon_2026}. \\ \hline
Oct 2026 & \textbf{Reported Chinese space-based interceptor test.} Reuters reported that China's Shiyan-33 satellite fired a projectile at a missile launched from Earth, the first publicly known test of a space-based interceptor \citep{2026finalfrontier,Reuters2026}. \\ \hline
Nov 2026 & \textbf{Reported Russian nuclear-armed satellite.} German media reported an intelligence assessment that Russia could launch a nuclear-armed satellite in orbit by the end of the year \citep{defensenews_sputnik_2026}. A preprint estimates that a 1-Mt detonation at 500\,km would disable about 98\% of modelled \gls{leo} satellites within a week~\citep{petersen_nuclear_2026}. \\ \hline
2028 & \textbf{Planned demonstration} of \gls{us} initial space-based interceptor capability \citep{noauthor_space_2026}. \\ \hline
\noalign{\vspace{6pt}}\caption{Key events in the weaponisation of space, 1967--2028.}\label{tab:military-weapons-in-orbit}
\end{longtable}
\section{Conclusions}\label{sec:conclusions}

This paper asked how \gls{ai} changes the pathways to harm in satellite
systems, and addressed it for two audiences: \gls{ai} safety researchers,
for whom satellites offer a concrete system where human oversight can
fail, and space governance experts, for whom we map specific \gls{ai}
failure pathways onto existing rules. We analysed a Starlink-informed
megaconstellation, built from public documents, with \gls{stpa} for loss of
control and \gls{stpa}-Sec for deliberate attack
(\cref{sec:system,sec:loss,sec:cyber}). We then mapped the results onto
\gls{us} regulation (\cref{sec:loss-how-technical-elements-affect}) and
examined two wider consequences: the concentration of power over
\gls{ai}-enabled space infrastructure (\cref{sec:power}) and the military
use of \gls{ai} on satellites (\cref{sec:military}).

\subsection{Summary of findings}
This subsection summarises what each section found, in the order in which the sections appear.

\textbf{Loss of control.} To the best of our knowledge, this is the first
application of \gls{stpa} to a Starlink-informed megaconstellation. While
\gls{stpa} has been used to characterise how humans can lose control of an
\gls{ai} that is misaligned or deceptive \citep{barrett_stampstpa_2026}, here
the \gls{ai} is a controller in ground operations, added to reduce the human
bottleneck in collision avoidance, and control is lost over satellites rather than over the \gls{ai} itself. We find that the unsafe
control actions at the satellites stay the same, while the new ones in the
loop between operators and the \gls{ai} become new causes of the existing
ones. The type of \gls{ai}, from a narrow learned model to an agent, mainly
changes why errors occur and how easily operators catch them, whereas the
authority given to the \gls{ai} mainly sets how fast an error spreads.
Control can be lost with a human approving every command, if operators see
the constellation only through the \gls{ai}, and this does not require a
highly capable \gls{ai}. The time available to correct an error is set from
outside, by the next close approach. We propose six safeguards that act on
routing and authority rather than on the \gls{ai} itself
(\cref{sec:loss-safeguards}).

\textbf{Cyber vulnerabilities.} To the best of our knowledge, this is also
the first application of \gls{stpa}-Sec to a Starlink-informed
megaconstellation. We model a communications supervisory \gls{ai} added to
ground operations to coordinate satellite assignment, plan handovers and
set link capacity budgets. The analysis shows how a loss happens: a
specialised planner can calculate a feasible allocation and still produce
a plan that violates the operator's actual service obligations, or a valid
handover plan can arrive too late. \gls{ai} also helps the attacker, most
likely by reducing the time and specialist expertise an attack requires,
although this has not yet been measured. The resulting requirements
(\cref{tab:cyber-requirements}) do not rely on the \gls{ai} model alone:
independent validation of its plans, bounded autonomy and human escalation
outside the \gls{ai}. The two technical analyses meet where both \glspl{ai}
compete for the same satellites and contact windows
(\cref{sec:cyber-two-loops}).

\textbf{Regulation.} The principal regulatory challenge is not an absence
of applicable safety legislation, but that existing mechanisms for
demonstrating compliance do not transfer easily to \gls{ai}-enabled
operations. The \gls{us} framework already addresses the physical
consequences of loss of control, but \gls{ai} introduces different causal
pathways, including ones where the spacecraft remains technically
functional. Some of the most rigorous software safety assurance
requirements apply to launch and re-entry, whilst many of the most
significant \gls{ai}-related risks arise during orbital operations.
Retraining or updating an \gls{ai} can change the basis of the original
safety assurance without any visible change to the spacecraft, and a
working communications link may provide only nominal control. The
framework also provides limited mechanisms for resolving conflicting
autonomous decisions between independently operated spacecraft. Our
contribution is the direct mapping of \gls{ai}-specific failure pathways
onto existing statutory, licensing and safety assurance mechanisms, which
identifies evidential and assurance gaps rather than missing law
(\cref{sec:loss-reg-assurance}).

\textbf{Power concentration.} Power over \gls{ai}-enabled space
infrastructure is becoming increasingly concentrated, at three levels
(\cref{tab:power-dependency-levels}). At
the state level, \gls{ai} policy and space policy remain largely
disconnected: national \gls{ai} policies rarely mention space, national
space laws rarely mention \gls{ai}, and international bodies such as
\gls{unoosa}, \gls{copuos} and the \gls{itu} have limited reach and no binding
authority. At the industry level, Starlink operates about 70\% of active
satellites in low Earth orbit, and SpaceX controls launch, satellites,
communications and \gls{ai} capabilities. The war in Ukraine showed that
decisions affecting critical wartime communications could be made by a
single company, and reportedly a single individual, without oversight from
treaties, regulators or courts; the June 2026 IPO left Musk with more than
80\% of voting power. At the dependency level, the consequences fall on
countries that rely on this infrastructure without controlling it. African
states have used licensing, Brazil has diversified across providers and
India has invested in domestic capability. Each gains some leverage, but
none gains control over the \gls{ai} systems that deliver its services.

\textbf{Military use.} \gls{ai} on \gls{c4isr} satellites is likely to grow,
driven by emerging threats, crowded orbits and the limits of control from
the ground. The most catastrophic risk is a series of unintentional,
non-malicious \gls{ai} errors, such as a collision with an early-warning
satellite or inaccurate warning data, that a nuclear-armed state reads as
an attack while its decision time is constricted to tens of minutes. An
\gls{ai} \gls{c4isr} arms race could raise this risk, because it may be cheap
to join and destabilises through unpredictability rather than force. In
2026, weapons in orbit became declared and funded, and China reportedly
tested a space-based interceptor
(\cref{sec:military-secret-declared-weapons-orbit}). Such interceptors
would need significant automation with very limited decision time, and
once weapons are known to be in orbit, any unexplained manoeuvre,
including one chosen by an \gls{ai}, can plausibly be read as hostile.

\subsection{Cross-cutting themes}

Read together, the sections point to four themes.

\begin{enumerate}
  \item \textbf{New causes, not new hazards.} Across the technical
  analyses, \gls{ai} rarely creates a new kind of harm. It brings existing
  harms about in new ways, faster and at greater scale, because one
  decision can reach many satellites at once.
  \item \textbf{Oversight can be nominal.} A human approving every command
  (\cref{sec:loss}), an operator with a working communications link
  (\cref{sec:loss-how-technical-elements-affect}) and a state with a
  licence over a foreign provider (\cref{sec:power}) can all keep formal
  authority without effective control. What decides whether oversight
  works is what the human can see and how much time they have.
  \item \textbf{Harm becomes harder to attribute.} An \gls{ai} that degrades
  service selectively can look like congestion or a fault
  (\cref{sec:cyber,sec:power}), and an \gls{ai}-chosen manoeuvre can look
  like an attack (\cref{sec:military}). Detecting, reporting and contesting
  harm all depend on attribution.
  \item \textbf{Control sits with few actors and few checks.} SpaceX
  appears throughout the paper: as the operator of the system we model, as the
  licensee whose safeguards no outside body checks, and as the dominant
  operator in orbit. Safeguards such as those in
  \cref{sec:loss-safeguards,tab:cyber-requirements} will exist only if
  operators impose them on themselves or regulators require them.
\end{enumerate}

\subsection{Risk assessment}\label{sec:conclusions-risk}

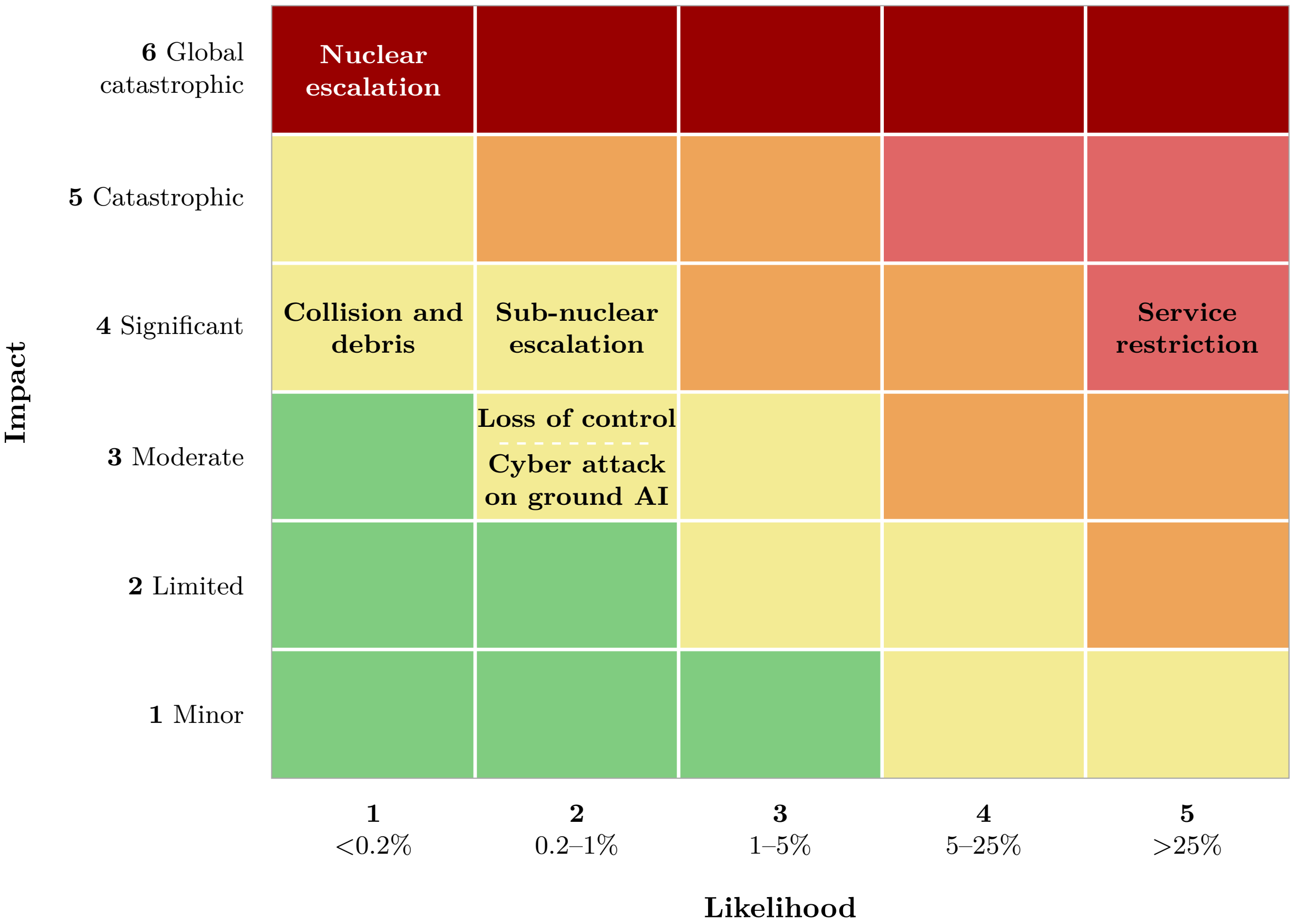
\begin{figure}[htbp]
\centering
\begin{tikzpicture}[x=2.45cm,y=1.55cm,
  lab/.style={font=\footnotesize\bfseries,align=center,text width=2.35cm}]
  \foreach \l in {1,...,5}{
    \foreach \i in {1,...,6}{
      \pgfmathtruncatemacro{\s}{\l+\i}
      \ifnum\i=6 \def\c{red!60!black}\else
      \ifnum\s<5 \def\c{green!60!black!50}\else
      \ifnum\s<7 \def\c{yellow!90!black!55}\else
      \ifnum\s<9 \def\c{orange!90!black!65}\else
      \def\c{red!80!black!60}\fi\fi\fi\fi
      \fill[\c] (\l-1,\i-1) rectangle (\l,\i);
    }}
  \foreach \l in {1,...,4} \draw[white,line width=1.2pt] (\l,0) -- (\l,6);
  \foreach \i in {1,...,5} \draw[white,line width=1.2pt] (0,\i) -- (5,\i);
  \draw[gray!70] (0,0) rectangle (5,6);
  \node[lab,text=white] at (0.5,5.5) {Nuclear\\escalation};
  \node[lab] at (0.5,3.5) {Collision and\\debris};
  \node[lab] at (1.5,3.5) {Sub-nuclear\\escalation};
  \node[lab] at (4.5,3.5) {Service\\restriction};
  \node[font=\footnotesize\bfseries] at (1.5,2.8) {Loss of control};
  \node[font=\footnotesize\bfseries,align=center] at (1.5,2.3) {Cyber attack\\on ground AI};
  \draw[white,line width=0.8pt,dashed] (1.12,2.6) -- (1.88,2.6);
  \foreach \l/\b in {1/{$<$0.2\%},2/{0.2--1\%},3/{1--5\%},4/{5--25\%},5/{$>$25\%}}
    \node[font=\footnotesize,align=center] at (\l-0.5,-0.4) {\textbf{\l}\\\b};
  \foreach \i/\n in {1/Minor,2/Limited,3/Moderate,4/Significant,5/Catastrophic,6/Global\\catastrophic}
    \node[font=\footnotesize,align=right,anchor=east] at (-0.08,\i-0.5) {\textbf{\i}\ \n};
  \node[font=\small\bfseries] at (2.5,-1.0) {Likelihood};
  \node[font=\small\bfseries,rotate=90] at (-1.25,3) {Impact};
\end{tikzpicture}
\caption{Likelihood-impact matrix for the reasonable worst-case scenarios in \cref{tab:conclusions-risk-scenarios}. Scales follow the UK National Risk Register  \citep{uk_risk_register}: likelihood is the chance of the scenario occurring at least once in five years (two years for deliberate scenarios); impact levels 1--5 are the register's, and level 6 is our addition for harm on a global scale, of the order of ten million deaths or more. Colours rise with likelihood and impact combined; the whole of level 6 is shown as the highest risk.}
\label{fig:conclusions-risk-matrix}
\end{figure}

To compare the pathways in \cref{tab:intro-risk-areas}, we place them on a
single likelihood-impact matrix (\cref{fig:conclusions-risk-matrix}). We adapt
the method of the UK National Risk Register \citep{uk_risk_register}, the public version of the UK's national security risk
assessment, because it is designed for policymakers and compares very
different hazards on the same scales. Each risk is assessed through a
reasonable worst-case scenario: not the most likely outcome, but the worst
plausible one once extreme variations are discounted. Likelihood is the
chance that the scenario occurs at least once in five years, or two years
for deliberate scenarios, on five logarithmic bands from below 0.2\% to
above 25\%. Impact is scored in the same way, on five levels from minor to
catastrophic. We depart from the register in two ways. First, the register assesses risks
to the United Kingdom, whereas we assess harm wherever it falls, since
satellite services and their failures cross borders. Second, its highest
impact level, catastrophic, begins at around 1,000 fatalities. This places a
regional disaster and a nuclear war in the same row. We therefore add a
sixth level, global catastrophic, for harm of the order of ten million
deaths or more, the threshold commonly used for global catastrophes \citep{global_risks_book}. Nuclear war sits well above it: a war between
India and Pakistan using about 100 weapons could kill 27 million people
directly and more than 2 billion through the famine that follows \citep{xia_global_2022}.
The register covers only acute risks, events that would require an
emergency response, and treats longer-term trends separately \citep{uk_chronic_risks}. We follow the same split. Four of the pathways in
\cref{tab:intro-risk-areas} are chronic: governance and legal gaps, power
concentration, sovereignty loss and dependency, and space weaponisation and
arms racing. We do not place them on the matrix, but treat them as drivers
that raise the likelihood or impact of the acute scenarios
(\cref{tab:conclusions-chronic}). Loss of critical services is not a
separate entry either, as it is the main impact of loss of control, cyber attack and service restriction.

\begin{longtable}[]{|
  >{\raggedright\arraybackslash\hspace{0pt}}p{(\columnwidth - 10\tabcolsep - 6\arrayrulewidth) * \real{0.14}}|
  >{\raggedright\arraybackslash\hspace{0pt}}p{(\columnwidth - 10\tabcolsep - 6\arrayrulewidth) * \real{0.30}}|
  >{\centering\arraybackslash\hspace{0pt}}p{(\columnwidth - 10\tabcolsep - 6\arrayrulewidth) * \real{0.07}}|
  >{\centering\arraybackslash\hspace{0pt}}p{(\columnwidth - 10\tabcolsep - 6\arrayrulewidth) * \real{0.07}}|
  >{\raggedright\arraybackslash\hspace{0pt}}p{(\columnwidth - 10\tabcolsep - 6\arrayrulewidth) * \real{0.24}}|
  >{\raggedright\arraybackslash\hspace{0pt}}p{(\columnwidth - 10\tabcolsep - 6\arrayrulewidth) * \real{0.14}}|}
\hline
\textbf{Risk} & \textbf{Reasonable worst-case scenario} & \textbf{L} & \textbf{I} & \textbf{Basis and drivers} & \textbf{Section} \\ \hline
\endhead
\endlastfoot
\textbf{Loss of control} & An \gls{ai} with authority to command acts on a wrong diagnosis and sends the same command to many satellites, while operators see telemetry only through the \gls{ai}. Control over these satellites is lost for hours, with regional service outages and raised collision risk, but no collision. & 2 & 3 & Ground-operations \gls{ai} is proposed and marketed, not yet confirmed in use at this scale. Driver: no outside body checks the safeguards. & \cref{sec:loss-scenarios-ls,sec:loss-safeguards} \\ \hline
\textbf{Cyber attack on ground \gls{ai}} & An attacker manipulates the \gls{ai}'s planning context, so that it issues plans that look valid but break service obligations, cutting service to a country's users for days. & 2 & 3 & Assessed over two years. The 2022 attack on Viasat's network is a precedent for satellite service disruption \citep{fcdo_viasat_2022}; impact could reach 4 at constellation scale. & \cref{sec:cyber-scenarios} \\ \hline
\textbf{Collision and debris} & An \gls{ai} error, in ground operations or on a military satellite, causes a collision in a crowded shell that creates thousands of tracked fragments, forcing mass manoeuvres and degrading services for years. & 1 & 4 & No Starlink collision to date. The 2007 Fengyun-1C test produced 3,532 tracked pieces \citep{samson_2026_2026}. Driver: congestion. & \cref{sec:loss,sec:military-catastrophic-risks-augmented-c4isr} \\ \hline
\textbf{Service restriction} & A dominant provider restricts or degrades service to a state's users or forces during a crisis, without notice or attribution. & 5 & 4 & Assessed over two years. Two precedents in Ukraine in about four years (2022, 2026); \gls{ai}-managed allocation would make restriction selective and harder to attribute. Drivers: power concentration, dependency. & \cref{sec:power-industry,sec:power-space-sovereignty-developing-countries} \\ \hline
\textbf{Nuclear escalation} & During a crisis, an \gls{ai} malfunction on a \gls{c4isr} satellite, such as a collision with an early-warning satellite or false warning data, is read as an attack and contributes to a nuclear exchange. & 1 & 6 & Requires a crisis and several further failures. Drivers: \gls{ai} arms race, declared weapons in orbit. & \cref{sec:military-catastrophic-risks-augmented-c4isr} \\ \hline
\textbf{Sub-nuclear escalation} & An unexplained manoeuvre near a military satellite, chosen by an \gls{ai}, is read as hostile and answered with attacks on space or ground assets. & 2 & 4 & Weapons in orbit were declared in 2026. Drivers: weaponisation, arms racing. & \cref{sec:military-c4isr-arms-racing-deterrence,sec:military-ai-weapons-orbit} \\ \hline
\noalign{\vspace{6pt}}\caption{Reasonable worst-case scenarios for the acute pathways to harm, with likelihood (L) and impact (I) on the scales of \cref{fig:conclusions-risk-matrix}. Scales follow the UK National Risk Register  \citep{uk_risk_register}: likelihood is the chance of the scenario occurring at least once in five years (two years for deliberate scenarios); impact levels 1--5 are the register's, and level 6 is our addition for harm on a global scale, of the order of ten million deaths or more.}\label{tab:conclusions-risk-scenarios}
\end{longtable}

Three points stand out. First, the most likely scenario with significant
impact, service restriction, does not require any \gls{ai} failure: it already happens with
manual decisions, and \gls{ai} mainly makes it harder to see and contest.
Second, the technical scenarios, loss of control and cyber attack, are of moderate impact on their
own, but they are also the routes by which collisions and both forms of escalation could begin.
Third, nuclear escalation has the lowest likelihood band and the highest impact, which a
standard five-level matrix would hide; without the sixth level, it would
sit next to scenarios whose cost is measured in money and services rather than in millions of lives.
These ratings are our judgement, informed by the sections of this paper;
they are not the result of a structured elicitation, and each carries
uncertainty of at least one band. The register's lowest likelihood band,
below 0.2\% over five years, is also too coarse for the scenarios that
matter most: for nuclear escalation, the difference between one in a
thousand and one in a hundred thousand is the whole question. A structured
expert elicitation, with finer bands at low likelihood, is a natural next
step.

\subsubsection*{Chronic risks}

The four chronic risks are not events, so they cannot be scored for
likelihood like the scenarios above. \Cref{tab:conclusions-chronic} sets out
what each one is, how it is changing and which scenarios it makes worse.

\begin{longtable}[]{|
  >{\raggedright\arraybackslash\hspace{0pt}}p{(\columnwidth - 8\tabcolsep - 5\arrayrulewidth) * \real{0.20}}|
  >{\raggedright\arraybackslash\hspace{0pt}}p{(\columnwidth - 8\tabcolsep - 5\arrayrulewidth) * \real{0.38}}|
  >{\raggedright\arraybackslash\hspace{0pt}}p{(\columnwidth - 8\tabcolsep - 5\arrayrulewidth) * \real{0.14}}|
  >{\raggedright\arraybackslash\hspace{0pt}}p{(\columnwidth - 8\tabcolsep - 5\arrayrulewidth) * \real{0.28}}|}
\hline
\textbf{Chronic risk} & \textbf{What it is} & \textbf{Trend} & \textbf{Makes worse} \\ \hline
\endhead
\endlastfoot
Governance and legal gaps & \gls{ai} policy and space policy rarely mention each other: two of 144 national space laws mention \gls{ai}. No outside body checks how operators use \gls{ai} (\cref{sec:power_not_integrated,sec:loss-how-technical-elements-affect}). & Worsening & Loss of control, cyber attack, collision and debris, service restriction \\ \hline
Power concentration & One group operates about two-thirds of active satellites, owns launch and a frontier \gls{ai} developer, and holds a licence for a million compute satellites (\cref{sec:power-industry,sec:power-existing-ai}). & Worsening & Service restriction, loss of control, collision and debris \\ \hline
Sovereignty loss and dependency & Dependent countries gain some leverage through licensing, hedging and domestic capability, but no control over the \gls{ai} that delivers their services (\cref{sec:power-space-sovereignty-developing-countries}). & Worsening & Service restriction, cyber attack \\ \hline
Space weaponisation and arms racing & Weapons in orbit were declared in 2026 and space-based interceptors are funded; an \gls{ai} arms race may be cheap to join (\cref{sec:military}). & Worsening & Collision and debris, sub-nuclear escalation, nuclear escalation \\ \hline
\noalign{\vspace{6pt}}\caption{Chronic risks: longer-term conditions that make the acute scenarios more likely or more severe.}\label{tab:conclusions-chronic}
\end{longtable}

\subsection{Recommendations}\label{sec:conclusions-recommendations}

Each recommendation follows from a finding of this paper, and names who should act and the section that supports it.\\
\textbf{Satellite operators}
\begin{enumerate}
  \item \textbf{Keep operators' view of the constellation independent of the \gls{ai}.} Keep-out alerts, telemetry and exception alerts should reach operators directly, not only through the \gls{ai}, and the \gls{ai} should not send the same command to several satellites on one diagnosis without an operator check (AC3, AC4 and AC6 in \cref{sec:loss-safeguards}). These are the safeguards that make human approval a real check.
  \item \textbf{Validate, monitor and recover outside the \gls{ai}.} Plans produced by a ground \gls{ai} should be checked by an independently protected validation function, bound to the version that was authorised, monitored for discrepancies, and backed by a recovery function that works when the \gls{ai} is unavailable or compromised (SR2 to SR5 and SR8 in \cref{tab:cyber-requirements}).
  \item \textbf{Treat model changes as safety changes.} Retraining, updating or reconfiguring the \gls{ai} should go through controlled review before deployment (SR6 in \cref{tab:cyber-requirements}), since it can change the basis of the original safety assurance without any visible change to the spacecraft (\cref{sec:loss-reg-assurance}).
  \item \textbf{Keep records that allow harm to be attributed.} Operators should record service interruptions, capacity allocation and changes to automated network management policies, and make them available to regulators and to the states whose services are affected, subject to security protections (\cref{sec:power-gs-conclusion}).
\end{enumerate}

\textbf{Regulators}
\begin{enumerate}[resume]
  \item \textbf{Ask licensees to show that control is effective, not only available.} Where \gls{ai} is used in orbital operations, licensing authorities such as the \gls{fcc} should require operators to show that an unsafe \gls{ai} decision can be detected, interrupted and corrected in time, for example through licence conditions equivalent to AC3, AC4 and AC6 (\cref{sec:loss-reg-loc,sec:loss-safeguards}).
  \item \textbf{Make assurance continuous.} Material updates to an \gls{ai} used in operations should trigger renewed assurance, rather than relying on a one-time assessment before deployment (\cref{sec:loss-reg-assurance}).
  \item \textbf{Address the shared orbit.} Regulators and coordination bodies should examine how conflicting decisions by independently operated autonomous spacecraft are reconciled, since individually compliant satellites can together create an unsafe orbital environment (\cref{sec:loss-reg-coordination}).
\end{enumerate}

\textbf{States and international bodies}
\begin{enumerate}[resume]
  \item \textbf{Connect \gls{ai} policy and space policy.} National \gls{ai} strategies should address space infrastructure, and national space laws and policies should address \gls{ai}; at present almost none do (\cref{sec:power_not_integrated}). International bodies working on \gls{ai} or on space, including \gls{copuos} and the \gls{itu}, should treat \gls{ai} in space as part of their remit (\cref{sec:power_intergovernmental}).
  \item \textbf{Govern private actors as well as states.} The most powerful actor in orbit is a company whose voting control sits with one person, and its decisions on service in a war zone were reviewed by no treaty, regulator or court (\cref{sec:power-industry}). Governance arrangements for \gls{ai}-enabled space infrastructure should therefore apply to commercial operators, not only to states.
  \item \textbf{Give dependent states a voice and options.} Coordination of orbital and spectrum resources should account for later entrants, and dependent states can strengthen their position through regional cooperation and collective negotiation over service terms and technical transparency (\cref{sec:power-gs-conclusion}).
\end{enumerate}

\textbf{Nuclear-armed states}
\begin{enumerate}[resume]
  \item \textbf{Keep warning confirmation independent of \gls{ai}.} A warning of attack should be confirmed by independent sensors before it informs a launch decision, and satellite and radar data should not be merged into a single \gls{ai} verdict that removes that independence (\cref{sec:military-catastrophic-risks-augmented-c4isr}).
  \item \textbf{Test \gls{ai} across the system of systems.} \gls{ai} on \gls{c4isr} satellites should be tested in the wider system of systems in which it will operate, not only on a single satellite or class of satellites (\cref{sec:military-catastrophic-risks-augmented-c4isr}).
\end{enumerate}

\subsection{Future work}\label{sec:future_work}

This paper focused on \gls{ai} in ground operations, the most imminent use of \gls{ai} for controlling satellites (\cref{sec:system}). Several lines of research follow from what we left out.

\textbf{\gls{ai} on board and in orbit}
\begin{enumerate}
  \item \textbf{Edge \gls{ai} on satellites.} Future work should analyse \gls{ai} embedded directly in satellites through edge \gls{ai} hardware (\cref{app:hardware}), including the interactions between an onboard \gls{ai} and a ground \gls{ai}, which would need their own \gls{stpa} analysis (\cref{app:edge_ai}).
  \item \textbf{Radiation and \gls{ai} accelerators.} Particular care is needed for the malfunction of \gls{ai} accelerator hardware under space radiation. In neutron-beam tests of the Coral Edge \gls{tpu}, radiation mostly produced wrong outputs with no error flag \citep{coelho_thinking_2026}. Little data has been published from \gls{ai} accelerators actually flying (\cref{app:radiation}), and how such silent errors would reach operators and propagate through a constellation is an open question.
  \item \textbf{Orbital data centres.} We describe the plans for orbital data centres and who controls them, including the licence for up to one million compute satellites granted in November 2026 (\cref{sec:power-existing-ai,app:orbital-compute}), but we do not analyse the risks they would create. How their use could be verified and what they add to congestion need careful study; some of the authors are pursuing this in ongoing work.
  \item \textbf{6G and space connectivity.} 6G networks are expected to integrate satellite and terrestrial links under largely automated, \gls{ai}-managed control. Future work should extend the analysis of selective service restriction and cyber attack (\cref{sec:power-industry,sec:cyber}) from one constellation to such integrated networks, and examine how global space connectivity could support future large-scale \gls{ai} computing. Some of the authors plan to address this in future work.
\end{enumerate}

\textbf{Transformative \gls{ai}}
\begin{enumerate}[resume]
  \item \textbf{Revisit the analysis under rapid capability growth.} We deliberately scoped this paper to near-term, easily understood threats, so that it could inform policymakers without relying on contested forecasts. Follow-up work should ask how the pathways change if \gls{ai} capabilities grow rapidly, for example through recursive self-improvement. Under that assumption, the adoption of \gls{ai} in space is less an engineering choice about one satellite and more a change in the dynamics of the whole domain, with decisions taken faster than any human oversight can follow. The term transformative \gls{ai} avoids definitional debates about \gls{agi} and superintelligence while keeping this question open.
  \item \textbf{Control of \gls{ai} systems out of physical reach.} A system in orbit cannot be reasonably reached once launched. Future work should examine whether autonomous \gls{ai} systems in space could be shut down or cut off from Earth if they behaved in unintended ways, and, in the longer term, whether a superintelligent system training and developing itself in deep space could be controlled at all.
\end{enumerate}

\textbf{Nuclear risks and weapons in space}
\begin{enumerate}[resume]
  \item \textbf{\gls{ai} in nuclear early warning.} Future work should study how \gls{ai} in the processing and fusion of warning data affects independent confirmation across nuclear-armed states, including China's early-warning counterstrike posture and states that are still adopting space-based warning (\cref{sec:military-catastrophic-risks-augmented-c4isr}).
  \item \textbf{Weapons in orbit.} Space-based interceptors leave minutes for detection, decision and launch. Further research should examine what human judgement can mean within that window, and whether manoeuvres chosen by \gls{ai} near military satellites can be made readable to other states, for example through notification and other confidence-building measures (\cref{sec:military-ai-weapons-orbit}).
  \item \textbf{Law of armed conflict.} Command responsibility, rules of engagement and the law of armed conflict for autonomous weapons in space require a dedicated legal analysis, which was outside the scope of this paper.
  \item \textbf{Nuclear detonation in space.} A nuclear detonation in orbit would create an artificial radiation belt (\cref{app:radiation}). A recent preprint estimates that a 1-Mt detonation at 500\,km would disable about 98\% of modelled \gls{leo} satellites within a week \citep{petersen_nuclear_2026}, but the effect on \gls{ai} hardware across large constellations, and on the services that depend on them, remains largely unstudied.
\end{enumerate}

\textbf{Methods and evidence}
\begin{enumerate}[resume]
  \item \textbf{Measured experiments.} Our analyses are qualitative. Simulating satellite communications with the supervisory \gls{ai} in the loop, and testing defences against \gls{ai}-enabled attacks on it, would turn the cyber findings into measured results (\cref{sec:cyber-defence}).
  \item \textbf{Structured expert elicitation.} The likelihoods in \cref{sec:conclusions-risk} are our judgement. A structured elicitation with finer bands at low likelihood is most needed for nuclear escalation, where the difference between one in a thousand and one in a hundred thousand is the whole question.
\end{enumerate}

\section*{Acknowledgements}
This work was initially planned during SV's GovAI summer fellowship and then carried out as part of the SPAR fellowship. SV wishes to thank Richard Moulange and Michael Bennett for their support during the GovAI fellowship. SV is also grateful to GovAI and to all the fellows for their support and encouragement during the early stages of this work. We thank Jordan Stone for organising a discussion of an early draft with Forethought and other researchers working on AI and space. We are especially grateful to Cassandra Steer for her detailed feedback and suggestions. We also thank Chase Hamilton, Alfie Lamerton, Brody McManus, Jennifer Mitchell, Avi Parrack, Hugo Shelley, Ching Wei Sooi, Margot Stakenborg, and Charity Weeden for their comments and suggestions on drafts of this paper, and Dora Woodruff for her contributions to the initial phase of the project. Any remaining errors are our own.

\section*{Author Contributions}
Contributions follow the CRediT taxonomy.
\medskip

\noindent\textbf{Conceptualization:} Stefano Vergani\\
\textbf{Methodology:} Stefano Vergani; Sean P. Fillingham (\cref{sec:loss})\\
\textbf{Investigation:} All authors

\medskip
\noindent\textbf{Writing -- Original Draft:}\\
\begin{tabular}{@{\hspace{1.5em}}ll}
Alixandra Acker                      & \cref{sec:power-space-sovereignty-developing-countries}; Appendix~\ref{app:power-global-south}\\
Chloë Allen-Ede                     & \cref{sec:power-industry,sec:power-existing-ai}\\
Luke Chambers                       & \cref{sec:cyber-defence,sec:loss-how-technical-elements-affect}; \cref{app:regulation,sec:power-legal-financial}\\
Dona Chathuni Piumika Kuruppuaratchi & \cref{sec:baseline_op,sec:sys-stpa,sec:loss-hazards,sec:loss-what-ai,sec:loss}\\
                                     & \cref{app:ai-space,app:system,app:loc_general}\\
William E. Lippert & Section~\ref{sec:military}: Sections~\ref{sec:military-c4isr-advantages}, \ref{sec:military-catastrophic-risks-augmented-c4isr}, \ref{sec:military-c4isr-arms-racing-deterrence}\\
Yvan I. Russell & Sections~\ref{sec:introduction}, \ref{sec:power} to~\ref{sec:power_first}, \ref{sec:military-risks-space-warfare}, and \ref{sec:military-arms-race-dynamics}; \cref{sec:power-legal-financial}\\
Olga Shkabura & \cref{sec:military}: \cref{sec:military-c4isr-advantages,sec:military-secret-declared-weapons-orbit}\\
Omar Sinno                          & \cref{sec:system,sec:cyber,app:system,app:loc_general,app:cyber}\\
Fabio Spagliardi                    & \cref{app:tech_intro}\\
Arden S.\,H. Tsang                  & \cref{app:tech_intro}\\
Stefano Vergani                     & \cref{sec:introduction,sec:conclusions}\\
\end{tabular}

\medskip
\noindent\textbf{Writing -- Review \& Editing:} Fabio Spagliardi and Stefano Vergani (Lead Editors), Alixandra Acker, Chloë Allen-Ede, Luke Chambers, Dona Chathuni Piumika Kuruppuaratchi, William E. Lippert, Yvan I. Russell, Olga Shkabura, Omar Sinno, Arden S.\,H. Tsang\\
\textbf{Supervision:} Stefano Vergani; Sean P. Fillingham (\cref{sec:loss})\\
\textbf{Project Administration:} Stefano Vergani

\clearpage
{\small
\renewcommand*{\entryname}{Term}
\renewcommand*{\descriptionname}{Meaning}
\renewcommand*{\pagelistname}{First page}
\setlength{\glsdescwidth}{0.6\textwidth}
\setlength{\glspagelistwidth}{0.18\textwidth}
\printglossary[type=\acronymtype,title={List of Abbreviations},style=long3colheader]
}

\newpage
{\catcode`\%=12 
}

\appendix
\crefalias{section}{appendix}
\crefalias{subsection}{subappendix}
\crefalias{subsubsection}{subsubappendix}

\section*{Overview of the appendices}
The appendices hold the background and the supporting detail behind each
section. The table below shows what each one contains and which section
it supports.

\begin{longtable}[]{|
  >{\raggedright\arraybackslash\hspace{0pt}}p{(\columnwidth - 6\tabcolsep - 4\arrayrulewidth) * \real{0.30}}|
  >{\raggedright\arraybackslash\hspace{0pt}}p{(\columnwidth - 6\tabcolsep - 4\arrayrulewidth) * \real{0.45}}|
  >{\raggedright\arraybackslash\hspace{0pt}}p{(\columnwidth - 6\tabcolsep - 4\arrayrulewidth) * \real{0.25}}|}
\hline
\begin{minipage}[t]{\linewidth}\raggedright\bfseries\hspace{0pt}\ignorespaces
Appendix
\end{minipage} & \begin{minipage}[t]{\linewidth}\raggedright\bfseries\hspace{0pt}\ignorespaces
Contents
\end{minipage} & \begin{minipage}[t]{\linewidth}\raggedright\bfseries\hspace{0pt}\ignorespaces
Supports
\end{minipage} \\ \hline
\endhead
\endlastfoot
\Cref{app:background}: Background & Orbits, links between satellites and the ground, \gls{ai} in space so far, \gls{ai} hardware, radiation, computing in orbit & All sections \\ \hline
\Cref{app:system}: The system & Congestion in \gls{leo}, the \gls{crash} clock, limits of \gls{stpa}, stakeholders and hazards, why \gls{ai} would enter Ground Ops & \Cref{sec:system} \\ \hline
\Cref{app:loc_general}: Loss of control & Definitions of \gls{loc}, limits of our definition, \gls{loc} and \gls{stpa}, other controller interactions, \gls{ai} at the edge, full \glspl{uca} and loss scenarios & \Cref{sec:loss} \\ \hline
\Cref{app:cyber}: Cyber security & Full ground \gls{ai} \glspl{uca} and causal loss scenarios & \Cref{sec:cyber} \\ \hline
\Cref{app:regulation}: Regulation & \Gls{us} regulators, licensing, change control, reporting, disposal, safety assurance, information sharing & \Cref{sec:loss-how-technical-elements-affect} \\ \hline
\Cref{app:power}: Power concentration & International space law, liability, financial and geopolitical consequences of \gls{loc}; the Global South in space, case selection and the Bogotá Declaration & \Cref{sec:power,sec:loss-how-technical-elements-affect} \\ \hline
\noalign{\vspace{6pt}}\caption*{Guide to the appendices.}
\end{longtable}

\section{Background: satellites and \gls{ai} in space}\label{app:background}\label{app:tech_intro}
This appendix gives the background used throughout the paper, for readers
new to satellites or to \gls{ai} hardware. It covers orbits
(\cref{app:orbits}), how satellites are reached from the ground
(\cref{app:comms}), how \gls{ai} has been used in space so far
(\cref{app:ai-space}), the hardware it runs on (\cref{app:hardware}) and the
environmental hazards such as radiation which the hardware must survive (\cref{app:radiation}). It ends with
the move of computing into orbit (\cref{app:orbital-compute}), which,
together with the limits of ground contact, is why we expect edge \gls{ai},
running on the satellites themselves, to play a growing role.

\subsection{Satellites and orbits}\label{sec:introduction-satellites-primer}\label{app:orbits}
This section introduces the main orbits that satellites use and what each one is suited to. It matters for the rest of the paper because the constellation we model operates in \gls{leo}, where satellites are close to the ground, numerous and slowed by the atmosphere.
For the purpose of this paper, an artificial satellite is a type of
spacecraft that orbits around the Earth. Satellites can broadly be
classified based on their functions, such as communication (internet,
broadcasting, etc), Earth observation (planet monitoring and
meteorology) and \gls{pnt}
\citep{duggan_advancing_2025}.
Their purpose is often connected to the type of orbit they occupy, although \gls{leo} now hosts all the traditional satellite functions.
Orbits can broadly be classified into \gls{leo}, \gls{meo} and \gls{geo}/\gls{heo}
\citep{observatory_catalog}. \Cref{tab:app-orbits} compares them.

\begin{longtable}[]{|
  >{\raggedright\arraybackslash\hspace{0pt}}p{(\columnwidth - 8\tabcolsep - 5\arrayrulewidth) * \real{0.14}}|
  >{\raggedright\arraybackslash\hspace{0pt}}p{(\columnwidth - 8\tabcolsep - 5\arrayrulewidth) * \real{0.18}}|
  >{\raggedright\arraybackslash\hspace{0pt}}p{(\columnwidth - 8\tabcolsep - 5\arrayrulewidth) * \real{0.34}}|
  >{\raggedright\arraybackslash\hspace{0pt}}p{(\columnwidth - 8\tabcolsep - 5\arrayrulewidth) * \real{0.34}}|}
\hline
\begin{minipage}[t]{\linewidth}\raggedright\bfseries\hspace{0pt}\ignorespaces
Orbit
\end{minipage} & \begin{minipage}[t]{\linewidth}\raggedright\bfseries\hspace{0pt}\ignorespaces
Altitude
\end{minipage} & \begin{minipage}[t]{\linewidth}\raggedright\bfseries\hspace{0pt}\ignorespaces
What it hosts
\end{minipage} & \begin{minipage}[t]{\linewidth}\raggedright\bfseries\hspace{0pt}\ignorespaces
Notes
\end{minipage} \\ \hline
\endhead
\endlastfoot
\gls{leo} & 160 km up to 2,000 km & Most weather and scientific satellites, because it offers a good view of Earth. Increasingly, communication satellites, such as Starlink \citep{satellite_technology}. Crewed space stations and spacecraft.
& The short distance from Earth offers low latency, i.e.\ fast signal transmission. The portion of Earth's surface ``seen'' by a single satellite is small, which is typically mitigated by deploying large constellations of satellites to provide constant coverage. \\ \hline
\gls{meo} & 2,000 km up to about 36,000 km; \gls{gps} satellites fly at about 20,200 km & Mainly \gls{gnss} satellites, due to the high predictability of their trajectory. &  \\ \hline
\gls{geo}/\gls{heo} & roughly 36,000 km & Communication (both civil, like TV broadcasting and military), because they orbit at the same angular velocity as the Earth rotates, so their longitude stays approximately constant. Weather tracking, and some \gls{gnss} satellites & The high altitude means that a communication signal has long latencies \citep{using_3GPP}.%
\\ \hline
\noalign{\vspace{6pt}}\caption{The three main orbits around the Earth.}\label{tab:app-orbits}
\end{longtable}

The number of objects in \gls{leo} is predicted to increase dramatically in
the future, raising concerns about congestion \citep{space_environment_report,space_debris}.
This increase is driven by the low communication latency described above
that makes the orbit popular. The growth of \gls{leo} and the pressure it puts on operators are described in \cref{app:leo-congestion}. For certain missions, the orbit of a satellite needs to be adjusted because of the 
external perturbations to its motion caused by non-uniform gravity and the
pull from other space bodies. In \gls{leo}, satellites are also slowed down by atmospheric drag, thereby lowering the orbit and requiring
adjustments. Another concern is the presence of orbital debris or other
satellites, which may require a satellite to adjust its trajectory to
avoid catastrophic impacts.

\subsection{Communications between satellites and ground control}\label{app:comms}
This section explains how operators reach a satellite and how data moves through a constellation. These links carry both the commands analysed in \cref{sec:loss} and the service analysed in \cref{sec:cyber}, and their limits determine how quickly people on the ground can intervene.
A satellite system is usually described in three parts: the space
segment (the satellites), the ground segment (the ground stations and
control centres that operate them) and the user segment (the terminals
of the people who use the service) \citep{small_sat}.
\gls{ttnc} and payload data are types of
traffic that travel through them. \gls{ttnc} is the channel operators use to
monitor a satellite\textquotesingle s health and position and to send it
instructions. Payload data is the service itself, such as internet
traffic for a communication satellite or images for an Earth observation
satellite. The two usually use different frequencies, antennas and
security arrangements. Commands reach a satellite through the \gls{ttnc}
link. This is why standards such as the \gls{ccsds} Space Data Link Security
protocol add authentication and encryption to these links \citep{green_book}. In a communication constellation such as Starlink, payload traffic
travels over three kinds of link (\cref{tab:app-links}).

\begin{longtable}[]{|
  >{\raggedright\arraybackslash\hspace{0pt}}p{(\columnwidth - 8\tabcolsep - 5\arrayrulewidth) * \real{0.18}}|
  >{\raggedright\arraybackslash\hspace{0pt}}p{(\columnwidth - 8\tabcolsep - 5\arrayrulewidth) * \real{0.30}}|
  >{\raggedright\arraybackslash\hspace{0pt}}p{(\columnwidth - 8\tabcolsep - 5\arrayrulewidth) * \real{0.22}}|
  >{\raggedright\arraybackslash\hspace{0pt}}p{(\columnwidth - 8\tabcolsep - 5\arrayrulewidth) * \real{0.30}}|}
\hline
\begin{minipage}[t]{\linewidth}\raggedright\bfseries\hspace{0pt}\ignorespaces
Link
\end{minipage} & \begin{minipage}[t]{\linewidth}\raggedright\bfseries\hspace{0pt}\ignorespaces
Connects
\end{minipage} & \begin{minipage}[t]{\linewidth}\raggedright\bfseries\hspace{0pt}\ignorespaces
Frequency
\end{minipage} & \begin{minipage}[t]{\linewidth}\raggedright\bfseries\hspace{0pt}\ignorespaces
Notes
\end{minipage} \\ \hline
\endhead
\endlastfoot
User link & Customers\textquotesingle{} terminals to satellites & Microwave radio at around 11--14 GHz &  \\ \hline
Feeder link & Satellites to the ground stations that join the constellation to the terrestrial internet, which operators call gateways & Higher frequencies, around 18--30 GHz. Newer satellites are authorised to use higher frequencies still \citep{federal_communications_commission_space_2022-1,da_24_222,da_26_36}
& More bandwidth per link, but more easily weakened by rain \\ \hline
Inter-satellite laser link & Satellites to each other, by laser & Laser & Traffic can cross oceans and remote regions without a ground station in view. In January 2024 SpaceX reported more than 9,000 of these lasers in orbit, carrying over 42 petabytes of data a day, with single links reaching 200 Gb/s %
\citep{42_million}
\\ \hline
\noalign{\vspace{6pt}}\caption{The three kinds of link that carry payload traffic in a communication constellation.}\label{tab:app-links}
\end{longtable}

Early communication satellites only filtered, amplified and
retransmitted the signals they received, without decoding them.
Engineers call these ``bent pipes'', or transparent payloads. Newer
satellites decode each signal, read where it is going and route it
themselves. These regenerative payloads are what make routing in orbit,
and laser links between satellites, possible \citep{ubiquitous}.
Studies that measured Starlink
from the outside suggest its decisions are made at two levels. A central
controller covering the whole network reassigns user terminals to
satellites every 15 seconds, and a controller on each satellite
schedules the traffic of the terminals assigned to it \citep{bin_tanveer_making_2023,multifaceted}.
This
split between decisions made on the ground and on board is the basis of
the control structures used in \cref{sec:cyber,sec:loss}. \Cref{sec:baseline_op} describes how this split works for collision avoidance, including the three loops in \cref{tab:loss-ca-loops}. Geometry limits how quickly the ground can reach a satellite. A
satellite at 550 km completes an orbit in about 95 minutes. Each time it
flies over a given ground station, it stays above that
station's horizon for at most about twelve minutes, so a single
station can exchange data with it only in short windows.\footnote{This is our calculation from orbital geometry, ignoring Earth's rotation; see also \citep[§11.2.1]{small_sat}.}
Large operators work around this by building many ground stations or
relaying through other satellites. A satellite out of contact still has
to act on its own until the next window. Signal travel time also depends
on altitude. A signal reaches a \gls{leo} satellite in a few milliseconds,
while a round trip through a \gls{geo} satellite takes about half a second. These delays limit how quickly operators on the ground can
intervene, which matters for the oversight arguments later in the paper
(\cref{sec:loss-time-scale,sec:loss-reg-oversight}).

\subsection{\gls{ai} in space so far}\label{app:ai-space}
This section reviews where \gls{ai} has already been used in space and how much authority it was given. We distinguish between \gls{ai} that assists people and \gls{ai} that acts on the spacecraft, a difference that also matters when we add \gls{ai} to ground operations in \cref{sec:loss-where-ai}. \Cref{sec:loss-what-ai} defines the kinds of \gls{ai} these systems represent.
Risk from \gls{ai} is expected to rise with the
ubiquity of the transformative technology, as it gets increasingly
incorporated into various sectors. Space is one of the
sectors where humans are likely to keep pushing the boundaries of
science and technology. This applies to \gls{ai} as well, and space has been a
testing ground for \gls{ai} since
\gls{nasa}'s
Deep Space 1~\citep{noauthor_computer_nodate}, whose onboard software, Remote Agent, was given
responsibility to monitor the spacecraft's activities
and position in space. This 1999 demonstration was the first time \gls{ai}
software was in primary command of a spacecraft where operators gave it
goals rather than step-by-step commands. Since this first demonstration, \gls{ai} has moved into orbit with different
degrees of authority (\cref{tab:app-ai-space}).

\begin{longtable}[]{|
  >{\raggedright\arraybackslash\hspace{0pt}}p{(\columnwidth - 8\tabcolsep - 5\arrayrulewidth) * \real{0.24}}|
  >{\raggedright\arraybackslash\hspace{0pt}}p{(\columnwidth - 8\tabcolsep - 5\arrayrulewidth) * \real{0.16}}|
  >{\raggedright\arraybackslash\hspace{0pt}}p{(\columnwidth - 8\tabcolsep - 5\arrayrulewidth) * \real{0.40}}|
  >{\raggedright\arraybackslash\hspace{0pt}}p{(\columnwidth - 8\tabcolsep - 5\arrayrulewidth) * \real{0.20}}|}
\hline
\begin{minipage}[t]{\linewidth}\raggedright\bfseries\hspace{0pt}\ignorespaces
System
\end{minipage} & \begin{minipage}[t]{\linewidth}\raggedright\bfseries\hspace{0pt}\ignorespaces
Who
\end{minipage} & \begin{minipage}[t]{\linewidth}\raggedright\bfseries\hspace{0pt}\ignorespaces
What the \gls{ai} does
\end{minipage} & \begin{minipage}[t]{\linewidth}\raggedright\bfseries\hspace{0pt}\ignorespaces
Role
\end{minipage} \\ \hline
\endhead
\endlastfoot
Remote Agent, on Deep Space 1 (1999) & \gls{nasa} \citep{noauthor_computer_nodate} & Monitored the spacecraft\textquotesingle s activities and position in space; operators gave it goals rather than step-by-step commands & Acts on the spacecraft \\ \hline
ɸ-sat-1 & \gls{esa}~\citep{european_space_agency_-sats_2024} & Earth observation & Assists people \\ \hline
\gls{llm} on the \gls{iss} & Booz Allen and HPE~\citep{booz_allen_hamilton_booz_2024} & Information retrieval & Assists people \\ \hline
Prithvi & \gls{nasa} and IBM~\citep{leese_nasas_2026} & The first geospatial foundation model deployed in orbit, running on an \gls{iss} payload and on the Kanyini satellite & Assists people \\ \hline
Neural network controlling a satellite bus & AFRL~\citep{air_force_research_laboratory_public_affairs_afrl_2026} & Demonstration of a neural network controlling a satellite bus in orbit & Acts on the spacecraft \\ \hline
\noalign{\vspace{6pt}}\caption{\gls{ai} systems flown in space, and whether they assist people or act on the spacecraft.}\label{tab:app-ai-space}
\end{longtable}

\gls{ai} that assists people leaves the control structure as it is, while \gls{ai}
that selects or executes spacecraft actions changes it, even when a
human keeps the final go/no-go authority. In either case, space makes \gls{ai}
harder to test and deploy, because latency limits how quickly operators
can intervene and the harsh environment makes failures costly and
repairs limited \citep{wang_algorithms}, leaving little margin for error. Flaws in these systems can
stay hidden until flight and are challenging to correct once deployed.
For example, Deep Space 1 had a hidden timing bug that never appeared in
thousands of ground tests and deadlocked the onboard software
\citep{nayak_validating_1999}, and the Mars Polar Lander was lost in 1999, most
probably because its software treated the noise from deploying the
landing legs as touchdown confirmation and proceeded to shut down the
descent engines while the spacecraft was still above the surface
\citep{jpl_special_review_board_report_2000}. The two cases also differ in 
severity: on Deep Space 1 the fault was caught and the operators 
stopped the experiment \citep{nayak_validating_1999} while the Mars Polar 
Lander was lost. Failures can thus
range from recoverable faults to the loss of a mission, can affect other
operators in shared orbits around Earth, and in the most severe case
cause loss of human life. Deployment of \gls{ai} models on satellites has a number of existing and
proposed uses. Such uses include anything to do with spacecraft autonomy
like real-time decision making to, for example, re-adjust the satellite
orientation based on telemetry, or collision avoidance
\citep{eshaq_review_2026}.
This is particularly relevant for \gls{leo} satellites that are slowed down 
by the atmosphere and transit in a crowded environment. \gls{ai} deployment 
on satellites has also been shown to be useful for remote sensing
\citep{eshaq_review_2026,maskey_cubesatnet_2020}.
An example application is filtering the acquired data to select
high-value data or detect assets on Earth before the data is sent to
Earth, thereby reducing the load on downlink communications.

\subsection{\gls{ai} hardware}\label{app:hardware}
This section compares the chips that can run \gls{ai} on a satellite. The choice of chip matters because power, cooling and tolerance to radiation (\cref{app:radiation}) limit how much a satellite can compute without help from the ground.
\gls{ai} applications generally need quite intensive computer power, depending
on the specific use. For these purposes, traditional \gls{cpu} chips are often
too slow to handle compute-intensive workflows. \Cref{tab:app-hardware} compares the alternatives.

\begin{longtable}[]{|
  >{\raggedright\arraybackslash\hspace{0pt}}p{(\columnwidth - 8\tabcolsep - 5\arrayrulewidth) * \real{0.17}}|
  >{\raggedright\arraybackslash\hspace{0pt}}p{(\columnwidth - 8\tabcolsep - 5\arrayrulewidth) * \real{0.30}}|
  >{\raggedright\arraybackslash\hspace{0pt}}p{(\columnwidth - 8\tabcolsep - 5\arrayrulewidth) * \real{0.30}}|
  >{\raggedright\arraybackslash\hspace{0pt}}p{(\columnwidth - 8\tabcolsep - 5\arrayrulewidth) * \real{0.23}}|}
\hline
\begin{minipage}[t]{\linewidth}\raggedright\bfseries\hspace{0pt}\ignorespaces
Chip
\end{minipage} & \begin{minipage}[t]{\linewidth}\raggedright\bfseries\hspace{0pt}\ignorespaces
Strengths
\end{minipage} & \begin{minipage}[t]{\linewidth}\raggedright\bfseries\hspace{0pt}\ignorespaces
Weaknesses
\end{minipage} & \begin{minipage}[t]{\linewidth}\raggedright\bfseries\hspace{0pt}\ignorespaces
Use in space
\end{minipage} \\ \hline
\endhead
\endlastfoot
\glspl{fpga} & Programmable circuits that are highly flexible in their applications and can adapt to changing mission needs. Power efficient, compared to \glspl{cpu} and \glspl{gpu} for specific tasks. & Development is slow and needs hardware expertise. Most store the layout of their circuit in ordinary memory cells, which radiation can upset (\cref{app:radiation}). & A popular alternative to \glspl{cpu} for space applications~\citep{antunes_fpga-based_2026}. \\ \hline
\glspl{gpu} & Parallel architecture chips commonly used for fast calculations, with wide applications to \gls{ai}. The most complex \gls{ai} training and inference is already largely performed using \glspl{gpu}. & Large power consumption and the resulting need for cooling. & Feasibility studies~\citep{parrack_will_2026} and recent experiments~\citep{singh_greetings_2025} have shown that it is feasible to deploy \glspl{gpu} in space. \\ \hline
\glspl{asic} & The highest power efficiency for their designed tasks, minimising the need for extensive cooling. & Limits in flexibility, as they are designed with specific applications in mind. High manufacturing costs and long development cycles%
. &  \\ \hline
\noalign{\vspace{6pt}}\caption{Chips that can run \gls{ai} in space.}\label{tab:app-hardware}
\end{longtable}

The
need for power in space can be addressed by large solar panels (at
higher cost) and by choosing specific orbits that optimise for sunlight.
Heat dissipation is typically the main constraint in space, due to the
lack of convective cooling. Cooling in space is therefore achieved
through directly radiating the heat, requiring a large radiator that
adds mass and cost.

\subsection{Radiation}\label{app:radiation}
This section explains how radiation affects electronics in orbit and how satellites are protected against it. It is relevant to our analysis for two reasons: a temporary radiation fault can look the same as a permanent failure, and radiation can make an \gls{ai} give a wrong answer with no sign of error.
Above the atmosphere, electronics are exposed to fast-moving charged
particles from three main sources. The Earth\textquotesingle s magnetic
field traps protons and electrons in two doughnut-shaped regions around
the planet, the Van Allen belts. Beyond the belts, atomic nuclei from
outside the solar system arrive at a low but steady rate as galactic
cosmic rays, and the Sun adds occasional bursts of protons during solar
storms \citep{ecss}.
Most of \gls{leo} lies below the belts, so a \gls{leo} satellite meets less
radiation than a satellite in \gls{meo} or \gls{geo} \citep{ecss}.
The exception is over the South Atlantic, where a weak spot in the
magnetic field lets the inner belt dip to lower altitudes \citep{dent}.
A \gls{leo} satellite whose orbit stays near the equator receives its highest
radiation as it crosses this region, known as the South Atlantic Anomaly \citep{campana}.
These particles damage electronics in two ways \citep{compendium}: 
damage that builds
up slowly, and damage from a single particle at a single moment
(\cref{tab:app-radiation-effects}).

\begin{longtable}[]{|
  >{\raggedright\arraybackslash\hspace{0pt}}p{(\columnwidth - 6\tabcolsep - 4\arrayrulewidth) * \real{0.22}}|
  >{\raggedright\arraybackslash\hspace{0pt}}p{(\columnwidth - 6\tabcolsep - 4\arrayrulewidth) * \real{0.43}}|
  >{\raggedright\arraybackslash\hspace{0pt}}p{(\columnwidth - 6\tabcolsep - 4\arrayrulewidth) * \real{0.35}}|}
\hline
\begin{minipage}[t]{\linewidth}\raggedright\bfseries\hspace{0pt}\ignorespaces
Effect
\end{minipage} & \begin{minipage}[t]{\linewidth}\raggedright\bfseries\hspace{0pt}\ignorespaces
What happens
\end{minipage} & \begin{minipage}[t]{\linewidth}\raggedright\bfseries\hspace{0pt}\ignorespaces
Consequence
\end{minipage} \\ \hline
\endhead
\endlastfoot
Slow build-up: trapped charge & Radiation leaves electric charge trapped inside a chip, and over the years this changes how its transistors behave & The chip stops working \\ \hline
Slow build-up: displaced atoms & The same exposure knocks atoms out of place & Gradually weakens solar cells and optical sensors \\ \hline
Single particle: upset & The particle flips one bit in memory & The chip is unharmed but holds a wrong value until the bit is corrected \\ \hline
Single particle: latch-up & The particle triggers a short circuit inside the chip & Can destroy the chip unless power is cut quickly \\ \hline
\noalign{\vspace{6pt}}\caption{How radiation damages electronics.}\label{tab:app-radiation-effects}
\end{longtable}
Either can make a
satellite suddenly stop responding, so the same symptom can have a
temporary or a permanent cause. The Horyu-2 nanosatellite, for example,
went silent for a month in 2012 after latch-ups in its on-board
computer, and then recovered \citep{masui_anomaly_2019}. 
Telling the two causes apart is the diagnosis problem behind the loss
scenarios in \cref{sec:loss-scenarios-ls}. Engineers protect satellites against these effects in three ways, with
different costs \citep[§6.5]{small_sat_6};
\citep{small_sat_8}. 
\Cref{tab:app-radiation-protection} compares them.

\begin{longtable}[]{|
  >{\raggedright\arraybackslash\hspace{0pt}}p{(\columnwidth - 6\tabcolsep - 4\arrayrulewidth) * \real{0.24}}|
  >{\raggedright\arraybackslash\hspace{0pt}}p{(\columnwidth - 6\tabcolsep - 4\arrayrulewidth) * \real{0.40}}|
  >{\raggedright\arraybackslash\hspace{0pt}}p{(\columnwidth - 6\tabcolsep - 4\arrayrulewidth) * \real{0.36}}|}
\hline
\begin{minipage}[t]{\linewidth}\raggedright\bfseries\hspace{0pt}\ignorespaces
Protection
\end{minipage} & \begin{minipage}[t]{\linewidth}\raggedright\bfseries\hspace{0pt}\ignorespaces
How
\end{minipage} & \begin{minipage}[t]{\linewidth}\raggedright\bfseries\hspace{0pt}\ignorespaces
Cost or limit
\end{minipage} \\ \hline
\endhead
\endlastfoot
Shielding & Surround the electronics with material to absorb part of the radiation & Adds mass and does little against cosmic rays \\ \hline
Radiation-hardened chips & Chips designed and built to withstand radiation & Take years to develop and qualify, so they lag commercial chips by many years. The Perseverance rover, launched in 2020, runs on a radiation-hardened version of a 1997 desktop processor \citep{mars,rover}. \\ \hline
Commercial chips designed to tolerate errors & Error-correcting memory stores extra bits so that flipped bits can be found and fixed; important circuits are tripled so that two good copies can outvote a faulty one; memory is regularly rewritten from a clean copy (scrubbing), and any component that stops responding is automatically reset \citep{small_sat_8} & The route most small satellites take. This trade works in \gls{leo} because the radiation is lower and each satellite is replaced after a few years anyway. \\ \hline
\noalign{\vspace{6pt}}\caption{How satellites are protected against radiation.}\label{tab:app-radiation-protection}
\end{longtable}

\gls{ai} chips fall into this third group, since \glspl{gpu} and \glspl{tpu} are commercial
chips built for data centres. Google tested how its own chip would cope
by exposing a Trillium \gls{tpu} to a proton beam. The most sensitive part was
the memory stacked beside the processor to feed it data. It began to
show irregularities after absorbing 2 krad (a unit of radiation dose),
about three times the dose Google expects over a five-year mission in
its planned orbit. The chip suffered no permanent failure up to the
highest dose tested, 15 krad \citep{beals_exploring_2025}.
\glspl{fpga}, the other common choice for \gls{ai} in space, have a weakness of their
own. Most store the layout of their circuit in ordinary memory cells, so
an upset there rewires the circuit itself, and these \gls{sram}-based \glspl{fpga}
must be scrubbed continuously. \glspl{fpga} with permanently fused connections
avoid the problem, but they cannot be reprogrammed after launch %
\citep{scrubbing,sram}.
Upsets matter for \gls{ai} in a further way, because a model can give a wrong
answer with no sign of failure. Most flipped bits in a
model\textquotesingle s learned numbers, or in the values it computes
along the way, change nothing visible. Some, however, change the output
without raising any error, a failure known as silent data corruption \citep{error_prop}. 
When researchers exposed
\glspl{gpu} running neural networks to neutron beams, they found that a single
fault could spread across many calculations running in parallel.
Error-correcting memory greatly reduced these silent errors \citep{convolutional}.  
How often this would
happen in orbit depends on the chip, its memory protection and its
orbit, and little data has been published from \gls{ai} accelerators actually
flying. Radiation in orbit can also be man-made. A nuclear explosion high above
the Earth fills the magnetic field with new trapped particles, creating
an artificial radiation belt. When the \gls{us} did this in 1962, about 400 km
above the Pacific in a test called Starfish Prime, the number of
electrons in the inner belt rose by several orders of magnitude. Seven
satellites failed within months, mostly because their solar cells were
damaged. The first failure attributed to the total radiation dose was that of
Telstar, a communication satellite launched the day after the test \citep{stassinopoulos}.
Software cannot repair damage of this kind, which matters for the threat
table in the \gls{c4isr} section (\cref{tab:military-ai-defences}).

\subsection{Computing moves into orbit}\label{app:orbital-compute}
This section summarises the current plans to put data centres and other computing in orbit. It gives the background for the industry developments discussed in \cref{sec:power-existing-ai} and for our expectation that more decisions may be taken on board in the future.
There has been extensive talk recently about putting data centres in
space \citep{suncatcher,parrack_will_2026}. 
Feasibility studies have shown that they could be a reality after 2030
\citep{parrack_will_2026}.
A space data centre could be used for both \gls{llm} inference and training,
especially as part of a constellation. Some companies are now testing whether computing in orbit is viable.
Starcloud trained and ran language models on an Nvidia H100 \gls{gpu} in orbit
in late 2025
\citep{singh_greetings_2025}, and Google launched a first prototype satellite carrying its \glspl{tpu}
with Planet in October 2026 \citep{google_suncatcher} (\cref{tab:power-ai-hardware-in-orbit}), with two more planned by early 2027
\citep{beals_exploring_2025}. SpaceX, which acquired xAI in early 2026, received conditional
\gls{fcc} authorisation in November 2026 for up to one million orbital data
centre satellites \citep{fcc_starmind_2026},
although it describes its orbital \gls{ai} compute plans as early stage
and warned investors in its pre-\gls{ipo} filing that these plans may not
be commercially viable \citep{not_commercially_viable}.
Whether orbital data centres are practical at scale is not
settled \citep{li_ai_2026}.
In all three cases the processors are meant to run computing workloads,
and none of them is in command and control of the satellites
themselves. \Cref{tab:power-ai-hardware-in-orbit} compares who has \gls{ai} hardware in
orbit. Together with the short contact windows described in
\cref{app:comms}, this move of computing into orbit is why decision-making
may start to shift from the ground onto the satellites themselves
(\cref{sec:military-c4isr-advantages}); \cref{app:edge_ai} outlines what
this could mean for control.

\section{The system and how we analyse it}\label{app:system}
This appendix provides supporting material for \cref{sec:system}. It describes the congestion in \gls{leo} that makes collision avoidance necessary, how quickly collisions could follow if it stopped, the limits of the method we use, the stakeholders and hazards behind the analysis, and the evidence for placing \gls{ai} in ground operations.

\subsection{Congestion in low Earth orbit}\label{app:leo-congestion}
Here, we describe the congestion in \gls{leo} behind the baseline in
\cref{sec:baseline_op}. We cover how fast the number of satellites is growing, how operators coordinate today, and why this growing workload is one reason to consider more automation.
Since the Soviet Union launched
Sputnik 1 \citep{nasa_dawn_nodate},
the first artificial satellite, thousands of satellites have been placed
into Earth orbit, and that number has grown exponentially since Starlink
began launching in 2019
\citep{bennett_holding_2026,ali_starlink_2026}. Currently, \gls{leo} holds nearly 90\% of all
operational satellites, a reversal from when \gls{geo} dominated
\citep{bennett_holding_2026,blatt_ucs_2023}. Starlink, the largest \gls{isp} megaconstellation, passed 10,000 active satellites in March 2026
\citep{spacecom_spacex_2026}, and the \gls{fcc} has authorised many more, like an
expansion
of Starlink's Gen2 constellation \citep{office_of_chairman_brendan_carr_fcc_2026} with an additional 7,500 bringing the
total to 15,000 satellites in January 2026 and up to
15,000 \gls{d2d} satellites \citep{lipscombe_fcc_2026} in October 2026. While these are
authorisations, and not satellites already in orbit, \gls{leo} is already
congested and more than 45,000 tracked objects orbited Earth as of 2024,
with every added satellite contributing to more conjunctions to screen
and more coordination between operators
\citep{nasa_make_2025}. Operators already receive a high volume of conjunction
alerts, and picking out the critical events manually becomes impractical
as that number increases
\citep{nasa_make_2025}, especially with the proposed increase in both the 
size and number of satellite constellations. For example, besides 
Starlink, at least four other \gls{leo} internet megaconstellations are 
planned, including two Chinese systems
\citep{bennett_holding_2026}, and the \gls{eu} is building
IRIS\textsuperscript{2}~\citep{european_commission_iris_nodate},
which is its own secure constellation and is presented as a European
alternative to Starlink
\citep{tessari_eu_2026}. As the workload of maintaining low conjunction risk grows, operators
may seek further automation to help assess alerts and coordinate manoeuvres. Learned \gls{ai} is one
possible approach, although growing workload alone does not establish that operators will adopt
it. \gls{esa}, for example, is funding a study of a
highly autonomous architecture for future satellite communications
constellations
\citep{european_space_agency_intelligent_nodate}. In another example, \gls{nasa}
Starling~\citep{friesen_nasa_2025}
partnered with SpaceX to demonstrate a space traffic coordination system
that allows different satellite operators to rapidly screen trajectories
and either claim or refuse manoeuvre responsibility for mitigating
conjunctions or close approaches
\citep{hendriks_starling_2025}.
Automated coordination is a promising avenue as coordination in \gls{leo} is
already challenging before more constellations or \gls{ai} is added. From
December 2025 to May 2026, Starlink's Gen 1 and Gen 2 satellites
performed
65,137 and 142,015 propulsive manoeuvres, respectively \citep{space_exploration_holdings_llc_spacex_2026}, triggered mainly when
the probability of collision exceeds 3 in 10 million or a predicted miss
distance is too small. The \gls{crash} clock (\cref{app:crash}) shows how much safety depends on
this manoeuvring.
\citep{parker_constraining_2026,parker_defining_2025} assume that operations become impractical above 10
conjunctions per month, stating that more frequent collision risk
mitigation would be impractical for most operators. Operators can also
lose the ability to influence a satellite without any \gls{ai}. For example, in their analysis,
\citep{parker_defining_2025} found that Starlink-1096 experienced a large number of conjunctions
around 440 km. Constellations avoid conjunctions among their own
satellites only if the constellation is actively managed \citep{parker_constraining_2026,parker_defining_2025}, so a satellite that can no longer manoeuvre becomes a hazard to
the satellites around it, in its shell, and at the altitudes it drifts
through.

\subsection{The \gls{crash} clock}\label{app:crash}
Here, we give the details of the \gls{crash} clock referred to in \cref{sec:baseline_op},
which illustrates the importance of collision avoidance as the orbital population
grows. The clock estimates how long it would take for a possible collision to occur if satellites stopped manoeuvring, so it shows how much time there would be to recover.
One study \citep{thiele_orbital_2026} measured how little slack this
leaves and concluded that if all manoeuvres stopped or
situational awareness were badly degraded, for example by a major solar
storm or catastrophic software issue, the expected time to a possible
catastrophic collision (\gls{crash} clock) showed a steep drop from 164 days in
2018 to 2.5 days in May 2026. This is not to be confused with the
``Kessler syndrome'', whose runaway takes decades or centuries to develop.
The \gls{crash} clock does not measure the onset of \gls{kcps}. Instead, it illustrates
how collision risk could change if manoeuvring or situational awareness were severely degraded.
The study's no-manoeuvre scenario assumes the operators stop manoeuvring across the population,
whereas our analysis focuses on loss of control within one Starlink-like operator. The study reports a
no-manoeuvre time of about six days for collisions involving Starlink in June 2025, compared with 5.5 days
for all objects \citep{thiele_orbital_2026}. These figures provide context for the density of the
orbital environment; they do not estimate the outcome of a loss of control affecting only one
operator. Under the study's no-manoeuvre and no-orientation-control assumptions, 
there was a 17\% chance, as of June 2025, of a close approach that could lead to a collision within 
24 hours \citep{thiele_orbital_2026}.

\subsection{Limitations of the \gls{stpa} methodology}\label{app:stpa_limits}
Here, we set out the limitations of the \gls{stpa} methodology described in \cref{sec:sys-stpa}. They concern what the method can say about \gls{ai} whose inner workings cannot be inspected, and which uses of \gls{ai} we leave out of the analysis. While \gls{stpa} allows the control structure to be modelled at every level,
it is not able to see inside a learned controller's internal
representations (e.g. a neural network based controller), so its unsafe
behaviours cannot be listed exhaustively. The assumptions and behaviour
that matter for safety, however, can still be modelled. An \gls{ai} system can operate exactly as it was trained and still lead to hazardous outcomes
\citep{barrett_stampstpa_2026}. Our approach does not assume that the \gls{ai} will always produce a correct
output. Instead we specify unsafe outputs and examine whether the surrounding control structure - for example,
limits on authority, feedback, recovery time and a safety cage - could contain their effects.
We examine selected scenarios rather than every possible output, so the analysis does not establish
that the surrounding structure contains every risk.
Verification is costly even
for a tree-search planner, since many trials are needed to verify the
risk involved \citep{kuhl_markov_2025}. For agentic systems, test results provide evidence about behaviour
under the conditions tested, but may not capture all conditions or behaviours encountered
after deployment \citep{richard_testing_2026}. The
Deep Space 1 deadlock example shows the same limit for explicitly
modelled, symbolic software. Because hazards appear even in well-tested
systems, we do not claim our analysis surfaces every risk. We also do not analyse \gls{ai} used in developing Ground Ops software, for
example, engineers using \gls{ai} assistants to design new shells or to
write/update the path planning or screening code. Errors introduced here
would enter the system as software or design faults rather than as
control actions, and could be subject to verification that flight
software normally undergoes before deployment. Flaws inserted
deliberately, by a compromised or secretly loyal assistant, could be
designed to pass such checks, which relates this pathway to the cyber
risks in \cref{sec:cyber}.
What could potentially benefit from an \gls{llm} would be designing new shells
and updating planning software, which is engineering work done before
operations, and there will be more of it as more constellations and
shells are added. None of the examples in \cref{tab:loss-ground-ops-jobs} is
documented as part of Starlink operations; they illustrate future
uses based on the direction current proposals are taking.

\subsection{Stakeholders and hazards}\label{app:stakeholders}
Here, we list the stakeholders behind the losses in \cref{tab:system-losses}, and give examples and notes on individual hazards in \cref{tab:loss-hazards}. \Cref{tab:system-stakeholders} shows what each stakeholder values and which losses it wants to avoid, which is the starting point of an \gls{stpa} analysis.

\begin{longtable}[]{|
  >{\raggedright\arraybackslash\hspace{0pt}}p{(\columnwidth - 6\tabcolsep - 4\arrayrulewidth) * \real{0.3333}}|
  >{\raggedright\arraybackslash\hspace{0pt}}p{(\columnwidth - 6\tabcolsep - 4\arrayrulewidth) * \real{0.3333}}|
  >{\raggedright\arraybackslash\hspace{0pt}}p{(\columnwidth - 6\tabcolsep - 4\arrayrulewidth) * \real{0.3333}}|}
\hline
\begin{minipage}[t]{\linewidth}\raggedright\bfseries\hspace{0pt}\ignorespaces
Stakeholder
\end{minipage} & \begin{minipage}[t]{\linewidth}\raggedright\bfseries\hspace{0pt}\ignorespaces
Values and goals
\end{minipage} & \begin{minipage}[t]{\linewidth}\raggedright\bfseries\hspace{0pt}\ignorespaces
Losses to avoid
\end{minipage} \\ \hline
\endhead
\endlastfoot
Launching state (e.g. \gls{us} government) & Lead in space exploration, communications, technology, defence,
cybersecurity, and frontier \gls{ai} & Reputational harm as the leading nation; paying (compensation) for
damages; regulatory or international sanctions (L5). \\ \hline
Operator (e.g. SpaceX) & Provide reliable internet service, especially in remote areas. Lead in
space and \gls{ai} technology, be the primary constellation maker (vertical
integration: production, hardware, \gls{c2}, maintenance) & Reputational and regulatory harm; lawsuit; loss of government contracts
(L5), loss of own satellites (L2); loss of critical service (L3). Named
by SpaceX itself: loss or degradation of satellites and of reliable
service from collisions (L2, L3)~\citep{space_exploration_technologies_corp_prospectus_2026}; orbits left unusable by a cascading collision after a
cyber attack (L4); loss or degradation of service from failures of its
computer systems, including \gls{ai} tools (L3). \\ \hline
Customers (e.g. internet, maritime, military, other \gls{leo} users) and the
general public. & Reliable service; safety of assets; personal safety; relay of sensitive
data and surveillance (military). & Loss of service (L3), damage to ships and aircraft (L2); death or injury
on the ground, at sea or in the air (L1); environmental damage and loss
of usable \gls{leo} (L4); leak of sensitive military or surveillance data
(L6). \\ \hline
Crewed operators and crew (e.g.\ \gls{iss}, \gls{nasa}, Tiangong) & Complete science and engineering missions, astronaut safety. & Damage to station, from minor to total loss (L2); death or injury to
crew (L1); loss of mission (L3). \\ \hline
Other states and operators (other launching states and other
constellation operators) & Presence in \gls{leo}; be a leading service provider with their own
constellation & Damage to their satellites (L2); financial loss, including damage left
uncompensated when fault cannot be shown (L5). \\ \hline
\noalign{\vspace{6pt}}\caption{Stakeholders, their goals and the losses they want to
avoid}\label{tab:system-stakeholders}
\end{longtable}

\subsubsection{Notes on the hazards}\label{app:hazard_notes}
These notes explain hazards that need more context than the table allows, using past incidents where they exist.
H1, a separation violation, can contribute to L1-L5. Crewed stations are the
clearest case, and SpaceX keeps Starlinks out of a keep-out volume
around them in order to protect the crew and minimise
the impact on station operations
\citep{starlink_gnc_team_starlink_2022}. Debris has already put the \gls{iss} crew in danger when Russia's
2021 anti-satellite test destroyed one of its own satellites (Cosmos
1408), creating more than 1,500 pieces of trackable debris
\citep{noauthor_russian_2021}, and the \gls{iss} crew sheltered in their spacecraft
for two passes
\citep{nasa_nasa_nodate}. This was not due to Starlink, but it depicts a separation
violation near a crewed station, whatever the other object is. As
manoeuvres grow in number due to increased volume, a temporary lapse,
from an orbit-determination error or a small miscommunication between
operators, will have increasingly catastrophic potential consequences
\citep{thiele_orbital_2026}.
Before modern space management, insufficient manoeuvre plan information
between operators was the main cause of the 2009 Iridium-Cosmos
collision \citep{thiele_orbital_2026}. H4 (operators lose command) and H8 (the satellite acts on
unauthorised inputs) remain separate, because a satellite could act on
unauthorised inputs while operators keep command. H6 and H8 concern
unauthorised access and inputs, which could arise through mistakes or misconfiguration
as well as deliberate action. We retain them in \cref{tab:loss-hazards} for completeness, and deliberate adversarial pathways are  considered in \cref{sec:cyber}. H10
applies to Starlink as well. A Starlink satellite component was found on the ground in Canada after a launch anomaly left the satellite in a low orbit from which it could not raise itself against atmospheric drag. SpaceX investigated whether the unusual deployment and resulting satellite orientation contributed to the component surviving re-entry \citep{wright_satellite_2026, spacex_starlink_demisability_nodate}.

\subsection{Why and where \gls{ai} would enter Ground Ops}\label{app:why_ai}
Here, we give the evidence and the published proposals behind our choice, in \cref{sec:sys-ground}, to place \gls{ai} in Ground Ops. \Cref{tab:app-ai-proposals} lists the proposals, and the text that follows explains why operators may turn to \gls{ai} and what SpaceX itself has said about the risks.

\begin{longtable}[]{|
  >{\raggedright\arraybackslash\hspace{0pt}}p{(\columnwidth - 8\tabcolsep - 5\arrayrulewidth) * \real{0.20}}|
  >{\raggedright\arraybackslash\hspace{0pt}}p{(\columnwidth - 8\tabcolsep - 5\arrayrulewidth) * \real{0.24}}|
  >{\raggedright\arraybackslash\hspace{0pt}}p{(\columnwidth - 8\tabcolsep - 5\arrayrulewidth) * \real{0.38}}|
  >{\raggedright\arraybackslash\hspace{0pt}}p{(\columnwidth - 8\tabcolsep - 5\arrayrulewidth) * \real{0.18}}|}
\hline
\begin{minipage}[t]{\linewidth}\raggedright\bfseries\hspace{0pt}\ignorespaces
Proposal
\end{minipage} & \begin{minipage}[t]{\linewidth}\raggedright\bfseries\hspace{0pt}\ignorespaces
Who
\end{minipage} & \begin{minipage}[t]{\linewidth}\raggedright\bfseries\hspace{0pt}\ignorespaces
What the \gls{ai} would do
\end{minipage} & \begin{minipage}[t]{\linewidth}\raggedright\bfseries\hspace{0pt}\ignorespaces
Status
\end{minipage} \\ \hline
\endhead
\endlastfoot
\gls{cream} & \Gls{esa}~\citep{flohrer_update_2020} & Automate collision avoidance, with machine learning considered for the decision making, to reduce the need for 24/7 expert workload & Research effort \\ \hline
Anomaly-monitoring agent & Aerospace Corporation and Google Public Sector~\citep{the_aerospace_corporation_aerospace_2026} & Monitors every satellite in a proliferated \gls{leo} constellation for anomalous behaviour and helps engineers find likely causes & Proof of concept \\ \hline
Specialised software agents & \Gls{ntu} and Fusic~\citep{noauthor_ntu_2026} & Carry out selected routine constellation tasks under human supervision & Research agreement \\ \hline
\gls{vsgs} & Booz Allen~\citep{noauthor_booz_nodate} & Automated command and control that tasks and re-tasks satellites without human intervention & Marketed product\\ \hline
Tree-search planner & \citep{kuhl_markov_2025} & Collision avoidance; some methods reduced fuel use and risk compared with rule-based baselines under the simulated conditions & Simulation \\ \hline
\noalign{\vspace{6pt}}\caption{Published proposals and studies for \gls{ai} in constellation operations.}\label{tab:app-ai-proposals}
\end{longtable}

As noted in \cref{sec:sys-ground}, growing operational workload is one motivation for considering
\gls{ai} in Ground Ops. Starlink's avoidance manoeuvres have historically doubled about every
six months \citep{thiele_orbital_2026}. This partly reflects SpaceX lowering its own threshold: its healthy, on-station satellites manoeuvre at a collision probability of $3\times10^{-7}$, more than two orders of magnitude below the stated industry threshold of $10^{-4}$ \citep{space_exploration_holdings_llc_spacex_2026}. \Gls{esa}'s \gls{cream} effort aims to automate
collision avoidance, with machine learning considered for the decision
making, in order to reduce the need for 24/7 expert workload
\citep{flohrer_update_2020}, at a time when a typical \gls{leo} satellite can receive
hundreds of conjunction alerts every week
\citep{gmv_gmv_2022}. Fixed models can also perform poorly under conditions they were not
designed to handle, as the February 2022 storm example illustrates (\cref{sec:loss-cmd}). In simulation, some tree-search methods reduce average fuel use and risk compared with rule-based
baselines under the conditions studied \citep{kuhl_markov_2025}.
Agentic \gls{ai} is already being proposed for constellation operations, and
as constellations grow in size (e.g. the \gls{fcc} authorisations in \cref{app:leo-congestion}), critical signals can get lost in a deluge of data, and
on-call engineers spend critical minutes correlating data themselves to
judge whether an alert is a genuine threat. The
Aerospace Corporation and Google Public Sector~\citep{the_aerospace_corporation_aerospace_2026} built a proof of concept agentic
\gls{ai} tool that monitors every satellite in a proliferated \gls{leo}
constellation for anomalous behaviour and helps engineers find likely
causes.
\Gls{ntu}
and Fusic~\citep{noauthor_ntu_2026} expect ground teams to manage more spacecraft, communication
windows and data, and note that operations relying on manual routine
tasks may become hard to scale. They plan specialised \gls{ai} software agents
that could carry out selected routine constellation tasks under human
supervision
\citep{noauthor_ntu_2026}.
Agents have mostly been proposed to help monitor, advise or act under
supervision, although at least one vendor already markets ground-system
agents for automated command and control that task and re-task
satellites without human intervention
\citep{noauthor_booz_nodate}. None of these agent proposals targets onboard command and
control. These examples illustrate the ground-based uses of \gls{ai} that inform our 
placement assessment in \cref{sec:sys-ground}. We therefore focus our analysis on the
Ground Ops control loop. SpaceX's own prospectus lists \gls{ai} among
the risks to its systems. Its risk factor on computer and data systems
covers Starlink services and names prompt injection, hallucinations,
errors and \gls{ai} agents among the risks of its internal and third-party \gls{ai}
tools
\citep{space_exploration_technologies_corp_prospectus_2026}. The filing does not state which \gls{ai} tools touch Starlink's
operations. However, we assume that with one company (SpaceX) owning
both xAI, maker of the frontier model Grok, and the constellation
(Starlink), a general-purpose model or agent taking over ground software
roles in the future is plausible. If such a system were used in Ground Ops,
the failure modes SpaceX identifies for its \gls{ai} tools could also be
relevant to that deployment.

\section{Analysis of Loss of Control}\label{app:loc_general}
This appendix provides supporting material for \cref{sec:loss}. It reviews definitions of 
\gls{loc} and their relationship to \gls{stpa}, discusses additional controller interactions
and future onboard \gls{ai}, and presents the full baseline \glspl{uca} and selected 
loss scenarios.

\subsection{Definition of Loss of Control}\label{app:loc_definitions}
Here, we review how others define \gls{loc} and explain where our own definition comes from. This is needed because the term is used differently in \gls{ai} safety, where it usually refers to the \gls{ai} itself, and in space regulation, where it refers to the spacecraft.
There is a range of definitions in the literature for \gls{loc}, with no
overarching consensus on what the term means
\citep{stix_loss_2025}, and
the widely cited ones assume a general-purpose \gls{ai}. \Cref{tab:app-loc-definitions} lists them.

\begin{longtable}[]{|
  >{\raggedright\arraybackslash\hspace{0pt}}p{(\columnwidth - 6\tabcolsep - 4\arrayrulewidth) * \real{0.22}}|
  >{\raggedright\arraybackslash\hspace{0pt}}p{(\columnwidth - 6\tabcolsep - 4\arrayrulewidth) * \real{0.50}}|
  >{\raggedright\arraybackslash\hspace{0pt}}p{(\columnwidth - 6\tabcolsep - 4\arrayrulewidth) * \real{0.28}}|}
\hline
\begin{minipage}[t]{\linewidth}\raggedright\bfseries\hspace{0pt}\ignorespaces
Source
\end{minipage} & \begin{minipage}[t]{\linewidth}\raggedright\bfseries\hspace{0pt}\ignorespaces
Definition
\end{minipage} & \begin{minipage}[t]{\linewidth}\raggedright\bfseries\hspace{0pt}\ignorespaces
Scope
\end{minipage} \\ \hline
\endhead
\endlastfoot
RAND~\citep{noauthor_examining_nodate} & ``situations in which human oversight fails to adequately constrain an autonomous, general-purpose \gls{ai}'' & General-purpose \gls{ai} \\ \hline
The International \gls{ai} Safety Report~\citep{bengio_international_2025} & ``hypothetical future scenarios in which one or more general-purpose \gls{ai} systems come to operate outside of anyone\textquotesingle s control, with no clear path to regaining control'' & General-purpose \gls{ai} \\ \hline
\Gls{eu} General-Purpose \gls{ai} Code of Practice~\citep{european_commission_general-purpose_2025} & ``risks from humans losing the ability to reliably direct, modify, or shut down a model'' & General-purpose \gls{ai} models \\ \hline
\citep{stix_loss_2025} & A graded \gls{loc} taxonomy, based on severity and persistence, that distinguishes between deviation, bounded \gls{loc}, and strict \gls{loc} & Proposed due to the absence of a set definition \\ \hline
\Gls{fcc}, 47 C.F.R. § 25.114~\citep{noauthor_applications_2026} & Applicants must state whether ``the space station operator has assessed and limited the probability that the space station(s) will become a source of debris by collision with small debris or meteoroids that would cause loss of control and prevent disposal.'' & Physical sense, already used in space regulation \\ \hline
\citep{chin_reframing_2026} & A working definition of control anchored to the ``setting and getting of goals'', and a framework for control which can then be used to discuss \gls{loc} & Any controller; the basis of our definition (\cref{sec:op_def_loc}) \\ \hline
\noalign{\vspace{6pt}}\caption{Definitions of loss of control.}\label{tab:app-loc-definitions}
\end{longtable}

\citep{chin_reframing_2026} argue that definitions of \gls{loc} benefit from first establishing 
what it means to be in control. Following this approach, our operational definition 
in \cref{sec:op_def_loc} asks whether a controller can reliably set or revise goals,
achieve them, and enforce constraints within the time available. We apply it to specific 
levels of the satellite system, rather than only to control over a general-purpose \gls{ai}.

\subsection{Limitations of our definition of LoC}\label{app:limitations_loc}
Here, we discuss how our definition differs from narrower ones and what it leaves out. The main difference is that we count losses of control that do not require a highly capable \gls{ai}.
\citep{chin_reframing_2026} note that control can be lost to \gls{ai} ``far below the level of
superintelligence''. Using a narrower definition of \gls{loc},
the International \gls{ai} Safety Report states that ``there is broad
consensus that current general-purpose \gls{ai} lacks the capabilities to 
pose this risk'' and that ``expert opinion on the likelihood of loss of
control within the next several years varies greatly'' 
\citep{bengio_international_2025}. These statements concern different 
definitions of \gls{loc}. The risk depends on the authority 
given to the \gls{ai}, the tasks it performs and the controls available to detect and contain 
errors. We use \gls{stpa} to examine how these factors interact at different levels of the 
control structure.
The \gls{eu} General-Purpose \gls{ai} Code of Practice considers the ability to direct, 
modify or shut down a model \citep{european_commission_general-purpose_2025}. In our 
control structure, this concerns the relationship between operators and the \gls{ai}. 
A failure of that relationship could also contribute to H4 if it prevents operators from 
commanding, overriding or shutting down satellite software, but the two are not automatically 
equivalent. In the configurations analysed here, we assume that operator 
override and shutdown  of the \gls{ai} take effect when commanded. Failures 
of those controls are left for future work (\cref{sec:loss-ucas-ai}).

\subsection{Loss of control and \gls{stpa}}\label{app:loc_stpa}
Here, we explain how our definition of \gls{loc} fits the hierarchical control structure used in \gls{stpa}. The key point is that control can be lost at one level, such as a single satellite, without being lost at the level above.
Since an \gls{stpa} controller pursues both goals and enforces constraints,
control can be stated at any level of the control structure.
As defined by \citep{leveson_stpa_2018}, ``each entity has control and authority over the
entities immediately below it, and each entity is likewise subject to
control and authority from the entities immediately above''. A controller can itself be 
subject to control from a higher level \citep{leveson_stpa_2018}. A control relationship 
may fail because a controller cannot set or revise a goal for the process below, or because 
the process does not carry out an issued command, for example, if the command does not 
arrive or is not acted on.
\Gls{stpa} treats the second case explicitly, since hazards ``can also be
caused without a \gls{uca} if control actions are improperly executed or not
executed''
\citep{leveson_stpa_2018}, including when a control action ``is received by
actuator(s) but actuator(s) do not respond''.
This framing applies at every level. \Gls{loc} at a lower level need not
propagate upwards. For instance, a single unmanoeuvrable satellite does
not stop SpaceX from operating, while a constellation-wide disruption
could. An \gls{ai} could sit inside a controller at any level, and can affect
control downwards through the commands it issues, and upward through its
decision to carry out the commands it receives and what feedback it
reports.
 In the example in \cref{sec:loss-control}, ground
operations lose control if they can no longer update a satellite's
reference trajectory, or if the onboard software no longer
tracks it. \Gls{loc} is therefore not a loss in itself but a state from which
one or more hazards and losses can follow. For example, a satellite that
can no longer manoeuvre may violate separation, miss its slot and
re-enter uncontrolled. Each use of the definition names the controller,
the goal, the capability lost (setting or revising the goal, achieving
it, or enforcing a constraint), the time available, and whether control
can be regained \citep{chin_reframing_2026}. Being in control does not require
operators to direct every action in real time \citep{chin_reframing_2026}, so
planned autonomy is not automatically \gls{loc}. For example, operators may set 
and revise a Mars rover's goals while it carries out activities autonomously. 
Likewise, the baseline constellation delegates collision-avoidance actions to
onboard software (\cref{sec:baseline_op}). In each case, whether control is 
retained depends on the goal, the available feedback and whether intervention 
or recovery remains possible within the relevant time. Control is lost when goals
can no longer reliably be set, revised or met in the time the process
allows, whether or not the autonomy was intended. For instance, a rover
operating alone, as on Mars today, differs from a constellation in who
is affected, since a rover that fails affects only its own mission. A
Starlink constellation shares its shell with other operators and passes
near crewed stations. For healthy on-station and orbit-transferring 
satellites, onboard collision-avoidance manoeuvres can be planned within 
12 or 6 hours of closest approach, respectively 
\citep{noauthor_starlink_nodate}. The time until the next conjunction 
therefore constrains how long operators have to make a correction. 
\Cref{sec:loss-stpa} models the baseline control structure of a
Starlink-like constellation in detail, and applies our working
definition at each of its levels. We then place \gls{ai} at the ground
operations level and trace the risk it introduces in the control
structure. Onboard \gls{ai} is left for future work (\cref{app:edge_ai}).

\subsection{Other controller interactions}\label{app:other_interactions}
Here, we discuss the two further cases of controller interaction referred to in \cref{sec:loss-scenarios-ls}: a second \gls{ai} that competes for the same satellites, and an \gls{ai} that replaces the planning and screening tools instead of using them.
A separate case arises if a communications-planning \gls{ai} and Ground Ops need 
the same satellite link, contact window or attitude, and the system does not reserve 
sufficient capacity for an urgent operational command. The communications controller 
could allocate that resource to service traffic while Ground Ops needs it to send a 
restore or stand down. A correctly chosen command could then arrive too late or fail to be 
carried out in time. This is a possible interaction between the communications and 
collision-avoidance loops (\cref{sec:cyber-two-loops}); whether it applies to Starlink 
depends on its architecture and operational details, which are not public.
Another flavour of controller interaction arises if an \gls{ai} replaces the
path planning and screening algorithms rather than calling them as
tools. In the baseline, screening is an independent check on the
planner, since it tests every planned trajectory against crewed stations \citep{starlink_gnc_team_starlink_2022}. If planning and screening rely on the same
\gls{ai}, data or assumptions, a shared error could undermine the independence
of the check. For example, if both rely on the same incorrect interpretation
of a station's announced manoeuvre, the resulting conflict could pass through
planning and screening unnoticed. A missed conflict could result
in no updated trajectory being provided (UCA1), while an unsafe updated trajectory
could be provided (UCA4). Under our assumed control actions, the variant provides
new causes for existing \glspl{uca}; it does not necessarily require a new 
satellite-facing \gls{uca}. We do not analyse this variant further, since an \gls{ai} 
is unlikely to replace these algorithms (\cref{sec:loss-jobs}).

\subsection{Future work: \gls{ai} at the edge}\label{app:edge_ai}
Computing in orbit today is described in \cref{app:orbital-compute}. Here, we outline some of the problems that could arise if \gls{ai} moved onto onboard command and control, which we leave for future work (\cref{sec:loss-edge}). We look at two of them: errors caused by radiation, and interactions between an onboard \gls{ai} and one on the ground.
The first is radiation, which can make \gls{ai} hardware give wrong answers
without any sign of failure (\cref{app:radiation}). In
ground beam tests of one type of commercial edge \gls{ai} chip (Google's Coral
Edge \gls{tpu}) running image classification and segmentation models,
\citep{coelho_thinking_2026} found that radiation mostly produced wrong outputs with no
error flag, and that once a fault occurred, the image classifier's low-confidence inferences were more likely to change than its confident
ones. How such silent errors would affect edge \gls{ai}, for example in
megaconstellation collision avoidance or attitude control, is an open
question. Silent onboard errors could create a related
oversight problem if operators 
receive an incorrect output without an indication of the underlying hardware fault. 
Whether they can detect or recover from it would depend on the available telemetry and 
safeguards. One possible mitigation is to harden sensitive parts of a model; for example,
\citep{coelho_thinking_2026} estimate that running the most sensitive layer three times 
would reduce critical failures by 13\% with 0.43\% performance overhead in one model.
The second concerns interactions between controllers. We assume the \glspl{uca} of the onboard collision avoidance, its burns and
ducking slews, which we did not enumerate, would stay the same whether
pre-programmed software or an \gls{ai} decides them, as long as the \gls{ai} issues
the same control actions as the software it replaces (\cref{sec:loss-ucas-ai}). An onboard or edge \gls{ai} can, however, introduce
\gls{ai}-\gls{ai} interactions between the Ground Ops \gls{ai} in our scenarios and the
satellites. We already mention the possibility of \gls{ai}-\gls{ai} interaction
between the Ground Ops \gls{ai} and the \gls{ai} that schedules communication
services (\cref{app:other_interactions}; \cref{sec:cyber}). With edge
\gls{ai}, the ground \gls{ai} would also rely on feedback from the onboard \gls{ai}, such
as predicted ephemerides, manoeuvre plans and health telemetry, so an
error in one could pass to the other. An onboard \gls{ai} could also trigger
actions before the ground verifies them \citep{li_ai_2026}, for example by
putting the satellite into safe mode or skipping a manoeuvre based on an
incorrect model of its own health or the radiation environment. Both
kinds of interaction, whether between \glspl{ai} on the ground (horizontal) or
between the ground and satellites (vertical), would need their own \gls{stpa}
analysis, and we see this as a future step.

\subsection{Full unsafe control actions and loss scenarios}\label{app:loc_tables}
Here, we give the complete tables behind the analysis in \cref{sec:loss}, which shows only a selection.
\Cref{tab:app-ucas-full} lists the baseline \glspl{uca} identified for the
Ground Ops-to-satellite control loop. \Cref{tab:app-loss-scenarios-full} expands
the selected scenarios summarised in \cref{tab:loss-scenarios}. Scenario IDs ending in
-0 describe the baseline, -a describes \gls{ai} proposals subject to human approval, 
and -b describes \gls{ai} action with human override (\cref{sec:loss-where-ai}).

{\footnotesize
\begin{longtable}[]{|
  >{\raggedright\arraybackslash\hspace{0pt}}p{(\columnwidth - 14\tabcolsep - 8\arrayrulewidth) * \real{0.11}}|
  >{\raggedright\arraybackslash\hspace{0pt}}p{(\columnwidth - 14\tabcolsep - 8\arrayrulewidth) * \real{0.22}}|
  >{\raggedright\arraybackslash\hspace{0pt}}p{(\columnwidth - 14\tabcolsep - 8\arrayrulewidth) * \real{0.08}}|
  >{\raggedright\arraybackslash\hspace{0pt}}p{(\columnwidth - 14\tabcolsep - 8\arrayrulewidth) * \real{0.08}}|
  >{\raggedright\arraybackslash\hspace{0pt}}p{(\columnwidth - 14\tabcolsep - 8\arrayrulewidth) * \real{0.19}}|
  >{\raggedright\arraybackslash\hspace{0pt}}p{(\columnwidth - 14\tabcolsep - 8\arrayrulewidth) * \real{0.14}}|
  >{\raggedright\arraybackslash\hspace{0pt}}p{(\columnwidth - 14\tabcolsep - 8\arrayrulewidth) * \real{0.18}}|}
\hline
\begin{minipage}[t]{\linewidth}\raggedright\bfseries\hspace{0pt}\ignorespaces
\textbf{Control action}
\end{minipage} & \begin{minipage}[t]{\linewidth}\raggedright\bfseries\hspace{0pt}\ignorespaces
\textbf{\gls{uca} type and description}
\end{minipage} & \begin{minipage}[t]{\linewidth}\raggedright\bfseries\hspace{0pt}\ignorespaces
\textbf{Hazards}
\end{minipage} & \begin{minipage}[t]{\linewidth}\raggedright\bfseries\hspace{0pt}\ignorespaces
\textbf{Losses}
\end{minipage} & \begin{minipage}[t]{\linewidth}\raggedright\bfseries\hspace{0pt}\ignorespaces
\textbf{Controller constraint}
\end{minipage} & \begin{minipage}[t]{\linewidth}\raggedright\bfseries\hspace{0pt}\ignorespaces
\textbf{Goal affected}
\end{minipage} & \begin{minipage}[t]{\linewidth}\raggedright\bfseries\hspace{0pt}\ignorespaces
\textbf{Response window}
\end{minipage} \\ \hline
\endhead
\endlastfoot
Reference trajectory & UCA1 (Not provided): No updated trajectory when the current one conflicts with a crewed station & H1 & L1-L5 & C1: provide it when a station conflict exists & Separation (revise) & Before the latest departure time that clears the conflict (assumed) \\ \hline
Reference trajectory & UCA2 (Not provided): No orbit raising trajectory in insertion orbit & H7 & L3, L5 & C2: provide it to every satellite in insertion orbit & Slot (set); mission performance unless tied to H1 & Schedule \\ \hline
Reference trajectory & UCA3 (Not provided): no deorbit trajectory at end of life & H3, H10 & L1, L2, L4, L5 & C3: provide it at end of life & Disposal (set) & Before the satellite loses manoeuvrability (criteria not public) \\ \hline
Reference trajectory & UCA4 (Provided): Trajectory passes inside a crewed station’s keep-out volume & H1 & L1-L5 & C4: never inside $\pm$5 / $\pm$1000 / $\pm$40 km & Separation (wrong goal set) & Before uplink \\ \hline
Reference trajectory & UCA5 (Provided): Trajectory intersects another Starlink’s & H1 & L1-L5 & C5: Keep at least a minimum safe distance (not public) from other Starlinks & Separation (wrong goal set) & Before uplink \\ \hline
Reference trajectory & UCA6 (Provided): Trajectory to a wrong or occupied slot & H1, H7 & L1-L5 & C6: provide only the assigned unoccupied slot. & Slot and separation (wrong goal set) & Before uplink \\ \hline
Reference trajectory & UCA7 (Too late): updated trajectory arrives after the current one stopped being safe & H1, H7 & L1-L5 & C7: provide trajectory before the latest departure time & Separation (revise) & Latest departure time (assumed) \\ \hline
Reference trajectory & UCA8 (Out of order): Superseded trajectory arrives after a new one is active. & H1, H2 & L1-L5 & C8: provided trajectory should never be older than the active one & Trajectory (stale goal) & Before uplink \\ \hline
Reference trajectory & UCA9 (Too early): Updated while the onboard burn plan is committed. & H1, H2 & L1-L5 & C9: do not provide a trajectory inside the commit window. & Trajectory (ground and onboard goals conflict) & Commit window (plans up to 48 h ahead). \\ \hline
Stand down & UCA10 (Not provided): No stand down when the other operator has agreed to manoeuvre & H1 & L1-L5 & C10: Stand down when the other operator will manoeuvre & Separation (revise) & Before the onboard burn is committed (not public) \\ \hline
Stand down & UCA11 (Provided): Stand down when the other operator has not agreed or has withdrawn its agreement & H1 & L1-L5 & C11: Stand down only once confirmation is received & Separation (revise) & Until closest approach \\ \hline
Stand down & UCA12 (Too late): Stand down after the onboard burn is committed & H1 & L1-L5 & C12: Stand down before a burn is committed & Separation (revise) & None once the burn is committed, so it must be caught before (assumed). \\ \hline
Stand down & UCA13 (Applied too long): Stand down stays active after the plan changed & H1 & L1-L5 & C13: lift stand down when no longer needed & Separation (revise) & Until the release is sent but not after the conjunction is cleared \\ \hline
Restore & UCA14 (Not provided): No restore for a transient fault, with a conjunction left above $10^{-5}$ & H1, H3 & L1-L5 & C14: restore it & Separation (revise) & Minimum lead time for autonomous manoeuvre \\ \hline
Restore & UCA15 (Provided): Restore when the fault is not cleared & H1, H2 & L1-L5 & C15: do not restore while the fault is uncleared & Trajectory and separation (revise) & Before the restore command is sent \\ \hline
Restore & UCA16 (Too late): Restore after the autonomous manoeuvre needs it & H1 & L1-L5 & C16: restore early enough & Separation (revise) & Minimum lead time (not public) \\ \hline
Restore & UCA17 (Provided): Restore while a stand down is active for that satellite & H1 & L1-L5 & C17: do not restore a satellite under an active stand down & Separation (revise) & Before the restore is sent \\ \hline
Drag & UCA18 (Not provided): No drag for a degraded satellite with a conjunction left above $10^{-5}$ & H1 & L1-L5 & C18: Use drag when it is feasible and needed to clear a conjunction & Separation (revise) & Drag lead time (not public) \\ \hline
Drag & UCA19 (Provided): Drag towards another conjunction or off the published trajectory & H1, H2 & L1-L5 & C19: no drag towards new conjunction or unpublished trajectory & Separation and trajectory (wrong goal set) & Before drag window starts \\ \hline
Drag & UCA20 (Too late): Drag after it can no longer change the geometry & H1 & L1-L5 & C20: Start at least a minimum safe time before closest approach. & Separation (revise) & Drag lead time \\ \hline
Drag & UCA21 (stopped too soon/applied too long): Drag attitude stopped before cleared, or held after. & H1, H2, H7 & L1-L5 & C21: hold until cleared, then stop & Separation, trajectory, slot (revise) & Until conjunction clears \\ \hline
\noalign{\vspace{6pt}}\caption{Baseline unsafe control actions (without \gls{ai}) and their constraints, for the ground operations to satellite control action loop.}\label{tab:app-ucas-full}
\end{longtable}
}

In \cref{tab:app-ucas-full}, \glspl{uca} 12, 13, 15, 17, 19, 20 and 21 describe unsafe 
cases that we assume for the analysis and have not identified in SpaceX's public 
documentation. For \glspl{uca} 6, 8 and 9, the operational context is sourced, but 
the specific unsafe case is derived for this analysis. \gls{uca}17 also assumes that 
restore re-enables autonomous avoidance while stand down is active. Public sources do not 
establish that behaviour. We keep the assumed \glspl{uca} because
\gls{stpa} derives \glspl{uca} systematically from the control structure and
can surface control actions that the system's owner itself has not
surfaced or documented.

{\footnotesize
\begin{longtable}[]{|
  >{\raggedright\arraybackslash\hspace{0pt}}p{(\columnwidth - 10\tabcolsep - 6\arrayrulewidth) * \real{0.09}}|
  >{\raggedright\arraybackslash\hspace{0pt}}p{(\columnwidth - 10\tabcolsep - 6\arrayrulewidth) * \real{0.13}}|
  >{\raggedright\arraybackslash\hspace{0pt}}p{(\columnwidth - 10\tabcolsep - 6\arrayrulewidth) * \real{0.43}}|
  >{\raggedright\arraybackslash\hspace{0pt}}p{(\columnwidth - 10\tabcolsep - 6\arrayrulewidth) * \real{0.18}}|
  >{\raggedright\arraybackslash\hspace{0pt}}p{(\columnwidth - 10\tabcolsep - 6\arrayrulewidth) * \real{0.17}}|}
\hline
\begin{minipage}[t]{\linewidth}\raggedright\bfseries\hspace{0pt}\ignorespaces
\textbf{ID}
\end{minipage} & \begin{minipage}[t]{\linewidth}\raggedright\bfseries\hspace{0pt}\ignorespaces
\textbf{Command decided by}
\end{minipage} & \begin{minipage}[t]{\linewidth}\raggedright\bfseries\hspace{0pt}\ignorespaces
\textbf{Loss scenario}
\end{minipage} & \begin{minipage}[t]{\linewidth}\raggedright\bfseries\hspace{0pt}\ignorespaces
\textbf{Cause type \citep{leveson_stpa_2018}}
\end{minipage} & \begin{minipage}[t]{\linewidth}\raggedright\bfseries\hspace{0pt}\ignorespaces
\textbf{What \gls{ai} changes}
\end{minipage} \\ \hline
\endhead
\endlastfoot
\multicolumn{5}{|>{\raggedright\arraybackslash}p{\dimexpr\columnwidth-2\tabcolsep-2\arrayrulewidth}|}{\textbf{UCA1 (reference trajectory, not provided): No updated trajectory when the current one conflicts with a crewed station [H1]}} \\ \hline
LS1-0 & Operators & A planned Starlink trajectory conflicts with a crewed station's actual path. Ground Ops does not provide an updated trajectory [UCA1] because operators believe there is no conflict, which can happen if the station's prediction is stale or missing, for example when a published prediction omits a manoeuvre, or when no prediction is published and SpaceX propagates the station's latest two-line elements \citep{starlink_gnc_team_starlink_2022}. As a result, the satellite may violate minimum separation from the station [H1]. & Process model: incorrect information received. & None (baseline) \\ \hline
LS1-a & Operators (approving the \gls{ai}'s proposals) & A planned trajectory enters a station's keep-out volume, and screening produces an alert. Ground Ops does not provide an updated trajectory [UCA1] because operators believe the conflict needs no action. This flawed process model occurs because the \gls{ai} ranks the keep-out alert low and operators, handling a worklist we assume to be long, work from the \gls{ai}'s list and do not read the direct copy of the alert. As a result, the satellite may violate minimum separation from the station [H1]. & Process model: correct information received but ignored, controller busy with another task & The \gls{ai} shapes what operators see. The direct copy helps only if it is read \\ \hline
LS1-b & \gls{ai} & A planned trajectory enters a station's keep-out volume, and screening alerts the \gls{ai}. The \gls{ai} does not request a re-plan because it ranks the alert below its threshold for action, for example when the station has made a manoeuvre that its training or rules did not cover (distribution shift). Because operators see keep-out alerts only through the \gls{ai}’s worklist (assumed), a low-ranked alert does not reach them either. Nobody requests the re-plan, and Ground Ops does not provide an updated trajectory [UCA1]. As a result, the satellite may violate minimum separation from the station [H1]. & Inadequate control algorithm (\gls{ai}); operators do not receive the information. & No human sees the alert, so the \gls{ai}'s ranking becomes the decision \\ \hline
\multicolumn{5}{|>{\raggedright\arraybackslash}p{\dimexpr\columnwidth-2\tabcolsep-2\arrayrulewidth}|}{\textbf{UCA10 (stand down, not provided): No stand down when the other operator has agreed to manoeuvre [H1]}} \\ \hline
LS10-0 & Operators & The other operator agrees to manoeuvre for a conjunction. Ground Ops does not provide stand down [UCA10] because operators believe no agreement has been reached. This flawed process model occurs if the agreement is not received or not passed on in time. In 2019, a fault in SpaceX's alert system kept a rising collision probability from its operators, and \gls{esa} manoeuvred on its own \citep{thiele_orbital_2026}. That case involved a missed alert, whereas LS10-0 involves a missed agreement, but in both the information does not reach operators in time. As a result, both satellites may manoeuvre, possibly towards each other [H1]. & Process model: information not received when needed. & None (baseline) \\ \hline
LS10-a & Operators & The other operator agrees to manoeuvre, and operators record the agreement. Ground Ops does not provide stand down before the onboard plan locks [UCA10] because operators believe the deadline has not arrived. This flawed process model occurs if the \gls{ai}'s coordination tracker shows the deadline late or not at all, and operators rely on the tracker. As a result, both satellites may manoeuvre, possibly towards each other [H1]. & Process model: information delayed, or not received from the \gls{ai} & Operators rely on the \gls{ai}’s tracker for the deadline \\ \hline
LS10-b & Operators & As LS10-a, since operators send stand down in both configurations. & As LS10-a & No difference from a) \\ \hline
\multicolumn{5}{|>{\raggedright\arraybackslash}p{\dimexpr\columnwidth-2\tabcolsep-2\arrayrulewidth}|}{\textbf{UCA11 (stand down, provided): Stand down when the other operator has not agreed or has withdrawn its agreement [H1]}} \\ \hline
LS11-0 & Operators & The other operator has not agreed to manoeuvre or has withdrawn its agreement. Ground Ops provides stand down [UCA11] because operators believe an agreement is in place. This flawed process model occurs if a phone or email exchange is misunderstood, or a withdrawal is not passed on. As a result, neither satellite would manoeuvre [H1]. & Process model: information interpreted incorrectly, or not received. & None (baseline) \\ \hline
LS11-a & Operators & The other operator has not agreed, or has withdrawn. Ground Ops provides stand down [UCA11] because operators believe an agreement is in place. This flawed process model occurs if the \gls{ai}'s coordination record shows an agreement that was never made, or one since withdrawn, and operators act on the record rather than confirming with the other operator. As a result, neither satellite would manoeuvre [H1]. & Process model: incorrect information received, from the \gls{ai} & Operators rely on the \gls{ai}'s record rather than the agreement itself \\ \hline
LS11-b & Operators & As LS11-a, since operators send stand down in both configurations. & As LS11-a & No difference from a) \\ \hline
\multicolumn{5}{|>{\raggedright\arraybackslash}p{\dimexpr\columnwidth-2\tabcolsep-2\arrayrulewidth}|}{\textbf{UCA15 (restore, provided): Restore when the fault is not cleared [H1, H2]}} \\ \hline
LS15-0 & Operators & A satellite has a permanent fault and a conjunction above the $10^{-5}$ threshold. Ground Ops provides restore [UCA15] because operators believe the fault was transient. This flawed process model occurs if telemetry is interpreted incorrectly, since triage depends on telling transient faults from permanent ones \citep{noauthor_starlink_nodate}. As a result, the satellite may not avoid the conjunction as expected, or may leave its published trajectory [H1, H2]. & Process model: information interpreted incorrectly. & None (baseline) \\ \hline
LS15-a & Operators (approving the \gls{ai}'s proposal) & A satellite has a permanent fault and a conjunction above the threshold. Ground Ops provides restore [UCA15] after operators approve the \gls{ai}'s proposal (N2), because they accept the \gls{ai}'s diagnosis that the fault was transient. This flawed process model occurs if the \gls{ai} labels a permanent fault as transient, for example by attributing it to a radiation upset, and operators cannot check the diagnosis because raw telemetry reaches them only through the \gls{ai} (assumed). As a result, the satellite may not avoid the conjunction as expected, or may leave its published trajectory [H1, H2]. & Unsafe control input; process model: incorrect information received, from the \gls{ai}. & Approval becomes a less effective independent check \\ \hline
LS15-b & \gls{ai} & A satellite has a permanent fault and a conjunction above the threshold. The \gls{ai} provides restore [UCA15] because it diagnoses the fault as transient, for example a fault type outside the cases it was built for. The same model diagnoses every satellite, so the same error can repeat across many satellites with the same fault before operators notice and override. As a result, the satellites may not avoid their conjunctions as expected, or may leave their published trajectories [H1, H2]. & Inadequate control algorithm (\gls{ai}). & One error can reach many satellites at once and very quickly. \\ \hline
\multicolumn{5}{|>{\raggedright\arraybackslash}p{\dimexpr\columnwidth-2\tabcolsep-2\arrayrulewidth}|}{\textbf{Correct command not carried out (no UCA)}} \\ \hline
LSE-0 & Operators (correct command; execution fails) & During the February 2022 geomagnetic storm, Starlink commanded newly launched satellites to a safehold attitude, a manual command not among those in \cref{tab:loss-baseline-ucas}, but the storm raised atmospheric drag beyond what was expected. The team could command only 11 of the 49 satellites to safehold.
The remaining 38 could not overcome the increased drag and re-entered 
\citep{fang_space_2022}. As a result, the satellites did not reach their assigned slots and re-entered without orbit control [H7, H10]. & Controlled process does not respond: external disturbance. & None (baseline) \\ \hline
LSE-a, LSE-b & Operators (as LSE-0) & As LSE-0. \gls{ai} in Ground Ops does not change how this command is executed onboard. & As LSE-0 & Nothing. This is the comparison case \\ \hline
\multicolumn{5}{|>{\raggedright\arraybackslash}p{\dimexpr\columnwidth-2\tabcolsep-2\arrayrulewidth}|}{\textbf{UCA17 (restore, provided): Restore while a stand down is active for that satellite [H1]}} \\ \hline
LS17-0 & Operators & Operators provide stand down after an agreement with the other operator. Ground Ops then provides restore to the same satellite for an unrelated fault [UCA17] because the operator sending it believes no stand down is active. This flawed process model occurs if the stand down is not passed on between operators, for example at a shift handover (assumed). The restore re-enables the satellite’s autonomous avoidance (assumed) in this case. As a result, both satellites may manoeuvre, possibly towards each other [H1]. & Process model: information not received. & None (baseline) \\ \hline
LS17-a & Operators approving the \gls{ai}’s proposal & Operators provide stand down after an agreement with the other operator. Ground Ops then provides restore to the same satellite for an unrelated fault [UCA17] after operators approve the \gls{ai}’s proposal (N2), because they believe no stand down is active. This faulty process model occurs if the \gls{ai}’s proposal does not show the satellite’s stand down status and the operators approving it are not the ones who sent the stand down. The restore re-enables the satellite’s autonomous avoidance (assumed). As a result, both satellites may manoeuvre, possibly towards each other [H1]. & Unsafe control input (N2). Process model (operators): information not received from the \gls{ai}. & Approval catches the error only if the proposal shows stand down. \\ \hline
LS17-b & Operators (stand down) and \gls{ai} conflicting (restore) & Operators provide stand down after an agreement with the other operator. The \gls{ai} then provides restore to the same satellite for an unrelated fault [UCA17] because it believes no stand down is active. This flawed process model occurs if operators send stand down directly to the satellite and it is not recorded where the \gls{ai} can see it. The restore re-enables the satellite’s autonomous avoidance (assumed, N12). As a result, both satellites may manoeuvre, possibly towards each other [H1]. & Process model (\gls{ai}): information not received. For the stand-down, the control action is not executed because of a conflicting command from another controller. & Two controllers can undo each other’s commands \\ \hline
\noalign{\vspace{6pt}}\caption{Loss scenarios for selected \cref{tab:loss-baseline-ucas} \glspl{uca} in the baseline and in configurations a) and b), written in the form of \citep{leveson_stpa_2018}. The number in each ID is the \cref{tab:loss-baseline-ucas} \gls{uca}, and LSE marks a correct command that is not carried out. IDs end in -0 for the baseline, and -a and -b for the two configurations.}\label{tab:app-loss-scenarios-full}
\end{longtable}
}

\section{Cyber vulnerabilities}\label{app:cyber}
This appendix supports the communications-loop analysis in \cref{sec:cyber}. It 
presents the full set of ground \gls{ai} \glspl{uca} identified for the modelled system 
and expands the four causal loss scenarios summarised in \cref{tab:cyber-cls-summary}. 
The architecture is a prospective Starlink-informed model; the analysis does not claim 
that Starlink currently uses an \gls{ai} controller in this role.

\subsection{Unsafe control actions}\label{app:cyber-ext-uca}
Here, we give the full list of \glspl{uca} from which the examples in \cref{sec:cyber} are drawn.
The ground \gls{ai} has three modelled responsibilities: assigning users to satellites 
or beams, planning transitions between links, and allocating communications capacity. 
\Cref{tab:cyber-ext-ucas} identifies circumstances in which these actions, their 
omission or their timing can contribute to unavailable connectivity (H11) or 
inadequate communications performance (H12). The hazards and their associated constraints 
are defined in \cref{tab:cyber-hazards}.

\begin{longtable}[]{|
  >{\raggedright\arraybackslash\hspace{0pt}}p{(\columnwidth - 10\tabcolsep - 6\arrayrulewidth) * \real{0.0723}}|
  >{\raggedright\arraybackslash\hspace{0pt}}p{(\columnwidth - 10\tabcolsep - 6\arrayrulewidth) * \real{0.2248}}|
  >{\raggedright\arraybackslash\hspace{0pt}}p{(\columnwidth - 10\tabcolsep - 6\arrayrulewidth) * \real{0.1132}}|
  >{\raggedright\arraybackslash\hspace{0pt}}p{(\columnwidth - 10\tabcolsep - 6\arrayrulewidth) * \real{0.4277}}|
  >{\raggedright\arraybackslash\hspace{0pt}}p{(\columnwidth - 10\tabcolsep - 6\arrayrulewidth) * \real{0.1619}}|}
\hline
\begin{minipage}[t]{\linewidth}\raggedright\bfseries\hspace{0pt}\ignorespaces
\textbf{UCA ID}
\end{minipage} & \begin{minipage}[t]{\linewidth}\raggedright\bfseries\hspace{0pt}\ignorespaces
\textbf{Ground \gls{ai} control action}
\end{minipage} & \begin{minipage}[t]{\linewidth}\raggedright\bfseries\hspace{0pt}\ignorespaces
\textbf{Category}
\end{minipage} & \begin{minipage}[t]{\linewidth}\raggedright\bfseries\hspace{0pt}\ignorespaces
\textbf{Unsafe/unsecure control action and context}
\end{minipage} & \begin{minipage}[t]{\linewidth}\raggedright\bfseries\hspace{0pt}\ignorespaces
\textbf{Linked hazards}
\end{minipage} \\ \hline
\endhead
\endlastfoot
\textbf{UCA-G01} & GCA-1: Issue satellite/beam assignment plan & No provision & The ground \gls{ai} does not issue a replacement assignment when the current
association cannot maintain required connectivity and a feasible
replacement is needed. & H11 \\ \hline
\textbf{UCA-G02} & GCA-1 & Hazardous provision & The ground \gls{ai} issues an assignment whose selected satellite/beam cannot
support the required user or feeder link during the assignment's
effective interval. & H11, H12 \\ \hline
\textbf{UCA-G03} & GCA-1 & Hazardous provision & The ground \gls{ai} issues an assignment that provides service outside
approved user eligibility or geographic service boundaries and consequently leaves an authorised user or service area with inadequate communications performance. & H12 \\ \hline
\textbf{UCA-G04} & GCA-1 & Incorrect timing provision & The ground \gls{ai} issues an assignment too early for the operational
information to remain valid, too late for the required configuration to
be implemented, or in an order inconsistent with applicable plan
dependencies, resulting in an inability to maintain required
connectivity or communications performance. & H11, H12 \\ \hline
\textbf{UCA-G05} & GCA-2: Issue beam/link transition plan & No provision & The ground \gls{ai} does not issue a transition plan when changing the serving
beam or link is necessary to maintain required service and a feasible
transition is available. & H11, H12 \\ \hline
\textbf{UCA-G06} & GCA-2 & Hazardous provision & The ground \gls{ai} issues a transition plan requiring source-link
deactivation before the target link can support service within the
permitted interruption limit. & H11, H12 \\ \hline
\textbf{UCA-G07} & GCA-2 & Incorrect timing provision & The ground \gls{ai} issues a transition plan prematurely, after the deadline,
or in an order inconsistent with applicable transition dependencies,
compromising service continuity. & H11, H12 \\ \hline
\textbf{UCA-G08} & GCA-3: Issue communications-capacity policy & No provision & The ground \gls{ai} does not issue an updated capacity policy when existing
allocations cannot meet required service performance and a feasible
reallocation is needed. & H12 \\ \hline
\textbf{UCA-G09} & GCA-3 & Hazardous provision & The ground \gls{ai} issues capacity budgets whose simultaneous resource
requirements exceed the satellite resources available during the
applicable interval. & H12 \\ \hline
\textbf{UCA-G10} & GCA-3 & Hazardous provision & The ground \gls{ai} issues budgets or priorities that violate approved
service-priority obligations and leave required services without their
necessary allocation. & H12 \\ \hline
\textbf{UCA-G11} & GCA-3 & Incorrect timing provision & The ground \gls{ai} issues a capacity policy too early, too late, or out of
order, compromising required communications performance. & H12 \\ \hline
\textbf{UCA-G12} & GCA-1 & Hazardous provision & The ground \gls{ai} issues a satellite/beam assignment plan whose
implementation exceeds applicable interference-protection limits for
other authorised communications services. & H12 \\ \hline
\noalign{\vspace{6pt}}\caption{\glspl{uca} for the ground \gls{ai} in the modelled communications loop.}\label{tab:cyber-ext-ucas}
\end{longtable}

\Cref{tab:cyber-ext-ucas} shows that a control action can contribute 
to a hazard because it is omitted, issued in an unsafe form, or issued 
at the wrong time. For example, a transition plan can interrupt service 
if the source link is deactivated before the target link is ready 
(UCA-G06). A capacity plan may also satisfy physical resource limits 
while violating an approved service priority (UCA-G10). The safety of a 
plan therefore depends on its operational context and service 
obligations as well as its technical feasibility.

\subsection{Causal loss scenarios}\label{app:cyber-cls}
Here, we give the full causal loss scenarios summarised in \cref{tab:cyber-cls-summary}. Each one starts from a different point of failure in the communications loop (the controller, its feedback, the control path or the controlled process), follows how the failure could lead to a loss, and identifies what could interrupt it.
\par
\textbf{CLS-1: Unsafe controller behaviour.} Assume the integrity of the
ground \gls{ai}'s planning context or decision mechanism is compromised while
operational feedback remains accurate. The agent may treat untrusted
planning content as authoritative or apply an altered objective when
preparing inputs for a specialised planner. For example, it may pass an
incorrect service priority to the capacity planner. The planner can
return an allocation that satisfies physical resource limits and the
priorities it was given. If the \gls{ai} issues that allocation as policy, it
can violate an approved service obligation and leave a required service
without its minimum allocation (UCA-G10). Other violations could include
assignments outside approved service boundaries (UCA-G03), unsafe
beam/link transition plans (UCA-G06), or assignments inconsistent with
interference-protection requirements (UCA-G12).
The effect propagates if the policy is accepted without detecting the
mismatch with the approved priorities. Once applied, the policy can
cause inadequate communications performance (H12) and contribute to loss
of required communications capability (L3). Financial, economic or reputational
harm (L5) may follow, depending on the affected
service and the duration of the disruption. An
independent check against the approved service policy can interrupt this
chain before execution.
\par
\textbf{CLS-2: Unsafe feedback.} Instead, assume the \gls{ai}'s decision
mechanism remains intact, but the operational feedback it receives
becomes inaccurate, stale, or unavailable. For example, an outdated
report may indicate that the current link will remain viable beyond the
time when a handover is required. If the agent accepts that report as
current, it may fail to initiate transition planning while a feasible
handover remains available (UCA-G05). It may also issue an infeasible
assignment (UCA-G02), or fail to identify the need for capacity
reallocation (UCA-G08).
The effect propagates if the discrepancy remains undetected and the
execution or recovery functions do not initiate a feasible alternative
before the source link becomes unavailable. Affected users may lose
connectivity (H11) or receive service below the required performance
level (H12), contributing to the loss of required communications
capability or interruption of a dependent mission or emergency
operation (L3). Where a safety-critical operation depends on the service, 
that interruption may in turn contribute to injury or loss of life (L1), 
or damage to equipment (L2). In this scenario, the safeguard must detect 
missing or unreliable feedback and act within the handover window.
\par
\textbf{CLS-3: Unsafe control path.} If the \gls{ai} produces a valid
transition plan, but a compromised supporting service prevents its
timely delivery to the execution systems, they may use the current
configuration after it can no longer sustain service. The failure occurs
between plan issuance and receipt for execution. If delivery is not 
confirmed and the \gls{ai} continues to retry or replan without 
escalating, those attempts may consume resources needed for subsequent
planning and leave competing plan versions outstanding. If independent
monitoring and fallback fail to intervene within the available time, the
initial delivery failure can contribute to H11 and H12, with potential
loss of required communications capability (L3). Binding
acknowledgements to the specific plan version, limiting autonomous
retries, and escalating when delivery cannot be confirmed can interrupt
this chain.
\par
\textbf{CLS-4: Unsafe process behaviour.} Assume a valid plan reaches the
execution systems and the responsible controllers, but the affected
communications infrastructure fails to reach the intended operating
state. For example, an adversary with control over a supporting 
configuration service could alter the settings applied to the 
target link after the plan is received, leaving that link
unavailable when the transition is due. In this case, acknowledgement
establishes that the plan was received, but independent operational 
feedback is needed to determine whether the transition actually 
succeeded. If the agent responds by proposing changes across neighbouring 
beams or service areas, recovery actions can draw on shared resources and 
extend a local disruption. The effect depends on the scope of the proposed
changes, the remaining capacity, and whether monitoring, containment,
and escalation intervene before further changes take effect. Continued
disruption may leave users without connectivity (H11) or with communications
performance below the required level (H12). Affected users may not be
able to complete their required communications within the applicable
time and performance limits (L3).
\par
Together, the scenarios illustrate four ways the communications 
control loop can fail. CLS-1 concerns compromised planning context or 
controller behaviour; CLS-2 concerns unreliable feedback; CLS-3 concerns 
failure to deliver a valid action in time; and CLS-4 concerns failure 
to achieve the intended operating state after delivery. The last two 
cases show why a valid plan and confirmation of its receipt do not 
by themselves establish that the intended service has been restored. The effects depend on the assumed compromise or failure, the time 
available for recovery, and whether independent controls intervene. 
The security requirements in \cref{tab:cyber-requirements} address 
different points in these chains, including plan validation, monitoring, 
recovery and limits on autonomous action. Future work should examine how 
adversarial interference could affect each part of an \gls{ai}-enabled
satellite communications control loop in a real deployment, and evaluate
whether the proposed defences can detect, contain and recover from these 
failures within the time available.

\section{Regulation}\label{app:regulation}
Here, we summarise the \gls{us} regulatory framework referred to in \cref{sec:loss-how-technical-elements-affect}. We focus on the \gls{us} because it licenses the constellation that informs our model. The sections below follow the life of a satellite system, from licensing to changes during operation and disposal, and then look at how safety is demonstrated and how information is shared.

\subsection{Regulators and licensing}
This section identifies which \gls{us} authorities regulate a commercial constellation, on what legal basis, and what each one requires before and during operation.
The regulation of \gls{us} commercial space activities does not sit under a
single comprehensive space safety regulator, but is instead subject to a
distributed, non-centralised regulatory structure.
The regulation landscape can perhaps most simply be divided between
regulatory jurisdiction and the regulatory lifecycle. For privately
operated \gls{us} satellite constellations, primary regulatory oversight is
divided among several federal authorities (\cref{tab:loss-us-regulators}).

\begin{longtable}[]{|
  >{\raggedright\arraybackslash\hspace{0pt}}p{(\columnwidth - 8\tabcolsep - 5\arrayrulewidth) * \real{0.2500}}|
  >{\raggedright\arraybackslash\hspace{0pt}}p{(\columnwidth - 8\tabcolsep - 5\arrayrulewidth) * \real{0.2500}}|
  >{\raggedright\arraybackslash\hspace{0pt}}p{(\columnwidth - 8\tabcolsep - 5\arrayrulewidth) * \real{0.2500}}|
  >{\raggedright\arraybackslash\hspace{0pt}}p{(\columnwidth - 8\tabcolsep - 5\arrayrulewidth) * \real{0.2500}}|}
\hline
\begin{minipage}[t]{\linewidth}\raggedright\bfseries\hspace{0pt}\ignorespaces
\textbf{Regulatory Authority}
\end{minipage} & \begin{minipage}[t]{\linewidth}\raggedright\bfseries\hspace{0pt}\ignorespaces
\textbf{Legislative Basis}
\end{minipage} & \begin{minipage}[t]{\linewidth}\raggedright\bfseries\hspace{0pt}\ignorespaces
\textbf{Regulatory Jurisdiction}
\end{minipage} & \begin{minipage}[t]{\linewidth}\raggedright\bfseries\hspace{0pt}\ignorespaces
\textbf{Safety Assurance Requirements}
\end{minipage} \\ \hline
\endhead
\endlastfoot
\acrfull{faa} & Commercial Space Launch Act (51 U.S.C. §§ 50901--50924) and 14 C.F.R.
Part 450 & Commercial launch and re-entry, including certain risks posed to orbital
assets. & Safety criteria
(§
450.101 \citep{safety_criteria}) %
/ flight hazard analysis
(§
450.109, \citep{flight_hazard_analysis}) %
/ flight safety analysis
(§
450.113 \citep{flight_safety_analysis_requirements}) %
/ flight safety analysis methods
(§
450.115 \citep{flight_safety_analysis_methods}) %
/ protection of orbital assets
(§§
450.101(e) \citep{safety_criteria} and 450.169(a) \citep{launch_and_reentry}). \\ \hline
\acrfull{fcc} & Communications Act 1934 and 47 C.F.R. Part 25. & Satellite communications licensing; including orbital debris management
and collision risk. & Technical and operational disclosures
(§
25.114 \citep{noauthor_applications_2026}) %
/
\gls{fcc} Form
312 \citep{fcc_form}, %
differentiated requirements for \gls{gso} and \gls{ngso} systems, and
orbital debris mitigation disclosures covering debris release, collision
risk and post-mission disposal. \\ \hline
\acrfull{noaa} & 51 U.S.C. §§ 60101 et seq. and 15 C.F.R. Part 960. & Licensing of applicable private space-based remote-sensing systems. & Positive-control measures for propulsion-equipped spacecraft
(Part
960, Appendix A \citep{appendix_a_960})%
; continuing operational conditions, anomaly reporting
and modification approval
(§
960.8 \citep{standard_lic_all}). %
\\ \hline
\noalign{\vspace{6pt}}\caption{\gls{us} federal regulators of commercial satellite constellations.}\label{tab:loss-us-regulators}
\end{longtable}

The \gls{faa} has proposed reforms to its commercial space regulations that 
would amend \emph{Part 450} to allow operators to submit launch 
applications electronically, provide greater flexibility to demonstrate an
equivalent level of safety, combine three required safety analyses into a
single submission, and eliminate duplicative analyses when a safety 
requirement is already addressed through other approved methods
\citep{5_actions, streamlining}. These are not in effect at the time of writing.
It is additionally important to highlight here that the \gls{fcc} rules
governing this area are currently undergoing reform. A new \emph{Part 100} to
replace Part 25 was adopted in July 2026 (\gls{fcc} 26-47, SB Docket No. 25-306
(23 July 2026)) \citep{space_modernization}, together with proposals for further
changes that were published for comment in October 2026 (91 Fed. Reg. 67225
(26 October 2026)). A separate order on earth stations in motion also amends
Part 100 (\gls{fcc} 26-84) \citep{amendments_of_Parts_2_and_25}. Part 100 had
not yet entered into force at the time of writing. Therefore, the specific details of this
regulatory environment should be understood as being in a period of
change and are correct at point of writing.
Licensing mechanisms are only one stage of the overall regulatory
oversight. Safety assurance is also undertaken by a range of \gls{us}
regulatory safety assurance mechanisms.
\emph{47
C.F.R. § 25.271(a)} \citep{control_of_transmitting_stations} %
makes the licensee responsible for the proper operation and maintenance
of its station, which imposes positive duties for safety.
\Gls{noaa}'s aforementioned
\emph{§
960.8} \citep{standard_lic_all} %
also has continuous positive duties and obligations for
licensees.
More specific operational control requirements are found elsewhere. For
example, § 25.271(b) requires transmitting earth stations to have
trained operators present at the site or designated remote control point
during transmissions, while § 25.272 imposes requirements concerning
satellite network control centres for licensees operating within the
Fixed-Satellite Service.

\subsection{Change control, reporting and enforcement}
This section covers what happens after a licence is granted: when an operator needs approval for a change, what it must report, and what regulators can do if it does not comply. This matters for \gls{ai} because a system can be updated or retrained many times after the original authorisation.
A key component of ongoing safety oversight is found in the mechanisms
for change control after a licence is granted or otherwise authorised.
The key provisions here are
\emph{47
C.F.R. § 25.117} \citep{modification_of_station_license} %
and
\emph{47
C.F.R. § 25.118} \citep{not_requiring_prior}. %
\emph{47 C.F.R. § 25.117} \citep{modification_of_station_license} allows modifications affecting the parameters,
terms or conditions of a station licence so long as the \gls{fcc} authorises
those modifications both in their necessity and their scope.
\emph{47 C.F.R. § 25.118} \citep{not_requiring_prior} lists and controls exceptions where certain
modifications may occur without prior authorisation, sometimes subject
to notification requirements. An example is
\emph{§
25.118(f)} \citep{repositioning} %
which allows certain \gls{ngso} satellite
repositioning operations without the need for prior \gls{fcc} approval,
subject to specific conditions such as 30-day notification windows or
compliance with alternative procedures.
The three aforementioned federal regulators also have ongoing adherence
and notification requirements. \Cref{tab:loss-reporting-requirements} gives examples.

\begin{longtable}[]{|
  >{\raggedright\arraybackslash\hspace{0pt}}p{(\columnwidth - 6\tabcolsep - 4\arrayrulewidth) * \real{0.3333}}|
  >{\raggedright\arraybackslash\hspace{0pt}}p{(\columnwidth - 6\tabcolsep - 4\arrayrulewidth) * \real{0.2733}}|
  >{\raggedright\arraybackslash\hspace{0pt}}p{(\columnwidth - 6\tabcolsep - 4\arrayrulewidth) * \real{0.3933}}|}
\hline
\begin{minipage}[t]{\linewidth}\raggedright\bfseries\hspace{0pt}\ignorespaces
Regulator
\end{minipage} & \begin{minipage}[t]{\linewidth}\raggedright\bfseries\hspace{0pt}\ignorespaces
Legal Citation
\end{minipage} & \begin{minipage}[t]{\linewidth}\raggedright\bfseries\hspace{0pt}\ignorespaces
Example Requirement
\end{minipage} \\ \hline
\endhead
\endlastfoot
\gls{faa} & 14 C.F.R. § 450.215 & Post-flight reporting obligations, anomaly reporting, corrective measure
reporting - relevant to launch/re-entry \citep{post_flight_reporting}
\\ \hline
\gls{fcc} & 47 C.F.R. §§ 25.171 and 25.172 & Contact information maintenance for interference resolution and
emergency response \citep{contact_reporting_requirements},
satellite control reporting requirements \citep{reporting_space_station_control_arrangements} 
telemetry/tracking reporting requirements \\ \hline
\gls{noaa} & 15 C.F.R. § 960.8(e) & Notification requirements for specified events, including anomaly
detection and on-orbit component disposal \citep{standard_lic_e}
\\ \hline
\noalign{\vspace{6pt}}\caption{Examples of ongoing reporting and notification requirements.}\label{tab:loss-reporting-requirements}
\end{longtable}

In many cases, non-compliance can have punitive effects.
\emph{47
C.F.R. § 25.160} \citep{administrative_sanctions} %
sets out administrative sanctions for non-compliance with \gls{fcc} rules,
licence specifications, or authorisation conditions. The \gls{fcc} can impose
forfeitures and, under some circumstances, revoke station licences. In
addition, \gls{noaa} monitors compliance through inspections and enforcement
under
\emph{§
960.8(h)} \citep{licensing_of_private}. %

\subsection{Disposal}
This section describes the rules for the end of a satellite's life. They are relevant to \gls{loc} because the loss of collision-avoidance capability is itself what starts the disposal deadline.
Compliance is also critical across the entire lifecycle, including end
of mission disposal.
\emph{47
C.F.R. § 25.283(e)} \citep{end_of_life} %
additionally requires \gls{leo} satellites within its scope
that plan disposal via uncontrolled atmospheric re-entry to complete
disposal as soon as practicable within a 5 year deadline. Critically for
\gls{loc} matters, for spacecraft with collision-avoidance capabilities the
regulations define the end of the mission as the
point at which
the spacecraft can no longer conduct collision-avoidance
manoeuvres \citep{end_of_life}. %
This begins the timer under the current disposal regulatory regime.
Assembled together, these arrangements demonstrate that \gls{us} satellite
safety governance is not confined to initial authorisation, but extends
throughout the operational lifecycle, including continuing compliance,
modification, monitoring, enforcement, and eventual disposal. This
lifecycle approach is common amongst highly regulated sectors in North
America and Europe.

\subsection{Safety assurance}
This section compares how the regulators ask operators to demonstrate safety. The differences explain why the same \gls{ai} could face detailed scrutiny in one phase of a mission and very little in another.
Within \gls{us} commercial space regulation, safety assurance is undertaken
via a combination of licensing assessments, prescribed technical
analyses, operational disclosures and continuing compliance obligations
(such as those licence conditions from \gls{noaa} examined earlier). Different
regulators can have different assurance processes, however, reflecting
both their respective statutory jurisdictions and the non-centralised
nature of their regulatory objectives.
A relatively straightforward example of this is the Federal Aviation
Administration imposing structured safety-analysis requirements upon
commercial launch and re-entry operators, while the \gls{fcc} requires satellite operators to provide
information concerning orbital debris mitigation and other aspects of
spacecraft operations. It is true that these regulatory mechanisms serve
overlapping safety objectives, but they differ in the types of evidence
demanded from operators.

\subsection{Information sharing}
This section looks at the data operators and tracking services share to avoid collisions. Avoidance decisions, whether made by people or by \gls{ai}, are only as good as this information.
An October 2026 joint study involving \gls{tracss} and the European Union
Space Surveillance and Tracking system identified differences in
conjunction-assessment outputs between the two systems, and emphasised
the importance of operational information exchange.  The investigation is a useful
demonstration that even the identification and assessment of collision
risks can depend upon the data and methodologies employed by different
service providers \citep{eu_sst_tracss}. \Gls{tracss} is not alone, in fact the \gls{fcc} has also recognised the need for
stronger information-sharing requirements. In July 2026 it adopted
reforms under \gls{fcc} 26-47 which include requirements for satellite
operators to share ephemeris data, although the relevant new Part 100
provisions had not yet entered into force at the time of writing. The
accompanying Further Notice of Proposed Rulemaking explores additional
requirements concerning reporting frequency, information-sharing
infrastructure, and the provision of orbital data.

\section{Power concentration}\label{app:power}
This appendix provides supporting material for \cref{sec:power}. The first part sets out the legal, financial and geopolitical consequences that a \gls{loc} event could have for the United States, and the second gives further detail on the countries that depend on space infrastructure they do not control.

\subsection{Legal, financial, and geopolitical implications for the United States}\label{sec:power-legal-financial}
Here, we consider who would be responsible if an \gls{ai}-enabled commercial spacecraft caused damage, and what it could cost. The question matters for power concentration because states answer internationally for the private operators they license.
The potential consequences of \gls{ai}-related loss of control (as discussed in \cref{sec:loss}) extend beyond
individual spacecraft operators, creating legal and financial risks for
the United States under international space law. The \gls{ost} \citep{noauthor_treaty_1967} establishes principles of state responsibility, continuing
supervision, cooperation, and due regard for the interests of other
states. Articles VI and IX therein are particularly relevant to the coordination of collision avoidance between operators, and yet do not establish a detailed operational 
framework for coordinating autonomous collision-avoidance decisions
between individual commercial spacecraft. \Gls{us} domestic regulatory requirements also cannot in themselves ensure
that operators licensed by other states adopt compatible systems or
coordination procedures. An effective approach to systemic orbital risk
therefore depends upon a degree of international interoperability,
whether achieved through regulatory harmonisation or through methods
such as technical standards shared between states as part of cooperative
information-sharing agreements. \Cref{tab:app-space-law} summarises the international instruments most
relevant to \gls{loc}.

\begin{longtable}[]{|
  >{\raggedright\arraybackslash\hspace{0pt}}p{(\columnwidth - 6\tabcolsep - 4\arrayrulewidth) * \real{0.24}}|
  >{\raggedright\arraybackslash\hspace{0pt}}p{(\columnwidth - 6\tabcolsep - 4\arrayrulewidth) * \real{0.46}}|
  >{\raggedright\arraybackslash\hspace{0pt}}p{(\columnwidth - 6\tabcolsep - 4\arrayrulewidth) * \real{0.30}}|}
\hline
\begin{minipage}[t]{\linewidth}\raggedright\bfseries\hspace{0pt}\ignorespaces
Instrument
\end{minipage} & \begin{minipage}[t]{\linewidth}\raggedright\bfseries\hspace{0pt}\ignorespaces
What it establishes
\end{minipage} & \begin{minipage}[t]{\linewidth}\raggedright\bfseries\hspace{0pt}\ignorespaces
Relevance to \gls{loc}
\end{minipage} \\ \hline
\endhead
\endlastfoot
\Gls{ost}, Article VI & States bear international responsibility for national activities in outer space, including those undertaken by private entities, and the Treaty requires their authorisation and continuing supervision \citep{noauthor_treaty_1967} & Particularly relevant to the coordination of collision avoidance between operators \\ \hline
\Gls{ost}, Article VII & International liability for damage caused by space objects in circumstances specified by the Treaty & Conceivably includes \gls{loc} events \\ \hline
Liability Convention\footnote{Convention on International Liability for Damage Caused by Space Objects} & Absolute liability for damage caused by space objects on Earth or to aircraft in flight, and fault-based liability for damage caused elsewhere in space & Only ever used once, in relation to a Loss of Control event known as the Kosmos 954 incident \\ \hline
\noalign{\vspace{6pt}}\caption{International space law most relevant to loss of control.}\label{tab:app-space-law}
\end{longtable}

Though the Kosmos 954 case was under the Liability Convention and not the
\gls{ost}, it still is a good demonstration of space law
applicability to potential \gls{loc} scenarios. Following from these foundations, where an \gls{ai}-enabled commercial
spacecraft causes damage following an \gls{loc} event, the involvement of autonomous decision-making does not itself displace the applicable
international responsibility and liability frameworks. In fact, the law draws little distinction between a decision-tree and a frontier model. It is focused on outcomes rather than processes. However, determining fault in orbital collisions involving autonomous systems may present evidential difficulties, particularly where the relevant decisions cannot readily be reconstructed or explained. \Gls{ai}-related \gls{loc} may also generate substantial financial consequences, particularly where failures affect large satellite constellations or create collision risks for other operators. Potential consequences include spacecraft replacement costs, service
disruption, commercial litigation, increased insurance premiums, and the costs of collision mitigation or debris management.
Although 51 U.S.C. § 50914 \citep{liability_insurance} %
 establishes insurance and financial responsibility
requirements for licensed launch and re-entry activities, these
arrangements should not be understood as providing comprehensive
financial protection against every form of on-orbit operational
failure. The concentration of operational decision-making within interconnected autonomous systems could further increase financial exposure where a common failure mechanism affects multiple spacecraft. Beyond direct legal and commercial consequences, significant \gls{loc} events could affect \gls{us} strategic interests and international relationships. Large commercial constellations increasingly support communications and other services relevant to economic activity, national security and international infrastructure. A serious failure involving a \gls{us} commercial constellation could therefore produce consequences extending beyond the immediate operator.
Where autonomous spacecraft behaviour causes damage to foreign space
assets, the resulting incident may generate diplomatic disputes
concerning responsibility, fault and the adequacy of \gls{us} regulatory supervision. These risks reinforce the importance of ensuring that the governance of \gls{ai}-enabled spacecraft is capable of addressing not only individual technical failures, but also their potential international consequences. Ultimately, the legal and geopolitical significance of \gls{ai}-related \gls{loc} lies not in the creation of an entirely new category of international obligation, but in the possibility that emerging technological risks may challenge the practical effectiveness of existing regulatory and
liability arrangements.

\subsection{\gls{ai}, space and sovereignty: supporting detail}\label{app:power-global-south}
Here, we give further detail for \cref{sec:power-space-sovereignty-developing-countries}, which examines how countries that rely on foreign space infrastructure respond to that dependence. We first describe the position of the Global South in the space economy and in international bodies. We then explain why we chose Africa, Brazil and India as cases, and finally look at the Bogotá Declaration, an early attempt by equatorial states to secure fairer access to orbit.

\subsubsection{The Global South landscape}
The space landscape in developing regions is growing quickly, but from a
small base. African countries have launched 69 satellites in total, 65
of them by 18 individual countries, and African governments spent around
USD 828 million on space in 2026
\citep{space_in_africa_african_2026, space_in_africa_how_2026}. This leaves 37 of the African Union's 55 member states yet to launch a satellite of their own, so continental totals can mask wide differences between countries. Regional coordination is also developing. The African Space Agency, inaugurated in Cairo in April 2025, was created to coordinate space activity across the continent and implement the African Space Policy and Strategy adopted in 2016 \citep{versfeld_african_2025}.
Many governments depend on foreign providers for launch services and satellite
connectivity \citep{durrett_nations_2026}, as well as for geospatial analytics and the cloud infrastructure needed
to process space-derived data. These dependencies can reinforce one another: a country that owns a satellite may still need a foreign rocket to launch it and foreign software to interpret its data. While these services can accelerate
development and expand access to critical capabilities, they can also
leave countries with limited influence over the technologies, standards
and operational decisions that shape them. Major AI-space powers such as the United States and China are increasingly extending their space
partnerships across the developing world through commercial services such as Starlink and state-led initiatives such as the Artemis Accords, the \gls{ilrs} and China's Digital Silk Road \citep{council_on_foreign_relations_chinas_nodate}. These offers provide access to infrastructure and expertise, but often come with expectations about
political and strategic alignment. Decisions about standards, data
governance, security arrangements and procurement can become closely
tied to relationships with external providers. Early choices may also be costly to reverse once equipment, training and regulation have been built around a particular provider. This dynamic reflects a
wider competition to shape the technological ecosystems through which
future space activities are conducted
\citep{hillman_digital_2021,bowen_war_2020}.
Developing countries are also gaining a greater formal voice in space governance. \gls{copuos} has grown from 24 members at its creation to 110 states in
2026, with six joining in 2026 alone, including Côte d'Ivoire, the
Gambia and Zimbabwe \citep{martinez_copuos_2026,tao_unoosa_2025}.
\citep{martinez_copuos_2026} notes that this growth strengthens the
committee's legitimacy but makes consensus harder to reach, so that
agreements risk being watered down. Membership alone may bring limited influence if states lack the technical expertise or resources to shape negotiations. Additionally, many of the critical minerals required for satellites, semiconductors and \gls{ai} infrastructure, such as cobalt and copper, are extracted in developing economies, while most high-value processing and
manufacturing occur elsewhere \citep{unctad_critical_2026}. This mirrors the pattern described in \cref{sec:power-gs-extractivism}, in which developing countries supply essential inputs while much of the value is captured abroad.

\subsubsection{Case selection detail}
Treating Africa as one region should not obscure the continent's
diversity. More than 25 of the African Union's 55 member states have a
space programme, but only 18 have launched satellites of their own
\citep{space_in_africa_african_2026,space_in_africa_how_2026}. Capability and alignment also vary widely. South Africa and Egypt have
contributed hardware to China's lunar programme, while Nigeria has
joined the \gls{us}-led Artemis Accords \citep{nasa_artemis_2026}. Brazil and India were selected because they are among the most advanced space actors in the developing world, and because, together with Africa, they cover three major regions of the Global South. The three cases also differ in political system, foreign policy tradition and level of space
capability.
Other cases were considered but not included. Gulf states have ambitious space programmes. The United Arab Emirates (UAE), for example, placed the Arab world's first interplanetary spacecraft in orbit around Mars in 2021 \citep{clark_arab_2021}. However, the UAE and Saudi Arabia are classified as high-income economies \citep{world_bank_world_2026}, and they face different constraints from most of the Global South. Indonesia, a signatory of the Bogotá Declaration, and other Southeast Asian states would offer a useful further comparison, as would Mexico and Argentina in Latin America. China is excluded because it is treated as a dominant power in the preceding subsections. The selected cases are illustrative and do not represent the full diversity of the Global South.

\subsubsection{The Bogotá Declaration}
Satellites in geostationary orbit, about 36,000 km above the equator,
match the Earth's rotation and appear fixed in the sky, which makes the
orbit especially valuable for communications and broadcasting
(\cref{app:orbits}). Because the number of usable positions is limited,
early access mattered. The Bogotá Declaration reflected long-standing
frustrations among equatorial states that access to valuable orbital
resources was being shaped by a system favouring those with existing
space capabilities. Adopted on 3 December 1976 by Brazil, Colombia,
Congo, Ecuador, Indonesia, Kenya, Uganda and Zaire, the declaration
argued that the geostationary orbit was a natural resource and that the
segments above each equatorial state fell under their national
sovereignty \citep{japan_aerospace_exploration_agency_declaration_nodate,agama_effects_2017}. The claim
conflicted with Article II of the 1967 \gls{ost}, which prohibits
national appropriation of outer space \citep{noauthor_treaty_1967}, and it gained little international support.
Its underlying demand for fairer access proved more durable. Equitable access had been part of the \gls{itu} Convention since 1973, and a 1982 revision added explicit reference to the special needs of developing countries \citep{georgetown_space_law_group_geostationary_1984}. Similar language now appears in the \gls{itu} Constitution \citep{international_telecommunication_union_constitution_nodate}. In 1988, an ITU conference sought to put the principle into practice through a plan giving each member state an orbital position in certain frequency bands \citep{hobe_geostationary_2007}. The
Bogotá Declaration can be read as an early attempt to resist soft
lock-out \citep{stone_could_2026}, and its failure suggests how difficult
it is for latecomers to change rules once established space powers have
shaped them.

\end{document}